\documentclass[aps,prb,reprint,superscriptaddress,longbibliography,floatfix]{revtex4-2}
\usepackage[T1]{fontenc}
\usepackage{lmodern}
\usepackage{amsmath,amssymb,amsfonts,mathtools,bm,mathrsfs}
\usepackage{graphicx,booktabs,microtype,longtable,placeins}
\usepackage{xcolor}
\usepackage{hyperref}
\usepackage{orcidlink}
\hypersetup{citecolor=blue,colorlinks=true,urlcolor=blue}
\newcommand{\bk}{\bm{k}}

\newcommand{\bA}{\bm{A}}

\newcommand{\BZ}{\int_{\mathrm{BZ}}[d\bk]}
\newcommand{\eint}{\int_{-\infty}^{\infty}\frac{d\epsilon}{2\pi}}
\newcommand{\Tr}{\operatorname{Tr}}
\newcommand{\tr}{\operatorname{tr}}
\newcommand{\Real}{\operatorname{Re}}
\newcommand{\Imag}{\operatorname{Im}}

\newcommand{\Acal}{\mathcal A}
\newcommand{\Dcal}{\mathcal D}
\newcommand{\Kcal}{\mathcal K}

\newcommand{\Gam}{\widetilde\Gamma}
\newcommand{\Om}{\Omega}
\newcommand{\Lam}{\Lambda}
\newcommand{\ff}{f_{\rm F}}
\newcommand{\eps}{\varepsilon}
\newcommand{\order}{\mathcal O}
\newcommand{\geomcell}{\raggedright\let\\\tabularnewline}

\allowdisplaybreaks[4]

\begin{document}

\title{Quantum geometry of third-order dc response from a Keldysh formulation}

\author{Kazuki Nakazawa\,\orcidlink{0000-0002-7509-6540}}
\thanks{These authors contributed equally to this work.}
\affiliation{RIKEN Center for Quantum Computing (RQC), 2-1 Hirosawa, Wako, Saitama 351-0198, Japan}

\author{Junya Shibata\,\orcidlink{0009-0002-4944-3358}}
\thanks{These authors contributed equally to this work.}
\affiliation{Department of Electrical, Electronic and Communications Engineering, Toyo University, Kawagoe, Saitama, 350-8585, Japan}

\date{\today}
\begin{abstract}
The third-order electrical response probes both band dispersion and quantum geometry even in centrosymmetric materials.
The dependence of the response on the relaxation time $\tau$ helps distinguish these contributions.
We use Keldysh Green functions with constant, field-independent scalar self-energies to derive the nonlinear response of Hermitian one-body observables. The Hamiltonian and observable are instantaneous functions of a spatially uniform vector potential and transform covariantly under static gauge transformations.
With all electromagnetic contact vertices included, the dc limit is regular at every order for which the required derivatives exist, at fixed positive broadening and with a gauge-compatible trace and an analytic traced response numerator.
For smooth periodic finite-band Hamiltonians with separated bands, we take the dc limit at finite broadening, integrate over energy, and then expand at fixed positive temperature to obtain analytically all coefficients of nonnegative powers of the relaxation time in the third-order dc charge conductivity.
The terms proportional to $\tau^3$ and $\tau^2$ reproduce the nonlinear Drude and Berry-curvature-quadrupole responses, respectively.
At order $\tau$, two contributions accompany the Berry-connection-polarizability response.
The first is a kinetic correction that depends only on the band dispersion.
The second, a quantum metric--Hessian (QMH) term, can remain finite in the Hall conductivity. This term was denoted by HG in the first version of this work (arXiv:2612.08493v1).
The exact steady state of a single-band model independently yields the same kinetic correction.
Both the kinetic and QMH terms are third-order counterparts of corrections to the distribution function that are quadratic in the electric field.
In a complete band basis, the contribution at order $\tau$ from the torsion of the real connection cancels that from the imaginary parts of three-band loops.
The $\tau$-independent term involves only the second-order positional shift, the Berry curvature, and the symplectic connection.
By writing out the virtual paths through intermediate bands, we show how derivatives of these tensors account for all closed products involving four distinct bands.
In a chiral kagome model, QMH reverses the sign of the coefficient of $\tau$ in the longitudinal conductivity.
In an inversion-symmetric two-orbital model with a real Hamiltonian, QMH qualitatively changes the Hall response even though the Berry curvature vanishes.
The expansion in powers of the relaxation time relates the finite-broadening Green-function response to the equilibrium geometry of the bands.
Comparison with earlier formulations clarifies both the differences in the weights of shared geometric tensors and the distinction of the kinetic and QMH contributions from previously established terms.
\end{abstract}
\maketitle

\section{Introduction}\label{sec:intro}
The electrical response of Bloch electrons depends both on the dispersion of the bands and on the internal structure of the Bloch states. The spin Hall effect, current-induced spin and orbital polarization, and spin--orbit torques illustrate this dependence~\cite{Sinova2004,Edelstein1990,Gobel2025cp,Jo2024,Johansson2024}. In semiconductor heterostructures, tunable spin--orbit and Zeeman interactions provide access to the electronic spin texture~\cite{Scappucci2021,Terrazos2021,StanoLoss2025,NLKL2024,NakazawaNSdH2026}. To describe these effects within a common theory, we consider the nonlinear response of the charge current, spin, and other one-body observables.

Theories of nonlinear optical and dc response relate interband coherence and nonequilibrium occupations to the Berry curvature and the quantum metric~\cite{Kubo1957,Sipe2000,GYN2014,SF2015,PMOM,JL,MP,MN,DLX2021,DWSLX,OK2022}. Second-order transverse and nonreciprocal transport has been investigated in noncentrosymmetric, magnetic, and topological systems~\cite{Kang2019,Ma2019,He2018,Legg2022,Wang2022,Wang2023,Li2021,Ideue2017,Yokouchi2017,IN2020,Pan2019,LLK2022}. Quantum-metric currents, disorder, interband corrections, and orbital moments also enter nonlinear charge and thermoelectric transport~\cite{GCC2023,AXC2023,DLACA2023,DWSO2021,YNY2023,NYY2024,NYY2025,Thenapparambil2026}.

In centrosymmetric materials, the leading nonlinear charge response allowed by symmetry is cubic in the electric field. This makes third-order transport a useful probe of electronic structure. Third-harmonic measurements also probe the cubic response in noncentrosymmetric materials. Third-order transverse signals in MoTe$_2$ and TaIrTe$_4$ have been interpreted in terms of the Berry-connection polarizability (BCP)~\cite{Lai2021BCP,Wang2022TaIr}, while measurements in few-layer WTe$_2$ have highlighted the longitudinal quantum-metric-quadrupole (QMQ) response~\cite{Liu2025QuantumMetricQuadrupole}.

Experiments on the antiferromagnets FeSn and MnBi$_2$Te$_4$ have demonstrated the relevance of the Berry curvature and the quantum metric to third-order transport~\cite{Sankar2024FeSn,LiMnBi2Te42024}. A magnetization-odd third-order transverse response in Fe$_3$GaTe$_2$ has been interpreted in terms of the symplectic connection~\cite{Cao2026Symplectic}. Studies of nonlinear transport in the kagome metal RbV$_3$Sb$_5$ have explored possible connections to loop-current order and quantum-metric effects~\cite{Shi2026Kagome}. Ferroaxial symmetry breaking also permits a time-reversal-even nonlinear Hall response~\cite{WatanabeFerroaxial2026}. Third-order transport thus probes band geometry and electronic order across a range of crystal and magnetic symmetries.

One way to distinguish contributions to the third-order conductivity is to examine how they scale with the relaxation time. The nonlinear Drude term reflects the band dispersion~\cite{WolffPearson1966,WangRessler1969,PMOM,WatanabeOshikawa2020}. The Hall response from the Berry-curvature quadrupole (BCQ) is quadratic in the relaxation time~\cite{PMOM,LiuThirdOrder2022}. The contributions from the BCP, an inverse-gap-weighted quantum metric, are linear in the relaxation time and include the QMQ~\cite{LiuThirdOrder2022,MandalThirdOrder2024,GongThirdOrder2026}. The intrinsic Hall and symplectic-connection responses are nominally lifetime independent~\cite{XiangThirdOrder2023,MandalThirdOrder2024}.

Two features complicate the interpretation of transport measurements. Geometric and disorder-mediated contributions can scale with the same power of the relaxation time~\cite{Barman2025Disorder,GongThirdOrder2026}, so the exponent alone cannot identify the microscopic mechanism. Moreover, an anisotropic Ohmic current can contribute to a transverse conductivity component, which then differs from the Hall response~\cite{TsirkinSouza2022}. To interpret the measurements, one must therefore determine which geometric quantities and which corrections to the nonequilibrium distribution enter each coefficient.

Semiclassical and density-matrix approaches describe nonlinear transport in terms of field-induced changes in occupations and wave functions. In the Green-function approach, the spectral width remains finite during the energy integration, and the electromagnetic contact vertices and the observable enter on the same footing. General formulations in the length and velocity gauges have established how spurious low-frequency singularities cancel~\cite{AversaSipe1995,VenturaGauge2017,PassosVelocity2018,PMOM,JL}. Using Green functions, Rostami and Cappelluti derived the third-order longitudinal dc response of two-dimensional Dirac bands, including a constant-width benchmark and a conserving treatment~\cite{RostamiCappelluti2021}. In multiband systems, the second-order calculation shows explicitly how contact vertices ensure a regular dc limit~\cite{Shibata2026}.

The choice of relaxation model can affect the subleading coefficients in the lifetime expansion. We therefore seek a derivation that establishes the dc limit for observables satisfying the gauge-covariance and instantaneous-field conditions specified below and relates the full multiband geometry directly to the third-order Keldysh kernel.

We first derive the finite-frequency response of a general Hermitian one-body observable in the constant-broadening Keldysh formalism, assuming that the Hamiltonian and observable depend instantaneously on the spatially uniform vector potential. Static gauge covariance of both operators, a field-independent scalar self-energy, and a gauge-compatible trace with an analytic numerator allow us to show that the apparent inverse-frequency singularities cancel at every order at fixed positive broadening. Specializing the resulting third-order dc kernel to the electric current gives a finite-band expression that retains all Peierls vertices.

For smooth periodic finite-band Hamiltonians with separated bands, in the order of limits specified in Sec.~\ref{sec:hierarchy}, the coefficients of $\tau^3$, $\tau^2$, $\tau$, and $\tau^0$ can all be expressed in terms of equilibrium band quantities. The two leading terms reproduce the nonlinear Drude and BCQ responses. The coefficient linear in the relaxation time contains the full BCP response, a kinetic correction, and a quantum metric--Hessian (QMH) term. The lifetime-independent coefficient involves the second-order positional shift, the Berry curvature, and the symplectic connection. Derivatives of lower-order geometric tensors account for all closed products of four distinct bands in the momentum-resolved Green-function kernel. The derivation shows how torsion cancels the imaginary parts of three-band loops at order $\tau$ and how the pair and multiband remainders cancel at order $\tau^0$.

An independent expansion of the exact single-band steady state at finite broadening recovers the kinetic correction. Both this correction and QMH can be understood as a drift of the occupation associated with the second-order quasiequilibrium shift~\cite{Kitamura2026}. Comparing the coefficients with those of earlier theories shows how field-induced energy shifts, occupation corrections, and relaxation prescriptions affect the geometric response at linear and zeroth order in the relaxation time.

Two models illustrate how QMH affects longitudinal and Hall transport. In a chiral kagome model, QMH reverses the sign of the longitudinal coefficient linear in the relaxation time. In a real two-orbital model, its contribution to the Hall response can be as large as that of the BCP terms.

Section~\ref{sec:formalism} develops the general theory and establishes the dc limit. Sections~\ref{sec:hierarchy}, \ref{sec:tau1}, and \ref{sec:tau0} give the charge conductivity order by order in the relaxation time. Section~\ref{sec:toy_numerics} examines QMH in the two models. Section~\ref{sec:discussion} compares the results with earlier formulations and discusses symmetry and experimental implications. We summarize our findings in Sec.~\ref{sec:summary}.

Appendices~\ref{app:ac}--\ref{app:tau0reduction} derive the Green-function kernels and reduce each coefficient to band quantities. Appendix~\ref{app:TRparity} gives the time-reversal parity of the coefficients. The Supplemental Material (SM) gives two derivations of the geometric expressions, one direct and one organized by the number of distinct bands. It also derives and numerically checks the exact scalar steady state, compares individual coefficients, and presents further multiband tests and comparisons with experiment.

\section{Keldysh formulation of arbitrary-order response}
\label{sec:formalism}
\subsection{Hamiltonian, observables, and self-energy approximation}
\label{sec:basics}
Let $\hat{H}_0$ be a Hermitian single-particle Hamiltonian in an arbitrary fixed basis. The basis may include spin and orbital indices, and the Hamiltonian may include a background magnetic field. We introduce an additional spatially uniform, time-dependent electromagnetic vector potential $\bA(t)$ and expand the Hamiltonian and the measured one-body operator,
\begin{align}
\hat{H}[\bA]&=\hat{H}_0+\sum_{r=1}^3\frac{1}{r!}\hat{h}_{i_1\cdots i_r} A_{i_1}\cdots A_{i_r}+\order(A^4),\label{eq:hamexpand}\\
\hat{O}[\bA]&=\hat{O}_0+\sum_{r=1}^3\frac{1}{r!}\hat{O}_{i_1\cdots i_r} A_{i_1}\cdots A_{i_r}+\order(A^4),\label{eq:obsexpand}\\
\hat{h}_{i_1\cdots i_r}
&=\left.\partial_{A_{i_1}}\cdots\partial_{A_{i_r}}\hat{H}\right|_{\bA=0},\\
\hat{O}_{i_1\cdots i_r}
&=\left.\partial_{A_{i_1}}\cdots\partial_{A_{i_r}}\hat{O}\right|_{\bA=0}.
\end{align}
An observable that depends explicitly on the driving field, such as the charge current $\hat{j}_a=-\partial \hat{H}/\partial A_a$, requires the corresponding field derivatives. For a spin density independent of $\bA$, only $\hat{O}_0$ remains. The expansions shown here stop at third order. The definitions apply at any order for which the required derivatives exist.

Throughout the operator formulation, $\hat H[\bm A(t)]$ and $\hat O[\bm A(t)]$ are instantaneous functions of the spatially uniform vector potential, without explicit dependence on its time derivatives or history. Their field derivatives are therefore independent of the external frequencies. We assume that all field derivatives required at the order under consideration exist.

Throughout the arbitrary-basis formulation, hats denote operators on the one-particle Hilbert space, including Green functions and operator-valued kernels. We write individual matrix elements without hats. For a general one-body observable, the nonequilibrium expectation value is obtained from the lesser Green function~\cite{Keldysh1965,HaugJauho2008,StefanucciVanLeeuwen2013} as
\begin{equation}
\langle \hat{O}(t)\rangle=-i\Tr\left[\hat{O}[\bA(t)]\hat{G}_{\bm A}^<(t,t)\right],
\label{eq:O_lesser}
\end{equation}
where $G^<_{\bm A,\alpha\beta}(t,t')=\langle\alpha|\hat{G}_{\bm A}^<(t,t')|\beta\rangle=i\langle c^\dagger_\beta(t')c_\alpha(t)\rangle$ and $\Tr$ denotes the trace over the full one-particle Hilbert space, with the appropriate volume normalization for an intensive observable. The response follows by expanding both $\hat{O}[\bA]$ and the nonequilibrium Green function in powers of the external field. We represent all operators and Green functions in the same arbitrary fixed basis. We need no assumption of translational symmetry, no momentum representation, and no spectral decomposition of $\hat{H}_0$.

For the unperturbed system at chemical potential $\mu$, we use the equilibrium Green functions
\begin{align}
\hat{G}^{\mathrm R}(\epsilon)&=[(\epsilon+\mu+i\gamma)\hat{\mathbf{1}}-\hat{H}_0]^{-1},\\
\hat{G}^{\mathrm A}(\epsilon)&=[(\epsilon+\mu-i\gamma)\hat{\mathbf{1}}-\hat{H}_0]^{-1},\\
\hat{\Lam}(\epsilon)&=\hat{G}^{\mathrm A}(\epsilon)-\hat{G}^{\mathrm R}(\epsilon),\quad \hat{G}^<=\ff(\epsilon)\hat{\Lam}(\epsilon),\label{eq:closure}
\end{align}
where $\gamma>0$ and $\tau=\hbar/(2\gamma)$. The equilibrium reservoir has field-independent self-energies $\hat\Sigma^{\mathrm R,\mathrm A}=\mp i\gamma\hat{\mathbf 1}$ and $\hat\Sigma^<=2i\gamma\ff(\epsilon)\hat{\mathbf 1}$. The field couples to the Hamiltonian and the observable, leaving the broadening fixed. We consider the stationary response after adiabatic switching, when transients due to initial correlations have died out. The driven lesser Green function then follows from the Dyson expansion at fixed self-energy.

Here $\epsilon$ is measured from $\mu$, which is fixed by the reservoir along with the temperature, and $\ff(\epsilon)=[1+\exp(\epsilon/T)]^{-1}$, with $T$ in energy units ($k_{\rm B}=1$ unless explicitly restored). The equilibrium relation $\hat{G}^<=\ff(\hat{G}^{\mathrm A}-\hat{G}^{\mathrm R})$ applies to the unperturbed propagators. We do not impose it on the driven Green function.

\subsection{Arbitrary-frequency response and dc limit}

\subsubsection{General response at arbitrary order}

With the Fourier convention $A_i(t)=\int d\omega\,e^{-i\omega t}A_i(\omega)/(2\pi)$, the electric field is $E_i(\omega)=i\omega A_i(\omega)$. The output frequency equals the sum of the input frequencies. We symmetrize the $r$th-order response tensor $\chi^{(r)}$ over simultaneous permutations of the input indices and their frequencies. The convolution of the electric fields then carries no additional factor of $1/r!$. Ordered partitions provide a compact expression for the response at arbitrary order and frequency in any one-particle basis (see also Refs.~\cite{PassosVelocity2018,PMOM,JL}).

Let $L=\{1,\ldots,r\}$ be the set of input labels, each specifying a Cartesian index and a frequency. The labels in $C\subseteq L$ attach directly to the observable. An ordered partition $\mathcal B=(B_1|\cdots|B_m)$ of the remaining labels $L\setminus C$ assigns one block to each Hamiltonian vertex. We denote by $\operatorname{OP}(S)$ the set of ordered partitions of $S$ into nonempty blocks, including a unique empty partition for $S=\varnothing$. We write $|\mathcal B|=m$. The vertices $\hat h_B$ and $\hat O_C$ are derivatives with respect to the field components in the corresponding blocks, with $\hat O_{\varnothing}=\hat O_0$.

For a given pair $(C,\mathcal B)$, the Langreth rules~\cite{HaugJauho2008,StefanucciVanLeeuwen2013} yield $m+1$ terms in the lesser-component expansion, labeled by $p\in\{0,\ldots,m\}$ according to the position of the lesser Green function. With the equilibrium relation $\hat G^<=\ff\hat\Lam$, the $p$th term contains $p$ retarded Green functions, one spectral factor $\hat\Lam$, and $m-p$ advanced Green functions. For the empty partition, $\hat P_0(\varnothing)=\hat\Lam$. We shift the integration variable in each term so that all Fermi functions have the same energy argument. We then define the operator-valued numerator
\begin{align}
\hat{N}^{(r)}_{O;L}(\bm\omega)
=\eint\ff(\epsilon)
\sum_{C\subseteq L}
\sum_{\mathcal B\in\operatorname{OP}(L\setminus C)}
\sum_{p=0}^{|\mathcal B|}
\hat{O}_C\hat P_p(\mathcal B).
\label{eq:generalnumerator}
\end{align}
We specify $\hat P_p$ and its energy arguments in Appendix~\ref{app:ac}. The subscript $O$ denotes the entire operator family $\hat{O}[\bA]$, including its zero-field value $\hat{O}_0$. The numerator contains all Hamiltonian vertices and all terms arising from the explicit field dependence of the observable. The one-particle trace, the factorial, the prefactor of the lesser Green function, and the electric-field denominators enter separately in the $r$th-order response,
\begin{equation}
\chi^{(r)}_{O;L}(\bm\omega)
=\frac{-i}{r!}
\frac{\Tr\hat{N}^{(r)}_{O;L}(\bm\omega)}
{\prod_{j\in L}(i\omega_j)}.
\label{eq:generalacresponse}
\end{equation}
Equations~\eqref{eq:generalnumerator} and \eqref{eq:generalacresponse} do not assume translational symmetry or any particular basis.

To see why the apparent divergences in Eq.~\eqref{eq:generalacresponse} cancel, consider a static shift of the vector potential. For particles of charge $-e$ ($e>0$), a spatially uniform shift $\bA_0$ is implemented by the unitary transformation
\begin{equation}
\hat{U}(\bA_0)=\exp\left[-\frac{ie}{\hbar}\bA_0\cdot\hat{\bm r}\right],
\end{equation}
where $\hat{\bm r}$ is the position operator. We assume that the shift is a pure gauge under the boundary conditions of the system. We assume that the Hamiltonian and the observed operator transform covariantly,
\begin{align}
\hat{H}[\bA+\bA_0]&=\hat{U}(\bA_0)\hat{H}[\bA]\hat{U}^\dagger(\bA_0),\label{eq:staticcovarianceH}\\
\hat{O}[\bA+\bA_0]&=\hat{U}(\bA_0)\hat{O}[\bA]\hat{U}^\dagger(\bA_0).
\label{eq:staticcovariance}
\end{align}
The corresponding infinitesimal generator is
\begin{equation}
\mathscr D_b\hat{M}
=-\frac{ie}{\hbar}[\hat r_b,\hat{M}].
\label{eq:softgenerator}
\end{equation}
The scalar, field-independent self-energy ensures that the Green functions transform under the same unitary conjugation.

The commutator derivation $\mathscr D_b$ satisfies the Leibniz rule. Differentiating Eqs.~\eqref{eq:staticcovarianceH} and \eqref{eq:staticcovariance} gives
\begin{align}
\mathscr D_b \hat{h}_B&=\hat{h}_{B\cup\{b\}},\\
\mathscr D_b \hat{O}_C&=\hat{O}_{C\cup\{b\}}.
\end{align}
Its action on the retarded, advanced, and spectral Green functions is given by
\begin{align}
\mathscr D_b\hat{G}^{\mathrm R,\mathrm A}
&=\hat{G}^{\mathrm R,\mathrm A}\hat{h}_b\hat{G}^{\mathrm R,\mathrm A},\\
\mathscr D_b\hat{\Lam}
&=\hat{G}^{\mathrm R}\hat{h}_b\hat{\Lam}+\hat{\Lam} \hat{h}_b\hat{G}^{\mathrm A}.
\end{align}
These identities hold for arbitrary shifts of the energy arguments. By the Leibniz rule, applying $\mathscr D_b$ to the $(r-1)$th-order numerator inserts a zero-frequency component $b$ of the vector potential in every possible position. The insertion either creates a new Hamiltonian vertex or differentiates an existing Hamiltonian vertex or the observable once more with respect to the field. As shown in Appendix~\ref{app:ac}, the resulting terms are in one-to-one correspondence with the labeled terms of the $r$th-order numerator at $\omega_b=0$. Hence
\begin{equation}
\left.
\hat{N}^{(r)}_{O;L}(\bm\omega)
\right|_{\omega_b=0}
=
\mathscr D_b
\hat{N}^{(r-1)}_{O;L\setminus\{b\}}
(\bm\omega_{\setminus b}).
\label{eq:softward}
\end{equation}
Here $\bm\omega_{\setminus b}$ denotes the remaining $r-1$ frequencies, which need not vanish.

To show that the numerator has zero trace when one input frequency vanishes, let $\hat{N}_b^{(r-1)}[\bA_0]$ denote the lower-order numerator $\hat{N}^{(r-1)}_{O;L\setminus\{b\}}(\bm\omega_{\setminus b})$ evaluated in the presence of a uniform static background vector potential $\bA_0$. By Eqs.~\eqref{eq:staticcovarianceH} and \eqref{eq:staticcovariance}, the same unitary transformation acts on the Green functions and on every field derivative of the Hamiltonian and the observable. The full lower-order numerator therefore satisfies
\begin{equation*}
\hat{N}_b^{(r-1)}[\bA_0]
=\hat{U}(\bA_0)\hat{N}_b^{(r-1)}[0]\hat{U}^\dagger(\bA_0).
\end{equation*}
Provided that the complete one-particle trace, or its volume-normalized regularization, is invariant under this gauge transformation, we have
\begin{equation*}
\Tr\hat{N}_b^{(r-1)}[\bA_0]
=\Tr\hat{N}_b^{(r-1)}[0].
\end{equation*}
Assuming that the derivative and the trace commute, we differentiate this equality with respect to the static vector potential. Using Eq.~\eqref{eq:softward}, we obtain
\begin{align}
\left.
\Tr\hat{N}^{(r)}_{O;L}(\bm\omega)
\right|_{\omega_b=0}
&=-\frac{ie}{\hbar}
\Tr\left[\hat r_b,\hat{N}_b^{(r-1)}[0]\right]
\nonumber\\
&=\left.
\frac{\partial}{\partial A_{0b}}
\Tr\hat{N}_b^{(r-1)}[\bA_0]
\right|_{\bA_0=0}
\nonumber\\
&=0.
\label{eq:softtrace}
\end{align}
The trace of the commutator thus vanishes by invariance under a finite static gauge transformation. The proof avoids an unrestricted appeal to cyclicity of the trace in an infinite-dimensional Hilbert space (Appendix~\ref{app:softproof}). Since $b$ is arbitrary, the traced numerator vanishes as soon as any one input frequency is zero. The other frequencies can remain finite, so this cancellation precedes the dc limit.

At fixed $\gamma>0$, the shifted resolvents are analytic in a neighborhood of zero frequencies. Provided that the spectral trace and energy integral preserve this analyticity, Eq.~\eqref{eq:softtrace} implies
\begin{equation}
\Tr\hat{N}^{(r)}_{O;L}(\bm\omega)
=\left(\prod_{j\in L}\omega_j\right)
N^{(r)}_{\mathrm{reg},O;L}(\bm\omega),
\label{eq:softfactorization}
\end{equation}
where $N^{(r)}_{\mathrm{reg},O;L}$ is analytic near the origin. All apparent inverse-frequency singularities in Eq.~\eqref{eq:generalacresponse} are consequently removable. The homogeneous dc response is uniquely determined by the mixed frequency derivative
\begin{equation}
\chi^{(r),\mathrm{dc}}_{O;L}
=\left.
\frac{-i}{i^r r!}
\left(\prod_{j\in L}\partial_{\omega_j}\right)
\Tr\hat{N}^{(r)}_{O;L}
\right|_{\bm\omega=0}.
\label{eq:generalsoftdc}
\end{equation}
This result requires a gauge-compatible trace (or trace per unit volume) and analyticity of the traced, energy-integrated numerator near zero external frequencies. For a smooth finite-orbital periodic Hamiltonian on a compact Brillouin zone (BZ) at fixed positive $\gamma$ and $T$, bounded vertices and resolvents provide the required local domination. For an unbounded continuum Hamiltonian, these conditions must be imposed separately.

The frequency derivatives distribute $r$ energy derivatives among the Green functions. In the common-energy representation of Eq.~\eqref{eq:generalnumerator}, the internal propagators are independent of the frequencies assigned to the observable through $C$. By the instantaneous-field assumption, the observable vertices also have no explicit frequency dependence. The mixed derivative therefore removes all terms with $C\ne\varnothing$ in Eq.~\eqref{eq:generalsoftdc}. The field derivatives of the observable are still essential for the cancellation that makes the dc limit regular.

Under the assumptions above, this argument applies at every order in any basis. In a periodic system it reduces to the integral of a total derivative over the Brillouin zone~\cite{MP,NLKL2024,Shibata2026}, as shown in Appendix~\ref{app:ac}. Its scope is limited to a homogeneous static gauge insertion. The full nonlinear electromagnetic Ward identities at finite wave vector and frequency~\cite{RostamiWard2021} go beyond this statement, and physical divergences can still arise in the clean limit $\gamma\to0$.

\subsubsection{Third-order response}

For $r=3$, the overall phase factor in Eq.~\eqref{eq:generalacresponse} becomes $-i/i^3=1$. With $L=\{1,2,3\}$, the complete arbitrary-frequency response is therefore
\begin{align}
\chi^{(3)}_{O;123}(\bm\omega)
&=\frac{1}{3!\,\omega_1\omega_2\omega_3}
\eint\ff(\epsilon)
\nonumber\\
&\quad\times
\sum_{C\subseteq L}
\sum_{\mathcal B\in\operatorname{OP}(L\setminus C)}
\sum_{p=0}^{|\mathcal B|}
\Tr\bigl[\hat{O}_C\hat P_p(\mathcal B)\bigr].
\label{eq:acformal}
\end{align}
The perturbative expansion in Eq.~\eqref{eq:acformal} contains 26 terms. Applying the Langreth rules to extract their lesser components gives 75 terms, including all field derivatives of the observable. The explicit finite-frequency Green-function products for the different vertex topologies are given in Appendix~\ref{app:ac}.

For the three incoming legs $b,c,d$, Eq.~\eqref{eq:softward} takes the form
\begin{equation}
\hat{N}^{(3)}_{O;bcd}(0,\omega_c,\omega_d)
=
\mathscr D_b
\hat{N}^{(2)}_{O;cd}(\omega_c,\omega_d).
\end{equation}
The complete second-order ac numerator thus generates the third-order numerator with one static input. This second-order numerator extends the conductivity kernel of Ref.~\cite{Shibata2026} to an arbitrary observable. Applying the same identity to $\omega_c=0$ and $\omega_d=0$ shows that the traced numerator of Eq.~\eqref{eq:acformal} contains a factor $\omega_b\omega_c\omega_d$. The dc limit is therefore independent of the ratios in which the three input frequencies approach zero.

To express the dc response compactly, we introduce the normalized symmetrization operator acting on the three input indices
\begin{equation}
\mathcal S_{bcd}X_{bcd}
=\frac{1}{3!}\sum_{\pi\in S_3}
X_{\pi(b)\pi(c)\pi(d)}.
\label{eq:tau0symmetrizer}
\end{equation}
At finite frequency each Cartesian index and its frequency are permuted as a pair. For two inputs, $\mathcal S_{bc}$ denotes the average over the two permutations.

Evaluating the mixed third derivative in Eq.~\eqref{eq:generalsoftdc} and pairing the resulting Green-function products with their Hermitian conjugates, assuming cyclic trace rearrangements are valid for these products, we obtain
\begin{align}
\chi^{(3),\mathrm{dc}}_{O;bcd}
&=\frac{\hbar^3}{3}\eint\ff(\epsilon)
\Real\Tr\bigl[\hat{O}_0\,\hat{K}_{bcd}\bigr],
\label{eq:dcO}\\
\hat{K}_{bcd}
&=6\mathcal S_{bcd}\hat{K}_{111}(b,c,d)
\nonumber\\
&\quad+3\mathcal S_{bcd}\hat{K}_{21}(bc;d)
+(\partial_\epsilon^3\hat{G}^{\mathrm R})\hat{h}_{bcd}\hat{\Lam}.
\nonumber
\end{align}
The three terms in $\hat{K}_{bcd}$ correspond to the square, triangle, and bubble diagrams, respectively. The factor 6 counts the orderings of the first-order Hamiltonian vertices. The factor 3 counts the choices of the two field indices at the second-order contact vertex. The $7+6+1$ matrix products are derived in Appendix~\ref{app:dc}. The real part in Eq.~\eqref{eq:dcO} results from pairing complex conjugates in the full mixed derivative. The cyclic trace condition for this pairing is automatic for finite matrices and the usual Brillouin-zone trace; for a more general infinite system, it must be justified separately from static gauge invariance.

Although Eq.~\eqref{eq:dcO} gives the third-order dc response of the full field-dependent one-body observable $\hat{O}[\bA]$ in any one-particle basis, only its zero-field vertex $\hat{O}_0$ appears explicitly. For a crystal, the Bloch representation allows us to resolve this expression into band contributions.

\subsection{Band representation of charge conductivity}\label{sec:bands}
Consider particles of charge $-e$ ($e>0$) in a periodic crystal described by a finite-dimensional tight-binding Hamiltonian. Let $|\bm R,\alpha\rangle$ denote a localized orbital centered at $\bm R+\bm x_\alpha$, where $\bm R$ is a Bravais lattice vector and $\bm x_\alpha$ is the position of orbital $\alpha$ within the unit cell. We adopt the orbital-center Bloch convention,
\begin{equation}
|\bk,\alpha\rangle=\frac{1}{\sqrt{N_c}}\sum_{\bm R}e^{i\bk\cdot(\bm R+\bm x_\alpha)}|\bm R,\alpha\rangle,
\label{eq:orbital_center_bloch}
\end{equation}
with $N_c$ the number of unit cells. In the Peierls approximation, we represent the position operator by the orbital centers and neglect off-diagonal position matrix elements between localized orbitals. The electromagnetic coupling is then implemented by $H[\bA](\bk)=H_0(\bk+e\bA/\hbar)$, including both intercell and intracell displacements.

The orbital embedding is essential for the definition of the momentum derivatives entering the response. For example, in an orbital convention without the factors $e^{i\bk\cdot\bm x_\alpha}$ in Eq.~\eqref{eq:orbital_center_bloch}, the corresponding derivatives of the Bloch Hamiltonian are
\begin{align}
D^{\mathrm{orb}}_i H_{\mathrm{cell}}&=\partial_i H_{\mathrm{cell}}-i[X_i,H_{\mathrm{cell}}],\nonumber\\
(X_i)_{\alpha\beta}&=x_{\alpha,i}\delta_{\alpha\beta}.
\label{eq:orbital_embedding_derivative}
\end{align}
Higher Peierls vertices follow from repeated application of these position-covariant derivatives. We retain the full orbital model. In general, the Peierls approximation is inequivalent to projecting a continuum electromagnetic Hamiltonian onto an arbitrary subset of bands~\cite{VenturaGauge2017,PassosVelocity2018}.

From here on, hats are omitted for the Bloch matrices and their representations in the band basis. In particular, $H_0(\bk)$ and $O_0(\bk)$ are the Bloch matrices of $\hat{H}_0$ and $\hat{O}_0$, respectively. In this representation, Eq.~\eqref{eq:O_lesser} becomes
\begin{equation}
\langle\hat{O}(t)\rangle=-i\BZ\eint\tr\left[O[\bA(t)]G_{\bm A}^<(t,\epsilon,\bk)\right].
\label{eq:O_lesser_bloch}
\end{equation}
Here $[d\bk]=d^{d}k/(2\pi)^d$ in $d$ spatial dimensions. In this expression $G_{\bm A}^<(t,\epsilon,\bk)=\hbar^{-1}\int du\,e^{i\epsilon u/\hbar}G_{\bm A}^<(t+u/2,t-u/2,\bk)$ is the energy-domain Wigner transform with time evolution referred to the chemical potential, as in Sec.~\ref{sec:basics}. The trace $\tr$ runs over the internal degrees of freedom at fixed $\bk$.

In the fixed Peierls orbital basis, let $V^{\rm orb}_{i_1\cdots i_j}=\partial_{i_1}\cdots\partial_{i_j}H_0$ with $\partial_i=\partial/\partial k_i$. At each momentum, we diagonalize the Hamiltonian as $H_0=U\eps U^\dagger$, with $\eps_{nm}=\eps_n\delta_{nm}$. We denote the corresponding matrices in the band basis by $V_{i_1\cdots i_j}=U^\dagger V^{\rm orb}_{i_1\cdots i_j}U$. The Berry connection and covariant derivative are
\begin{align}
\Acal_i&=iU^\dagger\partial_iU,\qquad
\Dcal_i X = \partial_i X - i[\Acal_i,X],\\
V_i &=\Dcal_i\eps=\partial_i \eps + i[\eps,\Acal_i],\label{eq:bandvelocity}\\
V_{ij} &= \Dcal_i V_j, \qquad V_{ijk} = \Dcal_i \Dcal_j V_k.
\label{eq:bandcontacts}
\end{align}
We write $u^n_{a_1\cdots a_s}=\partial_{a_1}\cdots\partial_{a_s}\eps_n$ for the band-energy derivatives, so the physical group velocity is $u^n_a/\hbar$. Thus $V^{nm}_i=u^n_i\delta_{nm}+i(\eps_n-\eps_m)\Acal^{nm}_i$. Here $V^{nm}_i=\langle n|\partial_iH_0|m\rangle$, $V^{nm}_{ij}=\langle n|\partial_i\partial_jH_0|m\rangle$, and $V^{nm}_{ijk}=\langle n|\partial_i\partial_j\partial_kH_0|m\rangle$ are the band matrix elements of derivatives taken in the orbital basis. The order of differentiation and transformation to the band basis matters. For example, $V^{nn}_{ij}$ generally differs from $u^n_{ij}$. In a multiband crystal, replacing $V_{ij}$ and $V_{ijk}$ by the Hessian and third derivative of the band energies would omit virtual transitions. Their contributions are essential for the cancellation of connection-dependent terms.

In the Bloch representation, we make the shift $\epsilon\mapsto\epsilon+\mu$. Henceforth, $\epsilon$ denotes the absolute energy and $\ff(\epsilon)=[1+\exp((\epsilon-\mu)/T)]^{-1}$. Introducing $r_n=(\epsilon-\eps_n+i\gamma)^{-1}$, $a_n=(\epsilon-\eps_n-i\gamma)^{-1}$, and $\ell_n=a_n-r_n$, we write the dc charge response as a finite band sum,
\begin{align}
\sigma^{(3)}_{a;bcd}
&=-\frac{e^4}{\hbar}\BZ\eint\ff(\epsilon)
\nonumber \\
&\times \Real\Bigg\{
2 \mathcal S_{bcd}\sum_{pnml}V^{pn}_aV^{nm}_bV^{ml}_cV^{lp}_d\,F_{pnml}\nonumber\\
&+ \mathcal S_{bcd}\sum_{pnm}V^{pn}_a\Bigl[V^{nm}_{bc}V^{mp}_dH^{21}_{pnm} + V^{nm}_dV^{mp}_{bc}H^{12}_{pnm}\Bigr]\nonumber\\
&+ \frac{1}{3} \sum_{pn}V^{pn}_aV^{np}_{bcd}\,r_n^{[3]}\ell_p\Bigg\}.
\label{eq:bandkernel}
\end{align}
The same band formula applies to a Hermitian one-body observable $O$ satisfying the assumptions of Sec.~\ref{sec:basics} and the static gauge covariance condition in Eq.~\eqref{eq:staticcovariance}. In every term of Eq.~\eqref{eq:bandkernel}, we replace the observed current vertex $V^{pn}_a$ by $O_{pn}=(U^\dagger O_0U)_{pn}$ and the overall prefactor $-e^4/\hbar$ by $+e^3$. In compact substitution notation,
\begin{equation}
\chi^{(3),\mathrm{dc}}_{O;bcd}
=\left.-\frac{\hbar}{e}\,
\sigma^{(3)}_{a;bcd}\right|_{V^{pn}_a\,\mapsto\,O_{pn}},
\label{eq:O_band}
\end{equation}
with all driving vertices $V_b,V_{bc},V_{bcd}$ unchanged. Equation~\eqref{eq:bandkernel} thus gives a band representation for the response of a general observable.

Here $r_n^{[s]}=\partial_\epsilon^sr_n$ and $a_n^{[s]}=\partial_\epsilon^sa_n$. The scalar Green-function weights $F$, $H^{21}$, and $H^{12}$ are given explicitly in Appendix~\ref{app:band}. Equation~\eqref{eq:bandkernel} requires no expansion in $\tau$ and is exact at finite $\gamma$ within the specified finite-band Peierls model, even for degenerate bands. Resolving the result into the geometry of individual bands requires nondegenerate bands or exactly decoupled conserved blocks.

Every closed product of covariantly transformed vertices is invariant under band-by-band phase redefinitions. In the presence of degeneracies, the complete band sum is invariant under unitary rotations within each degenerate subspace. This \emph{band-gauge invariance} is distinct from the homogeneous electromagnetic gauge-invariance identity established above.

\section{Nonlinear Drude and Berry-curvature quadrupole contributions}\label{sec:hierarchy}
We consider smooth periodic finite-band Hamiltonians with isolated band projectors and a strictly positive minimum interband gap. We first take the dc limit at fixed $\gamma>0$, then expand in $\gamma$ at fixed positive temperature. The resulting charge tensor admits the asymptotic expansion
\begin{equation}
\sigma^{(3)}_{a;bcd}=\sigma^{\mathrm D}_{a;bcd}+\sigma^{\mathrm{BCQ}}_{a;bcd}+\frac{e^4\tau}{\hbar^2}Q_{a;bcd}+\frac{e^4}{\hbar}\Kcal^{(0)}_{a;bcd}+o(1).
\label{eq:hierarchy}
\end{equation}
The first two terms scale as $\tau^3$ and $\tau^2$, respectively. Appendix~\ref{app:tau23} establishes the absence of higher inverse powers of $\gamma$ and derives the two leading coefficients directly from Eq.~\eqref{eq:bandkernel}. Throughout, we write $f_n=\ff(\eps_n)$ and $f_n^{(r)}=\left.\partial_\epsilon^r\ff(\epsilon)\right|_{\eps_n}$. We denote the band-energy gradient by $u^n_a=\partial_a\eps_n$ (the physical group velocity is $u^n_a/\hbar$) and the Hessian by $u^n_{ab}=\partial_a\partial_b\eps_n$.
\subsection{Nonlinear Drude contribution}\label{sec:drude}
The familiar intraband contribution is
\begin{equation}
\sigma^{\mathrm D}_{a;bcd}
=\frac{e^4\tau^3}{\hbar^4}\sum_n\BZ
\ff(\eps_n)\,u^n_{abcd}.
\label{eq:drude}
\end{equation}
Equivalently, the intraband contribution is proportional to $-\int u^n_a\partial_{bcd}\ff(\eps_n)$. The tensor is fully symmetric in its four Cartesian indices, so its Hall projection vanishes. For any number $N$ of nondegenerate bands, the intraband tensor follows directly from the $\gamma^{-3}$ coefficient of Eq.~\eqref{eq:bandkernel} via Eq.~\eqref{eq:tau23drudelocal}. It agrees with the third-order Drude tensor obtained from the stationary bare-band Boltzmann equation with an order-independent relaxation time~\cite{Resta2022NonlinearDrude,LiuThirdOrder2022}. Other formulations give the same dependence on the dispersion~\cite{RostamiCappelluti2021,MandalThirdOrder2024,GongThirdOrder2026}. The prefactor, however, can depend on the relaxation prescription (Sec.~\ref{sec:comparison_main}). A globally trivial band can have a nonparabolic dispersion even if its Bloch eigenvectors are independent of momentum.

\subsection{Berry-curvature quadrupole contribution}\label{sec:bcq}
The leading geometric transverse term involves the Berry curvature $\Om^n_{ab}=-2\Imag\sum_{m\ne n}\Acal^{nm}_a\Acal^{mn}_b$ and its momentum-space quadrupole. Symmetrizing over the three input fields gives
\begin{align}
\sigma^{\mathrm{BCQ}}_{a;bcd}
&=-\frac{e^4\tau^2}{3\hbar^3}\sum_n\BZ\ff(\eps_n)\nonumber\\
&\quad\times\bigl[\partial_c\partial_d\Om^n_{ab}
+\partial_b\partial_d\Om^n_{ac}
+\partial_b\partial_c\Om^n_{ad}\bigr],
\label{eq:bcq}
\end{align}
where the sign corresponds to an electron charge of $-e$ and the conventional steady-state relaxation-time approximation (RTA). This expression follows directly from the anomalous velocity and the second field derivative of the distribution~\cite{MandalThirdOrder2024,GongThirdOrder2026,LiMnBi2Te42024}. It is purely Hall and changes sign upon reversal of all time-reversal-odd fields.

In the present calculation, Eq.~\eqref{eq:bcq}, including its prefactor, follows from the band-resolved identity at order $\gamma^{-2}$ in Eq.~\eqref{eq:tau23bcqlocal}. The result holds for any number $N$ of nondegenerate bands within Eq.~\eqref{eq:bandkernel}. Including the Peierls contact vertices and pairing the diagrams with their Hermitian conjugates leaves no other term quadratic in the relaxation time. Different relaxation prescriptions can yield different coefficients for the same curvature-quadrupole structure. Section~\ref{sec:comparison_main} compares these formulations, with particular attention to the subleading lifetime orders.

\section{Conductivity linear in the relaxation time: quantum geometry and band dispersion} \label{sec:tau1}

We turn to the terms linear in the relaxation time in the constant-broadening Keldysh formulation. We use $j_a^{(3)}=\sum_{bcd}\sigma^{(3)}_{a;bcd}E_bE_cE_d$ with no additional factor of $1/3!$. The tensor $\sigma^{(3)}_{a;bcd}$ is symmetric in its three field indices, which we keep explicit.

\subsection{Complete geometric expression}

For $m\ne n$, define the band-pair quantum geometric tensor (QGT) $\mathcal Q^{nm}_{ab}=\Acal^{nm}_a\Acal^{mn}_b=\mathcal G^{nm}_{ab}-i\Omega^{nm}_{ab}/2$, where $\mathcal G^{nm}_{ab}=\Real\mathcal Q^{nm}_{ab}$ and $\Omega^{nm}_{ab}=-2\Imag\mathcal Q^{nm}_{ab}$. The band QGT is $\mathcal Q^n_{ab}=\sum_{m\ne n}\mathcal Q^{nm}_{ab}=\mathcal G^n_{ab}-i\Omega^n_{ab}/2$.
The quantum metric~\cite{ProvostVallee1980} and Berry-connection polarizability (BCP)~\cite{GYN2014,LiuThirdOrder2022} are defined in our convention by 
\begin{align}
\mathcal G^n_{bc}&=\sum_{m\ne n}\operatorname{Re}\!\left[\Acal^{nm}_b\Acal^{mn}_c\right],
\label{eq:tau1metric}\\
\widetilde{\mathcal G}^n_{bc}&=2\sum_{m\ne n}\frac{\operatorname{Re}\!\left[\Acal^{nm}_b\Acal^{mn}_c\right]}{\Delta_{nm}}
\label{eq:geometry}
\end{align}
with $\Delta_{nm}=\eps_n-\eps_m$. Our $\widetilde{\mathcal G}$ is twice the tensor defined in Eq.~(42) of the first version of this work (arXiv:2612.08493v1). The definition of $\mathcal G$ is unchanged. For any number $N$ of nondegenerate bands, the exact coefficient at order $\tau$ in the constant-broadening Keldysh theory takes the following form after integration over the Brillouin zone,
\begin{align}
\sigma^{(3),\tau}_{a;bcd}&=\frac{e^4\tau}{\hbar^2}Q_{a;bcd},\nonumber\\
Q_{a;bcd}&=\sum_n\BZ\mathcal S_{bcd}\Bigg\{-\frac{1}{24}f_n^{(3)}u^n_{ab}u^n_{cd} \nonumber \\
&\qquad -f_n\left[\partial_c\partial_d\widetilde{\mathcal G}^n_{ab}-\frac12\partial_a\partial_b\widetilde{\mathcal G}^n_{cd}\right] \nonumber \\
&\qquad +\frac12u^n_{ab}\left[\mathcal G^n_{cd}f_n^{(2)}-\widetilde{\mathcal G}^n_{cd}f_n^{(1)}\right]\Bigg\}.
\label{eq:tau1closure}
\end{align}
The tensor $Q_{a;bcd}$ contains no field components and depends only on equilibrium band quantities. The first term, a kinetic correction, depends on the dispersion alone. The terms containing $\widetilde{\mathcal G}^n_{bc}$ give the BCP response. The remaining term is proportional to $u^n_{ab}\mathcal G^n_{cd}f_n^{(2)}$. We call it the quantum metric--Hessian (QMH) contribution because it couples the unweighted metric to the band Hessian.

To obtain Eq.~\eqref{eq:tau1closure}, we extract the $\gamma^{-1}$ coefficient of the full fourteen-term Green-function kernel, including the contact vertices, and integrate by parts over the Brillouin zone (SM Sec.~\ref{sm:directtau1}).

For an off-diagonal matrix element, let $D_c X_{mn}=\partial_c X_{mn}-i(\Acal^{mm}_c-\Acal^{nn}_c)X_{mn}$ be the phase-covariant derivative. To see why no independent three-band term remains, we use the pair metric defined above and define the real quantum connection $\Gamma^{nm}_{ab|c}=\Real[\Acal^{nm}_aD_c\Acal^{mn}_b]$, and its real torsion~\cite{Ahn2022Riemannian,JankowskiSlager2024PRL}
\begin{align}
\Upsilon^{nm}_{a|bc}&=\Gamma^{nm}_{ab|c}-\Gamma^{nm}_{ac|b},\label{eq:torsion}\\
\mathcal I^{nmr}_{abc}&=\Imag[\Acal^{nm}_a\Acal^{mr}_b\Acal^{rn}_c].\label{eq:imagloop}
\end{align}
The complete Bloch frame has a locally flat matrix Berry connection, which gives
\begin{equation}
\Upsilon^{nm}_{a|bc}=\sum_{r\ne n,m}(\mathcal I^{nmr}_{abc}-\mathcal I^{nmr}_{acb}).\label{eq:torsionloop}
\end{equation}
Before the final reorganization, the lifetime-linear coefficient contains an antisymmetric real-connection remainder $\sigma^\Lambda$, a metric-gradient remainder $\sigma^{\mathrm{QM},\nabla}$, and an explicit imaginary-loop term $\sigma^{\mathcal T,\mathcal I}$. Metric compatibility, $\partial_c \mathcal G^{nm}_{ab}=\Gamma^{nm}_{ab|c}+\Gamma^{nm}_{ba|c}$, combines the first two into a torsion contribution. The flatness identity~\eqref{eq:torsionloop} then yields
\begin{equation}
\sigma^\Lambda_{a;bcd}+\sigma^{\mathrm{QM},\nabla}_{a;bcd}+\sigma^{\mathcal T,\mathcal I}_{a;bcd}=0.\label{eq:tau1cancellation}
\end{equation}
Appendix~\ref{app:tau1reduction} defines the remainders and proves the cancellation. The direct residue calculation in SM Sec.~\ref{sm:directtau1} uses the same Maurer--Cartan identity to reconstruct the BCP derivatives. Both derivations require the sum over all intermediate bands of the specified Peierls Hamiltonian, including remote bands in the original frame~\cite{Avdoshkin2025Multistate,Mitscherling2024Projector}.

Integrating the term containing $\partial_a\partial_b\widetilde{\mathcal G}^n_{cd}$ twice by parts gives an equivalent decomposition into kinetic, BCP, and QMH contributions,
\begin{align}
&Q_{a;bcd}=\sum_n\BZ\mathcal S_{bcd}\Bigg[-\frac1{24}f_n^{(3)}u^n_{ab}u^n_{cd} \nonumber \\
&- f_n \partial_c \partial_d \widetilde{\mathcal G}^n_{ab} + \frac12f_n^{(2)}u^n_au^n_b\widetilde{\mathcal G}^n_{cd}+\frac12f_n^{(2)}u^n_{ab}\mathcal G^n_{cd}\Bigg].
\label{eq:tau1closurealt}
\end{align}
In particular, $Q^{\mathrm{QMH}}_{a;bcd}=\frac12\sum_n\BZ f_n^{(2)}\mathcal S_{bcd}u^n_{ab}\mathcal G^n_{cd}$. The BCP sector contains both the quadrupole and the velocity--BCP term. Its longitudinal limit agrees with the BCP tensor of Liu et al.~\cite{LiuThirdOrder2022}, as specified below. Assigning these structures to individual scattering processes requires a model of relaxation.

The kinetic contribution can be written without any geometric tensor,
\begin{align}
\sigma^{\mathrm{kin},\tau}_{a;bcd}&=-\frac{e^4\tau}{72\hbar^2}\sum_n\BZ f_n^{(3)}\nonumber\\
&\quad\times\left(u^n_{ab}u^n_{cd}+u^n_{ac}u^n_{bd}+u^n_{ad}u^n_{bc}\right).
\label{eq:kin}
\end{align}
Full symmetry in all four Cartesian indices makes its Hall projection vanish identically. This dispersion-dependent correction is the third-order counterpart of the subleading kinetic term in the second-order constant-width Keldysh response~\cite{Shibata2026}.

\subsection{Exact steady-state solution in the single-band limit}\label{sec:singleband_main}

The kinetic correction in Eq.~\eqref{eq:kin} can be isolated in a single-orbital model coupled to the same equilibrium reservoir. All interband geometric tensors then vanish. Through order $\tau^0$, only the nonlinear Drude term and its kinetic correction remain. The exact steady state of this model therefore gives an independent check of the kinetic coefficient without recourse to the multiband third-order Green-function kernel.

Consider a one-dimensional periodic dispersion $\eps_k$ in a uniform dc electric field $E_x$, and define $q_E=-eE_x/\hbar$. If the crystal momentum at the observation time is $k$, its value an interval $u$ earlier is $k-q_Eu$. The exact scalar retarded propagator, together with the field-independent lesser self-energy of Sec.~\ref{sec:formalism}, gives the stationary occupation~\cite{Han2013,Shibata2026}
\begin{align}
n(k)&=2\gamma\eint\ff(\epsilon)
\left|\mathcal J(k,\epsilon;q_E)\right|^2,
\label{eq:scalar_exact_occupation}\\
\mathcal J(k,\epsilon;q_E)
&=\frac{1}{\hbar}\int_0^\infty ds\,
\exp\Bigg[-\frac{\gamma s}{\hbar}+\frac{i\epsilon s}{\hbar}
\nonumber\\
&\qquad\qquad-\frac{i}{\hbar}\int_0^sdu\,\eps_{k-q_Eu}\Bigg].
\label{eq:scalar_exact_amplitude}
\end{align}
Once the transient due to the initial occupation has decayed, Eqs.~\eqref{eq:scalar_exact_occupation} and \eqref{eq:scalar_exact_amplitude} hold exactly at finite field and finite broadening for the specified scalar reservoir.

Expanding the occupation and the scalar amplitude as $n(k)=\sum_{r\geq0}q_E^r\nu_r(k)$ and $\mathcal J=\sum_{r\geq0}q_E^r\mathcal J_r$, respectively, we obtain the third-order occupation coefficient
\begin{align}
\nu_3(k)=4\gamma\eint\ff(\epsilon)
\Real\left[\mathcal J_0^*\mathcal J_3+\mathcal J_1^*\mathcal J_2\right].
\label{eq:scalar_cubic_occupation}
\end{align}
We perform the energy integral at finite $\gamma$ and then expand in $\gamma$ at fixed positive temperature. This gives
\begin{align}
\nu_3(k)
={}&-\tau^3\partial_k^3f_k
+\frac{\hbar^2\tau}{24}\partial_k
\left[\eps_k''f_k^{(3)}\right]
+o(1),
\label{eq:scalar_cubic_lifetime}
\end{align}
where $f_k=\ff(\eps_k)$, $f_k^{(r)}=\left.\partial_\epsilon^r\ff(\epsilon)\right|_{\epsilon=\eps_k}$, and primes on $\eps_k$ denote momentum derivatives. The detailed expansion of the time-evolution amplitude and the energy integrals is given in SM Sec.~\ref{app:singleband}.

The first term in Eq.~\eqref{eq:scalar_cubic_lifetime} is the stationary occupation from the bare-band Boltzmann equation with a single relaxation time. The second is a correction due to the finite spectral width, absent from that equation. Substituting the third-order occupation into the current density $j_x=-(e/\hbar)\BZ(\partial_k\eps_k)n(k)$ and integrating by parts gives
\begin{align}
\sigma^{(3)}_{x;xxx}
={}&\frac{e^4\tau^3}{\hbar^4}\BZ
f_k\partial_k^4\eps_k
\nonumber\\
&-\frac{e^4\tau}{24\hbar^2}\BZ
f_k^{(3)}(\eps_k'')^2
+o(1).
\label{eq:scalar_cubic_conductivity}
\end{align}
The signs and prefactors agree with those of the nonlinear Drude term in Eq.~\eqref{eq:drude} and the kinetic correction in Eq.~\eqref{eq:kin}. In higher dimensions one replaces the momentum derivatives by directional derivatives and restores the Cartesian tensor symmetric in the input indices. The single-band calculation identifies the origin of the kinetic correction as a field-induced change in occupation at finite spectral width. Neither interband coherence nor momentum-dependent eigenstates are required.

An independent numerical evaluation of the exact finite-width scalar response, presented in SM Sec.~\ref{sec:s13-singleband}, confirms this subleading lifetime coefficient without using the geometric reduction of the multiband kernel.

\subsection{Field-induced distribution corrections}

The kinetic correction derived independently in Sec.~\ref{sec:singleband_main} and the QMH term can both be understood in terms of field-induced changes in the band occupation. Kitamura et al.~\cite{Kitamura2026} derive two occupation corrections that are quadratic in the field and independent of the lifetime [their Eqs.~(46) and (55)]. In our notation they are
\begin{align}
\delta f_{n,\mathcal G}^{(2)}&=\frac{e^2}{2}E_cE_d \mathcal G^n_{cd} f_n^{(2)},\label{eq:source_metric}\\
\delta f_{n,\mathrm{kin}}^{(2)}&=-\frac{e^2}{24}E_cE_du^n_{cd} f_n^{(3)}.\label{eq:source_kin}
\end{align}
Repeated field indices are summed. The expansion of the drift of the quasiequilibrium distribution is given at arbitrary order in Appendix D [Eq.~(104)] of Ref.~\cite{Kitamura2026}. Applying one drift step, $\delta f^{(3)}_n=(e\tau/\hbar)E_b\partial_b\delta f_n^{(2)}$, to each source gives the occupation entering the current $j_a^{(3)}=-(e/\hbar)\sum_n\BZ u^n_a\delta f_n^{(3)}$. Integration by parts transfers the momentum derivative to the band velocity, producing the Hessian. The metric source then gives QMH in Eq.~\eqref{eq:tau1closurealt}, and the dispersion source gives the kinetic correction in Eq.~\eqref{eq:kin}. Since both sources are independent of the lifetime, the factor of $\tau$ comes entirely from the drift. This argument gives an interpretation of the kinetic and QMH coefficients independently derived here from the complete third-order Keldysh kernel. It does not require the full reservoir occupation to satisfy the bare-band Boltzmann equation.

In the scalar limit the kinetic source in Eq.~\eqref{eq:source_kin} gives $\left.\nu_2\right|_{\tau^0}=-(\hbar^2/24)\eps_k''f_k^{(3)}$. Acting with $-\tau\partial_k$ on this coefficient recovers the lifetime-linear part of Eq.~\eqref{eq:scalar_cubic_lifetime}, in agreement with the exact third-order occupation. The same drift acting on the quadratic source set by the quantum metric gives the geometric counterpart, QMH.

\subsection{Hall and Ohmic contributions}

For comparison with the BCP response of Ref.~\cite{LiuThirdOrder2022}, often called the quantum-metric-quadrupole (QMQ) response, consider the longitudinal component $x;xxx$. With the BCP convention in Eq.~\eqref{eq:geometry}, the complete longitudinal inverse-gap-metric contribution of Ref.~\cite{LiuThirdOrder2022} is denoted by $Q^{\mathrm{QMQ}}_{x;xxx}$ and is given by the following expression (not just the QMQ subterm in the numerical decomposition of SM Sec.~\ref{sec:multiband-coefficient-formulas})
\begin{align}
Q^{\mathrm{QMQ}}_{x;xxx}&=\sum_n\BZ\left[-f_n\partial_x^2\widetilde{\mathcal G}^n_{xx}+\frac12(u^n_{x})^2\widetilde{\mathcal G}^n_{xx}f_n^{(2)}\right]\nonumber\\
&=\sum_n\BZ\left[-\frac12f_n\partial_x^2\widetilde{\mathcal G}^n_{xx}-\frac12u^n_{xx}\widetilde{\mathcal G}^n_{xx}f_n^{(1)}\right].
\label{eq:tau1QMQ}
\end{align}
The second equality uses periodic Brillouin-zone integration by parts. Subtracting this longitudinal BCP term from Eq.~\eqref{eq:tau1closure} yields
\begin{align}
Q_{x;xxx}-Q^{\mathrm{QMQ}}_{x;xxx}&=\sum_n\BZ\Bigg[\frac12u^n_{xx}\mathcal G^n_{xx}f_n^{(2)}\nonumber\\
&\qquad-\frac1{24}(u^n_{xx})^2f_n^{(3)}\Bigg].
\label{eq:qmqdifference}
\end{align}
The first term on the right is the QMH contribution. It survives subtraction of the full longitudinal BCP response of Ref.~\cite{LiuThirdOrder2022}, including its velocity-dependent term. The second term in Eq.~\eqref{eq:qmqdifference} depends on the dispersion alone. The periodic analytic counterexample in SM Sec.~\ref{app:counterexample} establishes that QMH and the full QMQ term are inequivalent.

Equation~\eqref{eq:qmqdifference} thus isolates the two distribution corrections to the longitudinal result of Ref.~\cite{LiuThirdOrder2022}. We compare the coefficients with those of other formulations in Sec.~\ref{sec:comparison_main}. For transverse transport, the distinction between the Hall and fully symmetric parts of the tensor is essential.

Following Ref.~\cite{TsirkinSouza2022}, we separate the nonlinear Ohmic and Hall responses. For a response tensor symmetric in $b,c,d$, we define
\begin{equation}
\sigma^{\mathrm O}_{a;bcd}=\sigma_{(abcd)},\qquad \sigma^{\mathrm H}_{a;bcd}=\sigma_{a;bcd}-\sigma^{\mathrm O}_{a;bcd}.
\label{eq:tau1Hallprojection}
\end{equation}
The first projection extracts the fully symmetric (Ohmic) part. The second extracts the Hall part, which gives a current perpendicular to the electric field. For the tensor structures in Eq.~\eqref{eq:tau1closure}, full symmetrization amounts to averaging the two tensors related by exchanging the index pairs inside $\mathcal S_{bcd}$. The resulting general Hall coefficient is
\begin{align}
Q^{\mathrm H}_{a;bcd}=\sum_n
&\BZ \mathcal S_{bcd}\Bigg[\frac34f_n(\partial_a\partial_b\widetilde{\mathcal G}^n_{cd}-\partial_c\partial_d\widetilde{\mathcal G}^n_{ab}) \nonumber \\
&\qquad +\frac14f_n^{(2)}(u^n_{ab}\mathcal G^n_{cd}-u^n_{cd}\mathcal G^n_{ab})\nonumber\\
&\qquad -\frac14f_n^{(1)}(u^n_{ab}\widetilde{\mathcal G}^n_{cd}-u^n_{cd}\widetilde{\mathcal G}^n_{ab})\Bigg],\label{eq:tau1hall}\\
=\sum_n
&\BZ \mathcal S_{bcd}\Bigg[\frac12f_n(\partial_a\partial_b\widetilde{\mathcal G}^n_{cd}-\partial_c\partial_d\widetilde{\mathcal G}^n_{ab}) \nonumber \\
&\qquad +\frac14f_n^{(2)}(u^n_au^n_b\widetilde{\mathcal G}^n_{cd}-u^n_cu^n_d\widetilde{\mathcal G}^n_{ab})\nonumber\\
&\qquad +\frac14f_n^{(2)}(u^n_{ab}\mathcal G^n_{cd}-u^n_{cd}\mathcal G^n_{ab})\Bigg].\label{eq:tau1hallalt}
\end{align}
The second equality follows either by integration by parts over the periodic BZ or by projecting Eq.~\eqref{eq:tau1closurealt} directly. The kinetic term drops out because it is fully symmetric. QMH, by contrast, can contribute to the Hall response even at zero Berry curvature.

Equation~\eqref{eq:tau1hallalt} also admits a representation in terms of momentum-space curls. Define the vector fields $(\bm{\widetilde{\mathcal G}}^n_c)_i=\widetilde{\mathcal G}^n_{ic}$ and $(\bm{\mathcal G}^n_c)_i=\mathcal G^n_{ic}$ and the antisymmetric derivative
\begin{align}
R_{ab}[\bm F]&=\partial_bF_a-\partial_aF_b =[(\nabla_{\bk}\times\bm F)\times\hat{\bm e}_b]_a,
\end{align}
where $\hat{\bm e}_b$ is the Cartesian unit vector along direction $b$. Periodic BZ integrations by parts then give
\begin{align}
Q^{\mathrm H}_{a;bcd}
=\frac14\sum_n\BZ\mathcal S_{bcd}\Big\{
&2f_n^{(1)}u^n_dR_{ab}[\bm{\widetilde{\mathcal G}}^n_c]\nonumber\\
&+f_n^{(1)}R_{ab}[u^n_d\bm{\widetilde{\mathcal G}}^n_c]\nonumber\\
&+u^n_dR_{ab}[f_n^{(2)}\bm{\mathcal G}^n_c]
\Big\}.
\label{eq:tau1hallcurl}
\end{align}
The three curls act on the BCP, the velocity-weighted BCP, and the quantum metric weighted by the second derivative of the Fermi function, respectively. The antisymmetry $R_{ab}=-R_{ba}$ ensures that each current is transverse. All three curls can remain finite for a real Hamiltonian with zero Berry curvature. In Sec.~\ref{sec:toy_numerics} we evaluate the component $Q^{\mathrm H}_{y;xxx}=3(Q_{y;xxx}-Q_{x;xxy})/4$.

\section{Relaxation-time-independent contribution to the conductivity}\label{sec:tau0}
The constant term in the Laurent expansion of the constant-width Green-function response involves the second-order positional shift, the Berry curvature, and the symplectic connection. To define these tensors, use the pair Berry curvature defined in Sec.~\ref{sec:tau1} and define
\begin{equation}
\widetilde\Om^n_{ab}=\sum_{m\ne n}\frac{\Om^{nm}_{ab}}{\Delta_{nm}^{2}}.
\label{eq:tau0matchweighted}
\end{equation}
Using the phase-covariant derivative defined in Sec.~\ref{sec:tau1}, the complex pair connection is $\mathcal C^{nm}_{ab|c}=\Acal^{nm}_aD_c\Acal^{mn}_b=\Gamma^{nm}_{ab|c}-i\Gam^{nm}_{ab|c}$. Define the band-pair symplectic connection and the symmetric real three-band loop by
\begin{align}
\Gam^{nm}_{ac|b}&=-\Imag[\Acal^{nm}_aD_b\Acal^{mn}_c],\label{eq:tau0Gamma}\\
\Gam^{nm,\mathrm{cyc}}_{abc}&=\mathcal S_{abc}\Gam^{nm}_{ab|c},\label{eq:tau0matchTheta}\\
\mathcal R^{nmr}_{abc}&=\Real[\Acal^{nm}_a\Acal^{mr}_b\Acal^{rn}_c],\nonumber\\
\mathcal R^{nmr,\mathrm{cyc}}_{abc}&=\mathcal S_{abc}\mathcal R^{nmr}_{abc},\label{eq:tau0matchR}
\end{align}
where the three loop labels are distinct. The band-pair symplectic connection also enters optical shift-current geometry~\cite{Sipe2000,Ahn2022Riemannian,Ahn2020PRX}. On a patch where $\Acal^{mn}_a=|\Acal^{mn}_a|e^{i\phi^{mn}_{a}}\ne0$, define the shift vector $R^{nm}_{b;a}=\partial_b\phi^{mn}_{a}+\Acal^{nn}_b-\Acal^{mm}_b$. Then $\Gam^{nm}_{aa|b}=-\mathcal G^{nm}_{aa}R^{nm}_{b;a}$ (no sum over $a$). The connection product remains well defined even where the phase is undefined. In the dc response this product carries different energy and occupation weights from those in the optical response. The symmetrizer $\mathcal S_{abc}$ acts on the three indicated Cartesian indices as in Eq.~\eqref{eq:tau0symmetrizer}. Thus $\Gam^{nm,\mathrm{cyc}}_{abc}$ and $\mathcal R^{nmr,\mathrm{cyc}}_{abc}$ are fully symmetric in these indices. The geometric tensors entering the result are
\begin{align}
C^n_{bcd}&=\sum_{m\ne n}\Gam^{nm,\mathrm{cyc}}_{bcd}+\sum_{\substack{m,r\ne n\\m\ne r}}\mathcal R^{nmr,\mathrm{cyc}}_{bcd},\label{eq:tau0matchC}\\
L^n_{bcd}&=\sum_{m\ne n}\frac{\Gam^{nm,\mathrm{cyc}}_{bcd}}{\Delta_{nm}}\nonumber\\
&\quad+\frac12\sum_{\substack{m,r\ne n\\m\ne r}}\left(\frac1{\Delta_{nm}}+\frac1{\Delta_{nr}}\right)\mathcal R^{nmr,\mathrm{cyc}}_{bcd},\label{eq:tau0matchL}\\
\mathcal P^n_{a|bc}&=3\sum_{m\ne n}\frac{\Gam^{nm,\mathrm{cyc}}_{abc}}{\Delta_{nm}^2}+3\sum_{\substack{m,r\ne n\\m\ne r}}\frac{\mathcal R^{nmr,\mathrm{cyc}}_{abc}}{\Delta_{nm}\Delta_{nr}}.\label{eq:tau0matchP}
\end{align}
The double sums run over ordered pairs of distinct intermediate bands. In our convention, $\mathcal P^n_{a|bc}$ denotes the second-order positional shift and is distinct from the spectral projector $P_n$. All quantities are invariant under local band-phase changes. In particular, $\mathcal P^n_{a|bc}$ is fully symmetric in its three geometric indices, including the first. Symmetrizing the input indices alone would not impose this symmetry. The full lifetime-independent tensor is
\begin{align}
\Kcal^{(0)}_{a;bcd}={}&\sum_n 
\BZ \mathcal S_{bcd}\Bigg\{f_n(\partial_b\mathcal P^n_{a|cd}-\partial_a\mathcal P^n_{b|cd}) \nonumber \\
&+\frac12\widetilde\Om^n_{ab}(f_n^{(2)}u^n_cu^n_d+f_n^{(1)}u^n_{cd})\nonumber\\
&+\Om^n_{ab}\left(\frac12 f_n^{(1)}\widetilde{\mathcal G}^n_{cd}-\frac12 f_n^{(2)}\mathcal G^n_{cd}+\frac1{24}f_n^{(3)}u^n_{cd}\right) \nonumber \\
&+f_n^{(1)}\partial_a L^n_{bcd}-\frac16f_n^{(2)}\partial_a C^n_{bcd}\Bigg\}.
\label{eq:tau0geometric}
\end{align}
The charge conductivity at this order is $(e^4/\hbar)\Kcal^{(0)}_{a;bcd}$. We group the five terms in braces by their geometric origin. The first describes the positional shift. The next two involve the Berry curvature weighted by the inverse squared gap and products of the curvature and metric. The last two involve the symplectic connection. Denoting the three groups by $\sigma^{\mathcal P}_{a;bcd}$, $\sigma^\Omega_{a;bcd}$, and $\sigma^{\mathrm{SC}}_{a;bcd}$ gives $\sigma^{(3),\tau^0}=\sigma^{\mathcal P}+\sigma^\Omega+\sigma^{\mathrm{SC}}$. The fully symmetric four-index projection vanishes for both the positional shift and the curvature terms. The symplectic connection can contribute to both the Ohmic and Hall parts. For a longitudinal component (no sum over $a$), integration by parts gives
\begin{align}
\sigma^{(3),\tau^0}_{a;aaa}&=\sigma^{\mathrm{SC}}_{a;aaa}\nonumber\\
&=\frac{e^4}{\hbar}\sum_n\BZ u^n_a\left[-f_n^{(2)}L^n_{aaa}+\frac16 f_n^{(3)}C^n_{aaa}\right].\label{eq:constant_longitudinal}
\end{align}
The lifetime-independent coefficient can therefore contribute to electrical work in the driven steady state at finite coupling to the reservoir. This does not imply sustained electrical work in an isolated, nondissipative system. The grouping above follows the positional-shift and symplectic-connection structures familiar from semiclassical and density-matrix theories~\cite{XiangThirdOrder2023,MandalThirdOrder2024,GongThirdOrder2026}. Here the constant-broadening Green-function kernel fixes their coefficients.

The direct derivation in SM Sec.~\ref{sm:directtau0} classifies terms by the number of off-diagonal connections. An alternative derivation (Appendix~\ref{app:tau0reduction} and SM Sec.~\ref{sm:alt_tau0}) first brings the occupation factors to a common band label and then groups terms by the number of distinct bands. The gap-gradient, covariant-derivative, and curvature--metric remainders in the pair and three-band sectors cancel in pairs. Products with repeated labels and explicit four-band loops complete the covariant curls of the three-band products. In particular, the four-band loops supply terms required by the product rule and do not vanish individually.

After summing over all bands and symmetrizing the field indices, but before the final integrations by parts in momentum space, we find the following coefficient of the undifferentiated Fermi function,
\begin{align}
L^{(0)}_{n,0;a;bcd}=\mathcal S_{bcd}\Big[\partial_b\mathcal P^n_{a|cd}-\frac13\partial_a\mathcal P^n_{b|cd}
+\frac12\partial_c\partial_d\widetilde\Omega^n_{ab}\Big].\label{eq:tau0commonoccupation}
\end{align}
This polarized form of Eq.~\eqref{eq:directtau0r0geom} agrees with the alternative derivation, including the sum over all paths through four distinct bands. All coefficients of $f_n^{(r)}$ with $r>3$ cancel, and no independent four-band tensor is needed.

The curvature block includes the lifetime-independent counterpart of the BCQ. Before the reduction, the curvature term contains both $f_n\Omega^{nm}_{ab}\partial_c\partial_d(\Delta_{nm}^{-2})/2$ and $\Omega^{nm}_{ab}f_n^{(3)}u^n_{cd}/24$. The other parent terms complete the curvature block by supplying the remaining derivatives of the weighted curvature and the curvature--metric products (SM Sec.~\ref{sec:s12-bcq-constant-map}).

Equation~\eqref{eq:tau0geometric} admits a Fermi-surface representation for the entire lifetime-independent conductivity. The only apparent obstacle is the undifferentiated Fermi function in the positional-shift term. It multiplies a momentum derivative of a gauge-invariant periodic tensor. Smoothness and periodicity of the tensors suffice, even when no globally smooth eigenvector basis exists. Integrating by parts gives
\begin{align}
\Kcal^{(0)}_{a;bcd}={}&\sum_n
\BZ \mathcal S_{bcd}\Bigg\{
f_n^{(1)}(u^n_a\mathcal P^n_{b|cd}
-u^n_b\mathcal P^n_{a|cd})
\nonumber\\
&+\frac12\widetilde\Om^n_{ab}
(f_n^{(2)}u^n_cu^n_d+f_n^{(1)}u^n_{cd})
\nonumber\\
&+\Om^n_{ab}\left(
\frac12 f_n^{(1)}\widetilde{\mathcal G}^n_{cd}
-\frac12 f_n^{(2)}\mathcal G^n_{cd}
+\frac1{24}f_n^{(3)}u^n_{cd}
\right)
\nonumber\\
&+f_n^{(1)}\partial_a L^n_{bcd}
-\frac16 f_n^{(2)}\partial_a C^n_{bcd}
\Bigg\}.
\label{eq:tau0fermisurface}
\end{align}
Every term in Eq.~\eqref{eq:tau0fermisurface} contains an energy derivative of the Fermi function. At finite temperature these derivatives supply thermally broadened Fermi-surface weights. At zero temperature they are understood as distributions whenever the limit exists. This representation holds for the lifetime-independent Laurent coefficient and need not extend to the full finite-broadening response.

Within the present approximation, no irreducible Fermi-sea contribution remains in this coefficient. At zero temperature even a topologically nontrivial isolated band makes no contribution if it is completely filled. In the linear intrinsic anomalous Hall conductivity, the Berry-curvature integral of a filled band can remain finite.

Several known geometric contributions admit similar Fermi-surface representations~\cite{XiangThirdOrder2023,FarragThirdOrder2026}. Here the representation covers the entire lifetime-independent coefficient of the constant-width kernel. Section~\ref{sec:comparison_main} compares the geometric tensors and their occupation weights with those in earlier formulations.

\section{Quantum metric--Hessian contribution to the third-order conductivity}
\label{sec:toy_numerics}

The two models below separate competing contributions to the coefficient linear in the relaxation time. In a two-dimensional chiral kagome model we examine how QMH can reverse the sign of the longitudinal coefficient. A real three-dimensional two-orbital model isolates the geometric Hall response, which we compare directly with the full Keldysh calculation at finite broadening. Neither model is intended as a quantitative description of a specific material.

\subsection{Longitudinal response in a chiral kagome model}
\label{sec:kagome_main}

\begin{figure*}[tb]
\centering
\hspace{-4mm}
\includegraphics[width=\textwidth]{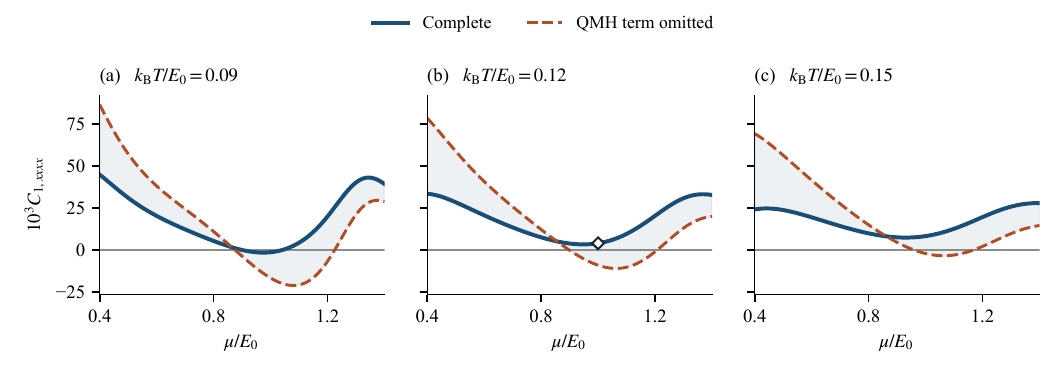}
\vspace{-5mm}
\caption{Temperature dependence of the sign of the lifetime-linear longitudinal coefficient $C_{1,x;xxx}$ in the chiral kagome model. The shaded difference isolates the QMH contribution at fixed Hamiltonian. In (a) the full curve crosses zero twice. In (b) and (c) both crossings have disappeared from the full curve but remain in the partial sum. Each panel uses $288^2$ momenta. The open diamond in (b) shows the finite-width residual at $\mu/E_0=1$ and $\gamma/E_0=0.002$ (SM Sec.~\ref{sec:s15-kagome-sign-width}). The vertical axis is multiplied by $10^3$.}
\label{fig:kagome_window}
\end{figure*}

We use the sublattice basis $(A,B,C)$ of the chiral flux model~\cite{Ohgushi2000}. Energies are measured in $E_0$ and momenta in $a^{-1}$, with $a$ the lattice constant. The Bravais vectors are $\bm a_1=(1,0)$ and $\bm a_2=(1/2,\sqrt3/2)$, and the orbital centers are $0,\bm a_1/2,\bm a_2/2$. Let $\bm b_1=\bm a_1/2$, $\bm b_2=(\bm a_2-\bm a_1)/2$, and $\bm b_3=-\bm a_2/2$. The Hamiltonian is
\begin{gather}
H_3(\bk)/E_0=\begin{pmatrix}e_A&z_1&z_3^*\\z_1^*&e_B&z_2\\z_3&z_2^*&e_C\end{pmatrix},\label{eq:model-kagome}\\
z_j=-2t_j e^{i\phi/3}\cos(\bk\cdot\bm b_j),\nonumber
\end{gather}
where $(e_A,e_B,e_C)=(0.10,-0.04,-0.06)$, $(t_1,t_2,t_3)=(1,0.9,1.1)$, and $\phi=0.55$. The flux breaks time reversal while inversion is preserved in the orbital-center convention. The hopping and onsite anisotropy remove the magnetic reflection selection rule of the symmetric model. The band geometry and additional components are given in SM Secs.~\ref{sec:s14-exact-model-geometry} and \ref{sec:s15-multiband-benchmarks}.

For the longitudinal response, the BCQ contribution at order $\tau^2$ and the positional-shift and curvature contributions at order $\tau^0$ vanish, whereas the nonlinear Drude, lifetime-linear, and symplectic-connection contributions generally remain. Define $\sigma_0=e^4a^2/(\hbar E_0^2)$ and $\bar\tau=E_0\tau/\hbar$ for the two-dimensional sheet conductivity, so that $\sigma^{(3)}_{a;bcd}/\sigma_0=\sum_{p=0}^3 C_{p,a;bcd}\bar\tau^p+o(1)$. The figure label $C_{1,xxxx}$ denotes $C_{1,x;xxx}$.

Figure~\ref{fig:kagome_window} compares the longitudinal coefficient linear in the relaxation time with and without QMH. The Hamiltonian and all other contributions are the same in both curves. QMH is comparable in magnitude to the kinetic and BCP terms. At $\mu/E_0=1$ and $k_{\mathrm B}T/E_0=0.12$, for example, including QMH changes the coefficient from $-9.1\times10^{-3}$ to $+4.0\times10^{-3}$. This reversal of sign persists over a finite interval of chemical potential. An independent finite-width calculation using the original Keldysh kernel reproduces the positive coefficient [open diamond in Fig.~\ref{fig:kagome_window}(b)].

At low temperature the full coefficient has two zeros. They merge and disappear as the temperature rises. Omitting QMH leaves both zeros throughout the temperature range shown. Since the Hamiltonian is fixed, the temperature dependence comes entirely from the Fermi weights. The sign reversal concerns the longitudinal coefficient linear in the relaxation time and need not occur in the total third-order conductivity.

SM Secs.~\ref{sec:s15-lifetime-curves} and \ref{sec:s15-kagome-sign-width} give the individual contributions, the locations of the zeros, and independent finite-width checks. SM Sec.~\ref{sec:s15-hall-energy-scans} discusses the Hall response of this kagome model and of other multiband models.

\subsection{Hall response in a real two-orbital model}
\subsubsection{Two-orbital model and symmetry}

\begin{figure*}[tb]
\centering
\includegraphics[width=150mm]{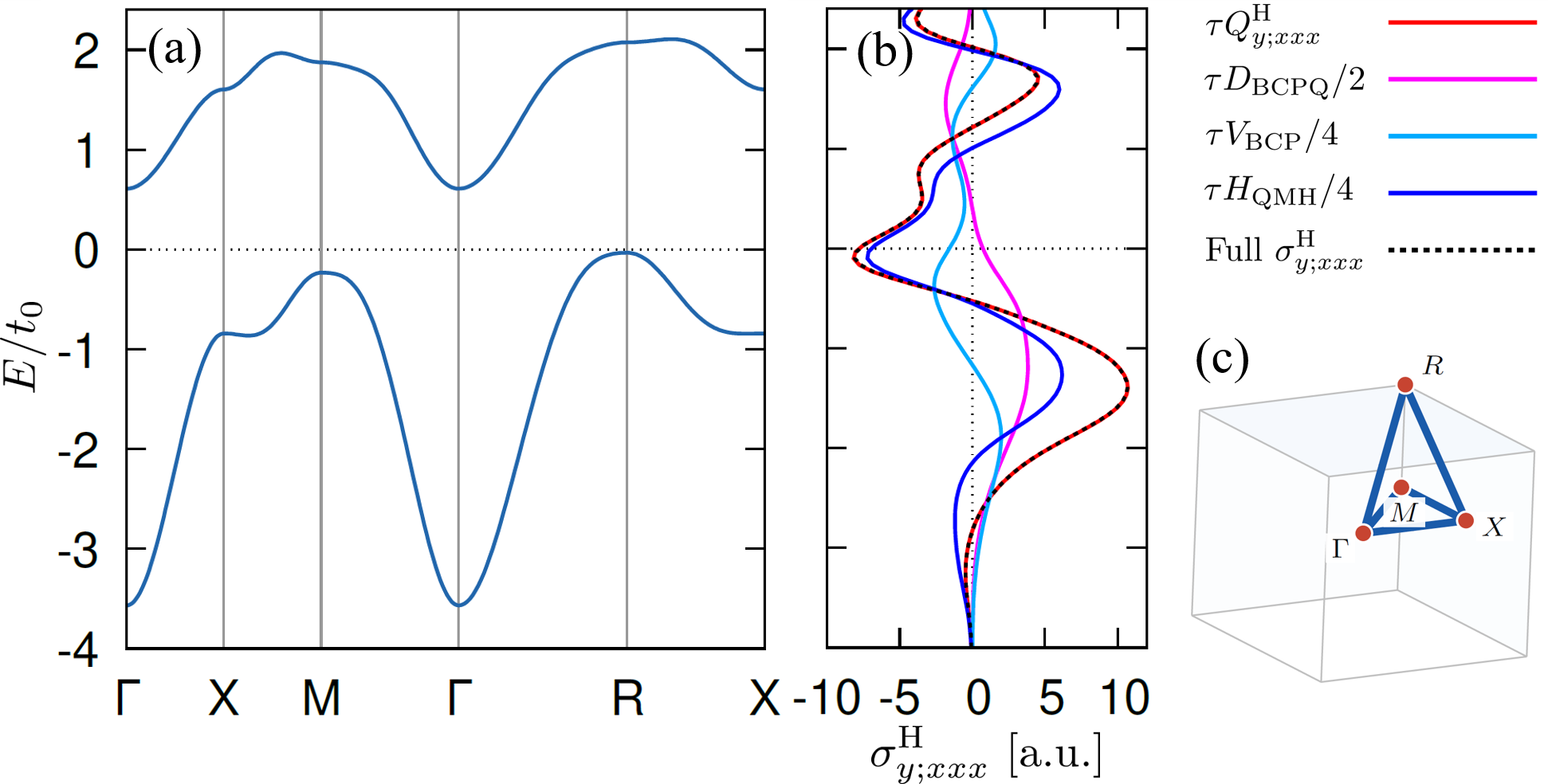}
\caption{Band structure and third-order Hall conductivity of the two-orbital toy model in the $\eta=+1$ configuration. (a) Band dispersions $\varepsilon_n(\bk)/t_0$ along the $\Gamma$--$X$--$M$--$\Gamma$--$R$--$X$ path, with $t_0$ the common energy scale. Each orbital band is twofold degenerate in spin. (b) Chemical-potential dependence of the full finite-broadening Hall conductivity $\sigma^{\mathrm H}_{y;xxx}$ (black dotted line) and its lifetime-linear contribution $\tau Q^{\mathrm H}_{y;xxx}$ (red line). The latter is decomposed into the BCP-quadrupole contribution $\tau D_{\mathrm{BCPQ}}/2$ (magenta), the velocity--BCP contribution $\tau V_{\mathrm{BCP}}/4$ (cyan), and the QMH contribution $\tau H_{\mathrm{QMH}}/4$ (blue). The vertical coordinate represents $\varepsilon_n/t_0$ in (a) and $\mu/t_0$ in (b). The parameters are $k_{\mathrm B}T/t_0=0.2$, $\gamma/t_0=0.06$, $\tau=\hbar/(2\gamma)$, and a uniform $50^3$ momentum mesh; all conductivities are shown using the same arbitrary normalization. (c) Simple-cubic first Brillouin zone and the path used in (a), with $\Gamma=(0,0,0)$, $X=(\pi,0,0)$, $M=(\pi,\pi,0)$, and $R=(\pi,\pi,\pi)$. The QMH contribution is comparable to the BCP-related terms and substantially changes the Hall-response profile.}
\label{fig:toy_response}
\end{figure*}

We consider the Bloch Hamiltonian
\begin{equation}
H(\bk)=t_0\left[\widetilde\varepsilon_0(\bk)\rho_0+\widetilde d_x(\bk)\rho_x+\widetilde d_z(\bk)\rho_z\right],
\label{eq:toy_hamiltonian}
\end{equation}
where $\rho_0$ is the identity and $\rho_{x,y,z}$ are Pauli matrices in orbital space. The parameter $t_0$ sets a common energy scale. We take it to be unity in the numerical calculations without identifying it with any particular hopping amplitude. The dimensionless functions are
\begin{align}
\widetilde\varepsilon_0(\bk)={}&-0.7\cos k_x-0.45\cos k_y\notag\\
&-0.23\cos(k_x+k_y)-0.1\cos k_z,\label{eq:toy_eps0}\\
\widetilde d_x(\bk)={}&0.45+0.25\cos(k_x+k_y)+0.12\cos k_x,\label{eq:toy_dx}\\
\widetilde d_z(\bk)={}&1.4+0.22\cos k_x+0.17\cos k_y\notag\\
&+0.13\cos(k_x-2k_y).\label{eq:toy_dz}
\end{align}
The lattice constants are taken as unity, so that the first Brillouin zone is $[-\pi,\pi]^3$ and the momentum components are dimensionless. Writing $\widetilde{\bm d}=(\widetilde d_x,0,\widetilde d_z)$, the orbital-band dispersions are
\begin{equation}
\frac{\varepsilon_\pm(\bk)}{t_0}=\widetilde\varepsilon_0(\bk)\pm\sqrt{\widetilde d_x^2(\bk)+\widetilde d_z^2(\bk)}.
\label{eq:toy_bands}
\end{equation}
The band path in Fig.~\ref{fig:toy_response}(a) is defined by the simple-cubic high-symmetry points $\Gamma=(0,0,0)$, $X=(\pi,0,0)$, $M=(\pi,\pi,0)$, and $R=(\pi,\pi,\pi)$, as illustrated in Fig.~\ref{fig:toy_response}(c).

In the absence of spin--orbit coupling we take two identical, separately conserved spin sectors, $H_{\mathrm{spin}}(\bk)=\operatorname{diag}[H(\bk),H(\bk)]$. Each orbital band is then doubly degenerate in spin. We evaluate the response within each nondegenerate orbital block before summing over spin. The two orbital degrees of freedom are assumed to transform according to the same real one-dimensional representation of the parent point group $D_{2h}$. The orbital Hamiltonian satisfies $H^*(\bk)=H(\bk)=H(-\bk)$. The spinful time-reversal operation is $i s_y K$, with $s_y$ the spin Pauli matrix and $K$ complex conjugation. The model thus preserves time reversal and inversion. Within each spin block, $\widetilde d_z\geq1.4-0.22-0.17-0.13=0.88$, so the direct gap obeys $\eps_+-\eps_-\geq1.76t_0>0$.

The mixed-momentum hopping terms, however, generally break the individual vertical mirrors $m_x$ and $m_y$, leaving spatial point group $2/m$ and time-reversal-symmetric magnetic point group $2/m1'$. This inversion-preserving axial symmetry reduction allows the Hall tensor component $\sigma^{\mathrm H}_{y;xxx}$. The same magnetic point group occurs in nonmagnetic monoclinic conductors, including the transition-metal dipnictides $\mathrm{NbAs}_2$, $\mathrm{TaAs}_2$, $\mathrm{NbSb}_2$, and $\mathrm{TaSb}_2$~\cite{Gresch2017HiddenWeyl}, as well as the quasi-one-dimensional metal $\mathrm{TaSe}_3$~\cite{Saleheen2020TaSe3}. The model captures the symmetry that allows a third-order Hall response in these materials. It does not describe their microscopic electronic structures or spin--orbit coupling.

The reduction in symmetry from $D_{2h}$ to $C_{2h}$ may also be associated with a shear distortion or with structural or electronic ferroaxial order in the same axial symmetry channel. This correspondence is phenomenological and does not identify the model with any particular ferroaxial material~\cite{WatanabeFerroaxial2026}.

To distinguish two mirror-related configurations, we write $H(\bk;\eta)=H_{\mathrm{even}}(\bk)+\eta H_{\mathrm{odd}}(\bk)$, where $H_{\mathrm{even}}$ and $H_{\mathrm{odd}}$ are respectively the even and odd parts under $k_x\to-k_x$. The odd part is
\begin{equation}
\begin{aligned}
\frac{H_{\mathrm{odd}}(\bk)}{t_0}&=0.23\sin k_x\sin k_y\,\rho_0\\
&-0.25\sin k_x\sin k_y\,\rho_x\\
&+0.13\sin k_x\sin(2k_y)\,\rho_z.
\end{aligned}
\label{eq:toy_odd}
\end{equation}
The parameter $\eta$ transforms as the $z$ component of a time-reversal-even axial vector ($B_{1g}$ in the parent point group $D_{2h}$), lowering the spatial symmetry from $D_{2h}$ to $C_{2h}$ for $\eta\ne0$. The Hamiltonian in Eqs.~\eqref{eq:toy_eps0}--\eqref{eq:toy_dz} corresponds to $\eta=+1$. Its mirror counterpart satisfies $H(k_x,k_y,k_z;-\eta)=H(-k_x,k_y,k_z;\eta)$ and consequently $\sigma^{\mathrm H}_{y;xxx}(-\eta)=-\sigma^{\mathrm H}_{y;xxx}(\eta)$. Here $\eta$ labels the symmetry-related Hamiltonians. We do not determine an order parameter self-consistently. All results below refer to $\eta=+1$.

Since the two-orbital Hamiltonian has only real $\rho_x$ and $\rho_z$ components, the Berry curvature vanishes identically, $\Omega^n_{ij}(\bk)=0$. The BCQ contribution at order $\tau^2$ therefore vanishes. In a locally real basis of eigenvectors, the off-diagonal Berry connections are purely imaginary and the diagonal connections vanish. Hence $\Gam^{nm}_{ac|b}$ and $\mathcal R^{nmr,\mathrm{cyc}}_{abc}$ also vanish. This gives $\widetilde\Omega^n_{ab}=C^n_{bcd}=L^n_{bcd}=\mathcal P^n_{a|bc}=0$ and thus $\Kcal^{(0)}_{a;bcd}=0$ by Eq.~\eqref{eq:tau0geometric}. The quantum metric and BCP can both remain finite. The fully symmetric nonlinear Drude tensor drops out of the Hall projection, leaving only the term linear in the relaxation time through order $\tau^0$.

\subsubsection{Hall conductivity linear in the relaxation time}

We employ the quantum metric $\mathcal G^n_{ij}$ and BCP $\widetilde{\mathcal G}^n_{ij}$ defined in Eqs.~\eqref{eq:tau1metric} and \eqref{eq:geometry}, respectively, together with the previously defined band and Fermi-function derivatives. We decompose the $y;xxx$ Hall component into three contributions,
\begin{align}
&D_{\mathrm{BCPQ}}=\sum_n\BZ f_n\bigl[\partial_x\partial_y \widetilde{\mathcal G}^n_{xx}-\partial_x^2 \widetilde{\mathcal G}^n_{xy}\bigr],\label{eq:toy_D}\\
&V_{\mathrm{BCP}}=\sum_n\BZ f_n^{(2)}\bigl[u^n_xu^n_y\widetilde{\mathcal G}^n_{xx}-(u^n_x)^2\widetilde{\mathcal G}^n_{xy}\bigr],\label{eq:toy_V}\\
&H_{\mathrm{QMH}}=\sum_n\BZ f_n^{(2)}\bigl[u^n_{xy}\mathcal G^n_{xx}-u^n_{xx}\mathcal G^n_{xy}\bigr].\label{eq:toy_H}
\end{align}
Here $D_{\mathrm{BCPQ}}$ is the BCP quadrupole, $V_{\mathrm{BCP}}$ is the velocity--BCP term, and $H_{\mathrm{QMH}}$ is the QMH term coupling the metric to the band Hessian. The sum over $n$ includes both conserved spin sectors, whereas the geometric matrix elements connect bands within a single spin sector. Equivalently, using the momentum-space vector fields $\bm{\widetilde{\mathcal G}}^n_x$ and $\bm{\mathcal G}^n_x$ introduced in Sec.~\ref{sec:tau1}, periodic BZ integrations by parts yield the curl representations
\begin{align*}
D_{\mathrm{BCPQ}}
&=\sum_n\BZ f_n^{(1)}u^n_x
(\nabla_{\bk}\times\bm{\widetilde{\mathcal G}}^n_x)_z,\\
V_{\mathrm{BCP}}
&=\sum_n\BZ f_n^{(1)}
[\nabla_{\bk}\times(u^n_x\bm{\widetilde{\mathcal G}}^n_x)]_z,\\
H_{\mathrm{QMH}}
&=\sum_n\BZ u^n_x
[\nabla_{\bk}\times(f_n^{(2)}\bm{\mathcal G}^n_x)]_z.
\end{align*}
Thus, the three contributions are governed by the momentum-space curls of the BCP~\cite{GYN2014,LiuThirdOrder2022}, the velocity-weighted BCP, and the quantum metric weighted by a derivative of the Fermi function, respectively.

Periodic Brillouin-zone integration by parts gives
\begin{align}
D_{\mathrm{BCPQ}}={}&V_{\mathrm{BCP}}+\sum_n\BZ f_n^{(1)}\notag\\
&\times\bigl[u^n_{xy}\widetilde{\mathcal G}^n_{xx}-u^n_{xx}\widetilde{\mathcal G}^n_{xy}\bigr].
\label{eq:toy_D_ibp}
\end{align}
Combining this identity with Eq.~\eqref{eq:tau1hall}, or directly specializing Eq.~\eqref{eq:tau1hallalt}, we obtain
\begin{equation}
Q^{\mathrm H}_{y;xxx} =
  \frac{1}{2} D_{\mathrm{BCPQ}}
+ \frac{1}{4} V_{\mathrm{BCP}}
+ \frac{1}{4} H_{\mathrm{QMH}},
\label{eq:toy_decomposition}
\end{equation}
so that $\sigma^{\mathrm H,(\tau)}_{y;xxx}=(e^4\tau/\hbar^2)Q^{\mathrm H}_{y;xxx}$. The Hall projection $\sigma^{\mathrm H}_{y;xxx}=3(\sigma_{y;xxx}-\sigma_{x;xxy})/4$ is already included in Eq.~\eqref{eq:toy_decomposition}. The conventional nonlinear Drude term at order $\tau^3$ and the dispersion-dependent kinetic correction at order $\tau^1$ are fully symmetric in all four Cartesian indices and therefore vanish in the Hall projection. The distinct combinations of geometric quantities in Eq.~\eqref{eq:toy_decomposition} need not correspond to independent scattering mechanisms. For example, $D_{\mathrm{BCPQ}}$ and $V_{\mathrm{BCP}}$ are related by Eq.~\eqref{eq:toy_D_ibp}.

\subsubsection{Numerical results and discussion}

Figure~\ref{fig:toy_response} presents the band dispersions and the third-order Hall conductivity over a wide chemical-potential interval. We set $t_0=e=\hbar=k_{\mathrm B}=1$, $k_{\mathrm B}T/t_0=0.2$, and $\gamma/t_0=0.06$, which gives $\tau t_0/\hbar=t_0/(2\gamma)\simeq8.33$. We sample $-4.0\leq\mu/t_0\leq2.1$ at 101 equally spaced chemical potentials and use a uniform $50^3$ mesh for the Brillouin-zone sum. The two line styles distinguish independent calculations that use the same temperature, broadening, and normalization. In the full calculation we evaluate Eq.~\eqref{eq:bandkernel} with all velocity and electromagnetic contact vertices and then project the complete tensor onto its Hall part. The second calculation uses the band-geometric expressions in Eqs.~\eqref{eq:toy_D}--\eqref{eq:toy_H} for the coefficient linear in the relaxation time.

In Fig.~\ref{fig:toy_response}(b) the full Hall conductivity at finite broadening (black dotted line) closely follows the lifetime-linear sum $\tau Q^{\mathrm H}_{y;xxx}$ (red line) over the entire energy range. The dotted curve retains the full dependence of the Green functions on $\gamma$, whereas the red curve keeps only the term linear in $\tau$ in the Laurent expansion about zero broadening. At nonzero $\gamma$, exact agreement is therefore not expected.

The nonlinear Drude tensor is fully symmetric, and the real orbital Hamiltonian makes the BCQ and lifetime-independent coefficients vanish. Once the BZ integral has converged, any residual difference comes from finite-broadening corrections beyond the four orders shown. We checked mesh convergence separately to distinguish these corrections from quadrature errors (Sec.~\ref{sm:numerics}). The close agreement supports the lifetime-linear approximation for this model and parameter set.

Over some chemical-potential intervals, $H_{\mathrm{QMH}}$ exceeds both the BCP quadrupole and the velocity--BCP term in magnitude. Elsewhere, the three contributions can be comparable. Near $\mu/t_0\simeq-1.4$, the total Hall conductivity displays a pronounced positive maximum, to which the QMH term makes a substantial contribution. Around $\mu/t_0\simeq0$, the total conductivity develops a deep negative feature, while at higher chemical potentials a second positive structure emerges. These changes cannot be reproduced by rescaling the BCP terms. Over parts of the interval, $H_{\mathrm{QMH}}$ differs in sign from the BCP contributions and has extrema at different values of $\mu$. Omitting QMH therefore changes both the relative heights of the peaks and the positions of the sign reversals. Even the sum of the BCP quadrupole and the velocity--BCP term cannot account for the full profile of the lifetime-linear Hall response.

The conclusion is specific to the band-geometric response obtained within the constant-broadening Keldysh formulation. Relaxation-time density-matrix theories and disorder-sensitive treatments can organize the response differently, and their coefficients should be compared after matching the treatment of relaxation~\cite{MandalThirdOrder2024,GongThirdOrder2026}. The model fixes the symmetry of the nonlinear Hall response but makes no prediction for its magnitude in a particular ferroaxial compound. Broken vertical mirrors permit the tensor component and imply opposite signs for the two mirror-related $\eta$ configurations, whereas the magnitudes of the individual geometric terms depend on the detailed band dispersion and orbital mixing. The same axial symmetry channel may be realized through shear distortions or ferroaxial order, but its microscopic realization is not specified here.

The calculation gives a finite signal over part of the indirect gap at the relatively high temperature $k_{\mathrm B}T/t_0=0.2$. Derivatives of the Fermi distribution receive thermally activated contributions from states near the band edges even when $\mu$ lies inside the gap. The coefficient $Q^{\mathrm H}$ tends to zero as $T\to0$ for a chemical potential strictly inside the global gap. This result alone cannot establish whether the limit of $\tau Q^{\mathrm H}$ is independent of the order in which one takes $\tau\to\infty$ and $T\to0$.

QMH can thus change the Hall response qualitatively in an inversion-symmetric two-band model with zero Berry curvature. The longitudinal sign reversal in the chiral kagome model shows that its effect can be equally pronounced in the Ohmic response.

\section{Discussion}\label{sec:discussion}
The relaxation-time dependence and the index symmetry of the conductivity distinguish several contributions in the constant-broadening Keldysh theory. The leading Drude term depends only on band dispersion and is fully symmetric. The transverse BCQ term probes the momentum dependence of the Berry curvature. At order $\tau$, the BCP response comprises a quadrupole and a velocity-dependent term. The kinetic correction is fully symmetric, while QMH couples the unweighted quantum metric to the band Hessian and generally lacks this symmetry. At order $\tau^0$, the response depends on the positional shift, curvature products, and symplectic connection. These expressions include virtual transitions through more than two bands and apply to arbitrary nondegenerate multiband Hamiltonians.

\begin{table}[t]
\begin{ruledtabular}
\begin{tabular}{cll}
Order & Contribution & Projection\\
\hline
$\tau^3$ & Nonlinear Drude & Ohmic\\
$\tau^2$ & BCQ & Hall\\
$\tau$ & Kinetic correction & Ohmic\\
 & BCP (QMQ sector), QMH & Ohmic and Hall\\
$\tau^0$ & Positional shift, curvature & Hall\\
 & Symplectic connection & Ohmic and Hall
\end{tabular}
\end{ruledtabular}
\caption{Band information entering the lifetime expansion in the constant-broadening approximation. ``Hall'' denotes the complementary projection to the fully symmetric tensor.}\label{tab:hierarchy}
\end{table}
The two models show how to distinguish contributions with the same lifetime dependence. In the real two-orbital model, the $\tau^2$ and $\tau^0$ coefficients vanish. The dispersion-only terms are fully symmetric and drop out of the Hall projection, exposing the competition between BCP and QMH. The finite-broadening calculation tests the asymptotic result and illustrates the relative magnitudes of these contributions. In the kagome model, QMH can reverse the sign of the longitudinal coefficient linear in the lifetime. Measuring that sign requires separating the leading longitudinal Drude current.

The real two-orbital model shares an inversion-preserving axial symmetry channel with ferroaxial systems~\cite{WatanabeFerroaxial2026}. A quantitative prediction requires a material-specific Hamiltonian and a treatment of the relevant scattering processes and degeneracies.

\subsection{Comparison with previous formulations}\label{sec:comparison_main}

Several of the same geometric tensors appear in semiclassical, density-matrix, and Green-function theories of nonlinear transport. To compare coefficients, we must first match the definitions of the tensors and the symmetrization of the field indices. The coefficients can still depend on the steady-state distribution, the treatment of relaxation, and the order of limits.

We retain all electromagnetic contact vertices and take the dc limit at a fixed positive broadening $\gamma$. At fixed positive temperature the energy integration precedes the Laurent expansion about zero broadening. The resulting steady state generally differs from the one obtained by imposing a relaxation-time approximation directly on the density-matrix hierarchy. The single-band solution in Sec.~\ref{sec:singleband_main} shows why the distinction matters. Even in the absence of band geometry, finite spectral width changes the occupation and can affect subleading coefficients. Related dispersion-only and geometric corrections occur in second-order transport~\cite{UlrichGeometry2026,Kitamura2026,Guo2026,Shibata2026}.

In comparing the lifetime-linear and lifetime-independent geometric terms, we use consistent conventions for the charge, energy gaps, Berry connections, and symmetrization of the fields. SM Sec.~\ref{sec:s12-comparison} gives the detailed comparison with earlier results.

\subsubsection{Lifetime-linear contribution}

Besides the two distribution corrections of Sec.~\ref{sec:tau1}, the term linear in the relaxation time contains the BCP response. Even the coefficients of this common geometric structure can differ among theories. To compare them, we introduce the inverse-gap metric $M^n_{ab}=\widetilde{\mathcal G}^n_{ab}/2$ and define three Brillouin-zone-integrated tensors,
\begin{align}
A_{a;bcd}
&=\sum_n\BZ f_n\mathcal S_{bcd}
\left[\partial_a\partial_bM^n_{cd}\right],
\label{eq:comparison_A}\\
B_{a;bcd}
&=\sum_n\BZ f_n\mathcal S_{bcd}
\left[\partial_c\partial_dM^n_{ab}\right],
\label{eq:comparison_B}\\
D_{a;bcd}
&=\sum_n\BZ f_n^{(1)}\mathcal S_{bcd}
\left[u^n_{ab}M^n_{cd}\right].
\label{eq:comparison_D}
\end{align}
Using the identity $\partial_a\partial_b f_n=f_n^{(2)}u^n_au^n_b+f_n^{(1)}u^n_{ab}$ and periodic Brillouin-zone integrations by parts, we obtain
\begin{align}
\sum_n\BZ f_n^{(2)}\mathcal S_{bcd}
\left[u^n_au^n_bM^n_{cd}\right]
=A_{a;bcd}-D_{a;bcd}.
\label{eq:comparison_bcp_ibp}
\end{align}
Consequently, the complete inverse-gap metric sector of Eq.~\eqref{eq:tau1closurealt}, including both the velocity-dependent BCP and the quadrupole terms, can be expressed as
\begin{align}
\sigma^{\mathrm{BCP},\tau}_{a;bcd}
=\frac{e^4\tau}{\hbar^2}
\left(A_{a;bcd}-2B_{a;bcd}-D_{a;bcd}\right).
\label{eq:comparison_present_bcp}
\end{align}
Here $\sigma^{\mathrm{BCP},\tau}$ denotes the entire inverse-gap metric sector, excluding the kinetic and QMH contributions.

Table~\ref{tab:s12-comparison-metric} summarizes the corresponding geometric coefficients obtained in several earlier formulations. The present result agrees with the field-symmetrized BCP tensor of Liu et al.~\cite{LiuThirdOrder2022}. The expressions of Mandal et al.~\cite{MandalThirdOrder2024}, Fang et al.~\cite{Fang2024Altermagnet}, and Farrag et al.~\cite{FarragThirdOrder2026} yield different combinations of the three tensors. The coefficients differ even in the longitudinal component, where $A_{a;aaa}=B_{a;aaa}$. Neither the Hall projection nor the convention for symmetrizing the fields can by itself account for these differences.

\begin{table*}[t]
\caption{Comparison of the inverse-gap metric sector of the lifetime-linear third-order conductivity in units of $e^4\tau/\hbar^2$. The tensors $A$, $B$, and $D$ are defined in Eqs.~\eqref{eq:comparison_A}--\eqref{eq:comparison_D}. For the longitudinal component $a;aaa$, $A=B$. The last two columns indicate the energy-shift and occupation prescriptions in the longitudinal drift construction of Eq.~\eqref{eq:comparison_drift}. The kinetic and QMH contributions are not included in this comparison.}
\label{tab:s12-comparison-metric}
\begin{ruledtabular}
\begin{tabular}{lcccc}
Formulation & General tensor $a;bcd$ & Longitudinal component $a;aaa$ & $s$ & $\lambda$\\
\hline
Present work & $A-2B-D$ & $-A-D$ & --- & ---\\
Liu et al., Eq.~(17)~\cite{LiuThirdOrder2022} & $A-2B-D$ & $-A-D$ & $-1$ & $1$\\
Mandal et al., Eq.~(19)~\cite{MandalThirdOrder2024} & $A-3B$ & $-2A$ & --- & ---\\
Fang et al., Eq.~(4)~\cite{Fang2024Altermagnet} & $2A-B$ & $A$ & $+1$ & $0$\\
Farrag et al., Eq.~(34)~\cite{FarragThirdOrder2026} & $2B-A$ & $A$ & $+1$ & $0$\\
\end{tabular}
\end{ruledtabular}
\end{table*}

The longitudinal coefficients depend on the field-induced energy shift and on the choice of occupation to which we apply the drift. Consider a field-dressed band energy
\begin{equation}
\widetilde\eps_n
=\eps_n+s e^2E_x^2M^n_{xx},
\label{eq:comparison_dressed_energy}
\end{equation}
where $s=\pm1$ specifies the sign of the quadratic energy correction. Let the population before the drift be
\begin{equation}
\widetilde f_n
=f_n+\lambda s e^2E_x^2f_n^{(1)}M^n_{xx},
\label{eq:comparison_dressed_population}
\end{equation}
with $\lambda=1$ for the field-dressed population and $\lambda=0$ for the bare population. We apply the drift $(e\tau/\hbar)E_x\partial_x$ to Eq.~\eqref{eq:comparison_dressed_population} and use the dressed current per state $-(e/\hbar)\partial_x\widetilde\eps_n$. Expanding to third order in $E_x$ and integrating by parts, we obtain the inverse-gap metric contribution
\begin{equation}
\sigma^{\mathrm{BCP},\tau}_{x;xxx}
=\frac{e^4\tau}{\hbar^2}s
\left(A_{x;xxx}+\lambda D_{x;xxx}\right).
\label{eq:comparison_drift}
\end{equation}
The first term pairs the correction to the band velocity with the drifted bare population. In the second, the drift acts on the field-induced correction to the population.

In the notation of SM Sec.~\ref{sec:s12-comparison-linear}, the wave-packet energy and distribution of Liu et al.~\cite{LiuThirdOrder2022} correspond to $s=-1$ and $\lambda=1$. For the longitudinal components considered here, the choices in Refs.~\cite{Fang2024Altermagnet,FarragThirdOrder2026} correspond to $s=+1$ and $\lambda=0$. These choices explain the relative weights of $A$ and $D$ in the longitudinal column of Table~\ref{tab:s12-comparison-metric}. The full Cartesian tensors in Refs.~\cite{Fang2024Altermagnet,FarragThirdOrder2026} still differ.

The relaxation rate introduces a further difference. Mandal et al.~\cite{MandalThirdOrder2024} use an order-dependent relaxation rate $r/\tau$ for the $r$th-order density matrix. For the diagonal distribution, this prescription introduces an additional factor of $1/r!$ relative to the stationary bare-band Boltzmann equation with an order-independent relaxation rate. This accounts for the factor of $1/6$ in the third-order Drude contribution. The comparison of two-band geometric coefficients must allow for this difference in steady states.

The tensor projection must also be the same on both sides of the comparison. The Hall-antisymmetrized QMQ tensor in Ref.~\cite{GongThirdOrder2026} should be compared with the Hall projection of our tensor. The unprojected longitudinal component tests a different quantity.

The energy shift, occupation correction, and relaxation prescription can thus change the weights of the same geometric tensors. Agreement with Ref.~\cite{LiuThirdOrder2022} is confined to the inverse-gap metric sector. The kinetic and QMH terms arise from the distribution corrections in Sec.~\ref{sec:tau1}. Changing the BCP prefactor cannot reproduce them.

Panels (a)--(c) of Fig.~\ref{fig:s15-published-comparison} in the SM compare the inverse-gap metric coefficients over a broad range of chemical potentials with the band structures held fixed. In particular, the present result coincides with that of Liu et al., whereas the different energy-shift and occupation prescriptions give substantially different longitudinal coefficients.

\subsubsection{Lifetime-independent contribution}

Consider first the positional shift in Eq.~\eqref{eq:tau0geometric}. Xiang et al.~\cite{XiangThirdOrder2023} derived the intrinsic third-order Hall current due to the second-order shift of a Bloch wave packet in an electric field. After conversion to our conventions for the connection and energy gaps (SM Sec.~\ref{sec:s12-comparison-constant}), their field-symmetrized tensor agrees with $\mathcal P^n_{a|bc}$ in Eq.~\eqref{eq:tau0matchP}, including the virtual paths through three distinct bands.

The constant-width Green-function kernel also gives curvature and symplectic-connection terms. Inverse-gap-weighted curvature and symplectic-connection structures appear in the two-band formulation of Mandal et al.~\cite{MandalThirdOrder2024}. The multiband formulation of Farrag et al.~\cite{FarragThirdOrder2026} likewise contains the curl of a second-order connection polarizability and the gradient of a three-band energy loop. The real three-band loop in their curl agrees with the one in our positional shift. The band-pair terms carry different numerical weights (see the SM).

For the conductivities to agree, the occupation weights must agree as well. The constant-width Green-function kernel fixes the occupation weights of the curvature--metric and curvature--Hessian products, the inverse-gap-squared curvature, and the derivatives of the weighted and unweighted symplectic connections. Any equivalent formulation of this steady state must account for all these terms, either explicitly or through geometric identities.

The longitudinal component isolates the symplectic-connection terms. Both the positional-shift and curvature terms vanish in this component, so Eq.~\eqref{eq:constant_longitudinal} reduces to
\begin{align}
\sigma^{(3),\tau^0}_{a;aaa}
&=\frac{e^4}{\hbar}\sum_n\BZ u^n_aw^n_a,
\label{eq:comparison_longitudinal}\\
w^n_a
&=-f_n^{(2)}L^n_{aaa}
+\frac16 f_n^{(3)}C^n_{aaa}.
\label{eq:comparison_longitudinal_weight}
\end{align}
To compare the energy weights with those of earlier theories, we also introduce
\begin{align}
X^n_a&=\sum_{m\ne n}
\frac{\Gam^{nm,\mathrm{cyc}}_{aaa}}{\Delta_{nm}^2},
\label{eq:comparison_X}\\
Y^n_a&=\sum_{\substack{m,r\ne n\\m\ne r}}
\frac{\mathcal R^{nmr,\mathrm{cyc}}_{aaa}}{\Delta_{nm}\Delta_{nr}},
\label{eq:comparison_Y}
\end{align}
where the band-pair connection $\Gam^{nm,\mathrm{cyc}}_{abc}$ and the real three-band loop $\mathcal R^{nmr,\mathrm{cyc}}_{abc}$ are defined in Eqs.~\eqref{eq:tau0matchTheta} and \eqref{eq:tau0matchR}, respectively. The corresponding longitudinal expressions are summarized in Table~\ref{tab:s12-comparison-ohmic}.

\begin{table*}[t]
\caption{Comparison of the longitudinal lifetime-independent third-order conductivity, written as $\sigma^{(3),\tau^0}_{a;aaa}=(e^4/\hbar)\sum_n\BZ u^n_aw^n_a$. The geometric tensors $C^n$, $L^n$, $X^n_a$, and $Y^n_a$ are defined in Eqs.~\eqref{eq:tau0matchC}, \eqref{eq:tau0matchL}, \eqref{eq:comparison_X}, and \eqref{eq:comparison_Y}, respectively. The last column indicates whether the expression is allowed to be nonzero in a complete magnetic two-band model.}
\label{tab:s12-comparison-ohmic}
\begin{ruledtabular}
\begin{tabular}{lcc}
Formulation & Energy weight $w^n_a$ & Two-band response\\
\hline
Present work & $-f_n^{(2)}L^n_{aaa}+f_n^{(3)}C^n_{aaa}/6$ & Allowed\\
Mandal et al., Eq.~(26)~\cite{MandalThirdOrder2024} & $-8f_n^{(1)}X^n_a$ & Allowed\\
Farrag et al., Eq.~(37)~\cite{FarragThirdOrder2026} & $-f_n^{(1)}Y^n_a$ & Zero\\
\end{tabular}
\end{ruledtabular}
\end{table*}

Mandal et al.~\cite{MandalThirdOrder2024} also found a lifetime-independent longitudinal response in a two-band model. The difference lies in how the band-pair symplectic connection is weighted. In our expression, the second energy derivative of the Fermi function multiplies the connection divided by the gap, and the third derivative multiplies the unweighted connection. In Ref.~\cite{MandalThirdOrder2024} the first derivative multiplies the connection divided by the square of the gap.

For three or more bands, $C^n$ and $L^n$ also contain real three-band loops with different gap weights. The longitudinal energy loop of Ref.~\cite{FarragThirdOrder2026} requires three distinct labels and therefore vanishes in a complete two-band model. Panels (d)--(f) of Fig.~\ref{fig:s15-published-comparison} in the SM show how strongly the longitudinal conductivity can depend on the energy weights at fixed band geometry. In the two-band QWZ model the three formulations give different coefficients even though the energy loop of Farrag et al. is identically zero.

The positional-shift term of Ref.~\cite{XiangThirdOrder2023} and the coherent connection and energy-gradient terms of Ref.~\cite{FarragThirdOrder2026} can each be written in terms of Fermi-function derivatives. For the constant-width kernel, Eq.~\eqref{eq:tau0commonoccupation} shows that the entire coefficient of the undifferentiated Fermi function is a sum of momentum derivatives of gauge-invariant periodic tensors. This yields the Fermi-surface representation in Eq.~\eqref{eq:tau0fermisurface} for the full lifetime-independent coefficient, with no irreducible Fermi-sea term.

Once the conventions are aligned, the comparison separates the geometric structures common to several theories from the weights that depend on the steady state. For the specified coupling to an equilibrium reservoir, our calculation gives the coefficients of all nonnegative powers of the lifetime. These coefficients provide a reference for comparing other treatments of relaxation, which need not yield the same conductivity.

\subsection{Symmetry and experimental implications}

At the same positive value of $\tau$, the four coefficients transform under time reversal as
\begin{equation}
\sigma^{(3),\tau^p}[H^\Theta]=(-1)^{p+1}\sigma^{(3),\tau^p}[H],\label{eq:TR-parity}
\end{equation}
where $H^\Theta(\bk)=U_\Theta H^*(-\bk)U_\Theta^\dagger$ is the time-reversed Hamiltonian (Appendix~\ref{app:TRparity}), with $U_\Theta$ the unitary part of the antiunitary time-reversal operator $\Theta=U_\Theta K$ and $K$ complex conjugation. The $\tau^3$ and $\tau$ sectors are even, and the $\tau^2$ and $\tau^0$ sectors are odd. In a symmetry-allowed longitudinal channel, taking the part odd under reversal of the entire magnetic state removes the Drude and lifetime-linear terms. The BCQ has no longitudinal component. The leading term that remains is therefore the symplectic-connection contribution. This test of the lifetime-independent longitudinal response complements third-harmonic Hall measurements. The comparison requires matched chemical potential (or the corresponding filling), temperature, and relaxation, and separation of the orbital response to the applied field~\cite{Sankar2024FeSn,Yu2025Ferromagnet,Cao2026Symplectic}.

For comparison with third-harmonic experiments, we adopt peak phasors $E_a(t)=\Real[E_a^\omega e^{-i\omega t}]$. In a uniform sample with no externally imposed current at $3\omega$, the direct third-order contribution generates
\begin{align}
E_a^{3\omega}&=-\frac14\rho^{(1)}_{ai}(3\omega)\chi_{i;jkl}E_j^\omega E_k^\omega E_l^\omega,\label{eq:voltageconversion}\\
\chi_{i;jkl}&=\sigma^{(3)}_{i;jkl}(3\omega;\omega,\omega,\omega).\nonumber
\end{align}
Here $\rho^{(1)}$ is the inverse linear conductivity. The factor $1/4$ follows from the cube of a real harmonic field. Reported voltage ratios also depend on probe geometry and amplitude conventions. Consider a low-frequency drive along a principal axis with $\rho^{(1)}_{aa}\propto\tau^{-1}$ and essentially fixed bands and occupations. A term proportional to $\tau^p$ in the conductivity then scales as $\tau^{p-1}$ in $E_a^{3\omega}/(E_x^\omega)^3$. QMH, BCP, and the kinetic correction can all have the same scaling. The intercept in a plot against the squared linear conductivity cannot distinguish them.

A Hall projection removes the kinetic term, but a transverse voltage alone can still contain an anisotropic Ohmic signal. Cascaded second-order fields, heating, and additional scattering processes must be controlled. The fixed-band WTe$_2$ cone comparison and the implications for tellurides, magnetic metals, and other third-harmonic measurements are detailed in SM Sec.~\ref{sec:s16-experiments}~\cite{Lai2021BCP,Liu2025QuantumMetricQuadrupole,GongThirdOrder2026,Shi2026Kagome}.

A complementary test would track the longitudinal coefficient linear in the relaxation time as a function of filling. Electrostatic gating could vary the filling while the linear conductivity is monitored and the other powers of the lifetime are separated. In the kagome model the competition between QMH, BCP, and the kinetic correction can even change the sign of this coefficient. Combining the longitudinal measurements and the Hall projection with a calculation of the material's band geometry would help distinguish QMH from other contributions with the same lifetime dependence.

\subsection{Scope and limitations}

The constant-broadening approximation does not incorporate disorder-induced self-energy changes, vertex corrections, side jump, or skew scattering. These processes can change the coefficients or add contributions with the same lifetime dependence. The QMH identity and the absence of an independent four-band residual are exact statements for the present kernel. They need not hold for an arbitrary collision operator.

The equilibrium reservoir fixes the chemical potential and temperature and can exchange particles and energy with the electronic subsystem. If the particle density is instead held fixed, the field-induced density correction must be compensated by a shift in the chemical potential, which can itself contribute to the third-order current. This additional constraint is not imposed in the present calculation (see also the discussion following Eq.~(46) of Ref.~\cite{Kitamura2026}).

The identity for a uniform static vector potential requires a gauge-compatible Hamiltonian and observable that are instantaneous functions of the vector potential, with the necessary field derivatives, a field-independent scalar self-energy, a gauge-compatible trace, and analyticity of the traced numerator at fixed positive broadening. The Hermitian-paired third-order kernel further requires cyclic trace rearrangements for the relevant operator products. The geometric formulas assume smooth periodic finite-band Hamiltonians with a positive minimum interband gap; the dc limit and energy integration precede the clean-limit expansion at fixed positive temperature. Degenerate subspaces require a separate block or non-Abelian treatment unless an exact conservation law permits evaluation within each block, as in our model.

\subsection{Extension to other observables}

The operator formulation of Sec.~\ref{sec:formalism} also applies to third-order spin polarization, nonlinear orbital magnetization, and spin currents~\cite{OK2022,Johansson2024,Shi2006,Zhang2008,Tokatly2008,Hamamoto2017,Samokhin2026}. Each application requires the microscopic observable and its own electromagnetic contact vertices, and is subject to the instantaneous-field and static gauge covariance conditions of Sec.~\ref{sec:basics} and the trace and regularity conditions of Sec.~\ref{sec:formalism}. The geometric expressions for the individual lifetime coefficients of the charge conductivity do not carry over automatically.

\section{Summary}\label{sec:summary}
Using Keldysh Green functions with constant, field-independent scalar self-energies, we have derived the nonlinear response of Hermitian one-body observables when the Hamiltonian and observable are instantaneous functions of a spatially uniform vector potential and transform covariantly under static gauge transformations. The key identity relates insertion of a static vector potential to a commutator acting as a derivation on the lower-order ac kernel. With the required field derivatives, a gauge-compatible trace, and analyticity of the traced numerator, it accounts for the cancellation of the apparent inverse-frequency singularities in any basis and at every order, and hence for the regular homogeneous dc limit at fixed positive broadening.

For smooth periodic finite-band Hamiltonians with separated bands, we have obtained analytically the coefficients of all nonnegative powers of the relaxation time in the third-order dc charge conductivity, taking the dc limit and performing the energy integration at finite broadening before the clean-limit expansion at fixed positive temperature. The two leading terms reproduce the nonlinear Drude and BCQ responses. The coefficient linear in the lifetime contains the BCP response and two distribution corrections, the kinetic and QMH terms. Both can be understood in terms of a single drift step applied to the respective occupation corrections quadratic in the field. In the coefficient linear in the lifetime, the contributions from the torsion of the real connection and the imaginary parts of three-band loops cancel. The lifetime-independent coefficient involves only the second-order positional shift, Berry curvature, and symplectic connection. These tensors account for all multiband paths, and the entire coefficient admits a Fermi-surface representation.

In a chiral kagome model, QMH reverses the sign of the lifetime-linear longitudinal coefficient. In a real two-orbital model, it qualitatively reshapes the Hall response even when the Berry curvature vanishes. The exact single-band steady state independently reproduces the nonlinear Drude and kinetic coefficients. Calculations at finite broadening in multiband models further test the geometric expressions.

Comparison with previous theories shows that the same geometric tensors can carry different energy weights, depending on the field-induced occupation and the relaxation prescription. In a symmetry-allowed longitudinal channel, the part odd under reversal of the entire magnetic state isolates the lifetime-independent sector. Within the specified self-energy approximation, the resulting expansion relates the full dc kernel to equilibrium band geometry.

\textit{Note added.}---After the first version of this work appeared, Jiang and Yan~\cite{JiangYan2026} presented a dressed-state formulation of nonlinear conductivity at arbitrary field order, organized by powers of the relaxation time. Their fermionic-bath formulation [Eqs.~(13) and (15)] incorporates the quadratic occupation corrections underlying the kinetic and QMH terms discussed here.

\begin{acknowledgments}
K.N. is supported by JSPS KAKENHI Grant Number JP26K07025. We acknowledge the use of GPT-6 Sol and GPT-6.2 Sol (OpenAI) to assist with the verification of analytical derivations, the development and testing of numerical codes, and the preparation and revision of the manuscript.
\end{acknowledgments}

\section*{Data Availability}
The model Hamiltonians, parameter sets, integration conventions, and analytical formulas used in this work are provided in the main text and the Supplemental Material. The numerical procedures, convergence tests, and independent finite-width benchmarks are described in the Supplemental Material. The experimental results discussed in this work are taken from the cited literature.

\appendix

\section{Derivation of the finite-frequency response and its dc limit}\label{app:ac}

\subsection{Perturbative expansion and application of the Langreth rules}
For an ordered partition $\mathcal B=(B_1|\cdots|B_m)$ of the labels not attached to the observable, let $\omega_B=\sum_{j\in B}\omega_j$. Number the propagators $\ell=0,\ldots,m$ from left to right. Before factoring out the Fermi function, we assign the lesser Green function at position $p$ the energy $\epsilon$. The energy change across block $B_q$ is $\hbar\omega_{B_q}$, so propagator $\ell$ has energy $\epsilon+\hbar\varpi_{\ell p}$, where
\begin{equation}
\varpi_{\ell p}=\begin{cases}
+\sum_{q=\ell+1}^{p}\omega_{B_q},&\ell<p,\\
0,&\ell=p,\\
-\sum_{q=p+1}^{\ell}\omega_{B_q},&\ell>p.
\end{cases}
\end{equation}
Applying the real-time Langreth rules~\cite{HaugJauho2008,StefanucciVanLeeuwen2013}, we obtain the complete reduced lesser component
\begin{align}
\hat P_p(\mathcal B)=&\left[\prod_{q=1}^p\bigl(\hat{G}^{\mathrm R}(\epsilon+\hbar\varpi_{q-1,p})\hat{h}_{B_q}\bigr)\right]\hat{\Lam}(\epsilon)\nonumber\\
&\times\left[\prod_{q=p+1}^m\bigl(\hat{h}_{B_q}\hat{G}^{\mathrm A}(\epsilon+\hbar\varpi_{q,p})\bigr)\right].
\label{eq:langreth}
\end{align}
We order factors from left to right by increasing $q$. An empty product is the identity. At any order, $m$ counts the Hamiltonian blocks in the ordered partition. At third order, grouping terms by the order of the field derivative of the observable gives $13+9+3+1=26$ perturbative terms. The Langreth rules yield $44+24+6+1=75$ terms in the lesser component. The fields labeled by $C$ act directly on the observable at the observation time, so their frequencies do not enter the internal energy shifts in Eq.~\eqref{eq:langreth}.

\subsection{Green-function expressions for the finite-frequency response}
\label{app:explicitac}

To make the matrix structure of Eq.~\eqref{eq:acformal} explicit, we sum the terms in the lesser-component expansion for a fixed ordered partition,
\begin{equation}
\hat{P}(B_1|\cdots|B_m)
=\sum_{p=0}^{m}\hat P_p(B_1|\cdots|B_m).
\label{eq:cutsummed}
\end{equation}
On the left-hand side, we suppress the dependence on $\epsilon$ and the external frequencies. The notation $bc$, for example, denotes the contact block $\{b,c\}$ with frequency $\omega_{bc}=\omega_b+\omega_c$. All spectral factors $\hat{\Lam}$ below are evaluated at the common energy $\epsilon$.

For a single Hamiltonian block $B$, the Langreth rules give two terms,
\begin{align}
\hat{P}(B)
&=\hat{G}^{\mathrm R}(\epsilon+\hbar\omega_B)\hat{h}_B\hat{\Lam}
\nonumber\\
&\quad+\hat{\Lam} \hat{h}_B\hat{G}^{\mathrm A}(\epsilon-\hbar\omega_B).
\label{eq:aconeblock}
\end{align}

For two Hamiltonian blocks $B_1$ and $B_2$, the Langreth rules give three terms,
\begin{widetext}
\begin{align}
\hat{P}(B_1|B_2)
={}&\hat{G}^{\mathrm R}\bigl(\epsilon+\hbar(\omega_{B_1}+\omega_{B_2})\bigr)
\hat{h}_{B_1}\hat{G}^{\mathrm R}(\epsilon+\hbar\omega_{B_2})\hat{h}_{B_2}\hat{\Lam}
\nonumber\\
&+\hat{G}^{\mathrm R}(\epsilon+\hbar\omega_{B_1})
\hat{h}_{B_1}\hat{\Lam} \hat{h}_{B_2}\hat{G}^{\mathrm A}(\epsilon-\hbar\omega_{B_2})
\nonumber\\
&+\hat{\Lam} \hat{h}_{B_1}\hat{G}^{\mathrm A}(\epsilon-\hbar\omega_{B_1})
\hat{h}_{B_2}\hat{G}^{\mathrm A}\bigl(\epsilon-\hbar(\omega_{B_1}+\omega_{B_2})\bigr).
\label{eq:actwoblocks}
\end{align}
We distinguish $\hat{P}(bc|d)$ from $\hat{P}(d|bc)$ because the second-order contact vertex and the first-order Hamiltonian vertex need not commute.

For three first-order Hamiltonian vertices in the order $(b|c|d)$, the Langreth rules give four terms,
\begin{align}
\hat{P}(b|c|d)
={}&\hat{G}^{\mathrm R}(\epsilon+\hbar\omega_{bcd})
\hat{h}_b\hat{G}^{\mathrm R}(\epsilon+\hbar\omega_{cd})
\hat{h}_c\hat{G}^{\mathrm R}(\epsilon+\hbar\omega_d)\hat{h}_d\hat{\Lam}
\nonumber\\
&+\hat{G}^{\mathrm R}(\epsilon+\hbar\omega_{bc})
\hat{h}_b\hat{G}^{\mathrm R}(\epsilon+\hbar\omega_c)
\hat{h}_c\hat{\Lam} \hat{h}_d\hat{G}^{\mathrm A}(\epsilon-\hbar\omega_d)
\nonumber\\
&+\hat{G}^{\mathrm R}(\epsilon+\hbar\omega_b)
\hat{h}_b\hat{\Lam} \hat{h}_c\hat{G}^{\mathrm A}(\epsilon-\hbar\omega_c)
\hat{h}_d\hat{G}^{\mathrm A}(\epsilon-\hbar\omega_{cd})
\nonumber\\
&+\hat{\Lam} \hat{h}_b\hat{G}^{\mathrm A}(\epsilon-\hbar\omega_b)
\hat{h}_c\hat{G}^{\mathrm A}(\epsilon-\hbar\omega_{bc})
\hat{h}_d\hat{G}^{\mathrm A}(\epsilon-\hbar\omega_{bcd}).
\label{eq:acthreeblocks}
\end{align}

Using Eqs.~\eqref{eq:aconeblock}--\eqref{eq:acthreeblocks}, we write the complete third-order ac response as
\begin{align}
\chi^{(3)}_{O;bcd}(\omega_b,\omega_c,\omega_d)
={}&\frac{1}{3!\,\omega_b\omega_c\omega_d}
\eint\ff(\epsilon)\Tr\Bigg\{
6\mathcal S_{bcd}
\left[\hat{O}_0\hat{P}(b|c|d)\right]
\nonumber\\
&+3\mathcal S_{bcd}
\left[\hat{O}_0\hat{P}(bc|d)
+\hat{O}_0\hat{P}(d|bc)\right]
+\hat{O}_0\hat{P}(bcd)
\nonumber\\
&+6\mathcal S_{bcd}
\left[\hat{O}_b\hat{P}(c|d)\right]
+3\mathcal S_{bcd}
\left[\hat{O}_b\hat{P}(cd)\right]
\nonumber\\
&+3\mathcal S_{bcd}
\left[\hat{O}_{bc}\hat{P}(d)\right]
+\hat{O}_{bcd}\hat{\Lam}
\Bigg\}.
\label{eq:acexplicit}
\end{align}
The normalized symmetrizer $\mathcal S_{bcd}$ in Eq.~\eqref{eq:tau0symmetrizer} permutes each input index with its frequency. The first two lines give the square, triangle, and bubble diagrams for $\hat{O}_0$ at zero field. The remaining lines contain its first three field derivatives. Substituting Eqs.~\eqref{eq:aconeblock}--\eqref{eq:acthreeblocks} yields all 75 lesser-component terms in Eq.~\eqref{eq:acformal}.

For later use, we restrict the same construction to two incoming legs $c$ and $d$ to obtain the second-order numerator
\begin{align}
\hat{N}^{(2)}_{O;cd}(\omega_c,\omega_d)
=\eint\ff(\epsilon)\Big\{
\hat{O}_0\big[
\hat{P}(c|d)+\hat{P}(d|c)
+\hat{P}(cd)
\big]
+\hat{O}_c\hat{P}(d)
+\hat{O}_d\hat{P}(c)
+\hat{O}_{cd}\hat{\Lam}
\Big\}.
\label{eq:acsecondexplicit}
\end{align}
The corresponding electric-field response is
\begin{equation}
\chi^{(2)}_{O;cd}(\omega_c,\omega_d)
=\frac{i}{2!\,\omega_c\omega_d}
\Tr\hat{N}^{(2)}_{O;cd}(\omega_c,\omega_d).
\label{eq:acsecondresponse}
\end{equation}
The perturbative expansion in Eq.~\eqref{eq:acsecondexplicit} contains six terms. Substituting Eqs.~\eqref{eq:aconeblock} and \eqref{eq:actwoblocks} gives 13 terms in the lesser-component expansion. When specialized to the current operator and the Bloch Peierls vertices, this construction gives the second-order ac conductivity of Ref.~\cite{MP,NLKL2024,Shibata2026}.

\subsection{Gauge invariance and cancellation of low-frequency singularities}
\label{app:softproof}

To prove Eq.~\eqref{eq:softward} in the arbitrary one-particle basis of Sec.~\ref{sec:formalism}, choose from the set $L$ of $r$ inputs a label $b\in L$. Set its frequency to zero and keep the others finite.

Differentiating the static gauge covariance relations in Eqs.~\eqref{eq:staticcovarianceH} and \eqref{eq:staticcovariance} gives
\begin{align}
\mathscr D_b\hat{H}_0&=\hat{h}_b,\\
\mathscr D_b\hat{h}_B&=\hat{h}_{B\cup\{b\}},\\
\mathscr D_b\hat{O}_C&=\hat{O}_{C\cup\{b\}},
\end{align}
where $\mathscr D_b$ is the commutator derivation defined in Eq.~\eqref{eq:softgenerator}. The Leibniz rule and the resolvent identity then imply, for any (possibly frequency-shifted) resolvent energy argument $z$,
\begin{align}
\mathscr D_b\hat{G}^{\mathrm R,\mathrm A}(z)
&=\hat{G}^{\mathrm R,\mathrm A}(z)\hat{h}_b\hat{G}^{\mathrm R,\mathrm A}(z),\label{eq:softresolvent}\\
\mathscr D_b\hat{\Lam}(z)
&=\hat{G}^{\mathrm R}(z)\hat{h}_b\hat{\Lam}(z)
+\hat{\Lam}(z)\hat{h}_b\hat{G}^{\mathrm A}(z).
\label{eq:softidentities}
\end{align}
In the second identity, substituting $\hat{\Lam}=\hat{G}^{\mathrm A}-\hat{G}^{\mathrm R}$ on the right cancels the mixed retarded--advanced products. Both identities hold at every shifted energy in Eq.~\eqref{eq:langreth}. The static gauge derivation leaves the scalar self-energy and the common Fermi function unchanged.

For example, consider the following contribution to the second-order numerator in Eq.~\eqref{eq:acsecondexplicit},
\begin{equation}
\hat{M}^{(2)}=
\hat{O}_0\hat{G}^{\mathrm R}(\epsilon+\hbar\omega_{cd})
\hat{h}_c\hat{G}^{\mathrm R}(\epsilon+\hbar\omega_d)
\hat{h}_d\hat{\Lam}(\epsilon).
\label{eq:softsecondexample}
\end{equation}
Its Leibniz derivative consists of seven terms,
\begin{align}
\mathscr D_b\hat{M}^{(2)}
={}&\hat{O}_b\hat{G}^{\mathrm R}(\epsilon+\hbar\omega_{cd})
\hat{h}_c\hat{G}^{\mathrm R}(\epsilon+\hbar\omega_d)
\hat{h}_d\hat{\Lam}(\epsilon)
\nonumber\\
&+\hat{O}_0\hat{G}^{\mathrm R}(\epsilon+\hbar\omega_{cd})
\hat{h}_b\hat{G}^{\mathrm R}(\epsilon+\hbar\omega_{cd})
\hat{h}_c\hat{G}^{\mathrm R}(\epsilon+\hbar\omega_d)
\hat{h}_d\hat{\Lam}(\epsilon)
\nonumber\\
&+\hat{O}_0\hat{G}^{\mathrm R}(\epsilon+\hbar\omega_{cd})
\hat{h}_{bc}\hat{G}^{\mathrm R}(\epsilon+\hbar\omega_d)
\hat{h}_d\hat{\Lam}(\epsilon)
\nonumber\\
&+\hat{O}_0\hat{G}^{\mathrm R}(\epsilon+\hbar\omega_{cd})
\hat{h}_c\hat{G}^{\mathrm R}(\epsilon+\hbar\omega_d)
\hat{h}_b\hat{G}^{\mathrm R}(\epsilon+\hbar\omega_d)
\hat{h}_d\hat{\Lam}(\epsilon)
\nonumber\\
&+\hat{O}_0\hat{G}^{\mathrm R}(\epsilon+\hbar\omega_{cd})
\hat{h}_c\hat{G}^{\mathrm R}(\epsilon+\hbar\omega_d)
\hat{h}_{bd}\hat{\Lam}(\epsilon)
\nonumber\\
&+\hat{O}_0\hat{G}^{\mathrm R}(\epsilon+\hbar\omega_{cd})
\hat{h}_c\hat{G}^{\mathrm R}(\epsilon+\hbar\omega_d)
\hat{h}_d\hat{G}^{\mathrm R}(\epsilon)\hat{h}_b\hat{\Lam}(\epsilon)
\nonumber\\
&+\hat{O}_0\hat{G}^{\mathrm R}(\epsilon+\hbar\omega_{cd})
\hat{h}_c\hat{G}^{\mathrm R}(\epsilon+\hbar\omega_d)
\hat{h}_d\hat{\Lam}(\epsilon)\hat{h}_b\hat{G}^{\mathrm A}(\epsilon).
\label{eq:softthirdexample}
\end{align}
\end{widetext}
Each term on the right contributes to the third-order ac numerator at $\omega_b=0$, with the other two frequencies still finite. The last two terms place the lesser Green function on either side of the inserted static vertex.

To establish the correspondence at arbitrary order, start from a term in the lesser-component expansion of $\hat{N}^{(r)}$ at $\omega_b=0$. It is specified by the subset $C$, the ordered partition $\mathcal B$, and the position $p$ of the lesser Green function. Removing the label $b$ leaves three possibilities.

If the label was attached to the observable, removal lowers the order of its field derivative by one. The original derivative is recovered from $\mathscr D_b\hat{O}_C$. If the label belonged to a Hamiltonian block with other labels, removal reduces the block by one element, and $\mathscr D_b\hat{h}_B$ restores it. If the label alone formed a block, its removal merges the two neighboring propagators. They have the same energy because the removed block carried zero frequency.

The resolvent derivative in Eq.~\eqref{eq:softresolvent} reinstates a block containing only the inserted label on the retarded or advanced side of the spectral factor. When the insertion is adjacent to the spectral factor, the two terms of $\mathscr D_b\hat{\Lam}$ give the two possible positions of the lesser Green function. These cases are mutually exclusive and exhaust all labeled terms. Conversely, every term generated by the Leibniz derivative of an $(r-1)$th-order contribution corresponds to exactly one of these insertions. The external labels remain distinct even if their Cartesian indices coincide, so no additional combinatorial factor arises.

Consequently, the complete sums over ordered partitions and terms in the lesser-component expansion obey
\begin{equation}
\left.\hat{N}^{(r)}_{O;L}\right|_{\omega_b=0}
=
\mathscr D_b
\hat{N}^{(r-1)}_{O;L\setminus\{b\}},
\end{equation}
which proves Eq.~\eqref{eq:softward} at arbitrary order.

In finite dimensions, cyclicity of the trace suffices to establish Eq.~\eqref{eq:softtrace} because the trace of a commutator vanishes. In an infinite-dimensional Hilbert space, however, one must first specify the operator domains and establish that the relevant traces exist. For example, the canonical commutator $[\hat x,\hat p]=i\hbar\hat{\mathbf{1}}$ is not trace class, and its ordinary trace is undefined.

We use invariance of the trace under the finite static gauge transformation in Eqs.~\eqref{eq:staticcovarianceH} and \eqref{eq:staticcovariance}. For a trace-class operator $\hat{M}$, unitarity of the transformation suffices. For an infinite system, a suitable trace per unit volume can be defined by
\begin{equation*}
\Tr_{\mathrm{vol}}\hat{M}
=\lim_{R\to\infty}
\frac{1}{|\mathcal V_R|}
\Tr_{\mathcal H}(\hat{P}_R\hat{M}\hat{P}_R),
\end{equation*}
where $\mathcal V_R$ is a bounded spatial region, $\hat{P}_R$ projects onto that region including all internal degrees of freedom, and $\Tr_{\mathcal H}$ denotes the ordinary Hilbert-space trace. Since $\hat{U}(\bA_0)$ is a function of the position operator, it commutes with $\hat{P}_R$. Consequently, writing $\hat{U}=\hat{U}(\bA_0)$, we have
\begin{align*}
\Tr_{\mathcal H}(\hat{P}_R\hat{U}\hat{M}\hat{U}^\dagger \hat{P}_R)
&=\Tr_{\mathcal H}(\hat{U}\hat{P}_R\hat{M}\hat{P}_R\hat{U}^\dagger)\\
&=\Tr_{\mathcal H}(\hat{P}_R\hat{M}\hat{P}_R),
\end{align*}
provided that the spatially restricted operator is trace class. If the thermodynamic limit exists, it follows that
\begin{equation*}
\Tr_{\mathrm{vol}}(\hat{U}\hat{M}\hat{U}^\dagger)
=\Tr_{\mathrm{vol}}\hat{M}.
\end{equation*}
This argument does not require translational symmetry.

On a bounded spatial region the position operator is bounded, so unitary conjugation of the restricted, locally trace-class operator is differentiable in trace norm. Provided that the insertion identity can be evaluated under this spatial restriction, differentiation at finite $R$ gives
\begin{equation*}
\Tr_{\mathcal H}(\hat{P}_R\mathscr D_b \hat{M} \hat{P}_R)=0.
\end{equation*}
The volume-normalized thermodynamic limit gives $\Tr_{\mathrm{vol}}\mathscr D_b\hat{M}=0$. In this construction the spatial restriction acts on the complete operator product. The Hamiltonian and the individual vertices remain unrestricted.

Applying this argument to the lower-order numerator establishes Eq.~\eqref{eq:softtrace} without assuming unrestricted trace cyclicity in an infinite-dimensional Hilbert space. The same reasoning applies to any input label. For the third-order response, defining
\begin{equation}
F(\bm\omega)
=\Tr\hat{N}^{(3)}_{O;bcd}(\bm\omega),
\end{equation}
we obtain
\begin{align}
F(0,\omega_c,\omega_d)&=0,\\
F(\omega_b,0,\omega_d)&=0,\\
F(\omega_b,\omega_c,0)&=0.
\end{align}
The corresponding identities with two or three vanishing frequencies are special cases of these relations.

At fixed $\gamma>0$, the shifted resolvents are analytic near zero external frequencies. Provided that the energy integral and the complete spectral trace permit differentiation under the integral, the Taylor expansion of $F$ has the form
\begin{equation}
F(\bm\omega)
=\sum_{l,m,n\geq1}
c_{lmn}\omega_b^l\omega_c^m\omega_d^n.
\end{equation}
Thus, all apparent low-frequency poles are removable, and the regular dc coefficient is
\begin{equation}
\chi^{(3),\mathrm{dc}}_{O;bcd}
=\frac{1}{3!}
\left.
\partial_{\omega_b}\partial_{\omega_c}
\partial_{\omega_d}F
\right|_{\bm\omega=0}.
\label{eq:softdc}
\end{equation}
The frequency derivatives generate energy derivatives through $\partial_{\omega_j}\hat{G}^{\mathrm R,\mathrm A}(\epsilon+\hbar\omega_B)=\hbar\partial_\epsilon \hat{G}^{\mathrm R,\mathrm A}(\epsilon+\hbar\omega_B)$ for $j\in B$, with the corresponding minus sign for a negative frequency shift. In the common-energy convention, a term with $C\ne\varnothing$ is independent of at least one input frequency because the fields labeled by $C$ act directly on the observable. The full mixed derivative annihilates such terms. They are still required to cancel the apparent frequency poles before differentiation.

The proof requires a complete gauge-compatible trace and boundary conditions admitting the static pure-gauge transformation, or the corresponding thermodynamic limit. For example, an artificial truncation of a Landau-level basis need not preserve the insertion identity and its trace cancellation. A nonscalar or field-dependent self-energy must be treated together with its gauge-consistent response vertices. Finally, the cancellation established here does not remove physical divergences associated with the clean limit $\gamma\to0$.

\subsection{Cancellation of low-frequency singularities in the Bloch representation}
\label{app:softbloch}

In this subsection, we omit hats on Bloch matrices.

In the Bloch representation the preceding proof reduces to the Brillouin-zone total-derivative argument used at second order in Ref.~\cite{Shibata2026}. Consider the Bloch orbital representation in which the driving field enters through the Peierls shift $\bk+e\bA/\hbar$, and suppose that the observed operator transforms consistently under the same shift. A homogeneous static gauge transformation then acts as a translation in momentum space. Its infinitesimal generator reduces to
\begin{equation}
\mathscr D_bM(\bk)
=\frac{e}{\hbar}\partial_bM(\bk),
\end{equation}
where $\partial_b=\partial/\partial k_b$. Equivalently, this relation follows from the momentum-space representation $\hat r_b=i\partial_b$ appropriate to the chosen Peierls orbital convention.

Applying Eq.~\eqref{eq:softward} in this representation yields
\begin{equation}
\left.
N^{(r)}_{O;L}(\bm\omega;\bk)
\right|_{\omega_b=0}
=
\frac{e}{\hbar}\partial_b
N^{(r-1)}_{O;L\setminus\{b\}}
(\bm\omega_{\setminus b};\bk).
\label{eq:softbloch}
\end{equation}
Here the numerator includes the energy integral. The trace over the internal degrees of freedom and the Brillouin-zone integral remain to be taken. Thus,
\begin{align}
\left.
\BZ\tr N^{(r)}_{O;L}
\right|_{\omega_b=0}
&=\frac{e}{\hbar}\BZ
\partial_b\tr
N^{(r-1)}_{O;L\setminus\{b\}}
\nonumber\\
&=0.
\label{eq:softblochtrace}
\end{align}
The last equality follows from the periodicity of the traced integrand over the Brillouin zone.

If a momentum-dependent internal basis is used, the ordinary derivative of a matrix is replaced by the corresponding covariant derivative. The connection-dependent commutator vanishes upon taking the internal trace, so Eq.~\eqref{eq:softblochtrace} remains unchanged.

For $r=2$, inserting a static vector potential differentiates the full linear ac numerator with respect to momentum. For $r=3$ it differentiates the full second-order numerator. The vanishing of the integral of this derivative over the Brillouin zone is precisely the Bloch form of Eq.~\eqref{eq:softtrace}, with no additional assumption specific to periodic crystals.

\subsection{Consistency with the linear Kubo formula}
\label{app:linearkubo}

At first order the cancellation just derived gives the usual static subtraction in linear response~\cite{Kubo1957}. Consider Eq.~\eqref{eq:generalacresponse} at $r=1$. In the conventional Kubo notation, let $K^{\mathrm R}_{O;h_b}(\omega)$ denote the retarded response of $\hat{O}_0$ to the Hamiltonian perturbation $\hat{h}_b A_b(t)$, excluding the explicit field dependence of the observed operator. Within the present self-energy approximation, this kernel is given by
\begin{equation*}
K^{\mathrm R}_{O;h_b}(\omega)
=-i\eint\ff(\epsilon)\Tr[\hat{O}_0\hat{P}(b)],
\end{equation*}
where $\hat{P}(b)$ is defined in Eq.~\eqref{eq:aconeblock}. The contribution from the explicit field dependence of the observable is
\begin{equation*}
\langle \hat{O}_b\rangle_{\mathrm{eq}}
=-i\eint\ff(\epsilon)\Tr[\hat{O}_b\hat{\Lam}].
\end{equation*}
The complete linear electric-field response is therefore
\begin{equation*}
\chi^{(1)}_{O;b}(\omega)
=\frac{K^{\mathrm R}_{O;h_b}(\omega)
+\langle \hat{O}_b\rangle_{\mathrm{eq}}}{i\omega}.
\end{equation*}

At first order, the identity for the insertion of a static vector potential reduces to the static gauge derivative of the equilibrium expectation value. In particular, defining the zeroth-order numerator as
\begin{equation*}
\hat{N}^{(0)}_{O;\varnothing}
=\eint\ff(\epsilon)\hat{O}_0\hat{\Lam},
\end{equation*}
Eqs.~\eqref{eq:softward} and \eqref{eq:softtrace} give
\begin{align*}
K^{\mathrm R}_{O;h_b}(0)+\langle \hat{O}_b\rangle_{\mathrm{eq}}
&=-i\Tr\mathscr D_b\hat{N}^{(0)}_{O;\varnothing}\\
&=\left.\frac{\partial}{\partial A_{0b}}
\langle O\rangle_{\mathrm{eq}}[\bA_0]
\right|_{\bA_0=0}\\
&=0.
\end{align*}
Eliminating the contact term yields the familiar subtracted Kubo formula,
\begin{equation*}
\chi^{(1)}_{O;b}(\omega)
=\frac{K^{\mathrm R}_{O;h_b}(\omega)
-K^{\mathrm R}_{O;h_b}(0)}{i\omega}.
\end{equation*}
For the charge current, $\hat{h}_b=-\hat{j}_b[0]$ and $\hat{O}_b=-\hat{h}_{ab}$, and this identity expresses the cancellation between the static paramagnetic response and the diamagnetic contact term. With all contact vertices retained, the conventional static subtraction follows directly from static gauge invariance. We evaluate the zero-frequency kernel at fixed $\gamma>0$, so physical singularities in the clean limit can persist.

\section{Green-function expression for the third-order dc response}\label{app:dc}
The velocity-gauge contact topologies are related to the nonlinear-response constructions of Refs.~\cite{PassosVelocity2018,PMOM,JL}. We use the operator notation of Sec.~\ref{sec:formalism}.
After pairing complex conjugates in Eq.~\eqref{eq:dcO}, we express each term directly in retarded and advanced Green functions and their energy derivatives. We use $\hat{\Lam}=\hat{G}^{\mathrm A}-\hat{G}^{\mathrm R}$ throughout, with no further abbreviations for the propagators.

The Hermitian pairing assumes that cyclic trace rearrangements are valid for the operator products appearing below. This condition holds for a finite-dimensional trace and the usual Brillouin-zone trace; for more general infinite systems, it must be justified for the chosen trace regularization.
\begin{align}
\hat{K}_{111}(a,b,c)&={}
\partial_\epsilon \Bigl[ \partial_\epsilon \Bigl\{ (\partial_\epsilon \hat{G}^{\mathrm R}) \hat{h}_a \hat{G}^{\mathrm R} \Bigr\} \hat{h}_b \hat{G}^{\mathrm R} \Bigr] \hat{h}_c \hat{\Lam} \nonumber\\
&- \partial_\epsilon \Bigl[(\partial_\epsilon \hat{G}^{\mathrm R})\hat{h}_a\hat{G}^{\mathrm R}\hat{h}_b \Bigr]
    \hat{\Lam} \hat{h}_c(\partial_\epsilon \hat{G}^{\mathrm A}),
\label{eq:k111}\\
\hat{K}_{21}(ab;c)&={}
 \partial_\epsilon \Bigl[ (\partial_\epsilon^2 \hat{G}^{\mathrm R}) \hat{h}_{ab} \hat{G}^{\mathrm R} \Bigr] \hat{h}_c \hat{\Lam} \nonumber\\
&+ \partial_\epsilon^2 \Bigl[(\partial_\epsilon \hat{G}^{\mathrm R}) \hat{h}_c \hat{G}^{\mathrm R} \Bigr] \hat{h}_{ab} \hat{\Lam} \nonumber\\
&- (\partial_\epsilon^2\hat{G}^{\mathrm R}) \hat{h}_{ab} \hat{\Lam} \hat{h}_c (\partial_\epsilon \hat{G}^{\mathrm A}).
\label{eq:k21}
\end{align}
In Eqs.~\eqref{eq:k111} and \eqref{eq:k21}, each energy derivative acts only on the Green-function factors enclosed in its brackets. The common-energy spectral factor $\hat{\Lam}(\epsilon)$ and the energy-independent vertices are not differentiated. In the square diagram the two nested derivatives give five terms when all propagators apart from the spectral factor are retarded. The mixed retarded--advanced product gives the other two. The bubble diagram gives $(\partial_\epsilon^3\hat{G}^{\mathrm R})\hat{h}_{abc}\hat{\Lam}$.

Here $6\mathcal S_{abc}$ sums all six labeled permutations, and $3\mathcal S_{abc}$ sums the three contact-pair choices for a kernel symmetric in the contact indices. The two orderings of a second- and a first-order Hamiltonian vertex are contained in the Hermitian pairing. The unsymmetrized matrix products for the two orderings are distinct. These expressions are used only after the finite-frequency construction specifies the regular dc coefficient.

For a product with all propagators on the retarded side of the spectral factor, the ordered first-order Hamiltonian vertices $\hat{h}_b,\hat{h}_c,\hat{h}_d$ carry successive retarded energy shifts $\hbar(\omega_b+\omega_c+\omega_d)$, $\hbar(\omega_c+\omega_d)$, and $\hbar\omega_d$. The triple mixed derivative therefore gives the nested derivatives in the first term of $\hat{K}_{111}$. For the product with one advanced propagator, the corresponding shifts are $\hbar(\omega_b+\omega_c)$, $\hbar\omega_c$, and $-\hbar\omega_d$, giving the second term and its minus sign. The remaining terms in the lesser-component expansion are their Hermitian partners after relabeling.

In a triangle with ordered blocks $(bc;d)$, the first retarded shift carries all three frequencies and the second carries $\omega_d$. Differentiation with respect to both $\omega_b$ and $\omega_c$ acts on the first propagator. The $\omega_d$ derivative then gives the first term of $\hat{K}_{21}$. The ordering $(d;bc)$ gives the second term, and the product containing both retarded and advanced Green functions gives the last term. In the bubble all three frequencies enter a single shift, so all three derivatives act on the same propagator. The total number of energy derivatives is therefore three for every product, including those with contact vertices.

\section{Green-function factors in the band representation}
\label{app:band}
For each band $n$, define $\ell_n=a_n-r_n$ and $r_n^{[j]}=\partial_\epsilon^jr_n$, with similar definitions for $a_n^{[j]}$. The scalar kernels in Eq.~\eqref{eq:bandkernel} are
\begin{align}
F_{pnml}={}&\ell_p\bigl[r_n^{[3]}r_mr_l
+2r_n^{[2]}r_m^{[1]}r_l
+r_n^{[2]}r_mr_l^{[1]}\nonumber\\
&\quad+r_n^{[1]}r_m^{[2]}r_l
+r_n^{[1]}r_m^{[1]}r_l^{[1]}\bigr]\nonumber\\
&-\ell_l a_p^{[1]}(r_n^{[2]}r_m+r_n^{[1]}r_m^{[1]}),\label{eq:Fkernel}\\
H^{21}_{pnm}={}&\ell_p(r_n^{[3]}r_m+r_n^{[2]}r_m^{[1]})
-r_n^{[2]}\ell_m a_p^{[1]},\\
H^{12}_{pnm}={}&\ell_p(r_n^{[3]}r_m+2r_n^{[2]}r_m^{[1]}+r_n^{[1]}r_m^{[2]}).
\label{eq:Hkernel}
\end{align}
At finite $\gamma$, Eqs.~\eqref{eq:bandkernel}--\eqref{eq:Hkernel} are explicit finite band sums. To preserve the pinch structure of the retarded and advanced poles, we integrate over energy before extracting the clean-limit coefficients. For four mutually distinct loop indices, define $\Phi^{F,[0]}_{pnml}$ as the coefficient of $\eta^0$, with $\eta=i\gamma$, in the sum of the advanced-pole residues of $\ff(z)F_{pnml}(z)$. The corresponding constant coefficient of the energy integral is $i\Phi^{F,[0]}_{pnml}$. With $r_j(z)=(z-\eps_j)^{-1}$,
\begin{align}
\Phi^{F,[0]}_{pnml}={}&\ff(\eps_p)H_F(\eps_p)
+\frac{\ff(\eps_l)B(\eps_l)}{(\eps_l-\eps_p)^2},\\
H_F(z)={}&r_n'''r_mr_l+2r_n''r_m'r_l
+r_n''r_mr_l'\nonumber\\
&+r_n'r_m''r_l+r_n'r_m'r_l',\\
B(z)={}&r_n''r_m+r_n'r_m'.
\end{align}
The residue rule in Appendix~\ref{app:tau23} also covers coincident indices. All four lifetime coefficients follow from the same finite-band kernel.

\section{Derivation of the nonlinear Drude and Berry-curvature quadrupole contributions}
\label{app:tau23}
\subsection{Evaluation of Laurent coefficients using the residue theorem}
Set $e=\hbar=1$ when extracting dimensionless coefficients. For each scalar weight in Eq.~\eqref{eq:bandkernel}, we substitute $\ell_j=a_j-r_j$ and differentiate the Green functions. This gives a sum of products with integer coefficients,
\begin{align}
M(z)&=\prod_j(z-\eps_j+i\gamma)^{-P_j}(z-\eps_j-i\gamma)^{-Q_j},\nonumber\\
&P_j,Q_j\in\mathbb N_0.
\label{eq:tau23genericprod}
\end{align}
For $z_n=\eps_n+i\gamma$ and $Q_n>0$, define $M_n(z)=(z-z_n)^{Q_n}\ff(z)M(z)$. The advanced-pole residue is
\begin{equation}
\operatorname{Res}_{z=z_n}[\ff(z)M(z)]=\frac{M_n^{(Q_n-1)}(z_n)}{(Q_n-1)!}.
\label{eq:tau23residue}
\end{equation}
Closing the contour in the upper half-plane gives the real-axis integral with measure $dz/(2\pi)$ as $i$ times the sum of the residues. At fixed $T>0$ the Fermi poles remain a finite distance from the real axis. Each original scalar kernel contains at least one spectral difference that is $\mathcal O(\gamma)$ at these poles. The propagator products decay fast enough for the sum of residues to converge absolutely. Provided each spectral difference is kept intact, the thermal poles contribute only a remainder $O(\gamma)$ at fixed positive $T$. They therefore contribute neither to the constant term nor to negative powers of the broadening. This estimate need not be uniform as $T\to0$ or as an interband gap closes.

\paragraph*{Independent real-axis evaluation.}
An independent calculation on the real axis gives the same nonpositive Laurent coefficients. Section~S9 of the first version of this work (arXiv:2612.08493v1) lists the ordered finite-width kernels and their Laurent expansions after energy integration. For each rational kernel $\mathscr K(\epsilon;\gamma)$, expand the kernel and the Fermi function near every distinct band energy $\eps_j$ using $\epsilon=\eps_j+\gamma\xi_j$. In particular,
\begin{equation}
\ff(\eps_j+\gamma\xi_j)\sim\sum_{p\geq0}\frac{\gamma^p\xi_j^p}{p!}f_j^{(p)}.
\end{equation}
The resulting local integrals involve moments of rational functions of $\xi_j$. The absolutely convergent even moments can be evaluated using
\begin{align}
\int_{-\infty}^{\infty}d\xi\,\frac{\xi^{2r}}{(1+\xi^2)^s}&=\frac{\Gamma(r+1/2)\Gamma(s-r-1/2)}{\Gamma(s)},\nonumber\\
&s>r+\frac12.
\end{align}
Although absolutely convergent odd moments vanish, divergent moments cannot in general be discarded. When the spectral differences are distributed among individual ordered kernels, one must also retain the contribution from energies away from the narrow band poles.

The outer contribution can be expressed in terms of the regularized Hilbert transforms of the Fermi function and its derivatives,
\begin{align}
h_j^{(p)}[\ff]&=\frac{1}{\pi}\operatorname{PV}\int_{-\infty}^{\infty}d\epsilon\,\frac{\ff^{(p)}(\epsilon)}{\epsilon-\eps_j},\quad p\geq1,\nonumber\\
h_j^{(0)}[\ff]-h_l^{(0)}[\ff]&=\frac{1}{\pi}\operatorname{PV}\int_{-\infty}^{\infty}d\epsilon\,\ff(\epsilon)\nonumber\\
&\quad\times\left(\frac{1}{\epsilon-\eps_j}-\frac{1}{\epsilon-\eps_l}\right).
\end{align}
Only differences of $h^{(0)}$ are needed, so that its common additive constant is immaterial. The higher-order poles of the outer kernel are integrated using the finite-part identity
\begin{equation}
\frac{1}{2\pi}\operatorname{Fp}\int_{-\infty}^{\infty}d\epsilon\,\frac{\ff(\epsilon)}{(\epsilon-\eps_j)^s}=\frac{h_j^{(s-1)}[\ff]}{2(s-1)!},
\end{equation}
where $\operatorname{Fp}$ denotes the Hadamard finite part, with the common-constant convention above for $s=1$. The finite-part prescription matches the local and outer expansions without double counting their common singular contributions.

In an alternative representation of the energy-integrated response, consider the two ordered triangle kernels with all three band labels equal to $n$,
\begin{align}
\mathscr K_{12}&=\partial_\epsilon\left[\partial_\epsilon\bigl((\partial_\epsilon r_n)r_n\bigr)a_n\right] -\partial_\epsilon\left[(\partial_\epsilon r_n)r_n\partial_\epsilon a_n\right]\nonumber\\
&\quad-\left[\partial_\epsilon^2\bigl((\partial_\epsilon r_n)r_n\bigr)\right]r_n,\\
\mathscr K_{21}&=\partial_\epsilon\left[(\partial_\epsilon^2r_n)r_na_n\right] -\left[\partial_\epsilon\bigl((\partial_\epsilon^2r_n)r_n\bigr)\right]r_n.
\end{align}
For $\epsilon\neq\eps_n$, their zero-width limits are
\begin{align}
\lim_{\gamma\to0}\mathscr K_{12}&=\frac{2}{(\epsilon-\eps_n)^6},\nonumber\\
\lim_{\gamma\to0}\mathscr K_{21}&=-\frac{2}{(\epsilon-\eps_n)^6}.
\end{align}
The corresponding outer contributions are $+h_n^{(5)}[\ff]/120$ and $-h_n^{(5)}[\ff]/120$, respectively. They cancel in the input-symmetrized conductivity, where the two kernels have identical vertex weights in the single-band limit. These auxiliary ordered kernels need not coincide individually with the common-energy scalar weights in Eq.~\eqref{eq:bandkernel}.

Every Green-function product in the full kernel of Eq.~\eqref{eq:bandkernel} retains a spectral difference. Away from the band poles the kernel is therefore of order $\gamma$. In the matched real-axis expansion, the outer contributions from the ordered kernels must then cancel through order $\gamma^0$ when summed. The local coefficients that remain agree with the residues calculated below. This cancellation explains the absence of nonlocal energy integrals in the geometric expressions without replacing broadened spectral functions by delta functions term by term.

Put $\eta=i\gamma$, $z=\eps_n+\eta(1+u)$, and $d_{nj}=\eps_n-\eps_j$. The advanced-pole residue of a monomial becomes
\begin{widetext}
\begin{align}
\operatorname{Res}_{z=z_n}[\ff(z)M(z)]={}&\eta^{1-P_n-Q_n}[u^{Q_n-1}]\frac{\ff(\eps_n+\eta(1+u))}{(2+u)^{P_n}}\\[-2pt]
&\times\prod_{j\ne n}[d_{nj}+\eta(2+u)]^{-P_j}[d_{nj}+\eta u]^{-Q_j}.
\label{eq:allorderresidue}
\end{align}
Here $[u^m]$ and $[\eta^k]$ denote coefficient extraction in Taylor and Laurent series, respectively. Write $R_{k,r}(M;n)$ for the coefficient of $\eta^k f_n^{(r)}$ in this residue. With $L=P_n+Q_n-1+k-r$, this coefficient vanishes if $Q_n=0$ or $L<0$. Otherwise expand the three factors by the binomial theorem. The fully explicit result is
\begin{align}
R_{k,r}(M;n)=\frac1{r!}\!\sum_{\substack{\alpha_j,\beta_j\ge0,\ \sum_{j\ne n}(\alpha_j+\beta_j)=L\\0\le h\le r,\ 0\le l_j\le\alpha_j,\ h+\sum_{j\ne n}(l_j+\beta_j)\le Q_n-1}}
&\binom rh\frac{(-1)^m(P_n)_m}{m!\,2^{P_n+m}}\prod_{j\ne n}\frac{(-1)^{\alpha_j+\beta_j}(P_j)_{\alpha_j}(Q_j)_{\beta_j}\binom{\alpha_j}{l_j}2^{\alpha_j-l_j}}{\alpha_j!\beta_j!\,d_{nj}^{P_j+Q_j+\alpha_j+\beta_j}},\nonumber\\
&m=Q_n-1-h-\sum_{j\ne n}(l_j+\beta_j).
\label{eq:finite-residue-sum}
\end{align}
The rising factorial satisfies $(P)_0=1$, including $P=0$. The formula follows from expanding $(1+u)^r$, $(2+u)^{-P_n}$, and the noncoincident denominators in Eq.~\eqref{eq:allorderresidue}. The constraint on the exponents selects the residue. It is a finite rational expression at arbitrary independent nonzero gaps. Apply it linearly to the 14 terms, with $\partial_z^j r=(-1)^jj!r^{j+1}$ and similarly for $a$. For any scalar kernel $F$, define $\phi_F^{(k,r)}(i_1\cdots i_m;n)=R_{k,r}(F;n)$. The factor from the contour integral is $i^{k+1}\gamma^k$. After factoring out $e^4/\hbar$, we obtain the coefficient of $\gamma^k f_n^{(r)}$ by multiplying the labeled loop sum by $-i^{k+1}/3$ and then taking the real part. No numerical energy integration or limit is needed.

When the retarded and advanced poles share no band label, their residues are analytic in $\gamma$ at the origin. A square diagram with four distinct bands satisfies this condition even for mixed products, so its expansion contains no negative powers. The most singular monomials have total denominator power seven, so no power below $\gamma^{-6}$ occurs. The coefficient comparison below shows that the powers $\gamma^{-6},\gamma^{-5},\gamma^{-4}$ cancel, leaving only the physical lifetime powers.

\subsection{Leading contributions to the third-order conductivity}
\label{sec:tau23proof}

To simplify the algebraic comparison while retaining the full tensor structure, we introduce an auxiliary vector $\bm\xi$ whose Cartesian components are independent, commuting variables with no momentum dependence. For any tensor $F_{a;bcd}$ symmetric in its three input indices, define the contracted homogeneous cubic polynomial
\begin{equation*}
F_{a;\xi\xi\xi}
\equiv\sum_{bcd}F_{a;bcd}\xi_b\xi_c\xi_d.
\end{equation*}
The output index $a$ remains free. Equation~\eqref{eq:tau1polarization} recovers the symmetric tensor uniquely from the polynomial. An identity valid for arbitrary $\bm\xi$ therefore holds for arbitrary $a;bcd$, with no restriction on the field direction or the Cartesian component.
We introduce the directional derivative $\partial_\xi=\sum_b\xi_b\partial_b$ and the contracted Hamiltonian vertices
\begin{align*}
X=\xi_bV_b,\qquad Y=V_a,\qquad Z=\xi_b\xi_cV_{bc},\qquad W=\xi_b\xi_c\xi_dV_{bcd},
\end{align*}
where repeated Cartesian indices are summed. Write $x_n=X_{nn}$, $y_n=Y_{nn}$. By Hermiticity, reversing the loop gives its complex conjugate. For a reference band $n$, the polynomial in vertex matrix elements to which $-\Real(i^{k+1}\cdot)$ is applied is
\begin{align}
M_{n,k,r}={}&2\sum_{ijkl}\phi_F^{(k,r)}(ijkl;n)Y_{ij}X_{jk}X_{kl}X_{li}\\
&+\sum_{ijk}Y_{ij}[\phi_{21}^{(k,r)}(ijk;n)Z_{jk}X_{ki}+\phi_{12}^{(k,r)}(ijk;n)X_{jk}Z_{ki}]+\frac13\sum_{ij}\phi_C^{(k,r)}(ij;n)Y_{ij}W_{ji}.
\label{eq:loop-collect}
\end{align}
The four weights correspond to the square, the two triangles, and the bubble in Appendix~\ref{app:band}. The factors $2,1,1,1/3$ follow from the multiplicities of the labeled terms. For real-part coefficients, add the two orientations of a non-self-conjugate monomial. For imaginary-part coefficients, subtract them. Self-conjugate monomials give zero in the imaginary sector. A monomial can have a nonzero coefficient only if it includes the reference band, since the Fermi derivative comes from the pole of that band.

Relabel this band 0 and label the remaining distinct bands 1 and 2, with gaps $p=\eps_1-\eps_0$, $q=\eps_2-\eps_0$. All monomials are enumerated by the partitions of the vertex positions, with at most three labels for a negative power. Table~\ref{tab:leadledger} in the SM gives the complete nonzero coefficient list for $k\le-2$ using Eq.~\eqref{eq:finite-residue-sum}. All other patterns vanish. The list makes the cancellation of higher negative powers explicit.

Using the band-basis differentiation rules of SM Sec.~\ref{sm:identities}, we obtain
\begin{align}
h_n&=Z_{nn}+2\sum_{m\ne n}\frac{X_{nm}X_{mn}}{d_{nm}}=\partial_\xi^2\eps_n,\label{eq:tau23Hn}\\
j_n&=W_{nn}+6\Real\sum_{m\ne n}\frac{Z_{nm}X_{mn}}{d_{nm}}-6x_n\sum_{m\ne n}\frac{X_{nm}X_{mn}}{d_{nm}^2} 
+6\sum_{m,l\ne n}\frac{X_{nm}X_{ml}X_{ln}}{d_{nm}d_{nl}}=\partial_\xi^3\eps_n.\label{eq:tau23Jn}
\end{align}
Grouping the entries of Table~\ref{tab:leadledger} gives $-y_n(f_n'j_n+3f_n''x_nh_n+f_n'''x_n^3)/8$ and $-\Omega^n_{a\xi}(f_n'h_n+f_n''x_n^2)/4$, respectively. Here $\Omega^n_{a\xi}=-2\Imag\sum_{m\ne n}Y_{nm}X_{mn}/d_{nm}^2$. Since the result is a homogeneous cubic polynomial for arbitrary $\bm\xi$, extracting its symmetric coefficients yields the identities for arbitrary Cartesian indices at each momentum. We denote by $C^{(k)}_{a;bcd}(\bk)$ the momentum-resolved coefficient of $\gamma^k$ after factoring out $e^4/\hbar$, before BZ integration. The coefficient normalized by $(2\gamma)^k$ in Sec.~\ref{sm:directgeometry} differs by the factor $2^{-k}$ from this $\gamma^k$ coefficient:
\begin{subequations}\label{eq:tau23local}
\begin{align}
C^{(-3)}_{a;bcd}(\bk)&=-\frac18\sum_n u^n_a\partial_b\partial_c\partial_df_n,\label{eq:tau23drudelocal}\\
C^{(-2)}_{a;bcd}(\bk)&=-\frac14\sum_n\mathcal S_{bcd}\Omega^n_{ab}\partial_c\partial_df_n.\label{eq:tau23bcqlocal}
\end{align}
\end{subequations}
We restore $\tau=\hbar/(2\gamma)$ and $e^4/\hbar$. Three integrations by parts give Eq.~\eqref{eq:drude}, and two give Eq.~\eqref{eq:bcq}.

\section{Geometric reduction of the lifetime-linear coefficient}\label{app:tau1reduction}
SM Sec.~\ref{sm:directtau1} groups the Laurent coefficients by the number of connections. To isolate the role of torsion in the cancellation, we instead group the energy-integrated terms according to their geometric origin. In this appendix and in the complementary reduction in SM Sec.~\ref{sm:alt_tau0}, $i;jkl$ denotes the same Cartesian slots as $a;bcd$ in the main text. $\sum^{[q]}$ denotes the ordered sum over $q$ mutually distinct bands, and we write half of the BCP explicitly where needed in the regrouped equations and literature comparisons. The dispersion derivative $u^n_a=\partial_a\varepsilon_n$ is $\hbar$ times the physical group velocity. The real connection, torsion, and imaginary loop are those of Eqs.~\eqref{eq:torsion}--\eqref{eq:torsionloop}. The off-diagonal Maurer--Cartan identity is Eq.~\eqref{eq:tau0matchMC}.
\subsection{Parent sectors}
\label{app:e-parents}
At order $\tau$, the four parent sectors contribute to the conductivity as
\begin{equation}
  \sigma_{i;jkl}(\tau)
  =\sigma^{\mathrm{ND}}_{i;jkl}(\tau)
   +\sigma^{\mathrm{QG},\mathcal G}_{i;jkl}(\tau)
   +\sigma^{\mathcal C,\Gamma}_{i;jkl}(\tau)
   +\sigma^{\mathcal T,\mathcal I}_{i;jkl}(\tau).
  \label{eq:tau1-parents}
\end{equation}
They are the dispersion-only kinetic parent (labeled ND at order $\tau$), the metric part of the QGT-linear terms, the real-connection part of the first-covariant-derivative terms, and the imaginary part of the three-band Berry-connection loop $\mathcal I^{nmr}_{abc}\equiv\operatorname{Im}(\Acal^{nm}_a\Acal^{mr}_b\Acal^{rn}_c)$. The dispersion-only parent is
\begin{equation}
  \sigma^{\mathrm{ND}}_{i;jkl}(\tau)
  =\frac{e^4\tau}{72\hbar^2}\sum_n\BZ u^n_i\Bigl[
   \bigl(u^n_ju^n_{kl}+u^n_ku^n_{lj}+u^n_lu^n_{jk}\bigr)f^{(4)}_n
   +3u^n_{jkl}f^{(3)}_n\Bigr].
  \label{eq:ND-parent}
\end{equation}
The geometric parents are
\begin{align}
\sigma^{\mathrm{QG},\mathcal G}_{i;jkl}(\tau)
&=-\frac{2e^4\tau}{\hbar^2}\BZ\sum_{nm}^{[2]}
\mathcal S_{jkl}\Biggl[\frac{f_n^{(1)}}{\Delta_{nm}^2}
\mathcal G^{nm}_{ij}u^n_k\partial_l\Delta_{nm}
+\frac{1}{4}f_n^{(3)}u^n_iu^n_j\mathcal G^{nm}_{kl}
-\frac{f_n^{(2)}}{2\Delta_{nm}}u^n_iu^n_j\mathcal G^{nm}_{kl}\notag\\
&\quad+\frac{f_n^{(1)}}{2\Delta_{nm}^2}\mathcal G^{nm}_{kl}
\bigl(u^n_i\partial_j\Delta_{nm}-u^n_j\partial_i\Delta_{nm}\bigr)\Biggr],
\label{eq:QG-parent}\\
\sigma^{\mathcal C,\Gamma}_{i;jkl}(\tau)
&=\frac{2e^4\tau}{\hbar^2}\BZ\sum_{nm}^{[2]}
\Biggl[\frac{f_n^{(1)}}{\Delta_{nm}}
\mathcal S_{jkl}[u^n_l\Gamma^{nm}_{ij|k}]
+u^n_i\left(\frac{f_n^{(1)}}{\Delta_{nm}}
-\frac{1}{2}f_n^{(2)}\right)\Gamma^{nm,\mathrm{cyc}}_{jkl}\Biggr],
\label{eq:CGamma-parent}\\
\sigma^{\mathcal T,\mathcal I}_{i;jkl}(\tau)
&=\frac{2e^4\tau}{\hbar^2}\BZ\sum_{nmr}^{[3]}
\frac{f_n^{(1)}}{\Delta_{nr}}
\mathcal S_{jkl}[u^n_l\mathcal I^{nmr}_{ijk}]
+\frac{e^4\tau}{\hbar^2}\BZ\sum_{nmr}^{[3]}
\frac{\Delta_{nm}f_r^{(1)}}{\Delta_{nr}\Delta_{mr}}
\mathcal S_{jkl}[u^r_l\mathcal I^{nmr}_{ijk}],
  \label{eq:TI-parent}
\end{align}
where $\Gamma^{nm,\mathrm{cyc}}_{jkl}\equiv\mathcal S_{jkl}\Gamma^{nm}_{jk|l}$ averages the three Cartesian indices over all six permutations.

\subsection{Dispersion-only correction}
\label{app:e-ND}
For each periodic band,
\begin{equation}
  \BZ u^n_iu^n_ju^n_{kl}f^{(4)}_n
  =\BZ u^n_iu^n_{kl}\,\partial_jf^{(3)}_n
  =-\BZ\bigl(u^n_{ij}u^n_{kl}+u^n_iu^n_{jkl}\bigr)f^{(3)}_n.
  \label{eq:ND-ibp}
\end{equation}
Adding the two cyclic images $(j,k,l)\mapsto(k,l,j)$ and $(l,j,k)$ produces $-3u^n_{i}u^n_{jkl}f^{(3)}_n$, which cancels the explicit third-derivative term in Eq.~\eqref{eq:ND-parent}. The result is Eq.~\eqref{eq:kin}.

\subsection{Metric and connection remainders}
\label{app:e-remainders}
The metric-compatibility relation $\partial_c\mathcal G^{nm}_{ab}=\Gamma^{nm}_{ab|c}+\Gamma^{nm}_{ba|c}$ fixes the part of the real connection symmetric in $a$ and $b$. We define the antisymmetric remainder
\begin{equation}
  \Lambda^{nm}_{ab|c}
  \equiv\Gamma^{nm}_{ab|c}-\frac{1}{2}\partial_c\mathcal G^{nm}_{ab}
  =\frac{1}{2}\bigl(\Gamma^{nm}_{ab|c}-\Gamma^{nm}_{ba|c}\bigr).
  \label{eq:Lambda-def-conn}
\end{equation}
Inserting $\Gamma=\frac{1}{2}\partial\mathcal G+\Lambda$ into the real-connection parent splits it as $\sigma^{\mathcal C,\Gamma}(\tau)=\sigma^{\mathcal C,\partial\Gamma}+\sigma^{\Lambda}$, with the connection remainder
\begin{equation}
  \sigma^{\Lambda}_{i;jkl}
  =\frac{2e^4\tau}{\hbar^2}\BZ\sum^{[2]}_{nm}
   \frac{f^{(1)}_n}{\Delta_{nm}}\,
   \mathcal S_{jkl}\bigl[u^n_l\Lambda^{nm}_{ij|k}\bigr].
  \label{eq:sigma-Lambda}
\end{equation}
The metric part $\sigma^{\mathrm{QM}}\equiv\sigma^{\mathrm{QG},\mathcal G}(\tau)+\sigma^{\mathcal C,\partial\Gamma}$ contains only the pair metric and its momentum derivatives.

\subsection{Integrations by parts in the metric sector}
\label{app:e-ibp}
For the inverse-gap-weighted metric in Eq.~\eqref{eq:geometry}, two integrations by parts and $\partial_k\partial_lf_n=f^{(1)}_nu^n_{kl}+f^{(2)}_nu^n_ku^n_l$ give
\begin{equation}
  \sum_n\BZ f_n\,\mathcal S_{jkl}\bigl[\frac12\partial_k\partial_l\widetilde{\mathcal G}^n_{ij}\bigr]
  =\BZ\sum^{[2]}_{nm}\mathcal S_{jkl}\Bigl[
   \bigl(f^{(1)}_nu^n_{kl}+f^{(2)}_nu^n_ku^n_l\bigr)
   \frac{\mathcal G^{nm}_{ij}}{\Delta_{nm}}\Bigr].
  \label{eq:QMQ-ibp}
\end{equation}
Further integrations by parts of $\sigma^{\mathrm{QM}}$, using $\partial_a\Delta_{nm}^{-1}=-\partial_a\Delta_{nm}/\Delta_{nm}^2$ and the symmetry of $\mathcal S_{jkl}$, reorganize it as
\begin{equation}
  \sigma^{\mathrm{QM}}_{i;jkl}
  =\sigma^{\mathrm{QM,BCP}}_{i;jkl}
   +\sigma^{\mathrm{QM,QMQ}}_{i;jkl}
   +\sigma^{\mathrm{QM,rem}}_{i;jkl},
  \label{eq:QM-reorganized}
\end{equation}
with the BCP and QMQ terms given by the third and second terms of Eq.~\eqref{eq:tau1closurealt}, respectively. Here these two labels denote separate terms whose sum is the full BCP response of Sec.~\ref{sec:tau1}, rather than two independent mechanisms. Two equal contributions make up the prefactor in Eq.~\eqref{eq:tau1closurealt}. One half of $\sigma^{\mathrm{QM,QMQ}}$ is already present before the last integration by parts. Differentiating the gap supplies the other half by Eq.~\eqref{eq:QMQ-ibp}. The equivalent forms in Eqs.~\eqref{eq:tau1closure} and \eqref{eq:tau1closurealt} account for both contributions. The remainder separates into the QMH term and a metric-gradient term,
\begin{align}
  \sigma^{\mathrm{QM,rem}}_{i;jkl}
  &=\sigma^{\mathrm{QMH}}_{i;jkl}+\sigma^{\mathrm{QM},\nabla}_{i;jkl},
  \label{eq:QM-rem-split}\\
  \sigma^{\mathrm{QM},\nabla}_{i;jkl}
  &=\frac{e^4\tau}{\hbar^2}\BZ\sum^{[2]}_{nm}
   \frac{f^{(1)}_n}{\Delta_{nm}}\,
   \mathcal S_{jkl}\bigl[u^n_j\partial_i\mathcal G^{nm}_{kl}
   -u^n_k\partial_l\mathcal G^{nm}_{ij}\bigr],
  \label{eq:sigma-QM-nabla}
\end{align}
Here $\sigma^{\mathrm{QMH}}$ denotes the QMH contribution, i.e., the last term in Eq.~\eqref{eq:tau1closurealt} multiplied by $e^4\tau/\hbar^2$, with $\mathcal G^n_{kl}=\sum_{m\neq n}\mathcal G^{nm}_{kl}$.

\subsection{Torsion and the three-band-loop cancellation}
\label{app:e-torsion}
The three metric-compatibility relations, combined with the definition of the torsion in Eq.~\eqref{eq:torsion}, give
\begin{equation}
  2\Lambda^{nm}_{ab|c}
  =\partial_b\mathcal G^{nm}_{ac}-\partial_a\mathcal G^{nm}_{bc}
   +\Upsilon^{nm}_{a|bc}-\Upsilon^{nm}_{b|ac}-\Upsilon^{nm}_{c|ab}.
  \label{eq:Lambda-torsion}
\end{equation}
We substitute this result into Eq.~\eqref{eq:sigma-Lambda} and relabel only the field indices inside $\mathcal S_{jkl}$. The metric derivatives then cancel those in Eq.~\eqref{eq:sigma-QM-nabla} at each momentum,
\begin{equation}
  \mathcal S_{jkl}\bigl[u^n_j\partial_i\mathcal G^{nm}_{kl}
   -u^n_k\partial_l\mathcal G^{nm}_{ij}
   +2u^n_{l}\Lambda^{nm}_{ij|k}\bigr]
  =-2\,\mathcal S_{jkl}\bigl[u^n_l\Upsilon^{nm}_{j|ik}\bigr],
  \label{eq:pointwise-torsion}
\end{equation}
so that
\begin{equation}
  \sigma^{\Lambda}_{i;jkl}+\sigma^{\mathrm{QM},\nabla}_{i;jkl}
  =-\frac{2e^4\tau}{\hbar^2}\BZ\sum^{[2]}_{nm}
   \frac{f^{(1)}_n}{\Delta_{nm}}\,
   \mathcal S_{jkl}\bigl[u^n_l\Upsilon^{nm}_{j|ik}\bigr].
  \label{eq:Lambda-plus-nabla}
\end{equation}
The torsion fixes the sum of the two remainders. This sum vanishes in a complete two-band model.

By the flatness identity~\eqref{eq:tau0matchMC}, the torsion is a sum of imaginary three-band loops,
\begin{equation}
  \Upsilon^{nm}_{a|bc}
  =-\sum_{r\neq m,n}\bigl(\mathcal I^{nmr}_{acb}-\mathcal I^{nmr}_{abc}\bigr).
  \label{eq:torsion-I}
\end{equation}
We insert Eq.~\eqref{eq:torsion-I} into Eq.~\eqref{eq:Lambda-plus-nabla} and use the cyclic relation $\mathcal I^{nmr}_{abc}=\mathcal I^{mrn}_{bca}$ to move the current index to the first edge of each loop. We then apply $\mathcal S_{jkl}[u_l\mathcal I^{mnr}_{ijk}]=-\mathcal S_{jkl}[u_l\mathcal I^{nmr}_{ijk}]$ and $1/\Delta_{nr}-1/\Delta_{mr}=-\Delta_{nm}/(\Delta_{nr}\Delta_{mr})$. In permuting the loop indices we keep the band-energy gradient component $u_l$ fixed. This gives
\begin{align}
  \sigma^{\Lambda}_{i;jkl}+\sigma^{\mathrm{QM},\nabla}_{i;jkl}
  &=-\frac{2e^4\tau}{\hbar^2}\BZ\sum^{[3]}_{nmr}
   \frac{f^{(1)}_n}{\Delta_{nr}}\,
   \mathcal S_{jkl}\bigl[u^n_l\mathcal I^{nmr}_{ijk}\bigr]
   \nonumber\\
  &\quad
   -\frac{e^4\tau}{\hbar^2}\BZ\sum^{[3]}_{nmr}
   \frac{\Delta_{nm}f^{(1)}_r}{\Delta_{nr}\Delta_{mr}}\,
   \mathcal S_{jkl}\bigl[u^r_l\mathcal I^{nmr}_{ijk}\bigr]
  =-\sigma^{\mathcal T,\mathcal I}_{i;jkl}(\tau).
  \label{eq:three-band-loop-cancellation}
\end{align}
The last equality follows by comparison with the imaginary three-band-loop parent. It requires both the $f^{(1)}_n$ and $f^{(1)}_r$ terms. Hence
\begin{equation}
  \sigma^{\Lambda}_{i;jkl}+\sigma^{\mathrm{QM},\nabla}_{i;jkl}
  +\sigma^{\mathcal T,\mathcal I}_{i;jkl}(\tau)=0,
  \label{eq:tau1-cancellation}
\end{equation}
and collecting Eqs.~\eqref{eq:tau1-parents}, \eqref{eq:QM-reorganized}, and \eqref{eq:QM-rem-split} gives the lifetime-linear coefficient in Eq.~\eqref{eq:tau1closurealt}. We do not assume $\Lambda^{nm}_{ab|c}=0$. In a multiband model, the torsion contribution of the two remainders cancels the explicit three-band loop.

\end{widetext}

\section{Geometric reduction of the lifetime-independent coefficient}\label{app:tau0reduction}
For the constant coefficient, the direct residue expansion of SM Sec.~\ref{sm:directtau0} and the alternative sector reduction of SM Sec.~\ref{sm:alt_tau0} give the same common-occupation coefficients. Suppress the prefactor $e^4/\hbar$ and write the integrand as $\sum_{r=0}^3 f_n^{(r)}L^{(0)}_{n,r;a;bcd}$. The directional contraction $L^{(0)}_{n,r;a;\xi\xi\xi}=\mathcal L^{(0)}_{n,r}$ uses the same coefficient convention as SM Sec.~\ref{sm:directtau0}; neither quantity is the geometric tensor $L^n_{bcd}$. The terms involving derivatives of the occupation are
\begin{align}
L^{(0)}_{n,1;a;bcd}&=\mathcal S_{bcd}\left[\frac23 u^n_a\mathcal P^n_{b|cd}+\frac12\Omega^n_{ab}\widetilde{\mathcal G}^n_{cd}\right],\nonumber\\
L^{(0)}_{n,2;a;bcd}&=\mathcal S_{bcd}\left[-u^n_aL^n_{bcd}-\frac12\Omega^n_{ab}\mathcal G^n_{cd}\right],\nonumber\\
L^{(0)}_{n,3;a;bcd}&=\mathcal S_{bcd}\left[\frac16 u^n_aC^n_{bcd}+\frac1{24}\Omega^n_{ab}u^n_{cd}\right].\label{eq:app_const_derivs}
\end{align}
These follow by collecting the weighted pair connection and real three-band loops and the curvature--metric products, as in Eq.~\eqref{eq:directtau0positivegeom}. For the undifferentiated Fermi function $L^{(0)}_{n,0;a;bcd}$, the alternative derivation groups the terms in $F^n$ by the number of distinct band labels, $F^n=F^{n,[2]}+F^{n,[3]}+F^{n,[4]}$. The distinction from the connection degree in Eq.~\eqref{eq:directtau0sum} matters when labels repeat. A product of four connections can then belong to the two- or three-band group.

Let $N^{n,[2]}$ and $N^{n,[3]}$ denote the reconstructed derivatives of the pair and three-band pieces of the positional tensor (with the weighted curvature in the pair piece). The three remainders $\mathcal E_D^n,\mathcal E_\varepsilon^n,\mathcal E_{\Omega\mathcal G}^n$ arise from covariant derivatives, inverse-gap derivatives, and curvature--metric products. In the notation of SM Sec.~\ref{sm:alt_tau0}, with the field symmetrization implicit in the remainder symbols, the explicit reductions give
\begin{align}
\mathcal S F^{n,[2]}&=\mathcal S N^{n,[2]}+\mathcal E_D^n+\mathcal E_\varepsilon^n+\mathcal E_{\Omega\mathcal G}^n,\nonumber\\
\mathcal S F^{n,[3]}&=\mathcal S N^{n,[3]}-\mathcal E_D^n-\mathcal E_\varepsilon^n-\mathcal E_{\Omega\mathcal G}^n\nonumber\\
&\quad+\mathcal T_{\mathrm{rep}}^n-\mathcal T_{\mathrm{curl}}^n,\nonumber\\
\mathcal S F^{n,[4]}&=\mathcal T_{\mathrm{curl}}^n-\mathcal T_{\mathrm{rep}}^n.\label{eq:app_const_cancellation}
\end{align}
Here $\mathcal T_{\mathrm{curl}}^n$ contains the covariant curls generated upon differentiating each edge of a three-band loop, and $\mathcal T_{\mathrm{rep}}^n$ contains products with repeated band labels. In a complete band basis the off-diagonal curl identity expresses these curls as products of four connections. The products with repeated labels and the loops through four distinct bands supply precisely the required terms. The explicit formulas and the band relabelings are given in SM Sec.~\ref{sm:alt_tau0}. Thus the sum is Eq.~\eqref{eq:tau0commonoccupation} before the momentum integral, in agreement with the direct construction of the primitives in Eq.~\eqref{eq:directtau0r0geom}.

Integrating $-f_n\partial_a\mathcal P^n_{b|cd}/3$ by parts gives $f_n^{(1)}u^n_a\mathcal P^n_{b|cd}/3$. Adding the coefficient $2/3$ in Eq.~\eqref{eq:app_const_derivs} then produces the full positional-shift contribution $f_n(\partial_b\mathcal P^n_{a|cd}-\partial_a\mathcal P^n_{b|cd})$. Two integrations by parts convert the weighted-curvature derivative to $\widetilde\Omega^n_{ab}\partial_c\partial_d f_n/2$. Finally, $-f_n^{(2)}u^n_aL^n_{bcd}$ and $f_n^{(3)}u^n_aC^n_{bcd}/6$ become $f_n^{(1)}\partial_a L^n_{bcd}$ and $-f_n^{(2)}\partial_a C^n_{bcd}/6$, respectively. Restoring the prefactor yields Eqs.~\eqref{eq:tau0geometric} and \eqref{eq:tau0fermisurface}. In the separated-band regime, each integration by parts involves smooth, periodic, gauge-invariant functions. The coefficient of $f_n$ is a total derivative, but its product with $f_n$ is not in general zero.

\section{Time-reversal parity of the lifetime coefficients}\label{app:TRparity}
Consider the time-reversed Hamiltonian $H^\Theta(\bk)=U_\Theta H^*(-\bk)U_\Theta^\dagger$ with the same chemical potential, temperature, and positive broadening. We use a locally sewn eigenbasis $|\bar n,\bk\rangle_\Theta=U_\Theta|n,-\bk\rangle^*$. Under $\bk\mapsto-\bk$, the gap and the energy derivatives of the Fermi function are even, and each momentum derivative contributes a minus sign. The connection transforms to its complex conjugate, and each explicit covariant derivative adds a minus sign. Hence $\mathcal G^n$ and $\widetilde{\mathcal G}^n$ are even and $\Omega^n$ and $\widetilde\Omega^n$ are odd. The symplectic connection $\Gam$ is even because it is minus the imaginary part of a pair containing one covariant derivative. The real three-band loop is also even. Thus $C^n,L^n,\mathcal P^n$ are even, whereas their first derivatives are odd.

Changing the momentum variable and relabeling the bands in Eqs.~\eqref{eq:drude}, \eqref{eq:bcq}, \eqref{eq:tau1closurealt}, and \eqref{eq:tau0geometric} gives Eq.~\eqref{eq:TR-parity}. The Hall projection commutes with this operation. In a time-reversal-invariant system, the odd coefficients vanish when the separated-band formulas apply or after summation over exactly conserved blocks. Unresolved degeneracies require a separate treatment. The reservoir parameters are held fixed throughout the comparison. In particular, the dissipative linewidth retains its sign.

\makeatletter\immediate\write\@auxout{\string\citation{apsrev42Control}}\makeatother
\bibliographystyle{apsrev4-2}

\clearpage
\onecolumngrid
\setcounter{section}{0}
\setcounter{subsection}{0}
\setcounter{equation}{0}
\setcounter{table}{0}
\setcounter{figure}{0}
\renewcommand{\thesection}{S\arabic{section}}
\renewcommand{\thesubsection}{\Alph{subsection}}
\renewcommand{\thesubsubsection}{\arabic{subsubsection}}
\renewcommand{\theequation}{S\arabic{section}.\arabic{equation}}
\renewcommand{\thetable}{S\arabic{table}}
\renewcommand{\thefigure}{S\arabic{figure}}
\renewcommand{\theHsection}{SM.\arabic{section}}
\renewcommand{\theHequation}{SM.\arabic{section}.\arabic{equation}}
\renewcommand{\theHtable}{SM.\arabic{table}}
\renewcommand{\theHfigure}{SM.\arabic{figure}}
\makeatletter
\def\@seccntformat#1{\csname the#1\endcsname.\quad}
\let\@sectioncntformat\@seccntformat
\def\@hangfrom@section#1#2#3{\@hangfrom{#1#2}\MakeTextUppercase{#3}}
\makeatother
\makeatletter
\renewcommand{\p@subsection}{\thesection\,}
\makeatother
\begin{center}
{\large\bfseries Supplemental Material for \\ \lq\lq Quantum geometry of third-order dc response from a Keldysh formulation''}\end{center}
We derive the conductivity at each order in the relaxation time and tabulate the coefficients of products of band matrix elements. The nonzero energy gaps and labeled vertex products are formal variables subject to Hermiticity and the symmetries of the derivative indices. We keep derivatives of the Fermi function separate. Equality of the coefficients is a stronger test than agreement for one Hamiltonian or Fermi distribution and requires no numerical choice of Hamiltonian or momentum mesh. We set $e=\hbar=1$ unless physical prefactors are shown explicitly. In all cases we take the dc limit before expanding about zero broadening.

\setlength{\LTcapwidth}{\linewidth}
\section{Mathematical identities for multiband systems}\label{sm:identities}
The geometric identities below are closely related to the band-pair and multistate descriptions in Refs.~\cite{Ahn2022Riemannian,JankowskiSlager2024PRL,Avdoshkin2025Multistate,Mitscherling2024Projector,Avdoshkin2023Extrinsic}. We follow the convention $\Delta_{nm}=\eps_n-\eps_m$ of the main text throughout the SM. In the band-basis formulas for residues and derivatives, we abbreviate this signed gap as $d_{nm}$, so that $d_{nm}=\Delta_{nm}$.

Differentiating the eigenvalue equation gives $\langle m|\partial_b n\rangle=V^{mn}_b/d_{nm}$ for $m\ne n$. At any given momentum we can choose the phases of the eigenstates so that the diagonal connections vanish. In this gauge, the band-basis matrix element $M_{ij}$ of a physical operator $\widehat M$ satisfies
\begin{equation}
\partial_b M_{ij}=(\partial_b\widehat M)_{ij}+\sum_{l\ne i}\frac{V^{il}_bM_{lj}}{d_{il}}+\sum_{l\ne j}\frac{M_{il}V^{lj}_b}{d_{jl}}.
\label{eq:frame-der}
\end{equation}
The resulting closed loops and their derivatives are phase invariant. A local choice of phase suffices. For example, the Hessian is $u^n_{bc}=V^{nn}_{bc}+2\Real\sum_{m\ne n}V^{nm}_bV^{mn}_c/d_{nm}$.

We use the formal input vector $\bm\xi$ of Appendix~\ref{app:tau23}, with $U=\xi_bV_{ab}$ and $T=\xi_b\xi_c V_{abc}$ in addition to $X,Y,Z,W$. All six symbols denote orbital-derivative vertices in the band basis. In this context, $U$ and $T$ are distinct from the eigenvector basis and the temperature, respectively. The fixed-basis derivatives are $\partial_\xi X=Z$, $\partial_\xi Y=U$, $\partial_\xi Z=W$, $\partial_\xi U=T$, $\partial_a X=U$, and $\partial_a Z=T$, before including the two contributions from derivatives of the eigenstates in Eq.~\eqref{eq:frame-der}.

For a tensor $F_{a;bcd}$ symmetric under permutations of its three input indices, the contraction introduced in Appendix~\ref{app:tau23} defines a homogeneous cubic polynomial $F_{a;\xi\xi\xi}=\sum_{bcd}F_{a;bcd}\xi_b\xi_c\xi_d$. We recover the components of the original tensor from the coefficients of this polynomial,
\begin{equation}
F_{a;bcd}=\left.\frac1{3!}\frac{\partial^3F_{a;\xi\xi\xi}}{\partial\xi_b\partial\xi_c\partial\xi_d}\right|_{\bm\xi=0}.
\label{eq:tau1polarization}
\end{equation}
This is the polarization identity for a symmetric tensor. The factor $1/3!$ accounts for the multiplicity introduced by differentiating the cubic polynomial, even when Cartesian indices coincide. Thus, if two contracted polynomials agree for every $\bm\xi$, the corresponding input-symmetric tensors agree component by component. The output index $a$ is arbitrary throughout.

For completeness, the flatness of the full Berry connection implies $\partial_b\Acal_c-\partial_c\Acal_b-i[\Acal_b,\Acal_c]=0$. Removing its diagonal parts gives, for $n\ne m$,
\begin{equation}
D_b\Acal^{nm}_c-D_c\Acal^{nm}_b=i\sum_{l\ne n,m}(\Acal^{nl}_b\Acal^{lm}_c-\Acal^{nl}_c\Acal^{lm}_b).\label{eq:tau0matchMC}
\end{equation}
The right-hand side vanishes in a complete two-band system. In a general multiband system it need not vanish, so we keep this term implicitly through Eq.~\eqref{eq:frame-der} without imposing pairwise flatness. Section~\ref{sec:sm_geometry_summary} of the SM summarizes the gauge, algebraic, and discrete-symmetry properties of the band-geometric tensors.

\subsection{Classification of products of band matrix elements}
In the coefficient tables, $0$ labels the reference band, whose pole defines the residue. We label the other distinct bands by $1,2,\ldots$. We call each product of band matrix elements a monomial and classify its coefficient by the order $r$ of the derivative of the Fermi function, with $f_n^{(0)}=f_n$.

For a topology with $m$ vertices ($m=2,3,4$), we enumerate the ordered tuples $(i_1,\dots,i_m)$ by assigning an equality pattern to the vertex positions. Equivalently, we list all tuples of length $m$ that contain 0, allowing repeated labels. We choose the distinct nonzero labels from $1,\dots,m-1$. We identify tuples only up to relabeling of these nonzero indices and reversal of the closed path with Hermitian conjugation. A monomial without the label 0 has zero coefficient at the reference pole.

To find the multiplicity of a monomial, we sum over all tuples that yield the same ordered product of matrix elements in Eq.~\eqref{eq:loop-collect}. Keeping a single cyclic ordering would miss some of these contributions. For negative Laurent orders, products involving four distinct bands vanish because they have no retarded--advanced pinch singularities. At order zero, they must be retained.

The other labels have independent gaps $p=\eps_1-\eps_0$, $q=\eps_2-\eps_0$, and $s=\eps_3-\eps_0$. We use these signed gaps throughout the derivation in Sec.~\ref{sm:directgeometry}. In formulas with general band labels, the corresponding gap is $p_m=\eps_m-\eps_n=-\Delta_{nm}=-d_{nm}$, where $\Delta_{nm}$ and $d_{nm}$ retain their original convention. In all coefficient tables, $d$ without band indices is a row-dependent common denominator, distinct from $d_{nm}$. Neither the use of a reference band index nor the finite list truncates the physical band sums.

The following table gives the leading coefficient reduction used in Appendix~\ref{app:tau23}. We expand each of the 14 scalar weights into monomials, apply Eq.~\eqref{eq:finite-residue-sum}, and sum over orientations with the real or imaginary projection in Eq.~\eqref{eq:loop-collect}. For example, for $Y_{00}W_{00}$ the relevant coefficient of the bubble residue is $\eta^{-3} f_0'= -6 f_0'/(2^4)$. Multiplication by the bubble factor and contour phase gives $-f_0'/8$. For $Y_{00}X_{00}^3$ the retarded and mixed square terms give $-f_0'''/8$ after the same extraction. The table lists only nonzero entries. All powers below $-3$ and all unlisted coefficients multiplying a monomial and a Fermi function or its derivative vanish after orientation pairing. Expanding $h_n,j_n,\Omega^n_{a\xi}$ in Appendix~\ref{app:tau23} gives the same coefficients from the geometric expressions. The two calculations therefore agree at each momentum, before BZ integration.
\begingroup\small\renewcommand{\arraystretch}{1.35}
\begin{longtable}{@{}cccc@{}}
\caption{Nonzero leading Laurent coefficients after factoring out $e^4/\hbar$. A non-self-conjugate monomial denotes $\Real M$ at $k=-3$ and $\Imag M$ at $k=-2$; a self-conjugate monomial denotes $M$.}\label{tab:leadledger}
\\\toprule 
$k$ & $r$ & $M$ & Coefficient\\\midrule\endfirsthead
\caption[]{(Continued.)}\\
\toprule $k$ & $r$ & $M$ & Coefficient\\\midrule\endhead\bottomrule\endfoot
-3 & 1 & $W_{00}Y_{00}$ & $- \frac{1}{8}$ \\
-3 & 1 & $X_{00}X_{01}X_{10}Y_{00}$ & $\frac{3}{4 p^{2}}$ \\
-3 & 1 & $X_{01}X_{10}X_{11}Y_{00}$ & $- \frac{3}{4 p^{2}}$ \\
-3 & 1 & $X_{01}X_{12}X_{20}Y_{00}$ & $- \frac{3}{2 p q}$ \\
-3 & 1 & $X_{01}Y_{00}Z_{10}$ & $\frac{3}{4 p}$ \\
-3 & 2 & $X_{00}X_{01}X_{10}Y_{00}$ & $\frac{3}{4 p}$ \\
-3 & 2 & $X_{00}Y_{00}Z_{00}$ & $- \frac{3}{8}$ \\
-3 & 3 & $X_{00}^{3}Y_{00}$ & $- \frac{1}{8}$ \\
-2 & 1 & $X_{01}^{2}X_{10}Y_{10}$ & $\frac{1}{p^{3}}$ \\
-2 & 1 & $X_{01}X_{02}X_{10}Y_{20}$ & $\frac{1}{p q^{2}}$ \\
-2 & 1 & $X_{01}Y_{10}Z_{00}$ & $- \frac{1}{2 p^{2}}$ \\
-2 & 2 & $X_{00}^{2}X_{01}Y_{10}$ & $- \frac{1}{2 p^{2}}$ \\
\end{longtable}
\endgroup

\clearpage
\section{Derivation of the geometric expressions for the third-order conductivity}\label{sm:directgeometry}
The direct reduction below uses the constant-width Green-function framework and phase-covariant band identities. Related second-order and multiband formulations are given in Refs.~\cite{Shibata2026,Ahn2022Riemannian,Avdoshkin2025Multistate}.

We derive the geometric form of each lifetime coefficient from the finite-width band kernel~\eqref{eq:bandkernel} by extending the second-order velocity-vertex decomposition of Ref.~\cite{Shibata2026} to third order. We expand the electromagnetic vertices in the Berry connection and its covariant derivatives and classify the resulting products.

We set $e=\hbar=1$ when extracting coefficients. We take the dc limit at fixed positive $\gamma$, integrate over energy, and only then expand in the broadening. The expansion assumes a fixed positive temperature and the nondegenerate bands specified in Sec.~\ref{sec:hierarchy}.

Throughout this derivation, we use the coefficient extraction notation
\begin{equation*}
[x^k]F(x)=c_k,\qquad F(x)=\sum_j c_jx^j,
\end{equation*}
for both Taylor and Laurent expansions. The operation $[x^k]F(x)$ extracts the coefficient $c_k$ of the term $c_kx^k$. For example, if
\begin{equation*}
\sigma^{(3)}=\gamma^{-3}c_{-3}+\gamma^{-2}c_{-2}+\gamma^{-1}c_{-1}+c_0+O(\gamma),
\end{equation*}
then $[\gamma^{-1}]\sigma^{(3)}=c_{-1}$.

\subsection{Expansion of the electromagnetic vertices in the Berry connection}\label{sm:directvertices}

We use the formal input vector $\bm\xi$ defined above and keep the output index $a$ arbitrary. We write $\partial_\xi=\sum_b\xi_b\partial_b$ and $\Acal_{\xi}=\sum_b\xi_b\Acal_b$ and denote the band-energy derivatives by $x_n=\partial_\xi\eps_n$, $y_n=\partial_a\eps_n$, $h_n=\partial_\xi^2\eps_n$, and $j_n=\partial_\xi^3\eps_n$. In matrix formulas, $x_n,y_n,h_n,$ and $j_n$ denote the diagonal matrices with these entries. We introduce the off-diagonal Berry-connection matrices $A,B$ and the matrices $K,J$ for the first and second phase-covariant directional derivatives of $A$. Their respective matrix elements $A_{nm},B_{nm},K_{nm},J_{nm}$ are
\begin{align}
A_{nm}&=\Acal^{nm}_{\xi},\qquad B_{nm}=\Acal^{nm}_a,\qquad n\ne m,\nonumber\\
K_{nm}&=D_\xi A_{nm},\qquad J_{nm}=D_\xi^2 A_{nm},\nonumber\\
D_i M_{nm}&=\partial_iM_{nm}-i(\Acal^{nn}_i-\Acal^{mm}_i)M_{nm}.
\label{eq:directconn}
\end{align}
By definition, the diagonal entries of $A,B,K,J$ vanish. We retain the diagonal Berry connection in $D_i$. These matrices are Hermitian, and the phase-covariant derivative $D_i$ obeys the Leibniz rule for matrix products, including their diagonal entries. We therefore need no globally smooth choice of phase.

To apply Eqs.~\eqref{eq:bandvelocity} and \eqref{eq:bandcontacts}, put $S=iA$, $S^{[1]}=iK$, $S^{[2]}=iJ$, and $S_a=iB$. The full covariant derivative is $\Dcal_\xi M=D_\xi M-[S,M]$. Directly applying this operator to the diagonal band Hamiltonian gives
\begin{align}
X&=x+[\eps,S],\qquad Y=y+[\eps,S_a],\nonumber\\
Z&=h+2[x,S]+[\eps,S^{[1]}]-[S,[\eps,S]],\nonumber\\
W&=j+3[h,S]+3[x,S^{[1]}]+[\eps,S^{[2]}]\nonumber\\
&\quad-3[S,[x,S]]-[S^{[1]},[\eps,S]]-2[S,[\eps,S^{[1]}]]+[S,[S,[\eps,S]]].
\label{eq:directXYZW}
\end{align}
For instance, the two terms $[x,S]$ in $Z$ originate from differentiating $[\eps,S]$ and from the commutator part of $\Dcal_\xi x$. Applying $D_\xi-[S,\cdot]$ once more gives the displayed $W$, including both orderings of the connection and its first derivative. This is the explicit third-order extension of the band-basis vertex expansion in the second-order calculation. In particular, with $\Delta_{nm}=\eps_n-\eps_m$, its first and second vertices read
\begin{align}
X_{nn}&=x_n,\qquad X_{nm}=i\Delta_{nm}A_{nm},\nonumber\\
Y_{nn}&=y_n,\qquad Y_{nm}=i\Delta_{nm}B_{nm},\nonumber\\
Z_{nn}&=h_n-2\sum_{m\ne n}\Delta_{nm}|A_{nm}|^2,\nonumber\\
Z_{nm}&=i\left[2(x_n-x_m)A_{nm}+\Delta_{nm}K_{nm}\right]\nonumber\\
&\quad+\sum_{l\ne n,m}(\eps_n+\eps_m-2\eps_l)(-A_{nl}A_{lm}),\qquad n\ne m.
\label{eq:directXZentries}
\end{align}
The last line gives the intermediate-band contribution to the contact vertex, which must be retained in a multiband system. At third order, the same commutator expansion gives both the diagonal and off-diagonal entries,
\begin{align}
W_{nm}={}&j_n\delta_{nm}+i\left[3(h_n-h_m)A_{nm}+3(x_n-x_m)K_{nm}+\Delta_{nm}J_{nm}\right]\nonumber\\
&-3\sum_l(x_n+x_m-2x_l)A_{nl}A_{lm}\nonumber\\
&+\sum_l\left[(3\eps_l-2\eps_n-\eps_m)K_{nl}A_{lm}+(3\eps_l-\eps_n-2\eps_m)A_{nl}K_{lm}\right]\nonumber\\
&+i\sum_{l,t}(3\eps_l-3\eps_t+\eps_m-\eps_n)A_{nl}A_{lt}A_{tm}.
\label{eq:directWentries}
\end{align}
All sums in this equation are unrestricted. Since the connection matrices have zero diagonal entries by definition, each off-diagonal factor automatically connects distinct bands. In particular, the second directional connection derivative, both orderings with one first derivative, and the three-connection part must all be retained. The arbitrary-input vertex is recovered by the polarization identity~\eqref{eq:tau1polarization}.

\subsection{Expansion of the conductivity kernel and energy integration}\label{sm:directexpansion}

\begin{figure}[tb]
\centering
\includegraphics[width=150mm]{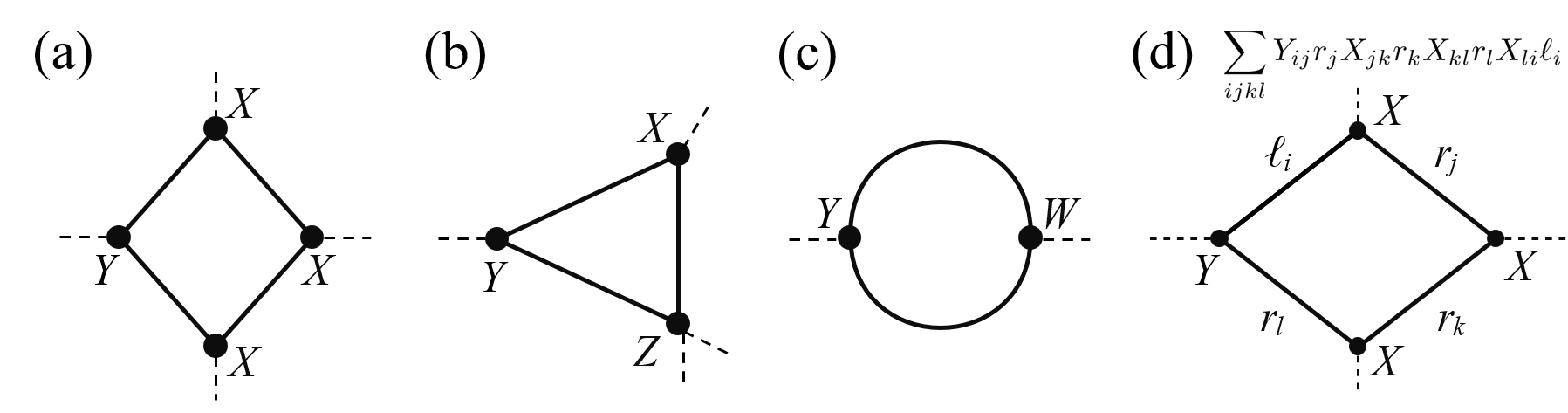}
\caption{Diagrammatic representation of the vertex products entering the third-order dc conductivity. (a) Square diagram with three first-order Hamiltonian vertices $X$. (b) Triangle diagram with a first-order Hamiltonian vertex $X$ and a second-order contact vertex $Z$. The two orderings of these vertices correspond to the scalar weights $H^{21}$ and $H^{12}$. (c) Bubble diagram with a third-order contact vertex $W$. In all three diagrams, $Y$ denotes the vertex associated with the observable, solid lines represent scalar band Green functions, and dashed lines represent external fields. (d) Illustration of the correspondence between a diagram and its ordered product of band matrix elements and Green functions. Energy derivatives and numerical prefactors are suppressed for clarity. The matrices $X,Y,Z,W$ are defined in Eq.~\eqref{eq:directXYZW}. The number of vertices in a diagram does not restrict the number of distinct band indices appearing after the covariant expansion of the contact vertices.}
\label{fig:sm_topologies}
\end{figure}

Our starting point is the exact conductivity at finite broadening in Eq.~\eqref{eq:bandkernel}. Contracting its three input indices with the formal vector $\bm\xi$ and using the vertices $X,Y,Z,W$ introduced above, we have
\begin{align}
\sigma^{(3)}_{a;\xi\xi\xi}
&\equiv\sum_{bcd}\xi_b\xi_c\xi_d\sigma^{(3)}_{a;bcd} \nonumber \\
&=-\frac{e^4}{\hbar}\BZ\eint \ff(\epsilon)\Real\Bigg\{
2\sum_{ijkl}F_{ijkl}Y_{ij}X_{jk}X_{kl}X_{li} \nonumber \\
&\qquad+\sum_{ijk}Y_{ij}\left[H^{21}_{ijk}Z_{jk}X_{ki}
+H^{12}_{ijk}X_{jk}Z_{ki}\right] +\frac13\sum_{ij}C_{ij}Y_{ij}W_{ji}
\Bigg\},
\end{align}
where $C_{ij}=r_j^{[3]}\ell_i$. Panels (a)--(c) of Fig.~\ref{fig:sm_topologies} show the three vertex topologies, namely, the square ($YXXX$), triangle ($YZX$ and $YXZ$), and bubble ($YW$) diagrams. Figure~\ref{fig:sm_topologies}(d) shows how the diagrams encode the ordered products of band matrix elements and the associated scalar Green-function factors. We identify the geometric structures in these products before integrating over energy and expanding about zero broadening.

The terms in each vertex in Eqs.~\eqref{eq:directXYZW}--\eqref{eq:directWentries} contain different numbers of off-diagonal Berry connections and their phase-covariant derivatives. Conversely, several diagrams can yield the same product of connections. A product of two connections, for instance, can come from two first-order Hamiltonian vertices in the square, a second-order contact vertex in a triangle, or a third-order contact vertex in the bubble. We therefore group terms by the number of connection factors.

To count these factors, we introduce a parameter $\lambda$ that multiplies each of $S,S_a,S^{[1]},S^{[2]}$ in Eq.~\eqref{eq:directXYZW}. For example, the second-order contact vertex becomes
\begin{align*}
Z(\lambda)
={}&h+\lambda\left(2[x,S]+[\eps,S^{[1]}]\right)-\lambda^2[S,[\eps,S]].
\end{align*}
The powers $\lambda^0,\lambda^1,\lambda^2$ thus distinguish terms containing zero, one, and two connection factors, respectively. Applying the same substitution to all four vertices gives
\begin{align*}
X(\lambda)&=X_0+\lambda X_1,\\
Y(\lambda)&=Y_0+\lambda Y_1,\\
Z(\lambda)&=Z_0+\lambda Z_1+\lambda^2Z_2,\\
W(\lambda)&=W_0+\lambda W_1+\lambda^2W_2+\lambda^3W_3.
\end{align*}
The subscript on each matrix counts the off-diagonal Berry connections and their covariant derivatives in a term. We call this count the connection degree to distinguish it from a band index. The parameter $\lambda$ serves only to count these factors. It does not describe a physical perturbation. We keep all powers of $\lambda$ and recover the original vertices at $\lambda=1$.

Substituting these $\lambda$-dependent vertices into the conductivity, we define the energy-resolved contracted kernel
\begin{align}
\mathscr B(\lambda)={}&2\sum_{i_1i_2i_3i_4}F_{i_1i_2i_3i_4}
Y_{i_1i_2}(\lambda)X_{i_2i_3}(\lambda)X_{i_3i_4}(\lambda)X_{i_4i_1}(\lambda)\nonumber\\
&+\sum_{i_1i_2i_3}Y_{i_1i_2}(\lambda)\left[H^{21}_{i_1i_2i_3}Z_{i_2i_3}(\lambda)X_{i_3i_1}(\lambda)+H^{12}_{i_1i_2i_3}X_{i_2i_3}(\lambda)Z_{i_3i_1}(\lambda)\right]\nonumber\\
&+\frac13\sum_{i_1i_2}C_{i_1i_2}Y_{i_1i_2}(\lambda)W_{i_2i_1}(\lambda).
\label{eq:directB}
\end{align}
Since $X(1)=X$, $Y(1)=Y$, $Z(1)=Z$, and $W(1)=W$, the exact contracted conductivity is recovered as
\begin{equation*}
\sigma^{(3)}_{a;\xi\xi\xi}
=-\frac{e^4}{\hbar}\BZ\eint \ff(\epsilon)\Real\mathscr B(1).
\end{equation*}

Introducing $\lambda$ lets us classify the vertex products in Eq.~\eqref{eq:directB} by collecting equal powers of $\lambda$. For example, the square diagram contains the product $Y(\lambda)X(\lambda)X(\lambda)X(\lambda)$, whose coefficient of $\lambda^2$ consists of the six ordered products
\begin{align*}
[\lambda^2](YXXX)
={}&Y_0X_1X_1X_0+Y_0X_1X_0X_1+Y_0X_0X_1X_1\\
&+Y_1X_1X_0X_0+Y_1X_0X_1X_0+Y_1X_0X_0X_1.
\end{align*}
We suppress the band indices and their scalar Green-function weights while retaining the order of the four vertices. Each of these products contains precisely two off-diagonal connection factors. Repeating this procedure for the triangle and bubble diagrams gives the exact finite polynomial
\begin{align*}
\mathscr B(\lambda)&=\sum_{\ell_{\rm c}=0}^4\lambda^{\ell_{\rm c}}\mathscr B_{\ell_{\rm c}},\\
\mathscr B_{\ell_{\rm c}}&=[\lambda^{\ell_{\rm c}}]\mathscr B(\lambda)
=\left.\frac{1}{\ell_{\rm c}!}\frac{\partial^{\ell_{\rm c}}\mathscr B(\lambda)}{\partial\lambda^{\ell_{\rm c}}}\right|_{\lambda=0}.
\end{align*}
For each of the three diagram topologies, the connection degree is at most four. The integer $\ell_{\rm c}$ should be distinguished from the gap $s=\eps_3-\eps_0$ used for paths through four distinct bands. A single off-diagonal matrix element changes the band index and cannot close a path on its own. Hence $\mathscr B_1=0$. Sector $\ell_{\rm c}=0$ contains only dispersion derivatives. Sector $\ell_{\rm c}=2$ contains products of band-pair connections and their covariant derivatives. Sectors $\ell_{\rm c}=3$ and $\ell_{\rm c}=4$ contain products of three and four connections, respectively. The last sector includes closed paths with repeated band labels as well as four distinct labels.

We can thus group the terms in the conductivity into four sectors according to their connection degree,
\begin{align*}
\sigma^{(3)}_{a;\xi\xi\xi}
&=-\frac{e^4}{\hbar}\BZ\eint \ff(\epsilon)
\Real\left(\mathscr B_0+\mathscr B_2+\mathscr B_3+\mathscr B_4\right).
\end{align*}
The decomposition is exact at finite $\gamma$. All four sectors are cubic in the electric field, irrespective of the connection degree $\ell_{\rm c}$. We evaluate each $\mathscr B_{\ell_{\rm c}}$ to determine which terms survive at each Laurent order in $\gamma$.

Equation~\eqref{eq:directXYZW} gives the components of the four vertices,
\begin{align}
X_0&=x,\qquad X_1=[\eps,S],\qquad Y_0=y,\qquad Y_1=[\eps,S_a],\nonumber\\
Z_0&=h,\qquad Z_1=2[x,S]+[\eps,S^{[1]}],\qquad Z_2=-[S,[\eps,S]],\nonumber\\
W_0&=j,\qquad W_1=3[h,S]+3[x,S^{[1]}]+[\eps,S^{[2]}],\nonumber\\
W_2&=-3[S,[x,S]]-[S^{[1]},[\eps,S]]-2[S,[\eps,S^{[1]}]],\qquad W_3=[S,[S,[\eps,S]]].
\label{eq:directdegreevertices}
\end{align}
We introduce multilinear band sums to associate each geometric vertex product with its original diagram topology without repeating the scalar Green-function weights. For arbitrary vertex matrices $P,Q,R,T$, we define
\begin{align}
B_{\mathrm{sq}}(P,Q,R,T)&=2\sum_{ijkl}F_{ijkl}P_{ij}Q_{jk}R_{kl}T_{li},\nonumber\\
B_{\mathrm{tri},21}(P,Q,R)&=\sum_{ijk}H^{21}_{ijk}P_{ij}Q_{jk}R_{ki},\qquad
B_{\mathrm{tri},12}(P,Q,R)=\sum_{ijk}H^{12}_{ijk}P_{ij}R_{jk}Q_{ki},\nonumber\\
B_{\mathrm{tri}}(P,Q,R)&=B_{\mathrm{tri},21}(P,Q,R)+B_{\mathrm{tri},12}(P,Q,R),\qquad
B_{\mathrm{bub}}(P,Q)=\frac13\sum_{ij}C_{ij}P_{ij}Q_{ji}.
\label{eq:directmultilinear}
\end{align}
The order of the two driving vertices in $B_{\mathrm{tri},12}$ is reversed relative to $B_{\mathrm{tri},21}$. Each ordering has its own scalar weight. These definitions retain the complete finite-width Green functions. In this notation, the original conductivity is simply
\begin{align*}
\sigma^{(3)}_{a;\xi\xi\xi}
=-\frac{e^4}{\hbar}\BZ\eint \ff(\epsilon)\Real\Big[
&B_{\mathrm{sq}}(Y,X,X,X)\\
&+B_{\mathrm{tri}}(Y,Z,X)+B_{\mathrm{bub}}(Y,W)
\Big].
\end{align*}
We now expand each of these three terms according to its connection degree. Collecting equal powers of $\lambda$ in Eq.~\eqref{eq:directB} gives
\begin{align}
\mathscr B_0={}&B_{\mathrm{sq}}(Y_0,X_0,X_0,X_0)+B_{\mathrm{tri}}(Y_0,Z_0,X_0)+B_{\mathrm{bub}}(Y_0,W_0)\nonumber\\
={}&\sum_n\left[2y_nx_n^3F_{nnnn}+y_nh_nx_n(H^{21}_{nnn}+H^{12}_{nnn})+\tfrac13y_nj_nC_{nn}\right],\label{eq:directB0}\\
\mathscr B_2={}&B_{\mathrm{sq}}(Y_0,X_1,X_1,X_0)+B_{\mathrm{sq}}(Y_0,X_1,X_0,X_1)+B_{\mathrm{sq}}(Y_0,X_0,X_1,X_1)\nonumber\\
&+B_{\mathrm{sq}}(Y_1,X_1,X_0,X_0)+B_{\mathrm{sq}}(Y_1,X_0,X_1,X_0)+B_{\mathrm{sq}}(Y_1,X_0,X_0,X_1)\nonumber\\
&+B_{\mathrm{tri}}(Y_0,Z_2,X_0)+B_{\mathrm{tri}}(Y_0,Z_1,X_1)+B_{\mathrm{tri}}(Y_1,Z_1,X_0)+B_{\mathrm{tri}}(Y_1,Z_0,X_1)\nonumber\\
&+B_{\mathrm{bub}}(Y_0,W_2)+B_{\mathrm{bub}}(Y_1,W_1),\label{eq:directB2}\\
\mathscr B_3={}&B_{\mathrm{sq}}(Y_0,X_1,X_1,X_1)+B_{\mathrm{sq}}(Y_1,X_0,X_1,X_1)+B_{\mathrm{sq}}(Y_1,X_1,X_0,X_1)+B_{\mathrm{sq}}(Y_1,X_1,X_1,X_0)\nonumber\\
&+B_{\mathrm{tri}}(Y_0,Z_2,X_1)+B_{\mathrm{tri}}(Y_1,Z_2,X_0)+B_{\mathrm{tri}}(Y_1,Z_1,X_1)+B_{\mathrm{bub}}(Y_0,W_3)+B_{\mathrm{bub}}(Y_1,W_2),\label{eq:directB3}\\
\mathscr B_4={}&B_{\mathrm{sq}}(Y_1,X_1,X_1,X_1)+B_{\mathrm{tri}}(Y_1,Z_2,X_1)+B_{\mathrm{bub}}(Y_1,W_3).
\label{eq:directB4}
\end{align}
These expressions show explicitly that each connection-degree sector generally contains contributions from all three diagram topologies.

To see how the geometric tensors emerge, consider the six square terms in $\mathscr B_2$. The first is
\begin{align*}
B_{\mathrm{sq}}(Y_0,X_1,X_1,X_0)
&=2\sum_{ijkl}F_{ijkl}
(Y_0)_{ij}(X_1)_{jk}(X_1)_{kl}(X_0)_{li}\\
&=2\sum_{n\ne m}F_{nnmn}
y_n(i\Delta_{nm}A_{nm})(i\Delta_{mn}A_{mn})x_n\\
&=2\sum_{n\ne m}F_{nnmn}
y_nx_n\Delta_{nm}^2|A_{nm}|^2.
\end{align*}
Here the two diagonal vertices fix the ordered band tuple to $(n,n,m,n)$. Thus the band-pair quantum metric $|A_{nm}|^2$ appears directly from the product of the two off-diagonal first-order Hamiltonian vertices. Similarly, the term $B_{\mathrm{sq}}(Y_1,X_1,X_0,X_0)$ gives
\begin{align*}
B_{\mathrm{sq}}(Y_1,X_1,X_0,X_0)
=2\sum_{n\ne m}F_{nmnn}
x_n^2\Delta_{nm}^2B_{nm}A_{mn}.
\end{align*}
In this case, the product $B_{nm}A_{mn}$ is the band-pair quantum geometric tensor, whose real and imaginary parts give the pair-resolved quantum metric and Berry curvature, respectively. Evaluating the remaining four square terms in the same manner yields
\begin{align}
\mathscr B_2^{\mathrm{square}}=2\sum_{n\ne m}\Delta_{nm}^2\Big\{&y_n|A_{nm}|^2\big[x_n(F_{nnmn}+F_{nnnm})+x_mF_{nnmm}\big]\nonumber\\
&+B_{nm}A_{mn}\big[x_n^2F_{nmnn}+x_nx_mF_{nmmn}+x_m^2F_{nmmm}\big]\Big\}.
\label{eq:directB2square}
\end{align}
The triangle and bubble terms are evaluated by the same substitution using the higher-rank vertices in Eqs.~\eqref{eq:directXZentries} and \eqref{eq:directWentries}. Unlike the square terms above, these contact vertices themselves contain products of multiple Berry connections and sums over intermediate bands. Thus, terms involving the same band-pair geometric tensor or the same closed connection product can be distributed among different diagram topologies.

We thus obtain an exact geometric decomposition of the conductivity at finite broadening,
\begin{equation*}
\sigma^{(3)}_{a;\xi\xi\xi}
=-\frac{e^4}{\hbar}\BZ\eint \ff(\epsilon)
\Real\sum_{\ell_{\rm c}=0,2,3,4}\mathscr B_{\ell_{\rm c}},
\end{equation*}
where each $\mathscr B_{\ell_{\rm c}}$ is given in Eqs.~\eqref{eq:directB0}--\eqref{eq:directB4}. So far we have only counted connection factors. The energy integral remains unevaluated, and the sectors at finite width do not individually represent QMH, BCP, or positional-shift conductivities. To identify the geometric tensors at each power of the lifetime, we must expand the integrated result in a Laurent series, sum over diagram topologies, and integrate by parts over the BZ.

The electromagnetic vertices depend on momentum alone, so the energy integral over $\epsilon$ acts only on the scalar Green-function weights in each $\mathscr B_{\ell_{\rm c}}$. To evaluate these integrals and extract the Laurent coefficients, we first take the energy derivatives in the scalar kernels,
\begin{align}
F_{ijkl}={}&-\ell_i(6r_j^4r_kr_l+4r_j^3r_k^2r_l+2r_j^3r_kr_l^2+2r_j^2r_k^3r_l+r_j^2r_k^2r_l^2)\nonumber\\
&+\ell_l a_i^2(2r_j^3r_k+r_j^2r_k^2),\nonumber\\
H^{21}_{ijk}={}&-\ell_i(6r_j^4r_k+2r_j^3r_k^2)+2r_j^3\ell_k a_i^2,\nonumber\\
H^{12}_{ijk}={}&-\ell_i(6r_j^4r_k+4r_j^3r_k^2+2r_j^2r_k^3),\qquad C_{ij}=-6r_j^4\ell_i.
\label{eq:directscalar}
\end{align}
Here $r_i,a_i$ are the scalar band Green functions defined in Sec.~\ref{sec:bands}. After expanding $\ell_i=a_i-r_i$, each scalar kernel consists of products of the form
\begin{equation*}
M(z)=\prod_j(z-\eps_j+i\gamma)^{-P_j}(z-\eps_j-i\gamma)^{-Q_j}.
\end{equation*}
To preserve the retarded--advanced pole structure, we integrate over energy before expanding in the broadening. At fixed positive temperature, the Fermi-function poles of the complete scalar weights contribute only at positive Laurent orders (Appendix~\ref{app:tau23}). For the orders of interest we therefore need only the residues at the advanced poles $z_n=\eps_n+i\gamma$.

To distinguish the Laurent order from the order of the Fermi-function derivative, write the residue of each scalar product as
\begin{equation*}
\operatorname{Res}_{z=z_n}[\ff(z)M(z)]
=\sum_{k,r}(i\gamma)^k f_n^{(r)}R_{k,r}(M;n).
\end{equation*}
The coefficient $R_{k,r}(M;n)$ is obtained directly from Eq.~\eqref{eq:allorderresidue}. Equivalently, for $Q_n>0$,
\begin{align}
R_{k,r}(M;n)={}&\frac{1}{r!}[u^{Q_n-1}][\eta^{P_n+Q_n-1+k-r}]
\frac{(1+u)^r}{(2+u)^{P_n}}\nonumber\\
&\times\prod_{l\ne n}[\Delta_{nl}+\eta(2+u)]^{-P_l}[\Delta_{nl}+\eta u]^{-Q_l},\qquad \eta=i\gamma.
\label{eq:directresidue}
\end{align}
The residue coefficient vanishes if $Q_n=0$ or if the power of $\eta$ to be extracted is negative. Since all interband gaps are nonzero, the coefficient extraction involves only a finite Taylor expansion of the noncoincident denominators. Applying this prescription linearly to the products in Eq.~\eqref{eq:directscalar} gives $R_{k,r}(F_{ijkl};n)$, $R_{k,r}(H^{21}_{ijk};n)$, $R_{k,r}(H^{12}_{ijk};n)$, and $R_{k,r}(C_{ij};n)$.

We can now express the conductivity directly in terms of the residues. For $-6\leq k\leq0$, the coefficient of $\gamma^k$ after energy integration is
\begin{align*}
[\gamma^k]\sigma^{(3)}_{a;\xi\xi\xi}
={}&-\frac{e^4}{\hbar}\BZ
\sum_n\sum_{r=0}^6 f_n^{(r)}
\Real\Bigg\{i^{k+1}\Bigg[
2\sum_{ijkl}R_{k,r}(F_{ijkl};n)
Y_{ij}X_{jk}X_{kl}X_{li}\\
&\qquad+\sum_{ijk}Y_{ij}\Big[
R_{k,r}(H^{21}_{ijk};n)Z_{jk}X_{ki}
+R_{k,r}(H^{12}_{ijk};n)X_{jk}Z_{ki}
\Big]
+\frac13\sum_{ij}R_{k,r}(C_{ij};n)Y_{ij}W_{ji}
\Bigg]\Bigg\}.
\end{align*}
This expression has the same ordered vertex products as the original conductivity at finite broadening, but the energy integration has been replaced entirely by real rational functions of the band gaps. The phase factor $i^{k+1}$ originates from the contour integral and the substitution $\eta=i\gamma$. The upper bound $r=6$ follows from the maximum total denominator power of seven in the scalar kernels.

The connection-degree decomposition of Eqs.~\eqref{eq:directB0}--\eqref{eq:directB4} can now be applied directly to this energy-integrated expression. More explicitly,
\begin{align*}
[\gamma^k]\sigma^{(3)}_{a;\xi\xi\xi}
=-\frac{e^4}{\hbar}\BZ
\sum_{\ell_{\rm c}=0,2,3,4}
[\gamma^k]\eint \ff(\epsilon)\Real\mathscr B_{\ell_{\rm c}}.
\end{align*}
On the right-hand side, we use Eq.~\eqref{eq:directresidue} to extract the coefficients after energy integration. Each Laurent coefficient combines contributions from the four connection degrees, with square, triangle, and bubble terms at each degree.

For a connection product of degree $\ell_{\rm c}$ originating from Eq.~\eqref{eq:directXYZW}, its factor of $i^{\ell_{\rm c}}$ multiplies the contour phase $i^{k+1}$. After factoring out $e^4/\hbar$ and $(2\gamma)^k$, a term with real rational coefficient $c$ and geometric product $M_{\rm geom}$ contributes $-2^{-k}c\,\Real(i^{k+1+\ell_{\rm c}}M_{\rm geom})$, where $M_{\rm geom}$ denotes the product of connection entries and dispersion derivatives without the factors of $i$. This prescription determines whether the real or imaginary part of each geometric product contributes at a given Laurent order. The multiplicities of conjugate products are determined by the ordered band sums.

Only finite sums remain. We multiply each scalar residue coefficient by the geometric vertex products of the corresponding connection degree and sum over the three diagram topologies. We show below that the terms at $k=-6,-5,-4$ cancel and derive the four surviving coefficients of the conductivity,
\begin{align*}
\sigma^{(3)}_{a;\xi\xi\xi} &= \sigma^{\mathrm D}_{a;\xi\xi\xi} + \sigma^{\mathrm{BCQ}}_{a;\xi\xi\xi} + \frac{e^4\tau}{\hbar^2}Q_{a;\xi\xi\xi} + \frac{e^4}{\hbar}\Kcal^{(0)}_{a;\xi\xi\xi}+o(1)
\end{align*}
\begin{align*}
\sigma^{\mathrm D}_{a;\xi\xi\xi}
&=\gamma^{-3}[\gamma^{-3}]\sigma^{(3)}_{a;\xi\xi\xi},\\
\sigma^{\mathrm{BCQ}}_{a;\xi\xi\xi}
&=\gamma^{-2}[\gamma^{-2}]\sigma^{(3)}_{a;\xi\xi\xi},\\
Q_{a;\xi\xi\xi}
&=\frac{2\hbar}{e^4}[\gamma^{-1}]\sigma^{(3)}_{a;\xi\xi\xi},\\
\Kcal^{(0)}_{a;\xi\xi\xi}
&=\frac{\hbar}{e^4}[\gamma^0]\sigma^{(3)}_{a;\xi\xi\xi}.
\end{align*}
Here the normalization follows from $\tau=\hbar/(2\gamma)$ and Eq.~\eqref{eq:hierarchy}. We now evaluate these four quantities in turn and derive their geometric form directly.

\subsubsection{Laurent expansion of the Green-function factors}
\label{sm:directscalarcoefficients}

For each scalar kernel $\mathscr K\in\{F,H^{21},H^{12},C\}$ and each ordered band tuple $I$ of the corresponding length, define
\begin{equation}
\phi^{(k)}_{\mathscr K}(I;n)=\sum_{r=0}^6 f_n^{(r)}R_{k,r}(\mathscr K_I;n),\qquad
\operatorname{Res}_{z=\eps_n+\eta}[\ff(z)\mathscr K_I(z)]=\sum_{k=-6}^0\eta^k\phi^{(k)}_{\mathscr K}(I;n)+O(\eta).
\label{eq:directphik}
\end{equation}
These residues exclude the contour factor $i$ and the gap factors in the vertices. We take the real part and convert to powers of $\tau$ only after combining the residues with the vertex factors. We assign label 0 to $n$ and label the remaining distinct bands $1,2,3$ in their order of first appearance in $I$. We use the signed gaps $p=\eps_1-\eps_0$, $q=\eps_2-\eps_0$, and $s=\eps_3-\eps_0$ defined in Sec.~\ref{sm:identities}. In Eq.~\eqref{eq:directresidue}, $\Delta_{0l}=\eps_0-\eps_l$ is therefore $-p$, $-q$, or $-s$ for $l=1,2,3$, respectively.

Each row lists $d\phi^{(k)}_{\mathscr K}$, where $d$ is the displayed common denominator. Dividing by $d$ recovers the residue. With this labeling, any combination of ordered tuple, Laurent exponent, and Fermi-function derivative absent from the tables has zero coefficient at the reference pole. Relabeling the unmarked bands and their gaps generates the other tuples. We assume no cyclic permutation or conjugation symmetry of a scalar kernel. The lists follow by applying Eq.~\eqref{eq:directresidue} separately to every term of Eq.~\eqref{eq:directscalar} and adding them.

For instance, for $I=(0,0,1)$ and $p=-\Delta_{01}$ the three terms of $H^{21}_{001}$ are $-6\ell_0r_0^4r_1$, $-2\ell_0r_0^3r_1^2$, and $2r_0^3\ell_1a_0^2$. At the pole associated with the reference band, their coefficients of $\eta^{-1}f_0''$ are
\begin{align}
R_{-1,2}(-6\ell_0r_0^4r_1;0)&=-\frac{6}{2!\,2^4}[\eta^1](2\eta-p)^{-1}=\frac{3}{8p^2},\nonumber\\
R_{-1,2}(-2\ell_0r_0^3r_1^2;0)&=-\frac{2}{2!\,2^3p^2}=-\frac{1}{8p^2},\nonumber\\
R_{-1,2}(2r_0^3\ell_1a_0^2;0)&=\frac{2}{p^2}[u^1]\frac{(1+u)^2}{(2+u)^3}=\frac{1}{8p^2}.
\end{align}
In the last line we have used $\ell_1=2\eta/p^2+O(\eta^2)$ in the rescaled variable. Thus $R_{-1,2}(H^{21}_{001};0)=3/(8p^2)$. For $H^{12}_{001}$ the first term is identical, the second gives $-4/(2!\,2^3p^2)=-1/(4p^2)$, and the third cannot contribute to this order. Their sum is $1/(8p^2)$. This example shows how both contact-vertex orderings are evaluated, including the retarded--advanced mixed term. The remaining entries use the same finite coefficient extraction.

\begingroup
\small
\setlength{\tabcolsep}{5pt}
\renewcommand{\arraystretch}{1.22}
\setlength{\LTcapwidth}{\linewidth}
\begin{longtable}{@{}cccc@{}}
\caption[Laurent coefficients of $F$]{Laurent coefficients of the scalar kernel $F$ (square diagram). The integer $k$ is the Laurent exponent of $\eta=i\gamma$ in the residue defined in Eq.~\eqref{eq:directphik}, and $I$ is the ordered tuple of four band indices, written as a string of four labels. Label $0$ denotes the band at the advanced pole associated with the reference band $z=\eps_0+\eta$; the other distinct bands are labelled $1,2,3$ in their order of first appearance in $I$. The gap variables are $p=\eps_1-\eps_0$, $q=\eps_2-\eps_0$, and $s=\eps_3-\eps_0$. Here $f_0=\ff(\eps_0)$ and $f_0^{(r)}=\left.\partial_\epsilon^r \ff(\epsilon)\right|_{\epsilon=\eps_0}$. Each row uses the common denominator $d$; dividing the last column, $d\phi^{(k)}_{F}(I;0)$, by $d$ gives the coefficient $\phi^{(k)}_{F}(I;0)$ of $\eta^k$ in the scalar residue. These coefficients do not yet include the vertex products, the contour-integration factor $i$, the real-part projection, or the conversion to powers of the lifetime. All unlisted coefficients vanish under the stated relabelling convention.}\label{tab:directscalarF}\\
\toprule
$k$ & $I$ & $d$ & $d\phi^{(k)}_{F}(I;0)$\\
\midrule
\endfirsthead
\caption[]{(Continued.)}\\
\toprule
$k$ & $I$ & $d$ & $d\phi^{(k)}_{F}(I;0)$\\
\midrule
\endhead
\bottomrule
\endfoot
\bottomrule
\endlastfoot
$-6$ & $0000$ & $32$ & $15f_0$\\
$-5$ & $0001$ & $8 p$ & $3f_0$\\
$-5$ & $0010$ & $8 p$ & $- 3f_0$\\
$-4$ & $0000$ & $64$ & $- 9f_0^{(2)}$\\
$-4$ & $0001$ & $16 p^{2}$ & $- 3f_0 + 6 pf_0^{(1)}$\\
$-4$ & $0010$ & $16 p^{2}$ & $- 3f_0 + 2 pf_0^{(1)}$\\
$-4$ & $0011$ & $8 p^{2}$ & $- 3f_0$\\
$-4$ & $0012$ & $8 p q$ & $- 3f_0$\\
$-4$ & $0100$ & $16 p^{2}$ & $3f_0$\\
$-4$ & $1000$ & $16 p^{2}$ & $3f_0$\\
$-3$ & $0000$ & $16$ & $- f_0^{(3)}$\\
$-3$ & $0001$ & $16 p^{2}$ & $3f_0^{(1)} + 3 pf_0^{(2)}$\\
$-3$ & $0010$ & $16 p^{2}$ & $3f_0^{(1)} + 3 pf_0^{(2)}$\\
$-3$ & $0011$ & $8 p^{2}$ & $- 3f_0^{(1)}$\\
$-3$ & $0012$ & $8 p^{2} q^{2}$ & $- \left(- 2 p + 2 q\right)f_0 - 3 p qf_0^{(1)}$\\
$-3$ & $0100$ & $16 p^{2}$ & $- 3f_0^{(1)}$\\
$-3$ & $0101$ & $4 p^{3}$ & $f_0$\\
$-3$ & $0102$ & $4 p^{2} q$ & $f_0$\\
$-3$ & $1000$ & $16 p^{2}$ & $3f_0^{(1)}$\\
$-3$ & $1010$ & $4 p^{3}$ & $- f_0$\\
$-3$ & $1020$ & $4 p^{2} q$ & $- f_0$\\
$-2$ & $0000$ & $256$ & $- 3f_0^{(4)}$\\
$-2$ & $0001$ & $32 p^{3}$ & $24f_0^{(1)} + 9 pf_0^{(2)} + 2 p^{2}f_0^{(3)}$\\
$-2$ & $0010$ & $32 p^{2}$ & $5f_0^{(2)} + 2 pf_0^{(3)}$\\
$-2$ & $0011$ & $16 p^{4}$ & $4f_0 - 8 pf_0^{(1)} - 3 p^{2}f_0^{(2)}$\\
$-2$ & $0012$ & $16 p^{2} q^{2}$ & $4f_0 - \left(4 p + 4 q\right)f_0^{(1)} - 3 p qf_0^{(2)}$\\
$-2$ & $0100$ & $32 p^{2}$ & $- 5f_0^{(2)}$\\
$-2$ & $0101$ & $4 p^{4}$ & $- f_0 + pf_0^{(1)}$\\
$-2$ & $0102$ & $4 p^{2} q^{2}$ & $- f_0 + qf_0^{(1)}$\\
$-2$ & $1000$ & $32 p^{2}$ & $3f_0^{(2)}$\\
$-2$ & $1010$ & $4 p^{4}$ & $- f_0 - pf_0^{(1)}$\\
$-2$ & $1020$ & $4 p^{2} q^{2}$ & $- f_0 - qf_0^{(1)}$\\
$-2$ & $1100$ & $4 p^{4}$ & $f_0$\\
$-2$ & $1200$ & $4 p^{2} q^{2}$ & $f_0$\\
$-1$ & $0001$ & $64 p^{4}$ & $96f_0^{(1)} + 48 pf_0^{(2)} + 10 p^{2}f_0^{(3)} + p^{3}f_0^{(4)}$\\
$-1$ & $0010$ & $192 p^{4}$ & $- 96f_0^{(1)} + 6 p^{2}f_0^{(3)} + p^{3}f_0^{(4)}$\\
$-1$ & $0011$ & $16 p^{4}$ & $- 20f_0^{(1)} - 8 pf_0^{(2)} - p^{2}f_0^{(3)}$\\
$-1$ & $0012$ & $16 p^{2} q^{3}$ & $\left(- 16 p - 4 q\right)f_0^{(1)} - \left(6 p q + 2 q^{2}\right)f_0^{(2)} - p q^{2}f_0^{(3)}$\\
$-1$ & $0100$ & $32 p^{4}$ & $48f_0^{(1)} - p^{2}f_0^{(3)}$\\
$-1$ & $0101$ & $8 p^{4}$ & $2f_0^{(1)} + pf_0^{(2)}$\\
$-1$ & $0102$ & $8 p^{2} q^{2}$ & $2f_0^{(1)} + qf_0^{(2)}$\\
$-1$ & $0110$ & $2 p^{4}$ & $- 3f_0^{(1)}$\\
$-1$ & $0120$ & $2 p^{3} q^{2}$ & $\left(- p - 2 q\right)f_0^{(1)}$\\
$-1$ & $1000$ & $32 p^{2}$ & $f_0^{(3)}$\\
$-1$ & $1010$ & $8 p^{4}$ & $- 2f_0^{(1)} - pf_0^{(2)}$\\
$-1$ & $1020$ & $8 p^{2} q^{2}$ & $- 2f_0^{(1)} - qf_0^{(2)}$\\
$-1$ & $1100$ & $4 p^{4}$ & $f_0^{(1)}$\\
$-1$ & $1200$ & $4 p^{2} q^{2}$ & $f_0^{(1)}$\\
$0$ & $0000$ & $1536$ & $f_0^{(6)}$\\
$0$ & $0001$ & $640 p^{5}$ & $1920f_0^{(1)} + 960 pf_0^{(2)} + 240 p^{2}f_0^{(3)} + 35 p^{3}f_0^{(4)} + 2 p^{4}f_0^{(5)}$\\
$0$ & $0010$ & $640 p^{6}$ & $1920f_0 - 5 p^{4}f_0^{(4)} - 2 p^{5}f_0^{(5)}$\\
$0$ & $0011$ & $64 p^{6}$ & $- 192f_0 - 192 pf_0^{(1)} - 88 p^{2}f_0^{(2)} - 16 p^{3}f_0^{(3)} - p^{4}f_0^{(4)}$\\
$0$ & $0012$ & $192 p^{5} q^{4}$ & $\begin{gathered}\left(- 192 p q^{2} - 384 q^{3}\right)f_0 - \left(384 p^{4} + 192 p^{3} q\right)f_0^{(1)}\\+ \left(- 192 p^{4} q - 72 p^{3} q^{2}\right)f_0^{(2)} - \left(40 p^{4} q^{2} + 8 p^{3} q^{3}\right)f_0^{(3)}\\- 3 p^{4} q^{3}f_0^{(4)}\end{gathered}$\\
$0$ & $0100$ & $128 p^{6}$ & $- 1920f_0 + p^{4}f_0^{(4)}$\\
$0$ & $0101$ & $24 p^{6}$ & $264f_0 + 24 pf_0^{(1)} + 9 p^{2}f_0^{(2)} + p^{3}f_0^{(3)}$\\
$0$ & $0102$ & $24 p^{5} q^{3}$ & $\left(72 p q + 192 q^{2}\right)f_0 + 24 p^{3}f_0^{(1)} + 9 p^{3} qf_0^{(2)} + p^{3} q^{2}f_0^{(3)}$\\
$0$ & $0110$ & $p^{6}$ & $30f_0$\\
$0$ & $0111$ & $p^{6}$ & $- 15f_0$\\
$0$ & $0112$ & $p^{5} q^{2}$ & $\left(- 3 p - 12 q\right)f_0$\\
$0$ & $0120$ & $p^{5} q^{4}$ & $\left(3 p^{3} + 6 p^{2} q + 9 p q^{2} + 12 q^{3}\right)f_0$\\
$0$ & $0121$ & $p^{5} q^{3}$ & $\left(- 2 p^{2} - 5 p q - 8 q^{2}\right)f_0$\\
$0$ & $0122$ & $p^{4} q^{4}$ & $\left(- 3 p^{2} - 6 p q - 6 q^{2}\right)f_0$\\
$0$ & $0123$ & $p^{4} q^{3} s^{2}$ & $\left(- p^{2} q - 2 p^{2} s - 2 p q^{2} - 4 p q s - 6 q^{2} s\right)f_0$\\
$0$ & $1000$ & $128 p^{2}$ & $f_0^{(4)}$\\
$0$ & $1010$ & $24 p^{6}$ & $24f_0 - 3 p^{2}f_0^{(2)} - p^{3}f_0^{(3)}$\\
$0$ & $1020$ & $24 p^{2} q^{4}$ & $24f_0 - 3 q^{2}f_0^{(2)} - q^{3}f_0^{(3)}$\\
$0$ & $1100$ & $8 p^{6}$ & $- 24f_0 + p^{2}f_0^{(2)}$\\
$0$ & $1110$ & $p^{6}$ & $3f_0$\\
$0$ & $1120$ & $p^{5} q^{2}$ & $\left(p + 2 q\right)f_0$\\
$0$ & $1200$ & $8 p^{2} q^{4}$ & $- 24f_0 + q^{2}f_0^{(2)}$\\
$0$ & $1210$ & $p^{4} q^{3}$ & $\left(2 p + q\right)f_0$\\
$0$ & $1220$ & $p^{2} q^{4}$ & $3f_0$\\*
$0$ & $1230$ & $p^{2} q^{3} s^{2}$ & $\left(q + 2 s\right)f_0$\\*
\end{longtable}
\endgroup

\begingroup
\small
\setlength{\tabcolsep}{5pt}
\renewcommand{\arraystretch}{1.22}
\setlength{\LTcapwidth}{\linewidth}
\begin{longtable}{@{}cccc@{}}
\caption[Laurent coefficients of $H^{21}$]{Laurent coefficients of the scalar kernel $H^{21}$ (triangle diagram with the vertex product $YZX$). Here $I$ is the ordered tuple of three band indices, written as a string of three labels. The last column gives $d\phi^{(k)}_{H^{21}}(I;0)$, to be divided by the row-dependent denominator $d$. The Laurent exponent, band-index convention for residue evaluation, gap variables, Fermi-function derivatives, and omitted zero coefficients follow the conventions of Table~\ref{tab:directscalarF}.}\label{tab:directscalarH21}\\
\toprule
$k$ & $I$ & $d$ & $d\phi^{(k)}_{H^{21}}(I;0)$\\
\midrule
\endfirsthead
\caption[]{(Continued.)}\\
\toprule
$k$ & $I$ & $d$ & $d\phi^{(k)}_{H^{21}}(I;0)$\\
\midrule
\endhead
\bottomrule
\endfoot
\bottomrule
\endlastfoot
$-5$ & $000$ & $8$ & $3f_0$\\
$-4$ & $000$ & $8$ & $- f_0^{(1)}$\\
$-4$ & $001$ & $8 p$ & $3f_0$\\
$-3$ & $000$ & $16$ & $- 3f_0^{(2)}$\\
$-3$ & $001$ & $8 p^{2}$ & $- 2f_0 + 3 pf_0^{(1)}$\\
$-3$ & $100$ & $4 p^{2}$ & $f_0$\\
$-2$ & $000$ & $16$ & $- f_0^{(3)}$\\
$-2$ & $001$ & $16 p^{2}$ & $4f_0^{(1)} + 3 pf_0^{(2)}$\\
$-2$ & $100$ & $4 p^{2}$ & $f_0^{(1)}$\\
$-1$ & $000$ & $192$ & $- f_0^{(4)}$\\
$-1$ & $001$ & $16 p^{3}$ & $16f_0^{(1)} + 6 pf_0^{(2)} + p^{2}f_0^{(3)}$\\
$-1$ & $010$ & $p^{3}$ & $f_0^{(1)}$\\
$-1$ & $100$ & $8 p^{2}$ & $f_0^{(2)}$\\
$0$ & $000$ & $320$ & $f_0^{(5)}$\\
$0$ & $001$ & $192 p^{4}$ & $384f_0^{(1)} + 192 pf_0^{(2)} + 40 p^{2}f_0^{(3)} + 3 p^{3}f_0^{(4)}$\\
$0$ & $010$ & $p^{5}$ & $- 12f_0$\\
$0$ & $011$ & $p^{5}$ & $8f_0$\\
$0$ & $012$ & $p^{4} q^{2}$ & $- \left(- 2 p - 6 q\right)f_0$\\
$0$ & $100$ & $24 p^{2}$ & $f_0^{(3)}$\\
$0$ & $110$ & $p^{5}$ & $- 2f_0$\\*
$0$ & $120$ & $p^{2} q^{3}$ & $- 2f_0$\\*
\end{longtable}
\endgroup

\begingroup
\small
\setlength{\tabcolsep}{5pt}
\renewcommand{\arraystretch}{1.22}
\setlength{\LTcapwidth}{\linewidth}
\begin{longtable}{@{}cccc@{}}
\caption[Laurent coefficients of $H^{12}$]{Laurent coefficients of the scalar kernel $H^{12}$ (triangle diagram with the vertex product $YXZ$). The last column gives $d\phi^{(k)}_{H^{12}}(I;0)$. All other conventions are the same as in Tables~\ref{tab:directscalarF} and \ref{tab:directscalarH21}.}\label{tab:directscalarH12}\\
\toprule
$k$ & $I$ & $d$ & $d\phi^{(k)}_{H^{12}}(I;0)$\\
\midrule
\endfirsthead
\caption[]{(Continued.)}\\
\toprule
$k$ & $I$ & $d$ & $d\phi^{(k)}_{H^{12}}(I;0)$\\
\midrule
\endhead
\bottomrule
\endfoot
\bottomrule
\endlastfoot
$-5$ & $000$ & $8$ & $- 3f_0$\\
$-4$ & $000$ & $8$ & $- 3f_0^{(1)}$\\
$-4$ & $001$ & $8 p$ & $3f_0$\\
$-3$ & $000$ & $16$ & $- 3f_0^{(2)}$\\
$-3$ & $001$ & $8 p^{2}$ & $2f_0 + 3 pf_0^{(1)}$\\
$-3$ & $010$ & $4 p^{2}$ & $- f_0$\\
$-2$ & $000$ & $16$ & $- f_0^{(3)}$\\
$-2$ & $001$ & $16 p^{2}$ & $4f_0^{(1)} + 3 pf_0^{(2)}$\\
$-2$ & $010$ & $4 p^{2}$ & $- f_0^{(1)}$\\
$-1$ & $000$ & $64$ & $- f_0^{(4)}$\\
$-1$ & $001$ & $16 p^{2}$ & $2f_0^{(2)} + pf_0^{(3)}$\\
$-1$ & $010$ & $8 p^{2}$ & $- f_0^{(2)}$\\
$0$ & $000$ & $320$ & $- f_0^{(5)}$\\
$0$ & $001$ & $192 p^{5}$ & $384f_0 + 8 p^{3}f_0^{(3)} + 3 p^{4}f_0^{(4)}$\\
$0$ & $010$ & $24 p^{5}$ & $- 192f_0 - p^{3}f_0^{(3)}$\\
$0$ & $011$ & $p^{5}$ & $12f_0$\\*
$0$ & $012$ & $p^{4} q^{3}$ & $- \left(- 2 p^{2} - 4 p q - 6 q^{2}\right)f_0$\\*
\end{longtable}
\endgroup

\begingroup
\small
\setlength{\tabcolsep}{5pt}
\renewcommand{\arraystretch}{1.22}
\setlength{\LTcapwidth}{\linewidth}
\begin{longtable}{@{}cccc@{}}
\caption[Laurent coefficients of $C$]{Laurent coefficients of the scalar kernel $C$ (bubble with the vertex product $YW$). Here $I$ is the ordered pair of band indices, written as a string of two labels. The last column gives $d\phi^{(k)}_{C}(I;0)$. All other conventions follow Table~\ref{tab:directscalarF}.}\label{tab:directscalarC}\\
\toprule
$k$ & $I$ & $d$ & $d\phi^{(k)}_{C}(I;0)$\\
\midrule
\endfirsthead
\caption[]{(Continued.)}\\
\toprule
$k$ & $I$ & $d$ & $d\phi^{(k)}_{C}(I;0)$\\
\midrule
\endhead
\bottomrule
\endfoot
\bottomrule
\endlastfoot
$-4$ & $00$ & $8$ & $- 3f_0$\\
$-3$ & $00$ & $8$ & $- 3f_0^{(1)}$\\
$-2$ & $00$ & $16$ & $- 3f_0^{(2)}$\\
$-1$ & $00$ & $16$ & $- f_0^{(3)}$\\
$0$ & $00$ & $64$ & $- f_0^{(4)}$\\*
$0$ & $01$ & $p^{4}$ & $- 6f_0$\\*
\end{longtable}
\endgroup

To obtain the coefficients at each connection degree, we expand the four ordered vertex products in Eq.~\eqref{eq:directB} using Eq.~\eqref{eq:directXYZW}. For every band tuple, we use Eq.~\eqref{eq:directscalar}, apply Eq.~\eqref{eq:directresidue} at each distinct advanced-pole label, and collect separately the coefficient of each $f_n^{(r)}$ and each degree $\ell_{\rm c}$. For each reference band, we retain all assignments of up to three additional distinct labels, including all patterns of coincident indices. Only after summing the ordered contributions do we identify a product with its conjugate.

Four labels suffice even for expanded contact vertices. The Hamiltonian derivatives in each trace have total order four, and every expanded product describes a closed path in the band indices. This limits the number of distinct labels on a path, while the physical system can have any number of bands. Expanding about the reference pole leaves only powers of $\Delta_{nl}$ in the scalar denominators. Since the vertices are polynomials in the gaps, we need only add finite Laurent polynomials in the independent gaps.

\subsubsection{Laurent coefficients of the conductivity}\label{sm:directcollect}

Define the coefficients before Brillouin-zone integration separately for each connection degree and each ordered vertex product by
\begin{align}
-\eint \ff(\epsilon)\Real\mathscr B_{\ell_{\rm c}}&=\sum_{k=-6}^0(2\gamma)^k\sum_{n,r}f_n^{(r)}\mathcal L^{(k,\ell_{\rm c})}_{n,r}+o(1),\nonumber\\
\mathcal L^{(k,\ell_{\rm c})}_{n,r}&=\sum_{\alpha\in\{F,21,12,C\}}\mathcal L^{(k,\ell_{\rm c};\alpha)}_{n,r},\qquad \mathcal L^{(k)}_{n,r}=\sum_{\ell_{\rm c}=0,2,3,4}\mathcal L^{(k,\ell_{\rm c})}_{n,r}.
\label{eq:directdegreeL}
\end{align}
Here $F,21,12,C$ label the square diagram, the two orderings of the triangle diagram, and the bubble diagram in Eq.~\eqref{eq:directmultilinear}. The subscript $r$ is the derivative order of $\ff$. Equivalently, the coefficient at reference band $n$ is obtained by replacing each scalar kernel in Eqs.~\eqref{eq:directB0}--\eqref{eq:directB4} by $R_{k,r}(\mathscr K_I;n)$, taking $-2^{-k}\Real(i^{k+1}\cdot)$ of the resulting band sums, and collecting the closed products. The factor $i^{\ell_{\rm c}}$ is already contained in the vertices of Eq.~\eqref{eq:directdegreevertices} and must not be inserted a second time. If the matrix products have first been written in terms of $A,B,K,J$, the corresponding projection is $-2^{-k}\Real(i^{k+1+\ell_{\rm c}}\cdot)$ as stated above.

To relate the tables to the momentum-resolved response and the integrated conductivity, we list the four ordered vertex contributions separately. A monomial appears whenever at least one contribution is nonzero, even if the four contributions cancel.

For fixed $k,\ell_{\rm c},r$ and reference band $n$, let $M$ denote a product of connection matrix elements and dispersion derivatives obtained by expanding the vertices in Eq.~\eqref{eq:directdegreevertices}. Here $M$ denotes a vertex product, rather than a scalar Green-function product. Depending on the Laurent order and the connection degree, either its real or its imaginary part contributes to the conductivity. We therefore define
\begin{equation*}
M_{\mathrm{pr}}=
\begin{cases}
\Real M, & k+1+\ell_{\rm c}\ \text{even},\\
\Imag M, & k+1+\ell_{\rm c}\ \text{odd}.
\end{cases}
\end{equation*}
For the ordered vertex product labeled $\alpha$, let $c_\alpha$ denote the coefficient of this projected product. Before Brillouin-zone integration, the coefficient is
\begin{equation*}
\mathcal L^{(k,\ell_{\rm c};\alpha)}_{n,r}
=\sum_M c_\alpha M_{\mathrm{pr}},
\qquad \alpha\in\{F,21,12,C\}.
\end{equation*}
Here and below, the sum over $M$ is taken over the distinct labeled products obtained by restoring the actual band indices of the representatives in the tables, with the reference band index $0$ replaced by $n$. A product and its Hermitian conjugate are counted only once. The factors $i^{k+1+\ell_{\rm c}}$, $-2^{-k}$, the diagram multiplicities $2,1,1,1/3$ in Eq.~\eqref{eq:directmultilinear}, and the conjugate-partner multiplicities are already included in $c_\alpha$.

The coefficients $c_\alpha$ are rational functions of the band gaps. We use a common denominator $d$ in each row and tabulate the numerators. The four columns for the ordered vertex products are
\begin{equation*}
dc_F,\qquad dc_{21},\qquad dc_{12},\qquad dc_C,
\end{equation*}
and the final column gives their sum,
\begin{equation*}
d\sum_\alpha c_\alpha
=dc_F+dc_{21}+dc_{12}+dc_C.
\end{equation*}
Dividing each numerator by $d$ recovers the coefficient of the corresponding ordered vertex product. Summing over the four ordered vertex products, we obtain
\begin{align*}
\mathcal L^{(k,\ell_{\rm c})}_{n,r}
&=\sum_\alpha\mathcal L^{(k,\ell_{\rm c};\alpha)}_{n,r}\\
&=\sum_M(c_F+c_{21}+c_{12}+c_C)M_{\mathrm{pr}}\\
&=\sum_M\frac{dc_F+dc_{21}+dc_{12}+dc_C}{d}
M_{\mathrm{pr}}.
\end{align*}
A zero in the final column indicates complete cancellation among the four ordered vertex products, even when individual contributions are nonzero.

Each row gives the coefficients for a single representative product before summation over permutations of its nonzero labels. The other band indices can be permuted together with their corresponding gaps $p,q,s$. For imaginary parts, reversing the orientation of a closed product changes its sign. Each inequivalent labeled product is reinstated once, with the conjugate-partner multiplicity already included in the tabulated coefficient. If a product is invariant under conjugation, its imaginary part vanishes identically.

Summing over the connection degrees before Brillouin-zone integration gives
\begin{equation}
\sigma^{(3)}_{a;\xi\xi\xi}
=\frac{e^4}{\hbar}\BZ
\sum_{k=-6}^{0}(2\gamma)^k
\sum_n\sum_{r=0}^6 f_n^{(r)}
\mathcal L^{(k)}_{n,r}+o(1),
\label{eq:directhierarchy}
\end{equation}
where
\begin{equation*}
\mathcal L^{(k)}_{n,r}
=\sum_{\ell_{\rm c}=0,2,3,4}\mathcal L^{(k,\ell_{\rm c})}_{n,r}.
\end{equation*}
The maximum derivative order $r=6$ follows from the largest total denominator power of seven in the scalar Green-function weights. Using $2\gamma=\hbar/\tau$, we can equivalently write the prefactor $(e^4/\hbar)(2\gamma)^k$ as $e^4\tau^{-k}/\hbar^{1-k}$.

In terms of the quantities explicitly listed in the tables, Eq.~\eqref{eq:directhierarchy} can therefore be written as
\begin{align*}
\sigma^{(3)}_{a;\xi\xi\xi}
={}&\frac{e^4}{\hbar}\BZ
\sum_{k=-6}^{0}(2\gamma)^k
\sum_n\sum_{r=0}^6
\sum_{\ell_{\rm c}=0,2,3,4} f_n^{(r)}
\sum_M\frac{d\sum_\alpha c_\alpha}{d}
M_{\mathrm{pr}}+o(1).
\end{align*}
Here $d$ and $c_\alpha$ in the sum over $M$ are the denominator and coefficients for the individual vertex products associated with the corresponding table entry. This expression shows explicitly how the coefficient in the final column of each row contributes to the third-order conductivity.

In particular, the four physical lifetime coefficients are obtained from
\begin{align*}
\sigma^{\mathrm D}_{a;\xi\xi\xi}
&=\frac{e^4\tau^3}{\hbar^4}\BZ
\sum_{n,r}f_n^{(r)}
\sum_{\ell_{\rm c}=0,2,3,4}\mathcal L^{(-3,\ell_{\rm c})}_{n,r},\\
\sigma^{\mathrm{BCQ}}_{a;\xi\xi\xi}
&=\frac{e^4\tau^2}{\hbar^3}\BZ
\sum_{n,r}f_n^{(r)}
\sum_{\ell_{\rm c}=0,2,3,4}\mathcal L^{(-2,\ell_{\rm c})}_{n,r},\\
Q_{a;\xi\xi\xi}
&=\BZ\sum_{n,r}f_n^{(r)}
\sum_{\ell_{\rm c}=0,2,3,4}\mathcal L^{(-1,\ell_{\rm c})}_{n,r},\\
\Kcal^{(0)}_{a;\xi\xi\xi}
&=\BZ\sum_{n,r}f_n^{(r)}
\sum_{\ell_{\rm c}=0,2,3,4}\mathcal L^{(0,\ell_{\rm c})}_{n,r}.
\end{align*}

To illustrate how to read the tables, consider an entry in the lifetime-linear sector,
\begin{align*}
&k=-1,\qquad \ell_{\rm c}=2,\qquad r=3,\\
&M=A_{01}A_{10}x_0y_0,\qquad d=4,\\
&(dc_F,dc_{21},dc_{12},dc_C)=(-3,1,1,-1).
\end{align*}
Since $k+1+\ell_{\rm c}=2$, the real part of $M$ contributes. Dividing the four numerator entries by the common denominator gives
\begin{equation*}
c_F=-\frac34,\qquad
c_{21}=\frac14,\qquad
c_{12}=\frac14,\qquad
c_C=-\frac14.
\end{equation*}
The total coefficient of this product is therefore
\begin{equation*}
\sum_\alpha c_\alpha
=-\frac34+\frac14+\frac14-\frac14
=-\frac12.
\end{equation*}
Restoring the band labels $0\to n$ and $1\to m$ and summing over $m\ne n$, we obtain the contribution of this row,
\begin{align*}
\Delta\mathcal L^{(-1,2)}_{n,3}
&=-\frac12\sum_{m\ne n}
\Real(A_{nm}A_{mn}x_ny_n)
=-\frac12y_nx_n\sum_{m\ne n}|A_{nm}|^2.
\end{align*}
Here $\Delta\mathcal L$ denotes only the part of the momentum-resolved coefficient reconstructed from this row. Its contribution to the lifetime-linear conductivity coefficient is
\begin{align*}
\Delta Q_{a;\xi\xi\xi}
&=\BZ\sum_n f_n^{(3)}
\Delta\mathcal L^{(-1,2)}_{n,3}=-\frac12\sum_n\BZ
f_n^{(3)}y_nx_n\sum_{m\ne n}|A_{nm}|^2.
\end{align*}
We combine this contribution with other products of two connections to identify the quantum metric contribution to the lifetime-linear response. The same procedure applies to all other entries.

The enumeration includes every ordered product and its Hermitian partner, so all unlisted coefficients vanish. Summing the four ordered vertex contributions at each Laurent order leaves the following combinations of connection degree and derivative order.

\begin{center}
\begin{tabular}{ccc}
\toprule
Laurent exponent $k$ & Connection degree $\ell_{\rm c}$ & Derivative orders $r$\\
\midrule
$-6,-5,-4$ & none & none\\
$-3$ & $0$ & $1,2,3$\\
$-2$ & $2$ & $1,2$\\
$-1$ & $0$ & $3,4$\\
$-1$ & $2$ & $1,2,3$\\
$-1$ & $3$ & $1$\\
$0$  & $2$ & $0,1,2,3$\\
$0$  & $3$ & $0,1,2,3$\\
$0$  & $4$ & $0,1,2$\\
\bottomrule
\end{tabular}
\end{center}
The individual contributions from different vertex topologies need not vanish at the same orders. We illustrate the extraction in each lifetime sector and give the complete collected expressions before any BZ integration by parts. 

\subsection{Cancellation of divergences stronger than $\tau^3$}\label{sm:directhigher}

At $k=-6$, individual scalar residues can be nonzero. Once we take the real part and combine conjugate partners, however, every coefficient vanishes separately for each connection degree and each ordered vertex product. At $k=-5$ and $k=-4$, Table~\ref{tab:directhigher} gives the complete list of nonzero contributions from the individual vertex products (the additional column $k$ identifies the Laurent exponent).
\begingroup
\footnotesize
\setlength{\tabcolsep}{3pt}
\renewcommand{\arraystretch}{1.22}
\begin{longtable}{@{}cccccccccc@{}}
\caption[Cancellation of higher-order divergences]{Contributions to the Laurent coefficients at $k=-5$ and $-4$ from the individual diagrams. Here $k$ denotes the exponent of $2\gamma$ in Eq.~\eqref{eq:directhierarchy}, $\ell_{\rm c}$ the connection degree, $r$ the derivative order of the Fermi function, and $M$ a representative product of matrix elements with reference band 0. The columns $dc_F$, $dc_{21}$, $dc_{12}$, and $dc_C$ give the coefficients from the square diagram, the two orderings of the triangle diagram, and the bubble diagram, respectively, multiplied by the common denominator $d$ for each row; the final column gives their sum in the same normalization. The projection and multiplicities are specified in Sec.~\ref{sm:directcollect}, and the conventions for the band indices and signed energy gaps $p,q,s$ are given in Sec.~\ref{sm:identities}. The sum of the four contributions vanishes in every row.}\label{tab:directhigher}\\
\toprule
$k$ & $\ell_{\rm c}$ & $r$ & $M$ & $d$ & $dc_F$ & $dc_{21}$ & $dc_{12}$ & $dc_C$ & $d\sum_\alpha c_\alpha$\\\midrule\endfirsthead
\caption[]{(Continued.)}\\
\toprule
$k$ & $\ell_{\rm c}$ & $r$ & $M$ & $d$ & $dc_F$ & $dc_{21}$ & $dc_{12}$ & $dc_C$ & $d\sum_\alpha c_\alpha$\\\midrule\endhead
\bottomrule\endfoot
$-5$ & $0$ & $0$ & $h_{0}x_{0}y_{0}$ & $1$ & $0$ & $- 12$ & $12$ & $0$ & $0$\\
$-5$ & $2$ & $0$ & $A_{01}A_{10}x_{0}y_{0}$ & $1$ & $0$ & $- 24 p$ & $24 p$ & $0$ & $0$\\
$-4$ & $2$ & $0$ & $A_{01}K_{10}y_{0}$ & $1$ & $0$ & $- 6 p$ & $6 p$ & $0$ & $0$\\
$-4$ & $3$ & $0$ & $A_{01}A_{12}A_{20}y_{0}$ & $1$ & $0$ & $6 p + 6 q$ & $- 6 p - 6 q$ & $0$ & $0$\\
\end{longtable}
\endgroup
The two triangle orderings cancel each other in every row. In particular, the $\ell_{\rm c}=2$ contribution at $k=-5$ arises from the degree-two component of the second-order contact vertex and cancels independently of the $\ell_{\rm c}=0$ contribution depending only on the band dispersion. At $k=-4$, the remaining two- and three-connection products cancel separately. Thus $\mathcal L^{(k,\ell_{\rm c})}_{n,r}=0$ for $k=-6,-5,-4$ and all $\ell_{\rm c},r$, before any integration over the BZ.

\subsection{Contributions proportional to $\tau^3$ and $\tau^2$}\label{sm:directleading}

The coefficients for the individual vertex products at order $k=-3$, obtained from the terms at finite broadening in Eqs.~\eqref{eq:directB0}--\eqref{eq:directB4}, are listed in Table~\ref{tab:directtau3}.
\begingroup
\footnotesize
\setlength{\tabcolsep}{3pt}
\renewcommand{\arraystretch}{1.22}
\begin{longtable}{@{}ccccccccc@{}}
\caption[Coefficients at order $\tau^3$]{Contributions to the coefficient at order $\tau^3$ ($k=-3$) from the individual diagrams, using the conventions of Table~\ref{tab:directhigher}. All contributions involving Berry connections cancel in the sum.}\label{tab:directtau3}\\
\toprule
$\ell_{\rm c}$ & $r$ & $M$ & $d$ & $dc_F$ & $dc_{21}$ & $dc_{12}$ & $dc_C$ & $d\sum_\alpha c_\alpha$\\\midrule\endfirsthead
\caption[]{(Continued.)}\\
\toprule
$\ell_{\rm c}$ & $r$ & $M$ & $d$ & $dc_F$ & $dc_{21}$ & $dc_{12}$ & $dc_C$ & $d\sum_\alpha c_\alpha$\\\midrule\endhead
\bottomrule\endfoot
$0$ & $1$ & $j_{0}y_{0}$ & $1$ & $0$ & $0$ & $0$ & $- 1$ & $- 1$\\
$0$ & $2$ & $h_{0}x_{0}y_{0}$ & $2$ & $0$ & $- 3$ & $- 3$ & $0$ & $- 6$\\
$0$ & $3$ & $x_{0}^{3}y_{0}$ & $1$ & $- 1$ & $0$ & $0$ & $0$ & $- 1$\\
$2$ & $0$ & $A_{01}A_{10}x_{0}y_{0}$ & $p$ & $0$ & $4$ & $- 4$ & $0$ & $0$\\
$2$ & $0$ & $A_{01}A_{10}x_{1}y_{0}$ & $p$ & $0$ & $- 4$ & $4$ & $0$ & $0$\\
$2$ & $0$ & $A_{01}B_{10}h_{0}$ & $1$ & $0$ & $2$ & $- 2$ & $0$ & $0$\\
$2$ & $0$ & $A_{01}K_{10}y_{0}$ & $1$ & $0$ & $- 2$ & $2$ & $0$ & $0$\\
$2$ & $1$ & $A_{01}A_{10}x_{0}y_{0}$ & $1$ & $6$ & $- 6$ & $- 6$ & $6$ & $0$\\
$2$ & $1$ & $A_{01}A_{10}x_{1}y_{0}$ & $1$ & $- 6$ & $6$ & $6$ & $- 6$ & $0$\\
$2$ & $1$ & $A_{01}K_{10}y_{0}$ & $1$ & $0$ & $3 p$ & $3 p$ & $- 6 p$ & $0$\\
$2$ & $2$ & $A_{01}A_{10}x_{0}y_{0}$ & $1$ & $6 p$ & $- 3 p$ & $- 3 p$ & $0$ & $0$\\
$3$ & $0$ & $A_{01}A_{12}A_{20}y_{0}$ & $p q$ & $0$ & $4 p^{2} - 4 q^{2}$ & $- 4 p^{2} + 4 q^{2}$ & $0$ & $0$\\
$3$ & $1$ & $A_{01}A_{12}A_{20}y_{0}$ & $1$ & $12 p - 12 q$ & $- 9 p + 9 q$ & $- 9 p + 9 q$ & $6 p - 6 q$ & $0$\\
$4$ & $0$ & $A_{01}A_{10}A_{01}B_{10}$ & $1$ & $0$ & $4 p$ & $- 4 p$ & $0$ & $0$\\
$4$ & $0$ & $A_{01}A_{10}A_{02}B_{20}$ & $1$ & $0$ & $4 p$ & $- 4 p$ & $0$ & $0$\\
\end{longtable}
\endgroup

For $\ell_{\rm c}=0$ the vertices are diagonal, so only $F_{nnnn}$, $H^{21}_{nnn}$, $H^{12}_{nnn}$, and $C_{nn}$ contribute. For example, the advanced-pole residue of $C_{nn}=-6r_n^4\ell_n$ is $-6\ff(\eps_n+\eta)/(2\eta)^4$. Its $\eta^{-3}f_n'$ coefficient is $-6/16$. Including the bubble factor $1/3$ and $-2^3\Real(i^{-2}\cdot)$ gives $-1$ multiplying $y_nj_nf_n'$. The same extraction for the two triangles gives $-3/2$ each multiplying $y_nx_nh_nf_n''$, and for the square gives $-1$ multiplying $y_nx_n^3f_n'''$. The connection-dependent contributions to this Laurent order cancel, as can be checked by summing the four entries in each row with $\ell_{\rm c}=2,3,4$. The surviving coefficients, still separated by connection degree, are
\begin{align}
\mathcal L^{(-3,0)}_{n,1}&=-y_nj_n,\qquad \mathcal L^{(-3,0)}_{n,2}=-3y_nx_nh_n,\qquad \mathcal L^{(-3,0)}_{n,3}=-y_nx_n^3,\nonumber\\
\mathcal L^{(-3,\ell_{\rm c})}_{n,r}&=0\quad(\ell_{\rm c}=2,3,4).
\label{eq:directtau3degree}
\end{align}
All other derivative orders in degree zero vanish. Therefore
\begin{align}
\sum_{r=0}^6 f_n^{(r)}\mathcal L^{(-3)}_{n,r}&=-y_n(j_nf_n'+3x_nh_nf_n''+x_n^3f_n''')=-u^n_a\partial_\xi^3 f_n.
\label{eq:directtau3}
\end{align}
The result follows directly from the finite-broadening kernel and depends only on the band dispersion. Polarization restores the three input indices, and integration by parts over the periodic BZ gives Eq.~\eqref{eq:drude}.

For order $k=-2$, the corresponding coefficients are listed in Table~\ref{tab:directtau2}.
\begingroup
\footnotesize
\setlength{\tabcolsep}{3pt}
\renewcommand{\arraystretch}{1.22}
\begin{longtable}{@{}ccccccccc@{}}
\caption[Coefficients at order $\tau^2$]{Contributions to the coefficient at order $\tau^2$ ($k=-2$) from the individual diagrams, using the conventions of Table~\ref{tab:directhigher}.}\label{tab:directtau2}\\
\toprule
$\ell_{\rm c}$ & $r$ & $M$ & $d$ & $dc_F$ & $dc_{21}$ & $dc_{12}$ & $dc_C$ & $d\sum_\alpha c_\alpha$\\\midrule\endfirsthead
\caption[]{(Continued.)}\\
\toprule
$\ell_{\rm c}$ & $r$ & $M$ & $d$ & $dc_F$ & $dc_{21}$ & $dc_{12}$ & $dc_C$ & $d\sum_\alpha c_\alpha$\\\midrule\endhead
\bottomrule\endfoot
$2$ & $1$ & $A_{01}B_{10}h_{0}$ & $1$ & $0$ & $- 1$ & $- 1$ & $0$ & $- 2$\\
$2$ & $1$ & $A_{01}K_{10}y_{0}$ & $1$ & $0$ & $1$ & $- 1$ & $0$ & $0$\\
$2$ & $2$ & $A_{01}B_{10}x_{0}^{2}$ & $1$ & $- 2$ & $0$ & $0$ & $0$ & $- 2$\\
$2$ & $2$ & $A_{01}K_{10}y_{0}$ & $4$ & $0$ & $3 p$ & $- 3 p$ & $0$ & $0$\\
$3$ & $1$ & $A_{01}A_{12}A_{20}y_{0}$ & $p q$ & $0$ & $- 2 p^{2} + 2 p q - 2 q^{2}$ & $2 p^{2} - 2 p q + 2 q^{2}$ & $0$ & $0$\\
$3$ & $2$ & $A_{01}A_{12}A_{20}y_{0}$ & $4$ & $0$ & $- 3 p - 3 q$ & $3 p + 3 q$ & $0$ & $0$\\
$4$ & $1$ & $A_{01}A_{10}A_{01}B_{10}$ & $1$ & $4 p$ & $- 2 p$ & $- 2 p$ & $0$ & $0$\\
$4$ & $1$ & $A_{01}A_{10}A_{02}B_{20}$ & $1$ & $4 p$ & $- 2 p$ & $- 2 p$ & $0$ & $0$\\
\end{longtable}
\endgroup
At $k=-2$, the projection selects the imaginary part of the terms of connection degree two. The terms involving intermediate-band products cancel except for the closed pair $\Imag(A_{nm}B_{mn})$. At fixed $m\ne n$, the two triangle weights contribute $-1$ each to $h_n f_n'\Imag(A_{nm}B_{mn})$, whereas the square contributes $-2$ to $x_n^2 f_n''\Imag(A_{nm}B_{mn})$. The other Laurent terms at this order cancel upon summation. In particular, degree zero is purely real before the contour phase, and the displayed degree-three and degree-four contributions sum to zero. We obtain
\begin{align}
\mathcal L^{(-2,2)}_{n,1}&=-2h_n\sum_{m\ne n}\Imag(A_{nm}B_{mn}),\qquad \mathcal L^{(-2,2)}_{n,2}=-2x_n^2\sum_{m\ne n}\Imag(A_{nm}B_{mn}),\nonumber\\
\mathcal L^{(-2,\ell_{\rm c})}_{n,r}&=0\quad(\ell_{\rm c}=0,3,4).
\label{eq:directtau2degree}
\end{align}
The other derivative orders in degree two vanish. Hence
\begin{align}
\sum_r f_n^{(r)}\mathcal L^{(-2)}_{n,r}&=-2\sum_{m\ne n}\Imag(A_{nm}B_{mn})(h_nf_n'+x_n^2f_n'').
\label{eq:directtau2raw}
\end{align}
The sum over interband matrix elements is $\Omega^n_{a\xi}=2\sum_{m\ne n}\Imag(A_{nm}B_{mn})=-2\Imag\sum_{m\ne n}\Acal^{nm}_a\Acal^{mn}_{\xi}$, and the expression in parentheses is $\partial_\xi^2 f_n$. Their combination gives $-\Omega^n_{a\xi}\partial_\xi^2 f_n$. We can thus identify the Berry curvature from the imaginary part of the two-band contribution before integrating over momentum. Polarization followed by two integrations by parts gives Eq.~\eqref{eq:bcq}.

\subsection{Contribution linear in the relaxation time}\label{sm:directtau1}

Table~\ref{tab:directtau1} gives the coefficients of the $k=-1$ contributions from the four finite-broadening terms before we introduce the metric and the BCP.
\begingroup
\footnotesize
\setlength{\tabcolsep}{3pt}
\renewcommand{\arraystretch}{1.22}
\begin{longtable}{@{}ccccccccc@{}}
\caption[Coefficients at order $\tau$]{Contributions to the coefficient at order $\tau$ ($k=-1$) from the individual diagrams, using the conventions of Table~\ref{tab:directhigher}. Products whose total coefficient vanishes are also included.}\label{tab:directtau1}\\
\toprule
$\ell_{\rm c}$ & $r$ & $M$ & $d$ & $dc_F$ & $dc_{21}$ & $dc_{12}$ & $dc_C$ & $d\sum_\alpha c_\alpha$\\\midrule\endfirsthead
\caption[]{(Continued.)}\\
\toprule
$\ell_{\rm c}$ & $r$ & $M$ & $d$ & $dc_F$ & $dc_{21}$ & $dc_{12}$ & $dc_C$ & $d\sum_\alpha c_\alpha$\\\midrule\endhead
\bottomrule\endfoot
$0$ & $3$ & $j_{0}y_{0}$ & $24$ & $0$ & $0$ & $0$ & $1$ & $1$\\
$0$ & $4$ & $h_{0}x_{0}y_{0}$ & $96$ & $0$ & $1$ & $3$ & $0$ & $4$\\
$2$ & $1$ & $A_{01}A_{10}x_{0}y_{0}$ & $p^{2}$ & $- 4$ & $4$ & $0$ & $0$ & $0$\\
$2$ & $1$ & $A_{01}A_{10}x_{0}y_{1}$ & $p^{2}$ & $- 1$ & $0$ & $0$ & $0$ & $- 1$\\
$2$ & $1$ & $A_{01}A_{10}x_{1}y_{0}$ & $p^{2}$ & $5$ & $- 4$ & $0$ & $0$ & $1$\\
$2$ & $1$ & $A_{01}B_{10}x_{0}^{2}$ & $p^{2}$ & $- 6$ & $4$ & $0$ & $0$ & $- 2$\\
$2$ & $1$ & $A_{01}B_{10}x_{0}x_{1}$ & $p^{2}$ & $6$ & $- 4$ & $0$ & $0$ & $2$\\
$2$ & $1$ & $A_{01}K_{10}y_{0}$ & $p$ & $0$ & $- 2$ & $0$ & $0$ & $- 2$\\
$2$ & $1$ & $B_{01}K_{10}x_{0}$ & $p$ & $0$ & $- 2$ & $0$ & $0$ & $- 2$\\
$2$ & $2$ & $A_{01}A_{10}x_{0}y_{0}$ & $2 p$ & $- 6$ & $3$ & $1$ & $0$ & $- 2$\\
$2$ & $2$ & $A_{01}A_{10}x_{1}y_{0}$ & $2 p$ & $4$ & $- 3$ & $- 1$ & $0$ & $0$\\
$2$ & $2$ & $A_{01}B_{10}h_{0}$ & $4$ & $0$ & $- 1$ & $1$ & $0$ & $0$\\
$2$ & $2$ & $A_{01}K_{10}y_{0}$ & $4$ & $0$ & $- 3$ & $- 1$ & $0$ & $- 4$\\
$2$ & $3$ & $A_{01}A_{10}x_{0}y_{0}$ & $4$ & $- 3$ & $1$ & $1$ & $- 1$ & $- 2$\\
$2$ & $3$ & $A_{01}A_{10}x_{1}y_{0}$ & $4$ & $1$ & $- 1$ & $- 1$ & $1$ & $0$\\
$2$ & $3$ & $A_{01}K_{10}y_{0}$ & $8$ & $0$ & $- p$ & $- p$ & $2 p$ & $0$\\
$2$ & $4$ & $A_{01}A_{10}x_{0}y_{0}$ & $48$ & $- 4 p$ & $p$ & $3 p$ & $0$ & $0$\\
$3$ & $1$ & $A_{01}A_{12}A_{20}y_{0}$ & $p^{2} q^{2}$ & $- 4 p^{3} + 2 p^{2} q - 2 p q^{2} + 4 q^{3}$ & $4 p^{3} - 2 p^{2} q + 2 p q^{2} - 4 q^{3}$ & $0$ & $0$ & $0$\\
$3$ & $1$ & $A_{01}A_{12}B_{20}x_{0}$ & $p q^{2}$ & $- 4 p^{2} + 2 p q + 2 q^{2}$ & $4 p^{2} - 2 p q$ & $0$ & $0$ & $2 q^{2}$\\
$3$ & $1$ & $A_{01}B_{12}A_{20}x_{0}$ & $p q$ & $2 p - 2 q$ & $0$ & $0$ & $0$ & $2 p - 2 q$\\
$3$ & $2$ & $A_{01}A_{12}A_{20}y_{0}$ & $2 p q$ & $- 4 p^{2} + 4 q^{2}$ & $3 p^{2} - 3 q^{2}$ & $p^{2} - q^{2}$ & $0$ & $0$\\
$3$ & $3$ & $A_{01}A_{12}A_{20}y_{0}$ & $8$ & $- 4 p + 4 q$ & $3 p - 3 q$ & $3 p - 3 q$ & $- 2 p + 2 q$ & $0$\\
$4$ & $2$ & $A_{01}A_{10}A_{01}B_{10}$ & $2$ & $0$ & $- p$ & $p$ & $0$ & $0$\\
$4$ & $2$ & $A_{01}A_{10}A_{02}B_{20}$ & $2$ & $0$ & $- p$ & $p$ & $0$ & $0$\\
\end{longtable}
\endgroup

At $k=-1$, the terms depending only on the band dispersion come from the subleading diagonal residues. The remaining contributions have two or three connection factors. To exhibit the extraction, consider $f_n''y_n\Real(A_{nm}K_{mn})$. It arises from $Y_{nn}Z_{nm}X_{mn}$ and $Y_{nn}X_{nm}Z_{mn}$, using the $i\Delta_{nm}K_{nm}$ part of the second-order contact vertex. At the pole associated with the reference band, Eq.~\eqref{eq:directresidue} gives $R_{-1,2}(H^{21}_{nnm};n)=3/(8\Delta_{nm}^2)$ and $R_{-1,2}(H^{12}_{nnm};n)=1/(8\Delta_{nm}^2)$. Multiplying by the vertex gap product $\Delta_{nm}^2$ and the lifetime projection $-2\Real$ gives $-3/4$ and $-1/4$, respectively. Their sum is $-1$. For the coefficient of $f_n'''y_nx_n|A_{nm}|^2$, the square, the two triangles, and the bubble give, in the same normalization,
\begin{equation}
-\frac34+\frac14+\frac14-\frac14=-\frac12.
\label{eq:directmetricexample}
\end{equation}
We obtain both examples by inserting the geometric vertices.

For the second example, the four contributions can be traced directly to the scalar residue lists. At fixed $m\ne n$, put $p_m=\eps_m-\eps_n=-\Delta_{nm}$ and denote the coefficients of $y_nx_n|A_{nm}|^2$ in $\mathcal L^{(-1,2;\alpha)}_{n,3}$ by $c_\alpha$. Inserting the degree-two terms at finite broadening, one finds
\begin{align}
c_F={}&-4p_m^2\big[R_{-1,3}(F_{nnmn};n)+R_{-1,3}(F_{nnnm};n)\big]\nonumber\\
={}&-4p_m^2\left(\frac{1}{32p_m^2}+\frac{5}{32p_m^2}\right)=-\frac34,\nonumber\\
c_{21}={}&-2\big[2p_mR_{-1,3}(H^{21}_{nnn};n)-2p_mR_{-1,3}(H^{21}_{nnm};n)\big]=\frac14,\nonumber\\
c_{12}={}&-2\big[2p_mR_{-1,3}(H^{12}_{nnn};n)-2p_mR_{-1,3}(H^{12}_{nnm};n)\big]=\frac14,\nonumber\\
c_C={}&-\frac23(-6)R_{-1,3}(C_{nn};n)=-\frac14.
\label{eq:directmetricresidues}
\end{align}
The diagonal triangle residues vanish, the off-diagonal triangle residues equal $1/(16p_m)$, and the diagonal bubble residue equals $-1/16$. The factor $-6$ in the bubble is the coefficient of $x_n|A_{nm}|^2$ in $(W_2)_{nn}$ [Eq.~\eqref{eq:directWentries}]. In both triangles the factor $2p_m$ comes from $(Z_2)_{nn}$, and $-2p_m$ comes from the dispersion-difference term of $(Z_1)_{nm}$ combined with $(X_1)_{mn}$ (or the reversed vertex ordering). The resulting sum is Eq.~\eqref{eq:directmetricexample}. The two structures that combine to give the QMH term thus emerge separately from the finite-broadening kernel.

For the general collected coefficient, let $p_m=\eps_m-\eps_n=-\Delta_{nm}$ for any intermediate label $m$ (and analogously $p_l,p_t$), $\delta x_m=x_n-x_m$, $\delta y_m=y_n-y_m$ (so $\partial_\xi p_m=-\delta x_m$ and $\partial_a p_m=-\delta y_m$), and define the off-diagonal commutator of the two connection components by
\begin{equation}
M_{ij}=\sum_{l\ne i,j}(B_{il}A_{lj}-A_{il}B_{lj}),\quad i\ne j,\qquad M_{ii}=0.
\label{eq:directcomm}
\end{equation}
The matrix $M$ is the off-diagonal part of $[B,A]$, with the two diagonal connections excluded. Collecting the rows of the coefficient list with a common degree gives all nonzero coefficients before Brillouin-zone integration. For the terms depending only on the band dispersion,
\begin{align}
\mathcal L^{(-1,0)}_{n,3}&=\frac{y_nj_n}{24},\qquad \mathcal L^{(-1,0)}_{n,4}=\frac{y_nx_nh_n}{24}.
\label{eq:directtau1degree0}
\end{align}
For two connections,
\begin{align}
\mathcal L^{(-1,2)}_{n,1}={}&\sum_{m\ne n}\left[-\frac{2y_n}{p_m}\Real(A_{nm}K_{mn})-\frac{2x_n}{p_m}\Real(B_{nm}K_{mn})\right.\nonumber\\
&\left.\hspace{11mm}+\frac{x_n\delta y_m-y_n\delta x_m}{p_m^2}|A_{nm}|^2-\frac{2x_n\delta x_m}{p_m^2}\Real(B_{nm}A_{mn})\right],\nonumber\\
\mathcal L^{(-1,2)}_{n,2}={}&y_n\sum_{m\ne n}\left[-\frac{x_n}{p_m}|A_{nm}|^2-\Real(A_{nm}K_{mn})\right],\nonumber\\
\mathcal L^{(-1,2)}_{n,3}={}&-\frac{y_nx_n}{2}\sum_{m\ne n}|A_{nm}|^2.
\label{eq:directtau1degree2}
\end{align}
For three connections, the only surviving derivative order is $r=1$,
\begin{align}
\mathcal L^{(-1,3)}_{n,1}&=-2x_n\sum_{m\ne n}\frac{\Imag(M_{nm}A_{mn})}{p_m}.
\label{eq:directtau1degree3}
\end{align}
At $k=-1$, the degree-four terms cancel separately for the two repeated-band products in the coefficient list, $-p/2$ from the first triangle and $p/2$ from the second. Terms with four distinct labels have no negative Laurent powers. All omitted $(\ell_{\rm c},r)$ combinations are zero, including $\mathcal L^{(-1,4)}_{n,r}=0$. Combining the degree-resolved results gives
\begin{equation}
\mathcal L^{(-1)}_{n,r}=\mathcal L^{(-1,0)}_{n,r}+\mathcal L^{(-1,2)}_{n,r}+\mathcal L^{(-1,3)}_{n,r}.
\label{eq:directtau1raw}
\end{equation}
The degree-three result in Eq.~\eqref{eq:directtau1degree3} follows by collecting the two types of closed three-band paths. For distinct $n,m,l$, the coefficient of $x_n\Imag(A_{nm}A_{ml}B_{ln})$ is $2/p_m$ (ordered $m,l$), and that of $x_n\Imag(A_{nm}B_{ml}A_{ln})$ is $2(1/p_l-1/p_m)$ when each conjugate pair is counted once. For example, the first path receives $2/p_m+2/p_l-4p_m/p_l^2$ from the square and $-2/p_l+4p_m/p_l^2$ from the triangle with weight $H^{21}$. The other two ordered vertex products give zero, so the sum of all four contributions is $2/p_m$. These two paths are precisely the expansion of $-2x_n\Imag(M_{nm}A_{mn})/p_m$ summed over $m$. No three-band path has been omitted.

Equation~\eqref{eq:directtau1degree2} displays unweighted and inverse-gap-weighted pair sums. They identify the quantum metric and Berry-connection polarizability of Sec.~\ref{sec:tau1}, namely
\begin{equation}
\mathcal G^n_{\xi\xi}=\sum_{m\ne n}|A_{nm}|^2,\qquad \widetilde{\mathcal G}^n_{\xi\xi}=-2\sum_{m\ne n}\frac{|A_{nm}|^2}{p_m},\qquad \widetilde{\mathcal G}^n_{a\xi}=-2\sum_{m\ne n}\frac{\Real(B_{nm}A_{mn})}{p_m}.
\label{eq:directmetric}
\end{equation}
In particular, the unweighted connection derivative in $\mathcal L^{(-1)}_{n,2}$ is $-y_n\partial_\xi \mathcal G^n_{\xi\xi}/2$. The inverse-gap-weighted terms in $\mathcal L^{(-1)}_{n,1}$ have the structure of first derivatives of $\widetilde{\mathcal G}$. To combine the terms involving the output connection, use the off-diagonal Maurer--Cartan identity~\eqref{eq:tau0matchMC},
\begin{equation}
D_a A_{nm}-D_\xi B_{nm}=iM_{nm}.
\label{eq:directMC}
\end{equation}
Applying the product rule to the three tensors in Eq.~\eqref{eq:directmetric} gives
\begin{align}
\frac12\partial_\xi \widetilde{\mathcal G}^n_{\xi\xi}={}&\sum_{m\ne n}\left[-\frac{2\Real(A_{nm}K_{mn})}{p_m}-\frac{\delta x_m|A_{nm}|^2}{p_m^2}\right],\nonumber\\
\partial_\xi \widetilde{\mathcal G}^n_{a\xi}-\frac12\partial_a\widetilde{\mathcal G}^n_{\xi\xi}={}&\sum_{m\ne n}\left[-\frac{2\Real(B_{nm}K_{mn})+2\Imag(M_{nm}A_{mn})}{p_m}\right.\nonumber\\
&\left.\hspace{16mm}-\frac{2\delta x_m\Real(B_{nm}A_{mn})-\delta y_m|A_{nm}|^2}{p_m^2}\right].
\label{eq:directBCPgrad}
\end{align}
The commutator supplies the intermediate-band term needed to turn the connection derivatives into derivatives of the BCP. At this order in the lifetime, it plays the same role as the combination of covariant derivatives and three-connection products in the second-order theory. Substitution into Eq.~\eqref{eq:directtau1raw} gives the geometric coefficient before Brillouin-zone integration,
\begin{align}
\sum_r f_n^{(r)}\mathcal L^{(-1)}_{n,r}={}\frac{y_n}{24}\partial_\xi(h_nf_n^{(3)})-\frac{y_n}{2}\partial_\xi(\mathcal G^n_{\xi\xi}f_n^{(2)})+\frac{y_n}{2}\partial_\xi(\widetilde{\mathcal G}^n_{\xi\xi}f_n^{(1)})+(\partial_\xi f_n)\left(\partial_\xi \widetilde{\mathcal G}^n_{a\xi}-\frac12\partial_a\widetilde{\mathcal G}^n_{\xi\xi}\right).
\label{eq:directtau1geom}
\end{align}
The organization into total derivatives follows from the relative coefficients of $f_n^{(r)}$ in the direct result. The first two terms show how the dispersion-dependent kinetic correction and the quantum metric--Hessian contribution arise. The product rule combines successive energy derivatives of the Fermi function, and integration by parts over the BZ transfers the directional derivative to $y_n$. Explicitly,
\begin{align}
\BZ\sum_r f_n^{(r)}\mathcal L^{(-1)}_{n,r}=\BZ\left[-\frac{1}{24}u^n_{a\xi}h_nf_n^{(3)}+\frac12u^n_{a\xi}\mathcal G^n_{\xi\xi}f_n^{(2)}-\frac12u^n_{a\xi}\widetilde{\mathcal G}^n_{\xi\xi}f_n^{(1)}\right. \left.-f_n\partial_\xi\left(\partial_\xi \widetilde{\mathcal G}^n_{a\xi}-\frac12\partial_a\widetilde{\mathcal G}^n_{\xi\xi}\right)\right].
\label{eq:directtau1int}
\end{align}
Polarization yields Eq.~\eqref{eq:tau1closure}. A second integration by parts of the term containing $\partial_a\partial_\xi \widetilde{\mathcal G}^n_{\xi\xi}$ gives Eq.~\eqref{eq:tau1closurealt}. Thus the ordinary metric, the BCP, and the kinetic correction have been identified without presupposing the integrated geometric tensor.

\subsubsection{Interpretation in terms of connection torsion}\label{sm:torsion_interpretation}
The three-band structure in Eq.~\eqref{eq:directtau1degree3} has a direct geometric interpretation. With $A_{nm}=\Acal^{nm}_{\xi}$, $B_{nm}=\Acal^{nm}_a$, and $M_{nm}$ defined in Eq.~\eqref{eq:directcomm}, the off-diagonal curl is $D_a A-D_\xi B=iM$. Since $M^\dagger=-M$, the real pair torsion defined in Eq.~\eqref{eq:torsion} satisfies
\begin{equation}
\Upsilon^{nm}_{\xi|a\xi}=\Real[-i A_{nm}M_{mn}]=\Imag(M_{nm}A_{mn}).\label{eq:directtorsionmatch}
\end{equation}
Consequently, $\mathcal L^{(-1,3)}_{n,1}=-2x_n\sum_{m\ne n}\Upsilon^{nm}_{\xi|a\xi}/p_m$, with $p_m=\varepsilon_m-\varepsilon_n$. In Appendix~\ref{app:tau1reduction} this directional imaginary-loop term cancels the real-connection and metric-gradient remainders. In the direct calculation, the same term enters the BCP derivative through Eq.~\eqref{eq:directBCPgrad}. Both derivations use the Maurer--Cartan identity for the complete frame and agree after symmetrizing the field indices and integrating by parts in momentum space. Thus both retain the three-band loop. Even in a two-band system the antisymmetric real-connection remainder need not vanish on its own. The metric and the inverse-gap-weighted metric include all partner bands~\cite{Ahn2022Riemannian,JankowskiSlager2024PRL,Avdoshkin2025Multistate}.

\subsection{Relaxation-time-independent contribution}
\label{sm:directtau0}

The projection at $k=0$ is imaginary for even connection degree and real for odd connection degree, with the signs prescribed after Eq.~\eqref{eq:directresidue}. Closed products involving four distinct bands first contribute at this order. We first collect terms involving derivatives of the Fermi function and then those proportional to the undifferentiated Fermi function.

\subsubsection{Terms involving derivatives of the Fermi function}

Table~\ref{tab:directtau0positive} gives the coefficient list for $r>0$.
\begingroup
\footnotesize
\setlength{\tabcolsep}{3pt}
\renewcommand{\arraystretch}{1.22}
\begin{longtable}{@{}ccccccccc@{}}
\caption[Coefficients at order $\tau^0$ ($r>0$)]{Contributions to the coefficient at order $\tau^0$ ($k=0$) involving derivatives of the Fermi function ($r>0$), using the conventions of Table~\ref{tab:directhigher}.}\label{tab:directtau0positive}\\
\toprule
$\ell_{\rm c}$ & $r$ & $M$ & $d$ & $dc_F$ & $dc_{21}$ & $dc_{12}$ & $dc_C$ & $d\sum_\alpha c_\alpha$\\\midrule\endfirsthead
\caption[]{(Continued.)}\\
\toprule
$\ell_{\rm c}$ & $r$ & $M$ & $d$ & $dc_F$ & $dc_{21}$ & $dc_{12}$ & $dc_C$ & $d\sum_\alpha c_\alpha$\\\midrule\endhead
\bottomrule\endfoot
$2$ & $1$ & $A_{01}K_{10}y_{0}$ & $p^{2}$ & $0$ & $- 2$ & $0$ & $0$ & $- 2$\\
$2$ & $2$ & $A_{01}K_{10}y_{0}$ & $p$ & $0$ & $- 1$ & $0$ & $0$ & $- 1$\\
$2$ & $3$ & $A_{01}B_{10}h_{0}$ & $24$ & $0$ & $1$ & $1$ & $0$ & $2$\\
$2$ & $3$ & $A_{01}K_{10}y_{0}$ & $24$ & $0$ & $- 5$ & $1$ & $0$ & $- 4$\\
$2$ & $4$ & $A_{01}K_{10}y_{0}$ & $64$ & $0$ & $- p$ & $p$ & $0$ & $0$\\
$3$ & $1$ & $A_{01}A_{12}A_{20}y_{0}$ & $p^{3} q^{3}$ & $\begin{gathered}- 4 p^{4} + 2 p^{3} q + 4 p^{2} q^{2} + 2 p q^{3}- 4 q^{4}\end{gathered}$ & $4 p^{4} - 2 p^{3} q - 2 p q^{3} + 4 q^{4}$ & $0$ & $0$ & $4 p^{2} q^{2}$\\
$3$ & $2$ & $A_{01}A_{12}A_{20}y_{0}$ & $p^{2} q^{2}$ & $- 2 p^{3} + 2 p^{2} q + 2 p q^{2} - 2 q^{3}$ & $2 p^{3} - p^{2} q - p q^{2} + 2 q^{3}$ & $0$ & $0$ & $p^{2} q + p q^{2}$\\
$3$ & $3$ & $A_{01}A_{12}A_{20}y_{0}$ & $12 p q$ & $- 4 \left(p - q\right)^{2}$ & $5 p^{2} - 5 p q + 5 q^{2}$ & $- p^{2} + p q - q^{2}$ & $0$ & $4 p q$\\
$3$ & $4$ & $A_{01}A_{12}A_{20}y_{0}$ & $64$ & $0$ & $p + q$ & $- p - q$ & $0$ & $0$\\
$4$ & $1$ & $A_{01}A_{10}A_{01}B_{10}$ & $p$ & $- 2$ & $0$ & $0$ & $0$ & $- 2$\\
$4$ & $1$ & $A_{01}A_{10}A_{02}B_{20}$ & $p$ & $- 2$ & $0$ & $0$ & $0$ & $- 2$\\
$4$ & $2$ & $A_{01}A_{10}A_{01}B_{10}$ & $1$ & $- 1$ & $0$ & $0$ & $0$ & $- 1$\\
$4$ & $2$ & $A_{01}A_{10}A_{02}B_{20}$ & $1$ & $- 1$ & $0$ & $0$ & $0$ & $- 1$\\
$4$ & $3$ & $A_{01}A_{10}A_{01}B_{10}$ & $12$ & $- 2 p$ & $p$ & $p$ & $0$ & $0$\\
$4$ & $3$ & $A_{01}A_{10}A_{02}B_{20}$ & $12$ & $- 2 p$ & $p$ & $p$ & $0$ & $0$\\
\end{longtable}
\endgroup

For $r=1,2,3$, the two-connection terms involving $K$ and the three-connection terms occur with three different gap weights. For example, at $r=1$ the coefficient of $y_n\Imag(A_{nm}K_{mn})$ is $-2/p_m^2$ and originates from $H^{21}$. The coefficient of $y_n\Real(A_{nm}A_{ml}A_{ln})$ for distinct $n,m,l$, with conjugate partners counted once, comes from the sum
\begin{align}
F:\quad &-\frac{4p_l}{p_m^3}+\frac{2}{p_m^2}+\frac{4}{p_mp_l}+\frac{2}{p_l^2}-\frac{4p_m}{p_l^3},\nonumber\\
H^{21}:\quad &\frac{4p_l}{p_m^3}-\frac{2}{p_m^2}-\frac{2}{p_l^2}+\frac{4p_m}{p_l^3}.
\end{align}
The other two vertex products give zero, so the sum is $4/(p_mp_l)$. This calculation fixes the relative pair and three-band weights of the second-order connection contribution. Define the ordered three-band product $T_{nml}=A_{nm}A_{ml}A_{ln}$ for distinct $n,m,l$. The prime on the ordered sum $\sum_{m,l}'$ excludes $n$ and requires $m\ne l$. The unprimed double sums allow $m=l$. From the degree-two rows of the coefficient list,
\begin{align}
\mathcal L^{(0,2)}_{n,1}&=-2y_n\sum_{m\ne n}\frac{\Imag(A_{nm}K_{mn})}{p_m^2},\nonumber\\
\mathcal L^{(0,2)}_{n,2}&=-y_n\sum_{m\ne n}\frac{\Imag(A_{nm}K_{mn})}{p_m},\nonumber\\
\mathcal L^{(0,2)}_{n,3}&=-\frac{y_n}{6}\sum_{m\ne n}\Imag(A_{nm}K_{mn})+\frac{h_n}{12}\sum_{m\ne n}\Imag(A_{nm}B_{mn}).
\label{eq:directtau0rpositive2}
\end{align}
The three-connection coefficients are
\begin{align}
\mathcal L^{(0,3)}_{n,1}&=2y_n\sum_{m,l}'\frac{\Real T_{nml}}{p_mp_l},\qquad
\mathcal L^{(0,3)}_{n,2}=y_n\sum_{m,l}'\frac{\Real T_{nml}}{p_m},\nonumber\\
\mathcal L^{(0,3)}_{n,3}&=\frac{y_n}{6}\sum_{m,l}'\Real T_{nml}.
\label{eq:directtau0rpositive3}
\end{align}
Finally, the degree-four rows yield
\begin{align}
\mathcal L^{(0,4)}_{n,1}&=-2\sum_{m,l\ne n}\frac{\Imag(A_{nm}B_{mn})|A_{nl}|^2}{p_l},\nonumber\\
\mathcal L^{(0,4)}_{n,2}&=-\sum_{m,l\ne n}\Imag(A_{nm}B_{mn})|A_{nl}|^2,\qquad \mathcal L^{(0,4)}_{n,3}=0.
\label{eq:directtau0rpositive4}
\end{align}
The $\ell_{\rm c}=0$ part is zero because the diagonal vertices are real and the finite contour phase is imaginary. The two quartic rows with $r=3$ cancel with coefficients $-p/6+p/12+p/12=0$, while the $r=4$ rows in degrees two and three cancel between the triangle orderings. The remaining possibilities at $r=5,6$ already vanish after projection and collection within each ordered vertex product. We thus determine all positive derivative orders before identifying the geometric tensors.
\begin{align}
\mathcal L^{(0)}_{n,r}&=\mathcal L^{(0,2)}_{n,r}+\mathcal L^{(0,3)}_{n,r}+\mathcal L^{(0,4)}_{n,r},\quad r=1,2,3,\nonumber\\
\mathcal L^{(0,\ell_{\rm c})}_{n,r}&=0,\quad r=4,5,6,\quad \ell_{\rm c}=0,2,3,4.
\label{eq:directtau0rpositive}
\end{align}

The coefficients $\mathcal L^{(0)}_{n,r}$ are the directional contractions $L^{(0)}_{n,r;a;\xi\xi\xi}$ of the fully indexed coefficients in Appendix~\ref{app:tau0reduction}.
The repeated appearance of the combination $-\Imag(A_{nm}K_{mn})$ identifies the two-band symplectic connection $\Gam^{nm,\mathrm{cyc}}_{\xi\xi\xi}$, while $\Real T_{nml}=\mathcal R^{nml,\mathrm{cyc}}_{\xi\xi\xi}$ is the real three-band connection product. The weights of the two- and three-connection terms in Eqs.~\eqref{eq:directtau0rpositive2} and \eqref{eq:directtau0rpositive3} suggest defining the same sums with zero, one, and two inverse-gap factors,
\begin{align}
C^n_{\xi\xi\xi}&=-\sum_{m\ne n}\Imag(A_{nm}K_{mn})+\sum_{m,l}'\Real T_{nml},\nonumber\\
L^n_{\xi\xi\xi}&=\sum_{m\ne n}\frac{\Imag(A_{nm}K_{mn})}{p_m}-\frac12\sum_{m,l}'\left(\frac1{p_m}+\frac1{p_l}\right)\Real T_{nml},\nonumber\\
\mathcal P^n_{\xi|\xi\xi}&=3\left[-\sum_{m\ne n}\frac{\Imag(A_{nm}K_{mn})}{p_m^2}+\sum_{m,l}'\frac{\Real T_{nml}}{p_mp_l}\right].
\label{eq:directweighted}
\end{align}
The symmetrized inverse-gap weight in $L$ follows because $T_{nlm}=T_{nml}^*$. These are the directional forms of Eqs.~\eqref{eq:tau0matchC}--\eqref{eq:tau0matchP}, obtained here from the weights of the direct expansion. The degree-four double sums in Eq.~\eqref{eq:directtau0rpositive4} factor into ordinary metric, BCP, and curvature sums as defined in Eq.~\eqref{eq:directmetric} and after Eq.~\eqref{eq:directtau2raw}. Therefore
\begin{align}
\mathcal L^{(0)}_{n,1}&=\frac23y_n\mathcal P^n_{\xi|\xi\xi}+\frac12\Omega^n_{a\xi}\widetilde{\mathcal G}^n_{\xi\xi},\nonumber\\
\mathcal L^{(0)}_{n,2}&=-y_nL^n_{\xi\xi\xi}-\frac12\Omega^n_{a\xi}\mathcal G^n_{\xi\xi},\nonumber\\
\mathcal L^{(0)}_{n,3}&=\frac16y_nC^n_{\xi\xi\xi}+\frac1{24}\Omega^n_{a\xi}h_n.
\label{eq:directtau0positivegeom}
\end{align}
In particular, the three gap weights and the curvature products are fixed before the coefficient of the undifferentiated Fermi function is considered.

\subsubsection{Terms proportional to the undifferentiated Fermi function}

Table~\ref{tab:directtau0zero} lists all coefficients of the undifferentiated Fermi function. Separate columns give the contributions from the four ordered vertex products, using the same normalization as above. Longer polynomials span several lines. The derivative order is $r=0$ throughout.
\begingroup
\small
\setlength{\tabcolsep}{3pt}
\renewcommand{\arraystretch}{1.22}
\begin{longtable}{@{}cccccccc@{}}
\caption[Coefficients at order $\tau^0$ ($r=0$)]{Contributions to the coefficient at order $\tau^0$ ($k=0$) proportional to the undifferentiated Fermi function ($r=0$). The columns follow Table~\ref{tab:directhigher}, with the derivative order $r$ omitted and all contributions involving two, three, and four Berry-connection factors retained.}\label{tab:directtau0zero}\\
\toprule
$\mathclap{\ell_{\rm c}}$ & $M$ & $d$ & $dc_F$ & $dc_{21}$ & $dc_{12}$ & $dc_C$ & $d\sum_\alpha c_\alpha$\\
\midrule
\endfirsthead
\caption[]{(Continued.)}\\
\toprule
$\mathclap{\ell_{\rm c}}$ & $M$ & $d$ & $dc_F$ & $dc_{21}$ & $dc_{12}$ & $dc_C$ & $d\sum_\alpha c_\alpha$\\
\midrule
\endhead
\bottomrule
\endfoot
\bottomrule
\endlastfoot
$2$ & $A_{01}B_{10}h_{0}$ & $p^{3}$ & $0$ & $0$ & $8$ & $- 6$ & $2$\\
$2$ & $A_{01}B_{10}h_{1}$ & $p^{3}$ & $0$ & $- 8$ & $0$ & $6$ & $- 2$\\
$2$ & $A_{01}B_{10}x_{0}^{2}$ & $p^{4}$ & $30$ & $- 24$ & $0$ & $0$ & $6$\\
$2$ & $A_{01}B_{10}x_{0}x_{1}$ & $p^{4}$ & $- 60$ & $24$ & $24$ & $0$ & $- 12$\\
$2$ & $A_{01}B_{10}x_{1}^{2}$ & $p^{4}$ & $30$ & $0$ & $- 24$ & $0$ & $6$\\
$2$ & $A_{01}K_{10}y_{0}$ & $p^{3}$ & $0$ & $0$ & $2$ & $0$ & $2$\\
$2$ & $A_{01}K_{10}y_{1}$ & $p^{3}$ & $0$ & $- 2$ & $0$ & $0$ & $- 2$\\
$2$ & $B_{01}K_{10}x_{0}$ & $p^{3}$ & $0$ & $- 12$ & $0$ & $6$ & $- 6$\\
$2$ & $B_{01}K_{10}x_{1}$ & $p^{3}$ & $0$ & $0$ & $12$ & $- 6$ & $6$\\
$2$ & $B_{01}J_{10}$ & $p^{2}$ & $0$ & $0$ & $0$ & $- 2$ & $- 2$\\
\midrule
$3$ & $A_{01}A_{12}A_{20}y_{0}$ & $p^{4} q^{4}$ & $\begin{gathered}4 p^{5} - 2 p^{4} q\\- 2 p^{3} q^{2}- 2 p^{2} q^{3}\\- 2 p q^{4} + 4 q^{5}\end{gathered}$ & $0$ & $\begin{gathered}- 4 p^{5} + 2 p^{4} q\\+ 2 p q^{4} - 4 q^{5}\end{gathered}$ & $0$ & $\begin{gathered}- 2 p^{3} q^{2} - 2 p^{2} q^{3}\end{gathered}$\\
\addlinespace[8pt]
$3$ & $A_{01}A_{12}A_{20}y_{1}$ & $p^{4} q$ & $\begin{gathered}2 p^{2} + 2 p q - 4 q^{2}\end{gathered}$ & $- 2 p q + 4 q^{2}$ & $0$ & $0$ & $2 p^{2}$\\
\addlinespace[8pt]
$3$ & $A_{01}A_{12}B_{20}x_{0}$ & $p^{3} q^{4}$ & $\begin{gathered}- 24 p^{4} + 6 p^{3} q+ 6 p^{2} q^{2}\\+ 6 p q^{3} + 6 q^{4}\end{gathered}$ & $\begin{gathered}24 p^{4} - 12 p^{3} q\end{gathered}$ & $\begin{gathered}12 p^{3} q - 4 p^{2} q^{2}\\- 4 p q^{3} - 4 q^{4}\end{gathered}$ & $- 6 p^{3} q$ & $\begin{gathered}2 p^{2} q^{2}\\+ 2 p q^{3} + 2 q^{4}\end{gathered}$\\
\addlinespace[8pt]
$3$ & $A_{01}A_{12}B_{20}x_{1}$ & $p^{3} q^{3}$ & $\begin{gathered}12 p^{3} - 6 p q^{2} - 6 q^{3}\end{gathered}$ & $- 12 p^{3} - 4 p^{2} q$ & $\begin{gathered}- 12 p^{3} + 4 p^{2} q\\+ 4 p q^{2} + 4 q^{3}\end{gathered}$ & $12 p^{3}$ & $- 2 p q^{2} - 2 q^{3}$\\
\addlinespace[8pt]
$3$ & $A_{01}A_{12}B_{20}x_{2}$ & $p q^{4}$ & $\begin{gathered}24 p^{2} - 18 p q - 6 q^{2}\end{gathered}$ & $12 p q + 4 q^{2}$ & $- 24 p^{2} + 12 p q$ & $- 6 p q$ & $- 2 q^{2}$\\
\addlinespace[8pt]
$3$ & $A_{01}B_{12}A_{20}x_{0}$ & $p^{3} q^{3}$ & $\begin{gathered}- 6 p^{3} + 6 p^{2} q\\+ 6 p q^{2} - 6 q^{3}\end{gathered}$ & $\begin{gathered}4 p^{3} - 4 p^{2} q\\- 4 p q^{2} + 4 q^{3}\end{gathered}$ & $0$ & $0$ & $\begin{gathered}- 2 p^{3} + 2 p^{2} q\\+ 2 p q^{2} - 2 q^{3}\end{gathered}$\\
\addlinespace[8pt]
$3$ & $A_{01}B_{12}A_{20}x_{1}$ & $p^{3} q$ & $- 6 p + 6 q$ & $4 p - 4 q$ & $0$ & $0$ & $- 2 p + 2 q$\\
$3$ & $A_{01}B_{12}K_{20}$ & $p q^{2}$ & $0$ & $- 2 p + 2 q$ & $0$ & $0$ & $- 2 p + 2 q$\\
$3$ & $A_{01}K_{12}B_{20}$ & $p q^{3}$ & $0$ & $\begin{gathered}- 6 p^{2} + 4 p q + 2 q^{2}\end{gathered}$ & $0$ & $6 p^{2} - 4 p q$ & $2 q^{2}$\\
\addlinespace[8pt]
$3$ & $B_{01}A_{12}K_{20}$ & $p^{3} q^{2}$ & $0$ & $0$ & $\begin{gathered}2 p^{3} + 2 p^{2} q\\+ 2 p q^{2} - 6 q^{3}\end{gathered}$ & $- 2 p q^{2} + 6 q^{3}$ & $2 p^{3} + 2 p^{2} q$\\
\midrule
$4$ & $A_{01}A_{10}A_{01}B_{10}$ & $p^{2}$ & $- 20$ & $16$ & $16$ & $- 8$ & $4$\\
$4$ & $A_{01}A_{10}A_{02}B_{20}$ & $p^{2} q^{3}$ & $\begin{gathered}- 16 p^{3} - 6 p^{2} q + 2 q^{3}\end{gathered}$ & $\begin{gathered}6 p^{3} + 8 p^{2} q + 2 p q^{2}\end{gathered}$ & $16 p^{3}$ & $- 6 p^{3} - 2 p^{2} q$ & $2 p q^{2} + 2 q^{3}$\\
$4$ & $A_{01}A_{12}B_{21}A_{10}$ & $p^{2} q^{3}$ & $\begin{gathered}- 4 p^{3} + 6 p^{2} q - 2 q^{3}\end{gathered}$ & $\begin{gathered}4 p^{3} - 6 p^{2} q + 2 p q^{2}\end{gathered}$ & $0$ & $0$ & $2 p q^{2} - 2 q^{3}$\\
\addlinespace[8pt]
$4$ & $A_{01}A_{12}A_{21}B_{10}$ & $p^{3} q^{3}$ & $\begin{gathered}4 p^{4} + 2 p^{3} q\\- 22 p q^{3} + 16 q^{4}\end{gathered}$ & $16 p q^{3} - 16 q^{4}$ & $\begin{gathered}- 4 p^{4} - 2 p^{3} q - 2 p^{2} q^{2}\\+ 14 p q^{3} - 6 q^{4}\end{gathered}$ & $- 8 p q^{3} + 6 q^{4}$ & $- 2 p^{2} q^{2}$\\
\addlinespace[8pt]
$4$ & $A_{01}A_{12}A_{23}B_{30}$ & $p q^{3} s^{3}$ & $\begin{gathered}- 2 \left(p - q\right)  \left(q - s\right) \\ \times \left(\begin{gathered}6 p q^{2}+4 p q s\\+2 p s^{2}+2 q^{2}s +q s^{2}\end{gathered}\right)\end{gathered}$ & $\begin{gathered}2 q^{3} \left(3 p + s\right) \\\times \left(p - 2 q + s\right)\end{gathered}$ & $\begin{gathered}2 p \left(2 p - q\right) \left(q - s\right) \\\times \left(\begin{gathered}3 q^{2}+2 q s + s^{2} \end{gathered}\right)\end{gathered}$ & $\begin{gathered}- 2 p q^{3} \\\times \left(3 p - 3 q + s\right)\end{gathered}$ & $- 2 q^{2} s^{3}$\\*
\addlinespace[8pt]
$4$ & $A_{01}A_{12}B_{23}A_{30}$ & $p q^{3} s$ & $\begin{gathered}2 \left(p - q\right)  \left(2 p + q\right) \\ \times \left(q - s\right)\end{gathered}$ & $\begin{gathered}- 4 p^{2} q + 4 p^{2} s\\+ 2 p q^{2} - 2 p q s\end{gathered}$ & $0$ & $0$ & $- 2 q^{3} + 2 q^{2} s$\\*
\end{longtable}
\endgroup

The remaining coefficient $\mathcal L^{(0)}_{n,0}$ receives contributions of connection degrees $\ell_{\rm c}=2,3,4$. The term with the highest derivative is particularly simple to extract. For the bubble, $Y_{nm}W_{mn}$ contains $p_m^2B_{nm}J_{mn}$ from the $[\eps,S^{[2]}]$ part of $W$. The advanced pole of $C_{nm}$ has residue $-6\ff(\eps_n+\eta)/(2\eta-p_m)^4$. Its finite coefficient proportional to $f_n$ is $-6/p_m^4$, and the reversed weight has no advanced pole at $n$. The result including the bubble factor is $-2\Imag(B_{nm}J_{mn})/p_m^2$. This calculation fixes the coefficient of the second derivative of the connection in the momentum-resolved kernel.

Set $\delta h_m=h_n-h_m$. The complete degree-two coefficient obtained by the same residue expansion is
\begin{align}
\mathcal L^{(0,2)}_{n,0}={}&\sum_{m\ne n}\left[\left(\frac{6\delta x_m^2}{p_m^4}+\frac{2\delta h_m}{p_m^3}\right)\Imag(A_{nm}B_{mn})+\frac{2\delta y_m}{p_m^3}\Imag(A_{nm}K_{mn})\right.\nonumber\\
&\left.\hspace{10mm}-\frac{6\delta x_m}{p_m^3}\Imag(B_{nm}K_{mn})-\frac{2}{p_m^2}\Imag(B_{nm}J_{mn})\right].
\label{eq:directtau0pair}
\end{align}
Differentiating pair-resolved connection products generates the same difference of dispersion derivatives and the same powers of the inverse gaps. We still need to include the terms with three and four connections.

For the degree-three coefficient, we define the symmetric insertion of the output index into the three-band product and the six terms obtained by differentiating one input connection along the field direction,
\begin{align}
T^a_{nml}&=B_{nm}A_{ml}A_{ln}+A_{nm}B_{ml}A_{ln}+A_{nm}A_{ml}B_{ln},\nonumber\\
T^{a,1}_{nml}&=B_{nm}K_{ml}A_{ln}+B_{nm}A_{ml}K_{ln}+K_{nm}B_{ml}A_{ln}\nonumber\\
&\quad+A_{nm}B_{ml}K_{ln}+K_{nm}A_{ml}B_{ln}+A_{nm}K_{ml}B_{ln}.
\label{eq:directTinsert}
\end{align}
For $w_{ml}=1/(p_mp_l)$, the product rule for the two gaps gives
\begin{align}
w^x_{ml}&=-\frac{\delta x_m}{p_m^2p_l}-\frac{\delta x_l}{p_mp_l^2}=-\partial_\xi w_{ml},\nonumber\\
w^y_{ml}&=-\frac{\delta y_m}{p_m^2p_l}-\frac{\delta y_l}{p_mp_l^2}=-\partial_a w_{ml}.
\end{align}
Direct residue collection gives the complete degree-three coefficient
\begin{align}
\mathcal L^{(0,3)}_{n,0}={}&\sum_{m\ne n}\left[-\frac{2\delta x_m}{p_m^3}\Real(A_{nm}M_{mn})+\frac{2}{p_m^2}\Real(M_{nm}K_{mn})\right]\nonumber\\
&+\sum_{m,l}'\left[w^y_{ml}\Real T_{nml}-w^x_{ml}\Real T^a_{nml}+w_{ml}\Real T^{a,1}_{nml}\right].
\label{eq:directtau0triple}
\end{align}
For example, the coefficient of $\Real(A_{nm}A_{ml}B_{ln})$, with the reference band at the first position, is $2\delta x_m/p_m^3-2w^x_{ml}$ when the conjugate partner is counted once. The first term is the $-A_{ml}B_{ln}$ contribution to $M_{mn}$, whereas the second is the gap term of the output-inserted three-band product, including the reversed path. The coefficient of $\Real(A_{nm}B_{ml}K_{ln})$ in the same convention is $2w_{ml}-2/p_l^2$. The first part comes from $T^{a,1}$ and the second from $M_{nm}K_{mn}$ with the appropriate relabeling. The remaining degree-three terms follow from the three possible placements of the output connection and of the differentiated input connection.

At degree four, we group closed paths according to whether they contain a repeated label or four distinct labels. In particular, for distinct $n,m,l,t$ the direct coefficients of the two independent oriented four-band products are
\begin{align}
\Imag(A_{nm}A_{ml}A_{lt}B_{tn}):\quad &-\frac{2}{p_mp_l},\nonumber\\
\Imag(A_{nm}A_{ml}B_{lt}A_{tn}):\quad &\frac{2}{p_mp_l}-\frac{2}{p_mp_t},
\label{eq:directfourband}
\end{align}
with their conjugate partners included in the displayed coefficients. For example, the square contributes to the second product with coefficient
\begin{equation*}
\frac{2}{p_mp_l}-\frac{2}{p_mp_t}+\frac{2}{p_l^2}-\frac{2}{p_lp_t}-\frac{4p_m}{p_l^3}+\frac{4p_m}{p_l^2p_t},
\end{equation*}
and $H^{21}$ contributes with coefficient $-2/p_l^2+2/(p_lp_t)+4p_m/p_l^3-4p_m/(p_l^2p_t)$. The other two vertex products give zero. Thus the second line of Eq.~\eqref{eq:directfourband} follows from their sum. Neither line generally vanishes.

For repeated labels, the nonzero quartic coefficients are combinations of $|A_{nm}|^2\Imag(A_{nl}B_{ln})$, $|A_{nm}|^2\Imag(A_{ml}B_{lm})$, and $|A_{ml}|^2\Imag(A_{nm}B_{mn})$. For $l\ne n,m$, their respective coefficients are $2/p_m^2+2/(p_mp_l)$, $-2/p_m^2+2/(p_mp_l)$, and $-2/(p_mp_l)$, while the coefficient of $|A_{nm}|^2\Imag(A_{nm}B_{mn})$ is $4/p_m^2$. The off-diagonal commutator in Eq.~\eqref{eq:directcomm} combines the results for repeated and distinct labels,
\begin{align}
\mathcal L^{(0,4)}_{n,0}={}&\sum_{m\ne n}\frac{|A_{nm}|^2}{p_m^2}(\Omega^n_{a\xi}-\Omega^m_{a\xi}) +\sum_{m,l}'w_{ml}\Imag(M_{nm}A_{ml}A_{ln}+A_{nm}M_{ml}A_{ln}+A_{nm}A_{ml}M_{ln}).
\label{eq:directtau0four}
\end{align}
To see the grouping, expand the curvature difference using $\Omega^i_{a\xi}=2\sum_{j\ne i}\Imag(A_{ij}B_{ji})$. Its $j=m$ and $j=n$ terms combine to give the repeated-pair coefficient $4/p_m^2$. The remaining curvature terms supply $2/p_m^2$ and $-2/p_m^2$ in the first two repeated-label coefficients. Inserting the two terms of $M$ in each of the three positions of the last line supplies the remaining mixed-gap factors, including both four-band coefficients in Eq.~\eqref{eq:directfourband}. This identifies the two contributions involving four Berry-connection factors directly from the residue calculation. Together, Eqs.~\eqref{eq:directtau0pair}, \eqref{eq:directtau0triple}, and \eqref{eq:directtau0four} specify the complete coefficient of the undifferentiated Fermi function,
\begin{equation}
\mathcal L^{(0)}_{n,0}=\mathcal L^{(0,2)}_{n,0}+\mathcal L^{(0,3)}_{n,0}+\mathcal L^{(0,4)}_{n,0}.
\label{eq:directtau0sum}
\end{equation}

\subsubsection{Total-derivative representation of the undifferentiated Fermi-function terms}

We now combine the terms involving derivatives of the Fermi function in Eq.~\eqref{eq:directtau0positivegeom} with the coefficient of the undifferentiated Fermi function in Eq.~\eqref{eq:directtau0sum}. The lifetime-independent conductivity becomes
\begin{align*}
\Kcal^{(0)}_{a;\xi\xi\xi}
=\sum_n\BZ\Big\{&
f_n\left(\mathcal L^{(0,2)}_{n,0}
+\mathcal L^{(0,3)}_{n,0}
+\mathcal L^{(0,4)}_{n,0}\right)\\
&+y_n\left(
\frac23 f_n'\mathcal P^n_{\xi|\xi\xi}
-f_n''L^n_{\xi\xi\xi}
+\frac16 f_n'''C^n_{\xi\xi\xi}
\right)
+\Omega^n_{a\xi}\left(
\frac12 f_n'\widetilde{\mathcal G}^n_{\xi\xi}
-\frac12 f_n''\mathcal G^n_{\xi\xi}
+\frac1{24}f_n'''h_n
\right)
\Big\}.
\end{align*}
Before integrating over the Brillouin zone, we examine the three coefficients of $f_n$ in the first line. The tensors already identified from the derivatives of the Fermi function suggest that we can write these coefficients as derivatives of gauge-invariant connection products.

In particular, the positional-shift tensor obtained in Eq.~\eqref{eq:directweighted} has the directional form
\begin{equation*}
-\frac13\mathcal P^n_{\xi|\xi\xi}
=\sum_{m\ne n}\frac{\Imag(A_{nm}K_{mn})}{p_m^2}
-\sum_{m,l}'w_{ml}\Real T_{nml},
\qquad w_{ml}=\frac{1}{p_mp_l}.
\end{equation*}
The derivatives of the inverse-gap factors appearing here generate precisely the types of denominators found in the direct two- and three-connection coefficients. We therefore test whether the coefficient of the undifferentiated Fermi function can be written as
\begin{equation*}
\mathcal L^{(0)}_{n,0}
=\partial_\xi t^n_{a;\xi\xi}
+\partial_a \zeta^n_{\xi\xi\xi}.
\end{equation*}
To test this representation against the independently calculated coefficients, we construct $t^n_{a;\xi\xi}$ and $\zeta^n_{\xi\xi\xi}$ by considering the three-band and two-band contributions separately.

\paragraph*{Contributions involving three distinct bands.}

Consider first the terms in the second line of Eq.~\eqref{eq:directtau0triple}, namely
\begin{equation*}
\sum_{m,l}'\left[
w^y_{ml}\Real T_{nml}
-w^x_{ml}\Real T^a_{nml}
+w_{ml}\Real T^{a,1}_{nml}
\right].
\end{equation*}
Since $w^y_{ml}=-\partial_a w_{ml}$ and $w^x_{ml}=-\partial_\xi w_{ml}$, the first two terms are naturally generated by
\begin{equation*}
\partial_\xi\sum_{m,l}'w_{ml}\Real T^a_{nml}
-\partial_a\sum_{m,l}'w_{ml}\Real T_{nml}.
\end{equation*}
Furthermore, differentiating the input connections in $T^a_{nml}$ along $\xi$ generates precisely the six terms constituting $T^{a,1}_{nml}$ in Eq.~\eqref{eq:directTinsert}. Thus the three terms of the direct coefficient suggest the same derivative structure.

The remaining terms generated by these derivatives involve $D_\xi B$ and $D_a A$. Their difference is determined by the off-diagonal Maurer--Cartan identity~\eqref{eq:directMC},
\begin{equation*}
D_\xi B_{ij}-D_a A_{ij}
=-iM_{ij}.
\end{equation*}
Each differentiated product contains three connections. The commutator $M$ replaces one differentiated connection by a product of two, bringing the total to four. The product rule gives
\begin{align}
&\partial_\xi\sum_{m,l}'w_{ml}\Real T^a_{nml}
-\partial_a\sum_{m,l}'w_{ml}\Real T_{nml}\nonumber\\
&=\sum_{m,l}'\left[
-w^x_{ml}\Real T^a_{nml}
+w^y_{ml}\Real T_{nml}
+w_{ml}\Real T^{a,1}_{nml}
\right]\nonumber\\
&\quad+\sum_{m,l}'w_{ml}\Imag(
M_{nm}A_{ml}A_{ln}
+A_{nm}M_{ml}A_{ln}
+A_{nm}A_{ml}M_{ln}).
\label{eq:directTderivative}
\end{align}
The first sum reproduces the second line of Eq.~\eqref{eq:directtau0triple}, while the second sum reproduces the second line of Eq.~\eqref{eq:directtau0four}. In particular, differentiating the three-band connection products generates all contributions involving four distinct bands.

This accounts for the three-band part of the derivative representation. To complete the comparison with the direct calculation, we still need to recover the two-connection coefficient in Eq.~\eqref{eq:directtau0pair}, the first line of the three-connection coefficient in Eq.~\eqref{eq:directtau0triple}, and the curvature difference in Eq.~\eqref{eq:directtau0four}.

\paragraph*{Two-band contributions: terms with the highest derivatives.}

We now examine the remaining terms involving two distinct bands. For convenience, write
\begin{equation*}
b_m=\Imag(A_{nm}B_{mn}),\qquad
c_m=\Imag(B_{nm}K_{mn}),\qquad
d_m=\Imag(A_{nm}K_{mn}).
\end{equation*}
In this notation, the contribution of a single pair to the degree-two coefficient in Eq.~\eqref{eq:directtau0pair} is
\begin{align*}
\left(\frac{6\delta x_m^2}{p_m^4}
+\frac{2\delta h_m}{p_m^3}\right)b_m
+\frac{2\delta y_m}{p_m^3}d_m
-\frac{6\delta x_m}{p_m^3}c_m
-\frac{2}{p_m^2}\Imag(B_{nm}J_{mn}).
\end{align*}
To reconstruct the derivative form, we start with the highest derivatives of the connections and band energies.

The term containing $J=D_\xi K$ suggests taking a directional derivative of the corresponding product containing $K$. Indeed,
\begin{equation*}
\partial_\xi c_m
=\Imag[(D_\xi B)_{nm}K_{mn}]
+\Imag(B_{nm}J_{mn}).
\end{equation*}
Consequently, the term
\begin{equation*}
-\frac{2}{p_m^2}\Imag(B_{nm}J_{mn})
\end{equation*}
in the direct coefficient is generated by differentiating $-2c_m/p_m^2$ along $\xi$.

Similarly, the terms containing the first and second directional derivatives of the gap satisfy
\begin{equation*}
\partial_\xi\left(\frac{2\delta x_m}{p_m^3}\right)
=\frac{6\delta x_m^2}{p_m^4}
+\frac{2\delta h_m}{p_m^3}.
\end{equation*}
The corresponding part of the direct coefficient is therefore generated by differentiating $2\delta x_m b_m/p_m^3$.

These observations suggest the following candidate for the two-band contribution to $t^n_{a;\xi\xi}$,
\begin{equation*}
t_m^{\mathrm{trial}}
=-\frac{2c_m}{p_m^2}
+\frac{2\delta x_m b_m}{p_m^3}.
\end{equation*}
By construction, its directional derivative reproduces the terms containing $J$, $\delta h_m$, and $\delta x_m^2$. It also generates additional terms through the product rule, which must be compared with the remaining direct coefficients.

The term containing the output derivative of the gap, on the other hand, is
\begin{equation*}
\frac{2\delta y_m}{p_m^3}d_m.
\end{equation*}
Since
\begin{equation*}
\partial_a\frac{1}{p_m^2}
=\frac{2\delta y_m}{p_m^3},
\end{equation*}
it is natural to introduce
\begin{equation*}
\zeta_m=\frac{d_m}{p_m^2}.
\end{equation*}
The derivatives of the Fermi function independently yield the same two-band contribution to $-\mathcal P^n_{\xi|\xi\xi}/3$. Thus the direct gap-derivative term and the independently identified positional-shift tensor suggest the same choice of $\zeta_m$.

\paragraph*{Two-band contributions: mixed derivatives.}

To identify the terms still missing from the trial expression for $t_m$, we evaluate the output derivative of $\zeta_m$,
\begin{align*}
\partial_a \zeta_m
={}&\frac{2\delta y_m}{p_m^3}d_m + \frac{1}{p_m^2}
\Imag\left[
(D_a A)_{nm}K_{mn}
+A_{nm}(D_a K)_{mn}
\right].
\end{align*}
The first term agrees with the direct coefficient. The second line, however, contains the mixed connection derivative
\begin{equation*}
\frac{1}{p_m^2}
\Imag[A_{nm}(D_aD_\xi A)_{mn}],
\end{equation*}
which is not explicitly present in the direct two-connection coefficient.

To cancel this mixed second derivative, we add to $t_m^{\mathrm{trial}}$ a term containing $D_a A$,
\begin{equation*}
\delta t_m
=-\frac{\Imag[A_{nm}(D_a A)_{mn}]}{p_m^2}.
\end{equation*}
Its directional derivative generates
\begin{equation*}
-\frac{1}{p_m^2}
\Imag[A_{nm}(D_\xi D_a A)_{mn}],
\end{equation*}
together with terms containing only first derivatives of the connections and gaps. The two mixed second derivatives now combine into a commutator:
\begin{align*}
&\frac{1}{p_m^2}
\Imag\left[
A_{nm}
\left(
D_aD_\xi-D_\xi D_a
\right)A_{mn}
\right]
=\frac{1}{p_m^2}
\Imag[A_{nm}([D_a,D_\xi]A)_{mn}].
\end{align*}
The full matrix covariant derivative is flat, whereas the diagonal phase-covariant derivative can have nonzero curvature. Since
\begin{equation*}
\partial_a\Acal^{ii}_{\xi}-\partial_\xi\Acal^{ii}_a
=\Omega^i_{a\xi},
\end{equation*}
its commutator satisfies
\begin{equation}
[D_a,D_\xi]M_{ij}
=-i(\Omega^i_{a\xi}-\Omega^j_{a\xi})M_{ij}.
\label{eq:directphasecurv}
\end{equation}
Applying this identity to the mixed derivative above gives
\begin{equation*}
\frac{1}{p_m^2}
\Imag[A_{nm}([D_a,D_\xi]A)_{mn}]
=\frac{|A_{nm}|^2}{p_m^2}
(\Omega^n_{a\xi}-\Omega^m_{a\xi}).
\end{equation*}
The correction that cancels the mixed second derivative thus generates the last four-connection contribution, the pair-resolved curvature difference in Eq.~\eqref{eq:directtau0four}.

Combining the trial expression and its correction, we arrive at the pair quantities
\begin{align}
t_m&=t_m^{\mathrm{trial}}+\delta t_m 
= -\frac{2c_m+\Imag[A_{nm}(D_a A)_{mn}]}{p_m^2}
+\frac{2\delta x_m b_m}{p_m^3},\nonumber\\
\zeta_m&=\frac{d_m}{p_m^2}.
\label{eq:directpairprimitives}
\end{align}
Each term in these expressions follows from the derivative structure of the independently calculated coefficients. We now verify that differentiation reproduces all remaining terms, including those with three connections.

\paragraph*{Two-band contributions: remaining terms.}

To evaluate $\partial_\xi t_m+\partial_a \zeta_m$, we first differentiate the two-band Berry-curvature product,
\begin{equation*}
\partial_\xi b_m
=-c_m+\Imag[A_{nm}(D_\xi B)_{mn}].
\end{equation*}
The terms containing $D_a A$ and $D_\xi B$ can be combined using the Maurer--Cartan identity. In particular, the terms arising from the first derivatives of the connection products give
\begin{align*}
\frac{2}{p_m^2}
\Imag[(D_a A-D_\xi B)_{nm}K_{mn}] 
= \frac{2}{p_m^2}
\Real(M_{nm}K_{mn}),
\end{align*}
while the terms involving the derivative of the inverse-gap factors give
\begin{align*}
-\frac{2\delta x_m}{p_m^3}
\Imag[A_{nm}(D_a A-D_\xi B)_{mn}]
=-\frac{2\delta x_m}{p_m^3}
\Real(A_{nm}M_{mn}).
\end{align*}
These are exactly the two remaining terms of the degree-three coefficient in Eq.~\eqref{eq:directtau0triple}.

Collecting all terms generated by the product rule and the two commutator identities, we obtain
\begin{align}
\partial_\xi t_m+\partial_a \zeta_m
={}&\left(\frac{6\delta x_m^2}{p_m^4}
+\frac{2\delta h_m}{p_m^3}\right)b_m
+\frac{2\delta y_m}{p_m^3}d_m -\frac{6\delta x_m}{p_m^3}c_m \nonumber \\
&-\frac{2}{p_m^2}\Imag(B_{nm}J_{mn})
-\frac{2\delta x_m}{p_m^3}
\Real(A_{nm}M_{mn})
+\frac{2}{p_m^2}\Real(M_{nm}K_{mn})
+\frac{|A_{nm}|^2}{p_m^2}
(\Omega^n_{a\xi}-\Omega^m_{a\xi}).
\label{eq:directpairderivative}
\end{align}
The first two lines reproduce the entire degree-two coefficient in Eq.~\eqref{eq:directtau0pair}. The third line reproduces the first line of the degree-three coefficient in Eq.~\eqref{eq:directtau0triple}, and the last line reproduces the curvature-difference term in Eq.~\eqref{eq:directtau0four}. This accounts for all remaining coefficients without introducing additional connection products.

\paragraph*{Identification of the geometric tensors.}

Combining the derivatives of the three-band products in Eq.~\eqref{eq:directTderivative} with those of the pair products in Eq.~\eqref{eq:directpairderivative}, we obtain
\begin{align}
\mathcal L^{(0)}_{n,0}
&=\mathcal L^{(0,2)}_{n,0}
+\mathcal L^{(0,3)}_{n,0}
+\mathcal L^{(0,4)}_{n,0} 
=\partial_\xi t^n_{a;\xi\xi} +\partial_a \zeta^n_{\xi\xi\xi},\nonumber\\
t^n_{a;\xi\xi}
&=\sum_{m\ne n}t_m
+\sum_{m,l}'w_{ml}\Real T^a_{nml},\nonumber\\
\zeta^n_{\xi\xi\xi}
&=\sum_{m\ne n}\zeta_m
-\sum_{m,l}'w_{ml}\Real T_{nml}.
\label{eq:directdivergence}
\end{align}
The collected residues thus establish the derivative representation proposed at the beginning of this subsection.

We now relate both quantities to the band-geometric tensors. We recognize $\zeta^n_{\xi\xi\xi}$ from Eq.~\eqref{eq:directweighted},
\begin{align*}
\zeta^n_{\xi\xi\xi}
&=\sum_{m\ne n}\frac{\Imag(A_{nm}K_{mn})}{p_m^2}
-\sum_{m,l}'w_{ml}\Real T_{nml} =-\frac13\mathcal P^n_{\xi|\xi\xi}.
\end{align*}
The quantity $t^n_{a;\xi\xi}$ contains one output index $a$ instead of an input index $\xi$. This suggests comparing it with the corresponding component of the positional-shift tensor, $\mathcal P^n_{a|\xi\xi}$. Polarizing the three connection factors of $\mathcal P^n_{\xi|\xi\xi}$ in Eq.~\eqref{eq:directweighted} gives
\begin{align*}
\mathcal P^n_{a|\xi\xi}
={}&-\sum_{m\ne n}\frac{1}{p_m^2}
\Imag\left[
B_{nm}K_{mn}
+A_{nm}(D_a A)_{mn}
+A_{nm}(D_\xi B)_{mn}
\right]\\
&+\sum_{m,l}'w_{ml}\Real T^a_{nml}.
\end{align*}
In particular, the three-band contribution agrees exactly with that of $t^n_{a;\xi\xi}$. The difference between the two expressions therefore involves only band pairs,
\begin{align*}
t^n_{a;\xi\xi}-\mathcal P^n_{a|\xi\xi}
={}&\sum_{m\ne n}\left[
\frac{-c_m+\Imag[A_{nm}(D_\xi B)_{mn}]}{p_m^2}
+\frac{2\delta x_m b_m}{p_m^3}
\right]\\
={}&\sum_{m\ne n}\left[
\frac{\partial_\xi b_m}{p_m^2}
+b_m\partial_\xi\frac{1}{p_m^2}
\right]\\
={}&\partial_\xi\sum_{m\ne n}\frac{b_m}{p_m^2}.
\end{align*}
The quantity inside the last derivative is half the inverse-gap-squared Berry curvature,
\begin{equation*}
\widetilde\Omega^n_{a\xi}
=2\sum_{m\ne n}\frac{\Imag(A_{nm}B_{mn})}{p_m^2}.
\end{equation*}
Consequently, the two quantities reconstructed from the direct coefficient are identified as
\begin{align*}
t^n_{a;\xi\xi}
&=\mathcal P^n_{a|\xi\xi}
+\frac12\partial_\xi\widetilde\Omega^n_{a\xi},\\
\zeta^n_{\xi\xi\xi}
&=-\frac13\mathcal P^n_{\xi|\xi\xi}.
\end{align*}
Substituting these expressions into Eq.~\eqref{eq:directdivergence} gives the geometric form of the complete coefficient of the undifferentiated Fermi function,
\begin{equation}
\mathcal L^{(0)}_{n,0}
=\partial_\xi\mathcal P^n_{a|\xi\xi}
-\frac13\partial_a\mathcal P^n_{\xi|\xi\xi}
+\frac12\partial_\xi^2\widetilde\Omega^n_{a\xi}.
\label{eq:directtau0r0geom}
\end{equation}
The positional-shift tensor has precisely the gap weights obtained independently from the derivatives of the Fermi function. The additional inverse-gap-squared curvature arises from the difference between the reconstructed contribution involving two distinct bands and the polarized positional-shift tensor.

Equations~\eqref{eq:directtau0positivegeom} and \eqref{eq:directtau0r0geom} now determine all coefficients of the conductivity before Brillouin-zone integration,
\begin{align*}
\Kcal^{(0)}_{a;\xi\xi\xi}
=\sum_n\BZ\Bigg\{&
f_n\left(
\partial_\xi\mathcal P^n_{a|\xi\xi}
-\frac13\partial_a\mathcal P^n_{\xi|\xi\xi}
+\frac12\partial_\xi^2\widetilde\Omega^n_{a\xi}
\right)\\
&+y_n\left(
\frac23f_n'\mathcal P^n_{\xi|\xi\xi}
-f_n''L^n_{\xi\xi\xi}
+\frac16f_n'''C^n_{\xi\xi\xi}
\right)\\
&+\Omega^n_{a\xi}\left(
\frac12f_n'\widetilde{\mathcal G}^n_{\xi\xi}
-\frac12f_n''\mathcal G^n_{\xi\xi}
+\frac1{24}f_n'''h_n
\right)
\Bigg\}.
\end{align*}
The lifetime-independent coefficient is now expressed entirely in derivatives and products of band-geometric tensors. These account for all terms with two, three, or four connections before BZ integration by parts. We next use the periodicity of the BZ to combine terms weighted by the occupation and its derivatives.

\subsubsection{Integration by parts over the Brillouin zone}

Equations~\eqref{eq:directtau0positivegeom} and \eqref{eq:directtau0r0geom} give the complete finite Laurent coefficient before Brillouin-zone integration. Under periodic BZ integration, the positional-shift terms combine as
\begin{align}
&\BZ\left[f_n\left(\partial_\xi\mathcal P^n_{a|\xi\xi}-\frac13\partial_a\mathcal P^n_{\xi|\xi\xi}\right)+\frac23f_n'y_n\mathcal P^n_{\xi|\xi\xi}\right] =\BZ f_n(\partial_\xi\mathcal P^n_{a|\xi\xi}-\partial_a\mathcal P^n_{\xi|\xi\xi}).
\end{align}
For the weighted curvature, two integrations by parts give $\BZ f_n\partial_\xi^2\widetilde\Omega^n_{a\xi}=\BZ\widetilde\Omega^n_{a\xi}(f_n''x_n^2+f_n'h_n)$. The two remaining velocity-weighted connection terms satisfy $-\BZ f_n''y_nL^n_{\xi\xi\xi}=\BZ f_n'\partial_aL^n_{\xi\xi\xi}$ and $\BZ f_n'''y_n C^n_{\xi\xi\xi}/6=-\BZ f_n''\partial_a C^n_{\xi\xi\xi}/6$. Consequently
\begin{align}
\Kcal^{(0)}_{a;\xi\xi\xi}=\sum_n\BZ\Big\{&f_n(\partial_\xi\mathcal P^n_{a|\xi\xi}-\partial_a\mathcal P^n_{\xi|\xi\xi})+\frac12\widetilde\Omega^n_{a\xi}(f_n''x_n^2+f_n'h_n)\nonumber\\
&+\Omega^n_{a\xi}\left(\frac12f_n'\widetilde{\mathcal G}^n_{\xi\xi}-\frac12f_n''\mathcal G^n_{\xi\xi}+\frac1{24}f_n'''h_n\right)+f_n'\partial_aL^n_{\xi\xi\xi}-\frac16f_n''\partial_a C^n_{\xi\xi\xi}\Big\}.
\label{eq:directtau0final}
\end{align}
We restore the input-symmetric Cartesian tensor using Eq.~\eqref{eq:tau1polarization} and obtain Eq.~\eqref{eq:tau0geometric}. The four-connection products contribute through the curvature commutator and derivatives of three-band products before Brillouin-zone integration. Thus no independent four-band tensor is needed. As a check, we reverse the calculation below, expressing the geometric tensors in terms of Hamiltonian derivatives and comparing coefficients.

\clearpage
\section{Single-band and two-band limits}\label{app:singleband}
\subsection{Single-band conductivity}
We derive the single-band result of Sec.~\ref{sec:singleband_main} directly from the exact steady state of a band coupled to a scalar reservoir~\cite{Han2013,Shibata2026}. This derivation and the numerical test below are independent of the third-order band kernel. Let $q_E=-eE_x/\hbar$ for the dc field $E_x$ and denote the instantaneous crystal wave vector by $k$. At a time $u$ before observation, the crystal wave vector was $k-q_Eu$. For the scalar retarded propagator coupled to the field-independent reservoir of Sec.~II, the stationary occupation obtained from $G^<=G^{\mathrm R}\Sigma^<G^{\mathrm A}$ is
\begin{align*}
n(k)&=2\gamma\int_{-\infty}^{\infty}\frac{d\epsilon}{2\pi} \ff(\epsilon)\left|\mathcal J(k,\epsilon;q_E)\right|^2,\\
\mathcal J(k,\epsilon;q_E)&=\frac{1}{\hbar}\int_0^\infty ds\,\exp\left[-\frac{\gamma s}{\hbar}+\frac{i\epsilon s}{\hbar}-\frac{i}{\hbar}\int_0^sdu\,\varepsilon_{k-q_Eu}\right].
\end{align*}
At finite $\gamma$ the transient due to the initial occupation has decayed. We expand $n(k)=\sum_{r\ge0}q_E^r\nu_r(k)$ and $\mathcal J=\sum_{r\ge0}q_E^r\mathcal J_r$. With $\mathcal D_\epsilon=\gamma+i(\varepsilon_k-\epsilon)$, $x=\partial_k\varepsilon_k$, $h=\partial_k^2\varepsilon_k$, and $j_k=\partial_k^3\varepsilon_k$, the expansion of the scalar time-evolution amplitude gives
\begin{align*}
\mathcal J_0&=\mathcal D_\epsilon^{-1},\\
\mathcal J_1&=i\hbar x \mathcal D_\epsilon^{-3},\\
\mathcal J_2&=\hbar^2\left(-ih\mathcal D_\epsilon^{-4}-3x^2\mathcal D_\epsilon^{-5}\right),\\
\mathcal J_3&=\hbar^3\left(ij_k\mathcal D_\epsilon^{-5}+10xh\mathcal D_\epsilon^{-6}-15ix^3\mathcal D_\epsilon^{-7}\right).
\end{align*}
Consequently
\begin{align*}
\nu_3(k)=4\gamma\int_{-\infty}^{\infty}\frac{d\epsilon}{2\pi} \ff(\epsilon)\operatorname{Re}\left[\mathcal J_0^*\mathcal J_3+\mathcal J_1^*\mathcal J_2\right].
\end{align*}
At fixed positive temperature, the nonpositive powers of $\gamma$ follow from the advanced poles, with the remaining thermal-pole contribution of order $\gamma$. Evaluating these residues gives
\begin{align*}
\nu_3(k)&=-\frac{\hbar^3}{8\gamma^3}\left[j_k \ff'+3xh \ff''+x^3 \ff'''\right]
+\frac{\hbar^3}{48\gamma}\left[j_k \ff'''+xh \ff^{(4)}\right]+o(1),
\end{align*}
where all Fermi derivatives are evaluated at $\varepsilon_k$. Using $\tau=\hbar/(2\gamma)$ and the chain rule, we obtain
\begin{equation}
\nu_3=-\tau^3\partial_k^3\ff(\eps_k)
+\frac{\hbar^2\tau}{24}\partial_k[\eps_k''\ff^{(3)}(\eps_k)]
+o(1),
\end{equation}
where the derivative of $\ff$ is with respect to its energy argument. Combining it with the current density $j_x=-(e/\hbar)\BZ(\partial_k\eps_k)n(k)$ and integrating by parts gives
\begin{align}
\sigma^{(3)}_{x;xxx}
&=\frac{e^4\tau^3}{\hbar^4}\BZ\ff(\eps_k)\eps_k^{(4)} 
-\frac{e^4\tau}{24\hbar^2}\BZ(\eps_k'')^2\ff^{(3)}(\eps_k)+o(1).
\end{align}
In more than one dimension, we replace $\partial_k$ by $\partial_\xi=\sum_b\xi_b\partial_b$ for the arbitrary constant input direction $\bm\xi$ of Appendix~\ref{app:tau23}, and use the polarization identity~\eqref{eq:tau1polarization}. The resulting expression, Eq.~\eqref{eq:kin}, independently checks the kinetic coefficient derived from the complete multiband Green-function kernel.

\subsubsection{Exact finite-width scalar coefficient and numerical check}\label{sec:s13-singleband}
The occupation formula above also permits a stable evaluation at finite broadening, as in the scalar-reservoir benchmark of Refs.~\cite{Shibata2026,Han2013}. Write $\kappa=k$ for the instantaneous momentum, $u_r=\partial_\kappa^r\varepsilon_\kappa$, $f_\kappa=f_{\rm F}(\varepsilon_\kappa)$, and $\int_\kappa=\int_{\rm BZ}d\kappa/(2\pi)$. The time integral $I=\hbar\mathcal J$ has the same coefficients as the amplitude above, with this overall factor. In the following formulas, $f$ denotes $f_{\rm F}$. With $s=(\varepsilon-\varepsilon_\kappa)/\gamma$, the terms proportional to $u_3$, $u_1u_2$, and $u_1^3$ are
\begin{align}
 \nu_3&=\frac{\hbar^3}{\pi}\int_{-\infty}^\infty ds\,
 f(\varepsilon_\kappa+\gamma s)
 \left[\frac{u_3}{\gamma^4}a(s)
       +\frac{u_1u_2}{\gamma^5}b(s)
       +\frac{u_1^3}{\gamma^6}c(s)\right],
 \label{eq:s13-cubic-kernels}\\
 a(s)&=\frac{8s(s^2-1)}{(1+s^2)^5},\qquad
 b(s)=\frac{18-204s^2+98s^4}{(1+s^2)^6},\qquad
 c(s)=\frac{24s(7-26s^2+7s^4)}{(1+s^2)^7}.
 \label{eq:s13-abc-kernels}
\end{align}
Using $q_E^3=-e^3E_x^3/\hbar^3$ and the definition $j_x^{(3)}=\sigma_{x;xxx}^{\mathrm{ND}}E_x^3$, which contains no factor $1/3!$, we obtain the exact third-order coefficient
\begin{equation}
 \sigma_{xxxx,\mathrm{exact}}^{\mathrm{ND}}(\gamma)
 =\frac{e^4}{\pi\hbar}\int_\kappa\int_{-\infty}^\infty ds\,
 f(\varepsilon_\kappa+\gamma s)
 \left[\frac{u_1u_3}{\gamma^4}a(s)
       +\frac{u_1^2u_2}{\gamma^5}b(s)
       +\frac{u_1^4}{\gamma^6}c(s)\right].
 \label{eq:s13-exact-raw-current}
\end{equation}
In this scalar benchmark, ND denotes the entire dispersion-only response, including the kinetic correction as well as the leading nonlinear Drude term. This coefficient is exact in $\gamma$. The current at large fields also requires higher orders in the field.

\subsubsection{Combining the kernels before the clean limit}
\label{sec:s13-kernel-reduction}
We define
\begin{align}
 q_0(s)&=\frac{s^2-1}{2(1+s^2)^4},\qquad
 w_0(s)=\frac{s(5s^2-3)}{(1+s^2)^5},
 \label{eq:s13-qw-kernels}\\
 Q_\gamma(E)&=\int_{-\infty}^{\infty}ds\,q_0(s)f(E+\gamma s),\qquad
 W_\gamma(E)=\int_{-\infty}^{\infty}ds\,w_0(s)f(E+\gamma s).
 \label{eq:s13-convolutions}
\end{align}
The subscript on $q_0$ distinguishes this kernel from the field parameter $q_E$. Direct differentiation gives
\begin{equation}
 a=w_0-q_0',\qquad b=3q_0''-w_0',\qquad c=-q_0'''.
 \label{eq:s13-kernel-identities}
\end{equation}
Using these identities and integrating by parts in $s$, we can write Eq.~\eqref{eq:s13-exact-raw-current} as
\begin{equation}
 \sigma_{xxxx,\mathrm{exact}}^{\mathrm{ND}}
 =\frac{e^4}{\pi\hbar}\int_\kappa
 \left[\frac{u_1}{\gamma^3}\partial_\kappa^3 Q_\gamma(\varepsilon_\kappa)
       +\frac{u_1}{\gamma^4}\partial_\kappa
          \{u_2W_\gamma(\varepsilon_\kappa)\}\right].
 \label{eq:s13-current-before-ibp}
\end{equation}
This follows from the chain rule, $\partial_\kappa^3 Q_\gamma=u_3Q_\gamma'+3u_1u_2Q_\gamma''+u_1^3Q_\gamma'''$ and $\partial_\kappa(u_2W_\gamma)=u_3W_\gamma+u_1u_2W_\gamma'$, where primes denote energy derivatives. Integrating by parts in $\kappa$, three times in the first term and once in the second, we obtain
\begin{equation}
 \sigma_{xxxx,\mathrm{exact}}^{\mathrm{ND}}(\gamma)
 =-\frac{e^4}{\pi\hbar}\int_\kappa
 \left[\frac{u_4}{\gamma^3}Q_\gamma(\varepsilon_\kappa)
       +\frac{u_2^2}{\gamma^4}W_\gamma(\varepsilon_\kappa)\right].
 \label{eq:s13-exact-reduced-current}
\end{equation}
No boundary terms arise because the band is periodic. Equation~\eqref{eq:s13-exact-reduced-current} gives the finite-linewidth third-order coefficient directly from the exact steady state, independently of the multiband geometric reduction.

The $\tau^3$ and $\tau$ terms and the leading finite-linewidth remainder follow from the moments (integrals over the real axis)
\begin{align}
 &\int ds\,q_0(s)=-\frac{\pi}{8},\qquad
 \int ds\,s^2q_0(s)=0,\qquad
 \int ds\,s^4q_0(s)=\frac{\pi}{8},
 \label{eq:s13-q-moments}\\
 &\int ds\,s\,w_0(s)=0,\qquad
 \int ds\,s^3w_0(s)=\frac{\pi}{8},\qquad
 \int ds\,s^5w_0(s)=\frac{5\pi}{4}.
 \label{eq:s13-w-moments}
\end{align}
Because $q_0$ is even and $w_0$ is odd, the convergent odd moments of $q_0$ and even moments of $w_0$ vanish. At fixed $T>0$, Taylor expansion of $f$ then gives
\begin{align}
 Q_\gamma(\varepsilon_\kappa)
 &=-\frac{\pi}{8}f_\kappa
   +\frac{\pi\gamma^4}{192}f_\kappa^{(4)}+o(\gamma^4),
 \label{eq:s13-Q-expansion}\\
 W_\gamma(\varepsilon_\kappa)
 &=\frac{\pi\gamma^3}{48}f_\kappa^{(3)}
   +\frac{\pi\gamma^5}{96}f_\kappa^{(5)}+o(\gamma^5).
 \label{eq:s13-W-expansion}
\end{align}
Parity alone does not explain why $\int s^2q_0$ and $\int s\,w_0$ vanish. If they were nonzero, $Q_\gamma$ would give an additional term $u_4f^{(2)}$ at order $\tau$, and $W_\gamma$ an additional term $u_2^2f^{(1)}$ at order $\tau^3$. With $\gamma=\hbar/(2\tau)$, we finally obtain
\begin{align}
 \sigma_{xxxx,\mathrm{exact}}^{\mathrm{ND}}
 &=\frac{e^4\tau^3}{\hbar^4}\int_\kappa f_\kappa u_4
   -\frac{e^4\tau}{24\hbar^2}\int_\kappa f_\kappa^{(3)}u_2^2
   +\mathcal O(\tau^{-1}),
 \label{eq:s13-cubic-lifetime-result}\\
 \sigma_{xxxx,\mathrm{exact}}^{\mathrm{ND}}
 -\sigma^{\mathrm{ND},\tau^3}_{xxxx}-\sigma^{\mathrm{ND},\tau}_{xxxx}
 &=-\frac{e^4\gamma}{\pi\hbar}\int_\kappa
 \left[\frac{\pi}{192}u_4f_\kappa^{(4)}
       +\frac{\pi}{96}u_2^2f_\kappa^{(5)}\right]+o(\gamma).
 \label{eq:s13-cubic-first-remainder}
\end{align}
Here $\sigma^{\mathrm{ND},\tau^3}_{xxxx}$ and $\sigma^{\mathrm{ND},\tau}_{xxxx}$ denote the first and second terms of Eq.~\eqref{eq:s13-cubic-lifetime-result}. The rational kernels have divergent moments at sufficiently high order. We use only convergent moments to estimate the remainder, so the estimates establish neither an all-orders expansion nor the absence of even powers of $\tau$. They require a smooth Fermi function at fixed nonzero temperature and cease to be uniform as $T\to0$.

\subsubsection{Relation to the second-order result and to occupation drift}
\label{sec:s13-second-order-comparison}
With the same conventions for the charge, spin, field factorials, and relaxation, the exact second-order calculation of Ref.~\cite{Shibata2026} gives
\begin{align}
 \sigma_{xxx}^{\mathrm{ND},\tau^2}
 &=-\frac{e^3\tau^2}{\hbar^3}\int_\kappa f_\kappa u_3,
 \label{eq:s13-second-leading}\\
 \sigma_{xxx}^{\mathrm{ND},\tau^0}
 &=-\frac{e^3}{24\hbar}\int_\kappa f_\kappa^{(2)}u_3
  =-\frac{e^3}{48\hbar}\int_\kappa f_\kappa^{(4)}u_1^3.
 \label{eq:s13-second-kinetic}
\end{align}
The nonnegative powers of $\tau$ are thus $(\tau^2,\tau^0)$ at second order and $(\tau^3,\tau)$ at third order. This comparison is made within one reservoir model and does not imply the same coefficients for other relaxation mechanisms.

The relation between the two orders is clearest in the occupation. In Ref.~\cite{Shibata2026}, the $\tau$-independent part of the $q_E^2$ coefficient is
\begin{equation}
 \left.\nu_2\right|_{\tau^0}=-\frac{\hbar^2}{24}u_2 f_\kappa^{(3)}.
 \label{eq:s13-quadratic-occupation}
\end{equation}
Expanding Eq.~\eqref{eq:s13-cubic-kernels} directly, without using this result, we obtain
\begin{equation}
 \nu_3=-\tau^3\partial_\kappa^3 f_\kappa
       +\frac{\hbar^2\tau}{24}\partial_\kappa
             (u_2f_\kappa^{(3)})+\mathcal O(\tau^{-1}).
 \label{eq:s13-cubic-occupation-expansion}
\end{equation}
The two displayed orders follow from the moments integrated over the entire real $s$ axis: $\int sa=-\pi/8$, $\int s^3a=\pi/8$, $\int s^2b=-3\pi/4$, $\int s^4b=\pi/2$, and $\int s^3c=-3\pi/4$, together with $\int b=\int sc=\int s^5c=0$. Comparing with Eq.~\eqref{eq:s13-quadratic-occupation}, and defining $\delta n^{(r)}=q_E^r\nu_r$, we find
\begin{equation}
 \left.\nu_3\right|_\tau=-\tau\partial_\kappa
       \left(\left.\nu_2\right|_{\tau^0}\right),\qquad
 \left.\delta n^{(3)}\right|_\tau
 =\frac{eE_x\tau}{\hbar}\partial_\kappa
       \left(\left.\delta n^{(2)}\right|_{\tau^0}\right).
 \label{eq:s13-one-drift-identity}
\end{equation}
A single drift step in the applied field generates the $\tau$-linear part of the third-order occupation from the $\tau$-independent part of the second-order occupation. Substituting this third-order correction into the current and integrating by parts once reproduces the second term of Eq.~\eqref{eq:s13-cubic-lifetime-result}, including its sign and the factor $1/24$.

Equation~\eqref{eq:s13-one-drift-identity} relates these particular coefficients. It does not establish a relaxation-time equation for the exact occupation. Applied to the bare Fermi function, the bare-band relaxation-time equation yields only the first term of Eq.~\eqref{eq:s13-cubic-occupation-expansion}.

In one dimension both terms are longitudinal. In several dimensions both lie in the fully symmetric part of the four-index conductivity tensor. We use the term Ohmic specifically for this projection, as in Sec.~\ref{sec:tau1} of the main text. The single-band test thus checks the sign and magnitude of the dispersion correction to the occupation. To test the quantum-metric source and the resulting QMH current, we need a multiband model. We construct its geometry in Sec.~\ref{sec:s14-exact-model-geometry} and evaluate and test the response in Sec.~\ref{sec:s15-multiband-benchmarks}.

\subsubsection{Finite-width numerical verification and reproducible evaluation}
\label{sec:s13-numerics}
\label{sec:s13-scalar-benchmark}
For the numerical test, we take the periodic scalar dispersion
\begin{equation}
 \frac{\varepsilon_k}{E_0}=-2\cos(ka)-0.4\cos(2ka),\qquad
 \frac{\mu}{E_0}=-0.60,\qquad\frac{k_{\mathrm B}T}{E_0}=0.30.
 \label{eq:s13-test-model}
\end{equation}
The model has one orbital per unit cell from the outset and involves no projection from a multiband Hilbert space. The eigenstate can therefore be taken independent of $k$, and all metrics and curvatures vanish. The model has inversion symmetry and spinless time-reversal symmetry, each of which forbids the second-order current but allows the third-order one. Let $\bar\tau=E_0\tau/\hbar$, $\gamma/E_0=1/(2\bar\tau)$, and $\sigma_{\mathrm{1D}}=e^4a^3/(\hbar E_0^2)$. The exact coefficient behaves as $\sigma_{\mathrm{exact}}/\sigma_{\mathrm{1D}}=C_3\bar\tau^3+C_1\bar\tau+\mathcal O(\bar\tau^{-1})$, with
\begin{equation}
 C_3=-1.261774983584,\qquad C_1=0.03973062023508.
 \label{eq:s13-numerical-clean-coefficients}
\end{equation}
The finite-width coefficient below is computed without using the value of $C_1$.

Subtracting the leading $\tau^3$ Drude term directly from the exact conductivity would cost significant digits. We avoid this loss of precision by defining the even and odd Fermi differences at $\delta=\gamma s$, where the argument $E$ of $F_{\mathrm e}$ and $F_{\mathrm o}$ denotes energy, not the electric field,
\begin{align}
 F_{\mathrm e}(E,\delta)
 &=f(E+\delta)+f(E-\delta)-2f(E)-\delta^2 f^{(2)}(E),
 \label{eq:s13-fermi-even-difference}\\
 F_{\mathrm o}(E,\delta)
 &=f(E+\delta)-f(E-\delta)-2\delta f^{(1)}(E).
 \label{eq:s13-fermi-odd-difference}
\end{align}
In reduced units ($E_0=a=e=\hbar=1$), the scaled residual is exactly
\begin{equation}
 D_1(\gamma)=\frac{\sigma_{\mathrm{exact}}-C_3\bar\tau^3}{\bar\tau}
 =-\frac{2}{\pi}\int_\kappa\int_0^\infty ds\,
 \left[\frac{u_4}{\gamma^2}q_0(s)F_{\mathrm e}(\varepsilon_\kappa,\gamma s)
       +\frac{u_2^2}{\gamma^3}w_0(s)F_{\mathrm o}(\varepsilon_\kappa,\gamma s)\right].
 \label{eq:s13-stable-residual}
\end{equation}
The subtracted terms $\delta^2f^{(2)}$ and $2\delta f^{(1)}$ do not change the integral because of the vanishing moments in Eqs.~\eqref{eq:s13-q-moments} and \eqref{eq:s13-w-moments}. For small $|\delta|/(k_{\mathrm B}T)$, $F_{\mathrm e}$ and $F_{\mathrm o}$ are evaluated from their Taylor series to avoid cancellation. The substitution $s=\tan\theta$ maps the positive real axis onto $0<\theta<\pi/2$. A periodic momentum grid and Gauss--Legendre quadrature in $\theta$ give
\begin{center}
\begin{tabular}{ccc}
\toprule
$\gamma/E_0$ & $D_1$ & $D_1-C_1$\\
\midrule
0.040 & 0.03975014236 & $1.9522\times10^{-5}$\\
0.020 & 0.03973602446 & $5.4042\times10^{-6}$\\
0.010 & 0.03973203799 & $1.4178\times10^{-6}$\\
0.006 & 0.03973114031 & $5.2008\times10^{-7}$\\
0.004 & 0.03973085354 & $2.3331\times10^{-7}$\\
0.002 & 0.03973067910 & $5.8868\times10^{-8}$\\
\bottomrule
\end{tabular}
\end{center}
The table uses $1024$ momentum points and $1024$ quadrature nodes. At $\gamma/E_0=0.004$, doubling either number changes $D_1$ by less than $2\times10^{-15}$.

As $\gamma/E_0\to0$, $D_1-C_1$ approaches the $(\gamma/E_0)^2$ law implied by Eq.~\eqref{eq:s13-cubic-first-remainder}, with the coefficient $-2\int_\kappa[u_4f^{(4)}_\kappa/192+u_2^2f^{(5)}_\kappa/96]\simeq1.485\times10^{-2}$. A quadratic fit in $(\gamma/E_0)^2$ through the three smallest widths gives $C_{1,\mathrm{extrap}}=0.03973062056$, a relative deviation of about $8\times10^{-9}$ from $C_1$. The small deviation reflects how smoothly these data vary with width. It gives no general error bound. The table reports the finite-width error at each point.

\begin{figure}[t]
\centering
\includegraphics[width=0.91\textwidth]{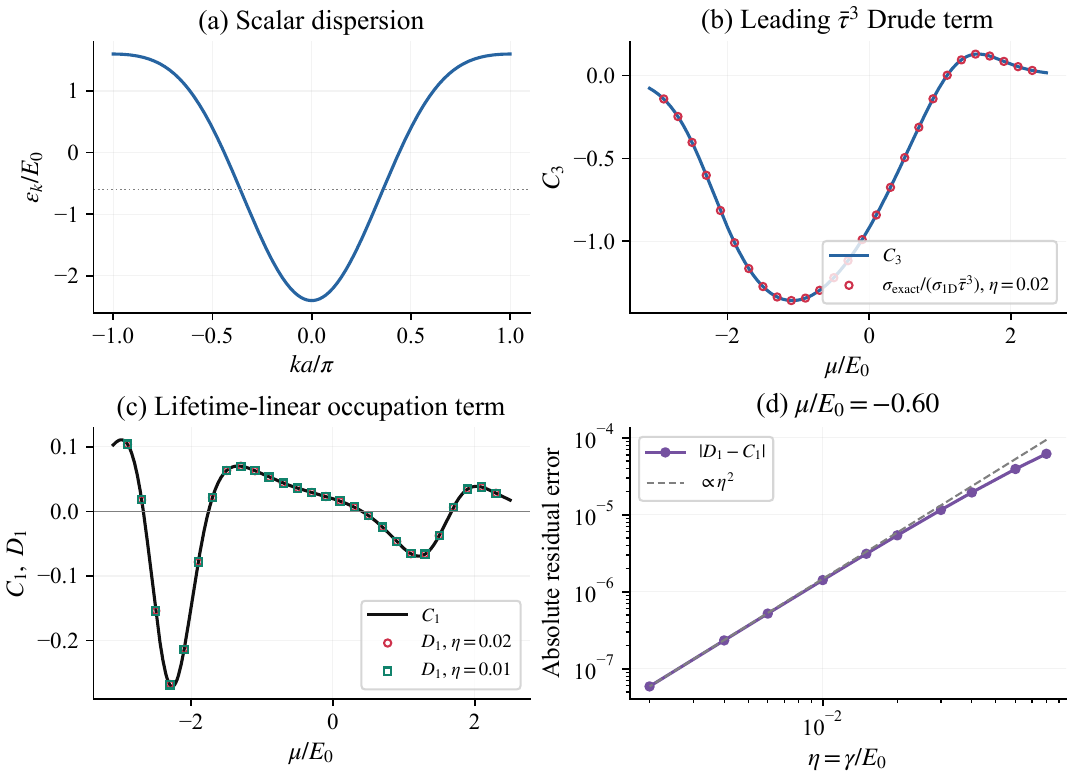}
\caption{Exact scalar-reservoir benchmark of the third-order dispersion response at $k_{\mathrm B}T/E_0=0.30$. (a) The one-orbital band of Eq.~\eqref{eq:s13-test-model}; the guide marks $\mu/E_0=-0.60$. (b) Leading coefficient $C_3$ and the finite-width value $\sigma_{\mathrm{exact}}/(\sigma_{\mathrm{1D}}\bar\tau^3)$. (c) Lifetime-linear coefficient $C_1$ and the independently integrated residual $\widehat C_1$ at two linewidths. (d) Convergence of $\widehat C_1$ at the marked chemical potential; the dashed guide scales as $(\gamma/E_0)^2$ (the figure uses $\eta=\gamma/E_0$). The markers in (b) and (c) come from the finite-width integral of the exact steady state, not from the lifetime expansion. All band-geometric tensors vanish in this model.}
\label{fig:s13-singleband-exact}
\end{figure}

As an independent check of the algebra and the numerics, we evaluated the raw form, Eq.~\eqref{eq:s13-exact-raw-current}, and the reduced form, Eq.~\eqref{eq:s13-exact-reduced-current}, directly. Their absolute difference in units of $\sigma_{\mathrm{1D}}$ is $4.5\times10^{-12}$ at $\gamma/E_0=0.08$ and $1.4\times10^{-9}$ at $\gamma/E_0=0.04$, where $\sigma_{\mathrm{exact}}/\sigma_{\mathrm{1D}}\simeq-307.80183$ and $-2463.90739$, respectively. The quadrature and mesh specifications above describe the scalar benchmark. The band structure, $C_3$, $C_1$, and the finite-width convergence are shown in Fig.~\ref{fig:s13-singleband-exact}. These results test the dispersion contribution against an exact steady state and complement the multiband geometric benchmarks.

In Fig.~\ref{fig:s13-singleband-exact}, $\widehat C_1$ denotes the residual $D_1$ of Eq.~\eqref{eq:s13-stable-residual}.

\subsection{Two nondegenerate bands}\label{app:tau0}
Let $m$ denote the only other band for each choice of $n$. The explicit three-band sum vanishes, and $\Gam^{nm,\mathrm{cyc}}_{bcd}=\mathcal S_{bcd}\Gam^{nm}_{bd|c}$, $\mathcal P^n_{a|bc}=3\Gam^{nm,\mathrm{cyc}}_{abc}/\Delta_{nm}^2$, $L^n_{bcd}=\Gam^{nm,\mathrm{cyc}}_{bcd}/\Delta_{nm}$, $C^n_{bcd}=\Gam^{nm,\mathrm{cyc}}_{bcd}$, and $\widetilde\Omega^n_{ab}=\Omega^n_{ab}/\Delta_{nm}^2$. Substitution into Eq.~\eqref{eq:tau0geometric} gives the explicit two-band result
\begin{align}
\Kcal^{(0)}_{a;bcd}=\BZ\sum_n\mathcal S_{bcd}\Bigg\{&3 f_n\left[\partial_b(\Gam^{nm,\mathrm{cyc}}_{acd}/\Delta_{nm}^2)-\partial_a(\Gam^{nm,\mathrm{cyc}}_{bcd}/\Delta_{nm}^2)\right]\\
&+\frac{\Omega^n_{ab}}{2\Delta_{nm}^2}(f_n''u^n_cu^n_d+f_n'u^n_{cd})+\Omega^n_{ab}\left(\tfrac12 f_n'\widetilde{\mathcal G}^n_{cd}-\tfrac12 f_n''\mathcal G^n_{cd}+\tfrac1{24}f_n'''u^n_{cd}\right)\nonumber\\
&+f_n'\partial_a(\Gam^{nm,\mathrm{cyc}}_{bcd}/\Delta_{nm})-\tfrac16 f_n''\partial_a\Gam^{nm,\mathrm{cyc}}_{bcd}\Bigg\}.
\label{eq:tau0resultagain}
\end{align}
With only two bands there is no third band to enter the off-diagonal Maurer--Cartan equation. If the two-band model is also real, both the symplectic connection and the curvature vanish. The entire lifetime-independent coefficient then vanishes, as used in Sec.~\ref{sec:toy_numerics}.

\subsubsection{Derivation in terms of the Berry connection}
For this direct two-band calculation, we use the connection components $A_{nm}$ and $B_{nm}$ of Sec.~\ref{sm:directvertices}, with the formal input direction specialized to $x$. The Hamiltonian-derivative vertices retain their original meanings. Set $\eps_0<\eps_1$, $\delta=\eps_1-\eps_0>0$, $f_n=\ff(\eps_n)$, $F=f_0-f_1$, $h_n=\partial_x^2\eps_n$, and $u^n_a=\partial_a\eps_n$.  The scalar $F$ is distinct from the Green-function weight $F$ of Appendix~\ref{app:band}. We use $F_i=\partial_i F$ and $F_{ij}=\partial_i\partial_j F$, with momentum derivatives. For the Berry connection and band-diagonal covariant derivative, introduce
\begin{align}
A_{01}&=\Acal^{01}_x,\qquad B_{01}=\Acal^{01}_a,\qquad
\alpha_i=\Acal^{00}_i-\Acal^{11}_i,\\
D_i A_{01}&=(\partial_i-i\alpha_i)A_{01},\qquad
D_i A_{10}=(\partial_i+i\alpha_i)A_{10},\\
\mathcal G&=|A_{01}|^2=\mathcal G^0_{xx}=\mathcal G^1_{xx},\quad
\Om_{ax}=\Omega^0_{ax}=-2\Imag(B_{01}A_{10}),\label{eq:tau0notation}\\
\Gam_{ac|b}&=\Gam^{01}_{ac|b}=-\Imag\!\left[\Acal^{01}_a(D_b\Acal_c)_{10}\right], \qquad
\mathcal W_{axx}=\Imag\!\left[B_{01}(D_x^2\Acal_x)_{10}\right].
\label{eq:tau0Wdef}
\end{align}
Here $A_{10}=A_{01}^*$ and $B_{10}=B_{01}^*$ by Hermiticity, and the positive two-band gap is given by $\delta=\Delta_{10}$. The phase-covariant derivative $D_i$ is exactly that of Eq.~\eqref{eq:directconn}. It acts on individual off-diagonal connection elements, whereas $\Dcal_i M=\partial_i M-i[\Acal_i,M]$ acts on a full matrix. Both derivatives are obtained from the same two-band eigenvector basis.

We generate the two-band forms of $V_a,V_x,V_{xx},V_{xxx}$ recursively using $\Dcal_i$ and substitute them into the scalar weights of Eqs.~\eqref{eq:Fkernel}--\eqref{eq:Hkernel}. We then apply the advanced-pole residue rule~\eqref{eq:finite-residue-sum} to all fourteen Green-function products and extract the finite Laurent coefficient. Before integration by parts over the Brillouin zone, we obtain
\begin{align}
\mathcal K^{(0),\mathrm{loc}}_{a;xxx}
&=C_\Omega\Om_{ax}-\frac{6F\delta_x}{\delta^3}\Gam_{ax|x}
+C_\Gamma\Gam_{xx|x}-\frac{2F}{\delta^2}\mathcal W_{axx},\label{eq:tau0localexpanded}\\
C_\Omega
&=\frac{h_0f_0^{(3)}-h_1f_1^{(3)}}{24}
-\frac{\mathcal G}{2}(f_0^{(2)}-f_1^{(2)})
-\frac{\mathcal G}{\delta}(f_0^{(1)}+f_1^{(1)})
+\frac{2\mathcal G F}{\delta^2}
-\frac{F\delta_{xx}}{\delta^3}
+\frac{3F\delta_x^2}{\delta^4},\label{eq:tau0COm}\\
C_\Gamma
&=\frac{u^0_af_0^{(3)}-u^1_af_1^{(3)}}6
+\frac{u^0_af_0^{(2)}+u^1_af_1^{(2)}}{\delta}
+\frac{2(u^0_af_0^{(1)}-u^1_af_1^{(1)})}{\delta^2}
+\frac{2F\partial_a\delta}{\delta^3}.
\label{eq:tau0CGam}
\end{align}
Here $\delta_i=\partial_i\delta$ and $\delta_{xx}=\partial_x^2\delta$. The quantity $\mathcal W_{axx}$ is an intermediate expression containing second covariant derivatives.  To express the original Hamiltonian vertices in the form used in Eq.~\eqref{eq:tau0localexpanded}, we need the two-band identities
\begin{align}
&(V_x)_{10}=i\delta A_{10},\qquad (V_x)_{01}=-i\delta A_{01},\qquad
(V_{xx})_{00}=h_0+2\delta \mathcal G,\quad (V_{xx})_{11}=h_1-2\delta \mathcal G,\nonumber\\
&(V_{xx})_{10}=i\delta D_x A_{10}+2i\delta_x A_{10},\qquad
(V_{ax})_{10}=i\delta D_a A_{10}+i\delta_a A_{10}+i\delta_x B_{10},\nonumber\\
&(V_{xxx})_{10}=i\delta D_x^2A_{10}+3i\delta_xD_x A_{10}
+3i\delta_{xx}A_{10}-4i\delta \mathcal G A_{10}.
\label{eq:tau0twovertexexplicit}
\end{align}
All $(01)$ partners follow by Hermitian conjugation. For example, the last $-4i\delta \mathcal G A_{10}$ term comes from the commutator of $\Acal_x$ with the diagonal part of $V_{xx}$. This term is needed to cancel the $\mathcal G\Om$ structure below. The identities follow by applying $V_{i\cdots j}=\Dcal_iV_{\cdots j}$ and using $\Dcal_x\eps$ recursively for a general two-band Hamiltonian.

Substituting these identities into the scalar weights in Appendix~\ref{app:band} and collecting the independent imaginary gauge invariants $\Om,\Gam,\mathcal W$ gives the coefficients $C_\Omega,C_\Gamma$ in Eqs.~\eqref{eq:tau0COm} and~\eqref{eq:tau0CGam}. Up to this point the calculation reduces the fourteen matrix products algebraically, using the scalar residues in Tables~\ref{tab:directscalarF}--\ref{tab:directscalarC}. We next use geometric identities and integrate by parts over the BZ.

\subsubsection{Reduction of Berry-connection derivatives using the Maurer--Cartan identity}
Because the complete two-band eigenvector basis $U$ is unitary, $\Acal_i=iU^\dagger\partial_iU$ is a pure-gauge matrix connection.  Its Maurer--Cartan equation is
\begin{equation}
\partial_i\Acal_j-\partial_j\Acal_i-i[\Acal_i,\Acal_j]=0.
\label{eq:tau0MC}
\end{equation}
Its $(01)$ component gives $D_x B_{01}=D_a A_{01}$. The difference between the diagonal $(00)$ and $(11)$ components gives the commutator acting on the complex conjugate of the connection,
\begin{equation}
[D_x,D_a]A_{10}=-2i\Om_{ax}A_{10},
\label{eq:tau0comm}
\end{equation}
where the phase-covariant derivative acting on $A_{10}=A_{01}^*$ is defined by interchanging the band indices in Eq.~\eqref{eq:tau0notation}.  As a first consequence,
\begin{align}
\partial_x\Om_{ax}
=-2\Imag[(D_x B_{01})A_{10}+B_{01}D_x A_{10}]
=2(\Gam_{ax|x}-\Gam_{xx|a}).
\label{eq:tau0gamdiff}
\end{align}
A second consequence, obtained by differentiating the connection bilinears and commuting $D_x,D_a$, is
\begin{align}
\partial_x\Imag[A_{01}D_a A_{10}]-\partial_a\Imag[A_{01}D_x A_{10}]
=-2\Imag[(D_a A_{01})(D_x A_{10})]-2\mathcal G\Om_{ax}.
\label{eq:tau0auxMC}
\end{align}
Finally, differentiating the definition of $\Gam_{ax|x}$ gives
\begin{equation}
\mathcal W_{axx}
=-\partial_x\Gam_{ax|x}-\Imag[(D_a A_{01})(D_x A_{10})].
\label{eq:tau0Wfirst}
\end{equation}
Combining Eqs.~\eqref{eq:tau0auxMC} and \eqref{eq:tau0Wfirst} yields the \emph{pointwise} two-band geometric identity
\begin{align}
\mathcal W_{axx}
=\mathcal G\Om_{ax}-\partial_x\Gam_{ax|x}
-\frac12\partial_x\Gam_{xx|a}
+\frac12\partial_a\Gam_{xx|x},\qquad
\Gam_{ax|x}-\Gam_{xx|a}=\frac12\partial_x\Om_{ax}.
\label{eq:Widentity}
\end{align}
The gauge-invariant scalars agree wherever two gauge patches overlap. We can therefore integrate them over the periodic BZ using locally defined Bloch eigenstates, without choosing a globally smooth phase.

\subsubsection{Integration by parts and the two-band conductivity}
Insert Eq.~\eqref{eq:Widentity} into the coefficient before Brillouin-zone integration~\eqref{eq:tau0localexpanded}.  The terms containing $\partial_x\Gam_{ax|x}$, $\partial_x\Gam_{xx|a}$, and $\partial_a\Gam_{xx|x}$ appear with coefficients $+2F/\delta^2$, $+F/\delta^2$, and $-F/\delta^2$.  On the periodic BZ,
\begin{align}
\BZ\frac{2F}{\delta^2}\partial_x\Gam_{ax|x}
&=-\BZ\left(\frac{2F_x}{\delta^2}-\frac{4F\delta_x}{\delta^3}\right)\Gam_{ax|x},\\
\BZ\frac{F}{\delta^2}\partial_x\Gam_{xx|a}
&=-\BZ\left(\frac{F_x}{\delta^2}-\frac{2F\delta_x}{\delta^3}\right)\Gam_{xx|a},\\
-\BZ\frac{F}{\delta^2}\partial_a\Gam_{xx|x}
&=\BZ\left(\frac{F_a}{\delta^2}-\frac{2F\delta_a}{\delta^3}\right)\Gam_{xx|x}.
\label{eq:tau0IBPfirst}
\end{align}
The net coefficients of $\Gam_{ax|x}$, $\Gam_{xx|a}$, and $\Gam_{xx|x}$ are therefore, respectively,
\begin{align}
&-\frac{2F_x}{\delta^2}-\frac{2F\delta_x}{\delta^3},\qquad
-\frac{F_x}{\delta^2}+\frac{2F\delta_x}{\delta^3},\qquad
C_\Gamma+\frac{F_a}{\delta^2}-\frac{2F\delta_a}{\delta^3}.
\label{eq:tau0IBPcoeffs}
\end{align}
Use the second identity in Eq.~\eqref{eq:Widentity}, $\Gam_{ax|x}=\Gam_{xx|a}+(\partial_x\Om_{ax})/2$.  The first two coefficients then combine to
\begin{equation}
-\frac{3F_x}{\delta^2}\Gam_{xx|a}
-\left(\frac{F_x}{\delta^2}+\frac{F\delta_x}{\delta^3}\right)\partial_x\Om_{ax}.
\label{eq:tau0lastOmega}
\end{equation}
We integrate the remaining derivative of $\Om$ by parts \emph{once more},
\begin{align}
-\BZ\left(\frac{F_x}{\delta^2}+\frac{F\delta_x}{\delta^3}\right)\partial_x\Om_{ax}
=\BZ\Om_{ax}\left[
\frac{F_{xx}}{\delta^2}-\frac{F_x\delta_x}{\delta^3}
+\frac{F\delta_{xx}}{\delta^3}-\frac{3F\delta_x^2}{\delta^4}\right].
\label{eq:tau0lastIBP}
\end{align}
The last two terms in the bracket cancel the corresponding contributions proportional to the undifferentiated Fermi function of $C_\Omega$ in Eq.~\eqref{eq:tau0COm}. The $2\mathcal G F/\delta^2$ term in $C_\Omega$ has already been canceled by $-2\mathcal G F\Om/\delta^2$ from $\mathcal W$.  Similarly, the $2F\delta_a/\delta^3$ term of $C_\Gamma$ is canceled by Eq.~\eqref{eq:tau0IBPcoeffs}.  Thus no term proportional solely to $F=f_0-f_1$ survives in the BZ-integrated expression.  This cancellation pertains to the specified Green-function kernel with constant broadening.

For explicit evaluation, one may use
\begin{align}
F_x&=u^0_xf_0^{(1)}-u^1_xf_1^{(1)},\\
F_a&=u^0_af_0^{(1)}-u^1_af_1^{(1)},\\
F_{xx}&=(u^0_x)^2 f_0^{(2)}+h_0f_0^{(1)}
-(u^1_x)^2 f_1^{(2)}-h_1f_1^{(1)}.
\label{eq:tau0Fderivatives}
\end{align}
In the connection notation of this subsection, collecting the nonzero terms gives the final BZ-integrated expression,
\begin{align}
\mathcal K^{(0)}_{a;xxx}&=\BZ\Bigg\{
\Om_{ax}\mathcal B_x
-\frac{3F_x}{\delta^2}\Gam_{xx|a}
+\mathcal S_a\Gam_{xx|x}\Bigg\},
\label{eq:tau0pairdirect}\\
\mathcal B_x={}&\frac{h_0f_0^{(3)}-h_1f_1^{(3)}}{24}
-\frac{\mathcal G}{2}(f_0^{(2)}-f_1^{(2)})
-\frac{\mathcal G}{\delta}(f_0^{(1)}+f_1^{(1)})
+\frac{F_{xx}}{\delta^2}
-\frac{\delta_xF_x}{\delta^3},\label{eq:tau0B}\\
\mathcal S_a={}&\frac{u^0_af_0^{(3)}-u^1_af_1^{(3)}}6
+\frac{u^0_af_0^{(2)}+u^1_af_1^{(2)}}{\delta}
+\frac{3F_a}{\delta^2}.
\label{eq:tau0S}
\end{align}

\clearpage
\section{Inequivalence of the quantum metric--Hessian and quantum metric quadrupole contributions}\label{app:counterexample}
For $\Delta>0$ and $T>0$, let a smooth two-band Bloch Hamiltonian on a unit lattice be
\begin{equation}
H(\bk)=t\cos(k_x+k_y)\mathbf{1}+\frac\Delta2
\left[\mathbf{1}+\cos k_x\,\sigma_z+\sin k_x\,\sigma_x\right].
\label{eq:counterH}
\end{equation}
The two energies are $\eps_-=t\cos(k_x+k_y)$ and $\eps_+=\eps_-+\Delta$. Both $\mathcal G^{\pm}_{xx}=1/4$ and $\widetilde{\mathcal G}^{\pm}_{xx}=\pm1/(2\Delta)$ are independent of momentum in the convention of Eq.~\eqref{eq:geometry}. At $\mu=0$, the complete lower-band QMQ integral in Eq.~\eqref{eq:tau1QMQ} vanishes because the transformation $k_x+k_y\mapsto k_x+k_y+\pi$ changes the sign of the integrand $(u^-_x)^2\ff''(\eps_-)$. The upper-band contribution is exponentially small as $\Delta/T\to\infty$ at fixed $|t|/T>0$.

The full QMQ integral therefore tends to zero in this limit, whereas the lower-band QMH term remains finite. With the normalized BZ measure for a unit lattice, the latter satisfies
\begin{equation}
\frac12\BZ u^-_{xx}\mathcal G^-_{xx}\ff''(\eps_-)
=-\frac{\mathcal G^-_{xx}}{2}\BZ \eps_-\ff''(\eps_-),
\end{equation}
which is strictly negative for any $t\ne0$ at finite $T$, because $\eps\ff''(\eps)>0$ for $\eps\ne0$. For $|t|/T\ll1$ its leading value is $-\mathcal G^-_{xx}t^2/(32T^3)$. Thus, no general integration by parts over the Brillouin zone can equate the QMH term with the complete conventional QMQ expression.

\clearpage
\section{Numerical calculation of the third-order Hall conductivity}\label{sm:numerics}
We use the tight-binding Hamiltonian, parameters, and mirror-domain convention of Sec.~\ref{sec:toy_numerics}. To obtain the full response at finite broadening, we evaluate Eq.~\eqref{eq:bandkernel} at the chosen $\gamma$ for both spin blocks and form the fully symmetric and Hall projections of Eq.~\eqref{eq:tau1Hallprojection}. Independently, we compute the geometric coefficient from Eqs.~\eqref{eq:geometry}, \eqref{eq:tau1metric}, and \eqref{eq:toy_D}--\eqref{eq:toy_H}, with the same Fermi function and BZ measure.

For the orbital block $H=t_0(\widetilde\eps_0\rho_0+\widetilde{\bm d}\cdot\bm\rho)$ with $\widetilde{\bm d}=(\widetilde d_x,0,\widetilde d_z)$, define $\hat{\bm d}=\widetilde{\bm d}/|\widetilde{\bm d}|$. Then $\mathcal G^{\pm}_{ab}=\partial_a\hat{\bm d}\cdot\partial_b\hat{\bm d}/4$ and $\widetilde{\mathcal G}^{\pm}_{ab}=2\mathcal G^{\pm}_{ab}/(\eps_\pm-\eps_\mp)$, while $u^{\pm}_a$ and $u^{\pm}_{ab}$ are derivatives of the explicit dispersions. These formulas are also obtained by diagonalizing the two-band block and applying the velocity--connection identity.

We evaluate the Brillouin-zone integrals with the uniform midpoint mesh
\begin{equation*}
k_j=2\pi\left[\frac{j+1/2}{N_k}-\frac12\right],\qquad j=0,\ldots,N_k-1.
\end{equation*}
For the two identical spin sectors, the BZ average has weight $2/N_k^3$. At finite broadening we retain all fourteen Green-function products in Eq.~\eqref{eq:bandkernel} and apply the Hall projection once to their sum. The geometric decomposition in Eq.~\eqref{eq:toy_decomposition} already includes this projection.

To integrate over energy, we decompose the rational Green-function products into partial fractions at the poles $\varepsilon_n\pm i\gamma$, whose maximum order is seven. We evaluate the resulting integrals using the digamma function and its derivatives. In particular, the Fermi-weighted retarded-pole integrals $I_j=\eint\ff(\epsilon)(\epsilon-\eps_n+i\gamma)^{-j}$ ($j\geq2$) are given by
\begin{align*}
z_n&=\frac12+\frac{\gamma+i(\varepsilon_n-\mu)}{2\pi T},\\
I_j(z_n)&=\frac{1}{2\pi(j-1)!}\left(\frac{i}{2\pi T}\right)^{j-1}\psi^{(j-1)}(z_n),\qquad j\ge2,
\end{align*}
with the first-order integral regularized by the common subtraction, $I_1(z_n)=\psi(z_n)/(2\pi)-i/4$, up to a common real constant that cancels in the complete kernel. The advanced contributions are obtained by conjugation. Here $\psi^{(m)}$ denotes the $m$th derivative of the digamma function. We use quadruple-precision arithmetic for the partial fractions and thermal integrals, retaining the kernel at finite broadening without expanding in the lifetime.

In this model, $k_z$ enters only through the common energy shift $-0.1t_0\cos k_z$. Both the eigenvectors and the in-plane vertices are independent of $k_z$. We therefore perform the $k_z$ average of the energy-integrated kernel through a convergent Taylor expansion in this shift, using the exact moments of the discrete midpoint grid through order 36. The geometric contribution is summed directly over the same $k_z$ mesh. We verified the moment approximation against explicit summation at representative momenta and chemical potentials. Only the expansion in the energy shift is truncated. We keep the full dependence of the Green functions on $\gamma$ without expanding in the lifetime.

At $\gamma/t_0=0.06$ and $T/t_0=0.2$, we tested $N_k=36,50,64,80$ at $\mu/t_0=-1.4,0.1,1.6$. The maximum difference between the $50^3$ and $80^3$ full Hall results at these three chemical potentials was $4.85\times10^{-8}$ in the unscaled dimensionless conductivity. At $N_k=50$, across the 101 chemical-potential points shown in Fig.~\ref{fig:toy_response}, the maximum absolute difference between the full result and the lifetime-linear approximation was $7.93\times10^{-5}$, or $0.743\%$ of the maximum absolute full signal. The first comparison tests mesh convergence at the sampled chemical potentials. The second measures the residual finite-width correction. Neither establishes convergence at every chemical potential or at arbitrarily small $\gamma$.

\clearpage
\section{Alternative geometric reduction based on distinct band indices}\label{sm:alt_tau0}
In SM Sec.~\ref{sm:directtau0} we grouped terms by the number of connection factors. Here we count distinct band labels, following the first version of this work (arXiv:2612.08493v1). Sections~S7--S10 of that version derive the eight geometric parent sectors from the Green-function kernels. Here we show how these sectors combine to give the final geometric expressions.

Both classifications start from the same energy-integrated vertex products. After symmetrizing the field indices and pairing Hermitian conjugates to take the real part, the square, triangle, and bubble weights of Eq.~\eqref{eq:bandkernel} give the same conductivity as the parent sectors. We use the vertex identities and extract the Laurent coefficients as in Sec.~\ref{sm:directvertices} and Eq.~\eqref{eq:directresidue}. We then group terms by the number of distinct band labels and write all occupations with the same band index. A product of four connections with repeated labels thus belongs to the two- or three-band group.

We use the same gap and geometric conventions as the main text. As in Appendix~\ref{app:tau1reduction}, $\mathcal G^{nm}_{ab}=\Real(\Acal^{nm}_a\Acal^{mn}_b)$, and $\sum^{[q]}$ runs over ordered distinct labels. The raw real three-band numerator is $\mathcal R^{nmr}_{abc}=\Real(\Acal^{nm}_a\Acal^{mr}_b\Acal^{rn}_c)$, while $\mathcal R^{nmr,\mathrm{cyc}}_{abc}=\mathcal S_{abc}\mathcal R^{nmr}_{abc}$ as in Eq.~\eqref{eq:tau0matchR}. The imaginary loop $\mathcal I$ is defined in Eq.~\eqref{eq:imagloop}. For four distinct bands, define $\mathcal I^{nmrs}_{abcd}=\Imag(\Acal^{nm}_a\Acal^{mr}_b\Acal^{rs}_c\Acal^{sn}_d)$. The product rule and the off-diagonal Maurer--Cartan relation~\eqref{eq:tau0matchMC} are used with the phase-covariant derivative in Sec.~\ref{sec:tau0}. In particular,
\begin{align}
[D_c,D_d]X_{nm}&=-i(\Omega^n_{cd}-\Omega^m_{cd})X_{nm},\label{eq:s11-covariant-commutator}\\
D_c\Acal^{mn}_b-D_b\Acal^{mn}_c&=i\sum_{r\ne m,n}(\Acal^{mr}_c\Acal^{rn}_b-\Acal^{mr}_b\Acal^{rn}_c).\label{eq:s11-offdiagonal-curl}
\end{align}
These identities require the complete eigenbasis of the orbital Hamiltonian. In the coefficient $\bar\sigma(\tau^0)$ below, we suppress the common factor $e^4/\hbar$. The separate parent expressions retain this prefactor until the reduced conductivity is formed.

\subsection{Complete parent terms and their reorganization}
\label{sec:s12-tau0}
At order $\tau^0$ we write every occupation factor with the same band index $n$. For each of the eight sectors we separate the coefficients of $f_n$, $f_n^{(1)}$, $f_n^{(2)}$, and $f_n^{(3)}$. We can then combine the geometric terms before the final integrations by parts without relabeling the occupation index again.

\subsubsection{The eight parents with a common occupation center}
\label{sec:s12-t0-eight-parents}
We label the parents (i)--(viii). Every expression has the same positive prefactor $e^4/\hbar$. All signs and numerical coefficients are inside the summand. Underbraces label the signed terms in the order shown. For example, (i-2) is the second term of parent (i). Terms are ordered by $f_n$, $f_n^{(1)}$, $f_n^{(2)}$, and $f_n^{(3)}$, omitting derivative orders absent from a given parent. We use $u^n_a=\partial_a\varepsilon_n$, $u^n_{ab}=\partial_a\partial_b\varepsilon_n$, and $f_n^{(p)}=d^pf(\varepsilon_n)/d\varepsilon_n^p$. The sums $\sum^{[q]}$ run over ordered, mutually distinct band labels, and $\mathcal S_{jkl}$ is the normalized permutation average of the three field indices. The constant conductivity is
\begin{align}
\sigma_{i;jkl}(\tau^0)&=\frac{e^4}{\hbar}\Kcal^{(0)}_{i;jkl},
\label{eq:s12-t0-total-definition}\\
\sigma_{i;jkl}(\tau^0)
&=\sigma^{\mathrm{QG},\Omega}_{i;jkl}(\tau^0)
+\sigma^{\mathcal C,\widetilde\Gamma}_{i;jkl}(\tau^0)
+\sigma^{\Omega\mathcal G,[2]}_{i;jkl}(\tau^0)
+\sigma^{\Omega\mathcal G,[3]}_{i;jkl}(\tau^0)\notag\\
&\quad+\sigma^{\mathcal H}_{i;jkl}(\tau^0)
+\sigma^{\mathcal T,\mathcal R}_{i;jkl}(\tau^0)
+\sigma^{\mathrm{DTL},\mathcal R}_{i;jkl}(\tau^0)
+\sigma^{\mathcal Q^{(4)},\mathcal I}_{i;jkl}(\tau^0).
\label{eq:s12-t0-parent-sum}
\end{align}
Here $\mathcal R$ and $\mathcal I$ specify real and imaginary loop numerators, respectively.

\paragraph*{{\rm (i)} Curvature part of the QGT-linear terms.}
The corresponding common-occupation parent is
\begin{align}
\sigma^{\mathrm{QG},\Omega}_{i;jkl}(\tau^0)
&=\frac{e^4}{\hbar}\BZ\sum_{nm}^{[2]}\mathcal S_{jkl}\Biggl[
\underbrace{\frac{3f_n\Omega^{nm}_{ij}(\partial_k\Delta_{nm})(\partial_l\Delta_{nm})}{\Delta_{nm}^4}}_{\text{(i-1)}} +
\underbrace{\left(-\frac{f_n\Omega^{nm}_{ij}\partial_k\partial_l\Delta_{nm}}{\Delta_{nm}^3}\right)}_{\text{(i-2)}}+ 
\underbrace{\frac{f_n^{(3)}}{24}\Omega^{nm}_{ij}u^n_{kl}}_{\text{(i-3)}}\Biggr].
\label{eq:s12-t0-input-curvature-common-n}
\end{align}

\paragraph*{{\rm (ii)} Imaginary-connection part of the first-covariant-derivative terms.}
The corresponding common-occupation parent is
\begin{align}
\sigma^{\mathcal C,\widetilde\Gamma}_{i;jkl}(\tau^0)
&=\frac{e^4}{\hbar}\BZ\sum_{nm}^{[2]}\mathcal S_{jkl}\Biggl[
\underbrace{\frac{2f_n(\partial_i\Delta_{nm})\Gam^{nm,\mathrm{cyc}}_{jkl}}{\Delta_{nm}^3}}_{\text{(ii-1)}} +
\underbrace{\left(-\frac{6f_n(\partial_l\Delta_{nm})\Gam^{nm}_{ij|k}}{\Delta_{nm}^3}\right)}_{\text{(ii-2)}}\notag\\*
&\quad+ 
\underbrace{\frac{2f_n^{(1)}u^n_i\Gam^{nm,\mathrm{cyc}}_{jkl}}{\Delta_{nm}^2}}_{\text{(ii-3)}} +
\underbrace{\left(-\frac{f_n^{(2)}u^n_i\Gam^{nm,\mathrm{cyc}}_{jkl}}{\Delta_{nm}}\right)}_{\text{(ii-4)}} +
\underbrace{\frac{f_n^{(3)}}6u^n_{i}\Gam^{nm,\mathrm{cyc}}_{jkl}}_{\text{(ii-5)}}\Biggr].
\label{eq:s12-t0-input-connection-common-n}
\end{align}

\paragraph*{{\rm (iii)} Two-band reducible QGT product.}
The corresponding common-occupation parent is
\begin{align}
\sigma^{\Omega\mathcal G,[2]}_{i;jkl}(\tau^0)
&=\frac{e^4}{\hbar}\BZ\sum_{nm}^{[2]}\mathcal S_{jkl}\Biggl[
\underbrace{\frac{2f_n\Omega^{nm}_{ij}\mathcal G^{nm}_{kl}}{\Delta_{nm}^2}}_{\text{(iii-1)}} +
\underbrace{\frac{f_n^{(1)}\Omega^{nm}_{ij}\mathcal G^{nm}_{kl}}{\Delta_{nm}}}_{\text{(iii-2)}} +
\underbrace{\left(-\frac{f_n^{(2)}}2\Omega^{nm}_{ij}\mathcal G^{nm}_{kl}\right)}_{\text{(iii-3)}}\Biggr].
\label{eq:s12-t0-input-product-two-common-n}
\end{align}

\paragraph*{{\rm (iv)} Three-band reducible QGT product.}
The corresponding common-occupation parent is
\begin{align}
\sigma^{\Omega\mathcal G,[3]}_{i;jkl}(\tau^0)
&=\frac{e^4}{\hbar}\BZ\sum_{nmr}^{[3]}\mathcal S_{jkl}\Biggl[
\underbrace{\frac{f_n(\Delta_{nm}+\Delta_{nr})\Omega^{nm}_{ij}\mathcal G^{nr}_{kl}}{\Delta_{nm}\Delta_{nr}^2}}_{\text{(iv-1)}} +
\underbrace{\left(-\frac{f_n\Omega^{nm}_{ij}\mathcal G^{mr}_{kl}}{\Delta_{nm}\Delta_{nr}}\right)}_{\text{(iv-2)}}\notag\\*
&\quad+ 
\underbrace{\left(-\frac{f_n\Delta_{mr}\Omega^{mr}_{ij}\mathcal G^{nm}_{kl}}{\Delta_{nm}^2\Delta_{nr}}\right)}_{\text{(iv-3)}}+ 
\underbrace{\frac{f_n^{(1)}\Omega^{nm}_{ij}\mathcal G^{nr}_{kl}}{\Delta_{nr}}}_{\text{(iv-4)}} +
\underbrace{\left(-\frac{f_n^{(2)}}2\Omega^{nm}_{ij}\mathcal G^{nr}_{kl}\right)}_{\text{(iv-5)}}\Biggr].
\label{eq:s12-t0-input-product-three-common-n}
\end{align}

\paragraph*{{\rm (v)} Second-covariant-derivative terms.}
The corresponding common-occupation parent is
\begin{align}
\sigma^{\mathcal H}_{i;jkl}(\tau^0)
&=\frac{e^4}{\hbar}\BZ\sum_{nm}^{[2]}\mathcal S_{jkl}\Biggl[
\underbrace{\left(-\frac{2f_n}{\Delta_{nm}^2}\operatorname{Im}[\Acal^{nm}_iD_lD_k\Acal^{mn}_j]\right)}_{\text{(v-1)}}\Biggr].
\label{eq:s12-t0-input-h-common-n}
\end{align}

\paragraph*{{\rm (vi)} Real three-band Berry-connection loop.}
The corresponding common-occupation parent is
\begin{align}
\sigma^{\mathcal T,\mathcal R}_{i;jkl}(\tau^0)
&=\frac{e^4}{\hbar}\BZ\sum_{nmr}^{[3]}\mathcal S_{jkl}\Biggl[
\underbrace{\left[-2f_n\mathcal R^{nmr}_{ijk}\left(\frac{\partial_l\Delta_{nm}}{\Delta_{nm}^2\Delta_{nr}}+\frac{\partial_l\Delta_{nr}}{\Delta_{nm}\Delta_{nr}^2}+\frac{\partial_l\Delta_{nr}}{\Delta_{nr}^3}\right)\right]}_{\text{(vi-1)}}\notag\\*
&\quad+ 
\underbrace{f_n\mathcal R^{nmr}_{jik}\left(-\frac{\partial_l\Delta_{nm}}{\Delta_{nm}^2\Delta_{nr}}-\frac{\partial_l\Delta_{nr}}{\Delta_{nm}\Delta_{nr}^2}+\frac{\partial_l\Delta_{nm}}{\Delta_{nm}^3}+\frac{\partial_l\Delta_{nr}}{\Delta_{nr}^3}\right)}_{\text{(vi-2)}}\notag\\*
&\quad+ 
\underbrace{f_n\mathcal R^{nmr,\mathrm{cyc}}_{jkl}\left(\frac{\partial_i\Delta_{nm}}{\Delta_{nm}^2\Delta_{nr}}+\frac{\partial_i\Delta_{nr}}{\Delta_{nm}\Delta_{nr}^2}\right)}_{\text{(vi-3)}}\notag\\*
&\quad+ 
\underbrace{\frac{2f_n^{(1)}u^n_i\mathcal R^{nmr,\mathrm{cyc}}_{jkl}}{\Delta_{nm}\Delta_{nr}}}_{\text{(vi-4)}} +
\underbrace{\left[-\frac{f_n^{(2)}}2u^n_{i}\mathcal R^{nmr,\mathrm{cyc}}_{jkl}\left(\frac1{\Delta_{nm}}+\frac1{\Delta_{nr}}\right)\right]}_{\text{(vi-5)}} +
\underbrace{\frac{f_n^{(3)}}6u^n_{i}\mathcal R^{nmr,\mathrm{cyc}}_{jkl}}_{\text{(vi-6)}}\Biggr].
\label{eq:s12-t0-input-three-band-common-n}
\end{align}

\paragraph*{{\rm (vii)} Real derivative-inserted three-band loop.}
The corresponding common-occupation parent is
\begin{align}
\sigma^{\mathrm{DTL},\mathcal R}_{i;jkl}(\tau^0)
&=\frac{e^4}{\hbar}\BZ\sum_{nmr}^{[3]}\mathcal S_{jkl}\Biggl[
\underbrace{\frac{2f_n(\Delta_{nm}+\Delta_{nr})}{\Delta_{nm}\Delta_{nr}^2}\operatorname{Re}[\Acal^{nm}_i\Acal^{mr}_j(D_l\Acal^{rn}_k)]}_{\text{(vii-1)}}\notag\\*
&\quad+ 
\underbrace{\frac{2f_n}{\Delta_{nm}\Delta_{nr}}\operatorname{Re}[\Acal^{nm}_i(D_l\Acal^{mr}_j)\Acal^{rn}_k]}_{\text{(vii-2)}} +
\underbrace{\left(-\frac{2f_n\Delta_{mr}}{\Delta_{nm}^2\Delta_{nr}}\operatorname{Re}[(D_l\Acal^{nm}_j)\Acal^{mr}_i\Acal^{rn}_k]\right)}_{\text{(vii-3)}}\Biggr].
\label{eq:s12-t0-input-dtl-common-n}
\end{align}

\paragraph*{{\rm (viii)} Imaginary four-band Berry-connection loop.}
The corresponding common-occupation parent is
\begin{align}
\sigma^{\mathcal Q^{(4)},\mathcal I}_{i;jkl}(\tau^0)
&=\frac{e^4}{\hbar}\BZ\sum_{nmrs}^{[4]}\mathcal S_{jkl}\Biggl[
\underbrace{\frac{2f_n\mathcal I^{nmrs}_{ijkl}}{\Delta_{nr}\Delta_{ns}}}_{\text{(viii-1)}} +
\underbrace{\frac{2f_n\Delta_{mr}\mathcal I^{nmrs}_{jikl}}{\Delta_{nm}\Delta_{nr}\Delta_{ns}}}_{\text{(viii-2)}}\Biggr].
\label{eq:s12-t0-input-four-band-common-n}
\end{align}

In parent (vi), (vi-1)--(vi-3) contain only $f_n$, while (vi-4), (vi-5), and (vi-6) contain $f_n^{(1)}$, $f_n^{(2)}$, and $f_n^{(3)}$, respectively. Parents (v), (vii), and (viii) contain only $f_n$. The covariant derivatives in parent (v) retain their original order.

In the intermediate identities, we suppress only $e^4/\hbar$ and write $\bar\sigma_{i;jkl}(\tau^0)=(\hbar/e^4)\sigma_{i;jkl}(\tau^0)$. The reduction identities at fixed $n$ hold after the remaining band sums and field average. The coefficients $F^n_{ijkl}$ and $F^{n,[q]}_{ijkl}$ are defined before that outer field average. The sums over $\bm k,n$ are included whenever a conductivity is written.

\subsubsection{Occupation derivatives and band-summed tensors}
\label{sec:s12-t0-occupation-derivatives}
We use the symmetric numerators defined in Sec.~\ref{sec:tau0},
\begin{align}
&\Gam^{nm,\mathrm{cyc}}_{abc}=\mathcal S_{abc}\Gam^{nm}_{ab|c},
\label{eq:s12-t0-symmetric-numerators-1}\\
&\mathcal R^{nmr,\mathrm{cyc}}_{abc}
=\mathcal S_{abc}\operatorname{Re}
(\Acal^{nm}_a\Acal^{mr}_b\Acal^{rn}_c),
\label{eq:s12-t0-symmetric-numerators}
\end{align}
where $\mathcal S_{abc}$ denotes the normalized permutation average over the indicated Cartesian indices. In terms of these numerators, the band-summed tensors needed in the reduction are
\begin{align}
&\Omega^n_{ab}=\sum_{m\ne n}\Omega^{nm}_{ab},
\label{eq:s12-t0-positional-tensor-1}\\
&\mathcal G^n_{ab}=\sum_{m\ne n}\mathcal G^{nm}_{ab},
\label{eq:s12-t0-positional-tensor-2}\\
&\widetilde{\mathcal G}^n_{ab}=2\sum_{m\ne n}\frac{\mathcal G^{nm}_{ab}}{\Delta_{nm}},
\label{eq:s12-t0-positional-tensor-3}\\
&\widetilde\Omega^n_{ab}=\sum_{m\ne n}\frac{\Omega^{nm}_{ab}}{\Delta_{nm}^2},
\label{eq:s12-t0-summed-pair}\\
&C^n_{abc}=\sum_{m\ne n}\Gam^{nm,\mathrm{cyc}}_{abc}+\sum_{\substack{m,r\ne n\\m\ne r}}\mathcal R^{nmr,\mathrm{cyc}}_{abc},
\label{eq:s12-t0-c-def}\\
&L^n_{abc}=\sum_{m\ne n}\frac{\Gam^{nm,\mathrm{cyc}}_{abc}}{\Delta_{nm}}
+\frac12\sum_{\substack{m,r\ne n\\m\ne r}}\left(\frac1{\Delta_{nm}}+\frac1{\Delta_{nr}}\right)
\mathcal R^{nmr,\mathrm{cyc}}_{abc},
\label{eq:s12-t0-l-def}\\
&\mathcal P^n_{a|bc}=3\sum_{m\ne n}\frac{\Gam^{nm,\mathrm{cyc}}_{abc}}{\Delta_{nm}^2}
+3\sum_{\substack{m,r\ne n\\m\ne r}}\frac{\mathcal R^{nmr,\mathrm{cyc}}_{abc}}{\Delta_{nm}\Delta_{nr}}.
\label{eq:s12-t0-positional-tensor}
\end{align}
The tensors $C^n$, $L^n$, and $\mathcal P^n$ carry different energy-denominator weights. The definition of $\mathcal P^n$ also includes an overall factor of three. Each is symmetric in its three Cartesian indices after the indicated sums. The bar in $\mathcal P^n_{a|bc}$ specifies the position index. The tensor $C^n$ is distinct from the pair connection $\mathcal C^{nm}$.

With our sign convention, the unweighted tensor $C^n$, including its real three-band loops, equals one half of the fully symmetric third-rank tensor $T$ of Avdoshkin and Popov~\cite{Avdoshkin2023Extrinsic}. The energy-weighted tensors $L^n$ and $\mathcal P^n$ are not determined by $T$ alone. Being symmetric, $C^n$ is also distinct from the antisymmetric torsion that appears in the lifetime-linear cancellation.

The first-, second-, and third-derivative terms (ii-3)--(ii-5) combine with (vi-4)--(vi-6), respectively,
\begin{align}
&u^n_i\sum_{m\ne n}\Gam^{nm,\mathrm{cyc}}_{jkl}
\left(\frac{2f_n^{(1)}}{\Delta_{nm}^2}-\frac{f_n^{(2)}}{\Delta_{nm}}+\frac{f_n^{(3)}}6\right)\notag\\*
&\quad+u^n_i\sum_{\substack{m,r\ne n\\m\ne r}}\mathcal R^{nmr,\mathrm{cyc}}_{jkl}
\left[\frac{2f_n^{(1)}}{\Delta_{nm}\Delta_{nr}}
-\frac{f_n^{(2)}}2\left(\frac1{\Delta_{nm}}+\frac1{\Delta_{nr}}\right)+\frac{f_n^{(3)}}6\right]\notag\\*
&=\frac23f_n^{(1)}u^n_i\mathcal P^n_{j|kl}-f_n^{(2)}u^n_iL^n_{jkl}+\frac16f_n^{(3)}u^n_iC^n_{jkl}.
\label{eq:s12-t0-connection-three-band-derivatives}
\end{align}

Similarly, (iii-2) and (iii-3) supply the $r=m$ parts of the first- and second-derivative product terms, while (iv-4) and (iv-5) supply their $r\ne m$ parts. Together they form a product of two independent band sums,
\begin{align}
\sum_{m\ne n}\mathcal S_{jkl}
[\Omega^{nm}_{ij}\mathcal G^{nm}_{kl}]
\left(\frac{f_n^{(1)}}{\Delta_{nm}}-\frac12f_n^{(2)}\right)
+\sum_{\substack{m,r\ne n\\m\ne r}}\mathcal S_{jkl}
[\Omega^{nm}_{ij}\mathcal G^{nr}_{kl}]
\left(\frac{f_n^{(1)}}{\Delta_{nr}}-\frac12f_n^{(2)}\right)
=\mathcal S_{jkl}
\left[f_n^{(1)}\frac12\Omega^n_{ij}\widetilde{\mathcal G}^n_{kl}
-\frac12f_n^{(2)}\Omega^n_{ij}\mathcal G^n_{kl}\right].
\label{eq:s12-t0-product-derivatives}
\end{align}
Term (i-3) supplies the remaining third-derivative contribution, $f_n^{(3)}\mathcal S_{jkl}[\Omega^n_{ij}u^n_{kl}]/24$. Let $F^n_{ijkl}$ denote the coefficient of $f_n$ before the outer field average $\mathcal S_{jkl}$. We obtain it directly from (i-1), (i-2), (ii-1), (ii-2), (iii-1), (iv-1)--(iv-3), (v-1), (vi-1)--(vi-3), (vii-1)--(vii-3), and (viii-1), (viii-2), with the Fermi factor removed. The reduced conductivity therefore has the ordered form
\begin{align}
\bar\sigma_{i;jkl}(\tau^0)
&=\sum_n\BZ\mathcal S_{jkl}\Biggl[
f_nF^n_{ijkl}
+f_n^{(1)}\left(\frac23u^n_{i}\mathcal P^n_{j|kl}+\frac12\Omega^n_{ij}\widetilde{\mathcal G}^n_{kl}\right)\notag\\*
&\quad+f_n^{(2)}\left(-u^n_iL^n_{jkl}-\frac12\Omega^n_{ij}\mathcal G^n_{kl}\right)
+f_n^{(3)}\left(\frac16u^n_{i}C^n_{jkl}+\frac1{24}\Omega^n_{ij}u^n_{kl}\right)\Biggr].
\label{eq:s12-t0-all-before-ibp}
\end{align}
We next determine $\mathcal S_{jkl}F^n_{ijkl}$ and then carry out the final integrations by parts in momentum space.

\subsubsection{The undifferentiated two-, three-, and four-band coefficients}
\label{sec:s12-t0-band-coefficients}
We group the terms in the coefficient in Eq.~\eqref{eq:s12-t0-all-before-ibp} by the number of distinct band labels,
\begin{align}
F^n_{ijkl}
&=F^{n,[2]}_{ijkl}+F^{n,[3]}_{ijkl}+F^{n,[4]}_{ijkl}.
\label{eq:s12-t0-band-decomposition}
\end{align}
The three coefficients are defined before the outer field average. The operator $\mathcal S_{jkl}$ acts on their sum in Eq.~\eqref{eq:s12-t0-all-before-ibp}. The symmetrizations already included in $\Gam^{nm,\mathrm{cyc}}$ and $\mathcal R^{nmr,\mathrm{cyc}}$ retain their original definitions. The superscript $[q]$ counts distinct explicit band labels, with $n$ fixed and the other labels summed. It does not truncate the complete band basis.

The two-band coefficient consists of (i-1), (i-2), (ii-1), (ii-2), (iii-1), and (v-1), with $f_n$ removed,
\begin{align}
F^{n,[2]}_{ijkl}
&=\sum_{m\ne n}\Bigg[
\Omega^{nm}_{ij}\left(
\frac{3(\partial_k\Delta_{nm})(\partial_l\Delta_{nm})}{\Delta_{nm}^4}
-\frac{\partial_k\partial_l\Delta_{nm}}{\Delta_{nm}^3}\right)\notag\\*
&+\frac{2(\partial_i\Delta_{nm})\Gam^{nm,\mathrm{cyc}}_{jkl}
-6(\partial_l\Delta_{nm})\Gam^{nm}_{ij|k}}{\Delta_{nm}^3}
-\frac2{\Delta_{nm}^2}\operatorname{Im}
[\Acal^{nm}_iD_lD_k\Acal^{mn}_j]
+\frac{2\Omega^{nm}_{ij}\mathcal G^{nm}_{kl}}{\Delta_{nm}^2}\Bigg].
\label{eq:s12-t0-two-band-coefficient}
\end{align}

The three-band coefficient consists of (iv-1)--(iv-3), (vi-1)--(vi-3), and (vii-1)--(vii-3), with $f_n$ removed,
\begin{align}
F^{n,[3]}_{ijkl}
&=\sum_{\substack{m,r\ne n\\m\ne r}}\Biggl[
\frac{(\Delta_{nm}+\Delta_{nr})\Omega^{nm}_{ij}\mathcal G^{nr}_{kl}}{\Delta_{nm}\Delta_{nr}^2}\notag\\*
&\quad -\frac{\Omega^{nm}_{ij}\mathcal G^{mr}_{kl}}{\Delta_{nm}\Delta_{nr}}\notag\\*
&\quad -\frac{\Delta_{mr}\Omega^{mr}_{ij}\mathcal G^{nm}_{kl}}{\Delta_{nm}^2\Delta_{nr}}\notag\\*
&\quad -2\mathcal R^{nmr}_{ijk}\left(\frac{\partial_l\Delta_{nm}}{\Delta_{nm}^2\Delta_{nr}}+\frac{\partial_l\Delta_{nr}}{\Delta_{nm}\Delta_{nr}^2}+\frac{\partial_l\Delta_{nr}}{\Delta_{nr}^3}\right)\notag\\*
&\quad +\mathcal R^{nmr}_{jik}\left(-\frac{\partial_l\Delta_{nm}}{\Delta_{nm}^2\Delta_{nr}}-\frac{\partial_l\Delta_{nr}}{\Delta_{nm}\Delta_{nr}^2}+\frac{\partial_l\Delta_{nm}}{\Delta_{nm}^3}+\frac{\partial_l\Delta_{nr}}{\Delta_{nr}^3}\right)\notag\\*
&\quad +\mathcal R^{nmr,\mathrm{cyc}}_{jkl}\left(\frac{\partial_i\Delta_{nm}}{\Delta_{nm}^2\Delta_{nr}}+\frac{\partial_i\Delta_{nr}}{\Delta_{nm}\Delta_{nr}^2}\right)\notag\\*
&\quad +\frac{2(\Delta_{nm}+\Delta_{nr})}{\Delta_{nm}\Delta_{nr}^2}\operatorname{Re}[\Acal^{nm}_i\Acal^{mr}_j(D_l\Acal^{rn}_k)]\notag\\*
&\quad +\frac{2}{\Delta_{nm}\Delta_{nr}}\operatorname{Re}[\Acal^{nm}_i(D_l\Acal^{mr}_j)\Acal^{rn}_k]\notag\\*
&\quad -\frac{2\Delta_{mr}}{\Delta_{nm}^2\Delta_{nr}}\operatorname{Re}[(D_l\Acal^{nm}_j)\Acal^{mr}_i\Acal^{rn}_k]\Biggr].
\label{eq:s12-t0-three-band-coefficient}
\end{align}

The four-band coefficient consists of (viii-1) and (viii-2), with $f_n$ removed,
\begin{align}
F^{n,[4]}_{ijkl}
&=\sum_{\substack{m,r,s\ne n\\m,r,s\ \mathrm{distinct}}}\Biggl[
\frac{2\mathcal I^{nmrs}_{ijkl}}{\Delta_{nr}\Delta_{ns}}
+\frac{2\Delta_{mr}\mathcal I^{nmrs}_{jikl}}{\Delta_{nm}\Delta_{nr}\Delta_{ns}}\Biggr].
\label{eq:s12-t0-four-band-coefficient}
\end{align}

The common-occupation coefficients multiplying $f_n^{(1)},f_n^{(2)},f_n^{(3)}$ agree with the polarized form of Eq.~\eqref{eq:directtau0positivegeom}. For the contribution from four distinct bands, we contract with three copies of $\bm\xi$, reverse the ordered loop by Hermitian conjugation, and relabel the internal bands. This converts Eq.~\eqref{eq:s12-t0-four-band-coefficient} into the two oriented products in Eq.~\eqref{eq:directfourband}. The two expressions agree after the full ordered sum, although individual terms before symmetrization can differ.

Equations~\eqref{eq:s12-t0-two-band-coefficient}--\eqref{eq:s12-t0-four-band-coefficient} retain the tensor ordering of the common-occupation parents. The subsequent reduction acts on $\mathcal S_{jkl}F^{n,[q]}_{ijkl}$ and combines their contributions to $\mathcal S_{jkl}F^n_{ijkl}$.

\subsubsection{Pair derivatives and the three-band remainders}
\label{sec:s12-t0-pair-reduction}
Applying $D_l$ to the off-diagonal curl identity, Eq.~\eqref{eq:s11-offdiagonal-curl}, with the band and Cartesian indices relabeled, gives
\begin{align}
&D_lD_i\Acal^{nm}_j
=D_lD_j\Acal^{nm}_i
+i\sum_{r\ne n,m}\Bigl[
(D_l\Acal^{nr}_i)\Acal^{rm}_j
+\Acal^{nr}_i(D_l\Acal^{rm}_j)
-(D_l\Acal^{nr}_j)\Acal^{rm}_i
-\Acal^{nr}_j(D_l\Acal^{rm}_i)\Bigr].
\label{eq:s12-t0-deriv-orders-2}
\end{align}
To interchange the derivative order in (v-1), we use the covariant commutator in Eq.~\eqref{eq:s11-covariant-commutator}:
\begin{align}
&D_iD_l\Acal^{nm}_j
=D_lD_i\Acal^{nm}_j
-i(\Omega^n_{il}-\Omega^m_{il})\Acal^{nm}_j.
\label{eq:s12-t0-deriv-orders}
\end{align}
To rewrite the second-covariant-derivative term in $F^{n,[2]}_{ijkl}$, we use the connection and curvature numerators already present in the parents. Their definitions are
\begin{align}
3\Gam^{nm,\mathrm{cyc}}_{ijk}
&=-\frac12\operatorname{Im}\Bigl[
\Acal^{nm}_jD_i\Acal^{mn}_k
+\Acal^{nm}_kD_i\Acal^{mn}_j
+\Acal^{nm}_iD_j\Acal^{mn}_k
+\Acal^{nm}_iD_k\Acal^{mn}_j
+\Acal^{nm}_jD_k\Acal^{mn}_i
+\Acal^{nm}_kD_j\Acal^{mn}_i\Bigr],
\label{eq:s12-t0-pair-p-numerator}\\
\Gam^{nm,\mathrm{cyc}}_{jkl}
&=\mathcal S_{jkl}\Gam^{nm}_{jk|l}
=-\mathcal S_{jkl}\operatorname{Im}
\bigl[\Acal^{nm}_jD_k\Acal^{mn}_l\bigr],
\label{eq:s12-t0-qo-def-2}\\
\Omega^{nm}_{ij}
&=-2\operatorname{Im}\bigl[\Acal^{nm}_i\Acal^{mn}_j\bigr].
\label{eq:s12-t0-qo-def}
\end{align}
Since these products are gauge invariant, an ordinary derivative acts as a covariant derivative on each factor. The product rule followed by the field average gives
\begin{align}
3\mathcal S_{jkl}\partial_l\Gam^{nm,\mathrm{cyc}}_{ijk}
&=-\mathcal S_{jkl}\operatorname{Im}\Bigl[
(D_l\Acal^{nm}_j)(D_i\Acal^{mn}_k)
+\Acal^{nm}_jD_lD_i\Acal^{mn}_k+(D_l\Acal^{nm}_i)(D_j\Acal^{mn}_k)
+\Acal^{nm}_iD_lD_j\Acal^{mn}_k\notag\\*
&\quad+(D_l\Acal^{nm}_j)(D_k\Acal^{mn}_i)
+\Acal^{nm}_jD_lD_k\Acal^{mn}_i\Bigr],
\label{eq:s12-t0-p-deriv}
\end{align}
\begin{align}
\partial_i\Gam^{nm,\mathrm{cyc}}_{jkl}
&=-\mathcal S_{jkl}\operatorname{Im}\Bigl[
(D_i\Acal^{nm}_j)(D_k\Acal^{mn}_l)
+\Acal^{nm}_jD_iD_k\Acal^{mn}_l\Bigr],
\label{eq:s12-t0-q-deriv}\\
\partial_k\Omega^{nm}_{ij}
&=-2\operatorname{Im}\Bigl[
(D_k\Acal^{nm}_i)\Acal^{mn}_j
+\Acal^{nm}_iD_k\Acal^{mn}_j\Bigr],
\label{eq:s12-t0-o-deriv1}\\
\mathcal S_{jkl}\partial_l\partial_k\Omega^{nm}_{ij}
&=-2\mathcal S_{jkl}\operatorname{Im}\Bigl[
(D_lD_k\Acal^{nm}_i)\Acal^{mn}_j
+2(D_k\Acal^{nm}_i)(D_l\Acal^{mn}_j)
+\Acal^{nm}_iD_lD_k\Acal^{mn}_j\Bigr].
\label{eq:s12-t0-o-deriv2}
\end{align}
Combining these derivatives, using Hermiticity, and relabeling field slots within $\mathcal S_{jkl}$, we obtain
\begin{align}
&\mathcal S_{jkl}\left[
3\partial_l\Gam^{nm,\mathrm{cyc}}_{ijk}-\partial_i\Gam^{nm,\mathrm{cyc}}_{jkl}
+\frac12\partial_k\partial_l\Omega^{nm}_{ij}\right]\notag\\*
&=\mathcal S_{jkl}\Bigl\{
-2\operatorname{Im}[\Acal^{nm}_iD_lD_k\Acal^{mn}_j]
-2\operatorname{Im}\bigl[(D_l\Acal^{nm}_j)
(D_i\Acal^{mn}_k-D_k\Acal^{mn}_i)\bigr]
+\operatorname{Im}[\Acal^{nm}_j[D_i,D_l]\Acal^{mn}_k]
\Bigr\}\notag\\*
&=\mathcal S_{jkl}\Bigl\{
-2\operatorname{Im}[\Acal^{nm}_iD_lD_k\Acal^{mn}_j]
+(\Omega^n_{ij}-\Omega^m_{ij})\mathcal G^{nm}_{kl}\notag\\*
&\qquad-2\sum_{r\ne n,m}\operatorname{Re}\bigl[
(D_l\Acal^{nm}_j)
(\Acal^{mr}_i\Acal^{rn}_k-\Acal^{mr}_k\Acal^{rn}_i)\bigr]
\Bigr\}.
\label{eq:s12-t0-pair-num1}
\end{align}
The first term on the right of the last equality reproduces the numerator of (v-1). The commutator gives the curvature--metric term. Its contribution from the band pair is (iii-1). We combine the contributions from the other intermediate bands with (iv-1)--(iv-3) below. The last term contains an explicit third band and is retained separately as a covariant-derivative remainder. For the terms in which the derivative acts on a gap, the same curl identity gives
\begin{align}
&-2\mathcal S_{jkl}\left[
(\partial_l\Delta_{nm})
(3\Gam^{nm,\mathrm{cyc}}_{ijk}+\partial_k\Omega^{nm}_{ij})\right]\notag\\*
&=\mathcal S_{jkl}\Bigl\{
-6(\partial_l\Delta_{nm})\Gam^{nm}_{ij|k}
+2(\partial_l\Delta_{nm})\sum_{r\ne n,m}
\operatorname{Re}\bigl[\Acal^{nm}_j
(\Acal^{mr}_i\Acal^{rn}_k-\Acal^{mr}_k\Acal^{rn}_i)\bigr]
\Bigr\}.
\label{eq:s12-t0-pair-num2}
\end{align}
The curvature difference separates into the pair term already present in Eq.~\eqref{eq:s12-t0-two-band-coefficient} and contributions from the other intermediate bands:
\begin{align}
(\Omega^n_{ij}-\Omega^m_{ij})\mathcal G^{nm}_{kl}
&=2\Omega^{nm}_{ij}\mathcal G^{nm}_{kl}
+\sum_{r\ne n,m}(\Omega^{nr}_{ij}-\Omega^{mr}_{ij})\mathcal G^{nm}_{kl}.
\label{eq:s12-t0-pair-z-product}
\end{align}
Substituting these numerator identities into Eq.~\eqref{eq:s12-t0-two-band-coefficient} separates the explicit three-band remainders. The product rule then combines the remaining pair terms into
\begin{align}
&\sum_{m\ne n}\mathcal S_{jkl}\Biggl[
\frac{3\partial_j\Gam^{nm,\mathrm{cyc}}_{ikl}-\partial_i\Gam^{nm,\mathrm{cyc}}_{jkl}
+\frac12\partial_k\partial_l\Omega^{nm}_{ij}}{\Delta_{nm}^2}\notag\\*
&\qquad+\frac{-2(\partial_l\Delta_{nm})
(3\Gam^{nm,\mathrm{cyc}}_{ijk}+\partial_k\Omega^{nm}_{ij})
+2(\partial_i\Delta_{nm})\Gam^{nm,\mathrm{cyc}}_{jkl}}{\Delta_{nm}^3}\notag\\*
&\qquad+\Omega^{nm}_{ij}\left(
\frac{3(\partial_k\Delta_{nm})(\partial_l\Delta_{nm})}{\Delta_{nm}^4}
-\frac{\partial_k\partial_l\Delta_{nm}}{\Delta_{nm}^3}\right)\Biggr]\notag\\*
&=\sum_{m\ne n}\mathcal S_{jkl}\left[
3\partial_j\frac{\Gam^{nm,\mathrm{cyc}}_{ikl}}{\Delta_{nm}^2}
-\partial_i\frac{\Gam^{nm,\mathrm{cyc}}_{jkl}}{\Delta_{nm}^2}
+\frac12\partial_k\partial_l\frac{\Omega^{nm}_{ij}}{\Delta_{nm}^2}\right].
\label{eq:s12-t0-pair-weighted}
\end{align}
Combining these derivatives with the remainders in Eqs.~\eqref{eq:s12-t0-pair-num1}--\eqref{eq:s12-t0-pair-z-product}, we obtain the original pair coefficient in the form
\begin{align}
\mathcal S_{jkl}F^{n,[2]}_{ijkl}
&=\sum_{m\ne n}\mathcal S_{jkl}\left[
3\partial_j\frac{\Gam^{nm,\mathrm{cyc}}_{ikl}}{\Delta_{nm}^2}
-\partial_i\frac{\Gam^{nm,\mathrm{cyc}}_{jkl}}{\Delta_{nm}^2}
+\frac12\partial_k\partial_l\frac{\Omega^{nm}_{ij}}{\Delta_{nm}^2}\right]\notag\\*
&\quad+2\sum_{\substack{m,r\ne n\\m\ne r}}\frac1{\Delta_{nm}^2}
\mathcal S_{jkl}\operatorname{Re}\bigl[
(D_l\Acal^{nm}_j)
(\Acal^{mr}_i\Acal^{rn}_k-\Acal^{mr}_k\Acal^{rn}_i)\bigr]\notag\\*
&\quad-2\sum_{\substack{m,r\ne n\\m\ne r}}
\mathcal S_{jkl}\left[
\frac{\partial_l\Delta_{nm}}{\Delta_{nm}^3}
\operatorname{Re}\bigl[\Acal^{nm}_j
(\Acal^{mr}_i\Acal^{rn}_k-\Acal^{mr}_k\Acal^{rn}_i)\bigr]\right]\notag\\*
&\quad-\sum_{\substack{m,r\ne n\\m\ne r}}\frac1{\Delta_{nm}^2}
\mathcal S_{jkl}\bigl[(\Omega^{nr}_{ij}-\Omega^{mr}_{ij})\mathcal G^{nm}_{kl}\bigr].
\label{eq:s12-t0-pair-identity}
\end{align}
To track the cancellations, we write the derivative block on the right-hand side as $\mathcal S_{jkl}N^{n,[2]}_{ijkl}$, defining $N^{n,[2]}_{ijkl}$ before the outer field average. The remaining derivative, gap-gradient, and curvature--metric terms, including their signs and field averages, are denoted by $\mathcal E_D^n$, $\mathcal E_{\varepsilon}^n$, and $\mathcal E_{\Omega\mathcal G}^n$, respectively (the indices $ijkl$ are suppressed on these remainders). Thus,
\begin{equation}
\mathcal S_{jkl}F^{n,[2]}_{ijkl}
=\mathcal S_{jkl}N^{n,[2]}_{ijkl}+\mathcal E_D^n
+\mathcal E_{\varepsilon}^n+\mathcal E_{\Omega\mathcal G}^n.
\label{eq:s12-t0-signed-pair-remainders}
\end{equation}
The derivative block and the three remainders in Eq.~\eqref{eq:s12-t0-pair-identity} are $\mathcal S_{jkl}N^{n,[2]}_{ijkl}$, $\mathcal E_D^n$, $\mathcal E_{\varepsilon}^n$, and $\mathcal E_{\Omega\mathcal G}^n$, respectively. Their explicit definitions are
\begin{align}
N^{n,[2]}_{ijkl}
&\equiv \sum_{m\ne n}\left[
3\partial_j\frac{\Gam^{nm,\mathrm{cyc}}_{ikl}}{\Delta_{nm}^2}
-\partial_i\frac{\Gam^{nm,\mathrm{cyc}}_{jkl}}{\Delta_{nm}^2}
+\frac12\partial_k\partial_l\frac{\Omega^{nm}_{ij}}{\Delta_{nm}^2}\right],
\label{eq:s12-t0-pair-derivative-block-definition}\\
\mathcal E_D^n
&\equiv 2\sum_{\substack{m,r\ne n\\m\ne r}}\frac1{\Delta_{nm}^2}
\mathcal S_{jkl}\operatorname{Re}\bigl[
(D_l\Acal^{nm}_j)
(\Acal^{mr}_i\Acal^{rn}_k-\Acal^{mr}_k\Acal^{rn}_i)\bigr],
\label{eq:s12-t0-ed-definition}\\
\mathcal E_{\varepsilon}^n
&\equiv -2\sum_{\substack{m,r\ne n\\m\ne r}}
\mathcal S_{jkl}\left[
\frac{\partial_l\Delta_{nm}}{\Delta_{nm}^3}
\operatorname{Re}\bigl[\Acal^{nm}_j
(\Acal^{mr}_i\Acal^{rn}_k-\Acal^{mr}_k\Acal^{rn}_i)\bigr]\right],
\label{eq:s12-t0-eepsilon-definition}\\
\mathcal E_{\Omega\mathcal G}^n
&\equiv -\sum_{\substack{m,r\ne n\\m\ne r}}\frac1{\Delta_{nm}^2}
\mathcal S_{jkl}\bigl[(\Omega^{nr}_{ij}-\Omega^{mr}_{ij})\mathcal G^{nm}_{kl}\bigr].
\label{eq:s12-t0-eomega-g-definition}
\end{align}
We next reduce the original three-band coefficient in Eq.~\eqref{eq:s12-t0-three-band-coefficient} and compare the result with these remainders.

\subsubsection{Reduction of the three-band coefficient}
\label{sec:s12-t0-three-band-reduction}
We start directly from $F^{n,[3]}_{ijkl}$ in Eq.~\eqref{eq:s12-t0-three-band-coefficient}. Its three sources are (vi-1)--(vi-3), (vii-1)--(vii-3), and (iv-1)--(iv-3). We reduce these sources in turn, keeping all residual terms. The inverse-gap derivative used in the first group is
\begin{align}
\partial_b\frac1{\Delta_{nm}\Delta_{nr}}
&=-\frac{\partial_b\Delta_{nm}}{\Delta_{nm}^2\Delta_{nr}}
-\frac{\partial_b\Delta_{nr}}{\Delta_{nm}\Delta_{nr}^2},
\qquad b=i,j,k,l.
\label{eq:s12-t0-w-def}
\end{align}
We first take the terms (vi-1)--(vi-3) in $F^{n,[3]}_{ijkl}$. Using the inverse-gap derivative in Eq.~\eqref{eq:s12-t0-w-def}, we combine them as
\begin{align}
&\sum_{\substack{m,r\ne n\\m\ne r}}\mathcal S_{jkl}\Biggl[
\mathcal R^{nmr}_{ijk}\left(
-\frac{2\partial_l\Delta_{nm}}{\Delta_{nm}^2\Delta_{nr}}
-\frac{2\partial_l\Delta_{nr}}{\Delta_{nm}\Delta_{nr}^2}
-\frac{2\partial_l\Delta_{nr}}{\Delta_{nr}^3}\right)\notag\\*
&\qquad+\mathcal R^{nmr}_{jik}\left(
-\frac{\partial_l\Delta_{nm}}{\Delta_{nm}^2\Delta_{nr}}
-\frac{\partial_l\Delta_{nr}}{\Delta_{nm}\Delta_{nr}^2}
+\frac{\partial_l\Delta_{nm}}{\Delta_{nm}^3}
+\frac{\partial_l\Delta_{nr}}{\Delta_{nr}^3}\right)\notag\\*
&\qquad+\mathcal R^{nmr}_{jkl}\left(
\frac{\partial_i\Delta_{nm}}{\Delta_{nm}^2\Delta_{nr}}
+\frac{\partial_i\Delta_{nr}}{\Delta_{nm}\Delta_{nr}^2}\right)\Biggr]\notag\\*
&=\sum_{\substack{m,r\ne n\\m\ne r}}\mathcal S_{jkl}\left[
(2\mathcal R^{nmr}_{ijk}+\mathcal R^{nmr}_{jik})
\partial_l\frac1{\Delta_{nm}\Delta_{nr}}
-\mathcal R^{nmr}_{jkl}\partial_i\frac1{\Delta_{nm}\Delta_{nr}}\right]\notag\\*
&\quad+2\sum_{\substack{m,r\ne n\\m\ne r}}\mathcal S_{jkl}\left[
\frac{\partial_l\Delta_{nm}}{\Delta_{nm}^3}
\operatorname{Re}\bigl[\Acal^{nm}_j
(\Acal^{mr}_i\Acal^{rn}_k-\Acal^{mr}_k\Acal^{rn}_i)\bigr]\right].
\label{eq:s12-t0-t-canonical}
\end{align}
The last equality uses the reversal relation $\mathcal R^{nrm}_{abc}=\mathcal R^{nmr}_{cba}$ and the field average. We denote the first group on the right by $\mathcal T_{\varepsilon}^n$, and the last line equals $-\mathcal E_{\varepsilon}^n$. Hence the undifferentiated part of (vi) contributes $\mathcal T_{\varepsilon}^n-\mathcal E_{\varepsilon}^n$. Its differentiated part has already been included in Eq.~\eqref{eq:s12-t0-connection-three-band-derivatives}.

For parent (vii), the coefficients of $f_n$ in (vii-1)--(vii-3) are the three terms in the first bracket below. Their common occupation center was fixed in SM Sec.~\ref{sm:directexpansion}, so only the gap decomposition remains.
\begin{align}
&\sum_{\substack{m,r\ne n\\m\ne r}}\mathcal S_{jkl}\Biggl[
\frac{2(\Delta_{nm}+\Delta_{nr})}{\Delta_{nm}\Delta_{nr}^2}
\operatorname{Re}[\Acal^{nm}_i\Acal^{mr}_j(D_l\Acal^{rn}_k)]\notag\\*
&\quad+\frac2{\Delta_{nm}\Delta_{nr}}
\operatorname{Re}[\Acal^{nm}_i(D_l\Acal^{mr}_j)\Acal^{rn}_k]
-\frac{2\Delta_{mr}}{\Delta_{nm}^2\Delta_{nr}}
\operatorname{Re}[(D_l\Acal^{nm}_j)\Acal^{mr}_i\Acal^{rn}_k]\Biggr]\notag\\*
&=2\sum_{\substack{m,r\ne n\\m\ne r}}\frac1{\Delta_{nm}\Delta_{nr}}
\mathcal S_{jkl}\operatorname{Re}\Bigl[
\Acal^{nm}_i(D_l\Acal^{mr}_j)\Acal^{rn}_k
+\Acal^{nm}_i\Acal^{mr}_j(D_l\Acal^{rn}_k)
+(D_l\Acal^{nm}_j)\Acal^{mr}_i\Acal^{rn}_k\Bigr]\notag\\*
&\quad-2\sum_{\substack{m,r\ne n\\m\ne r}}\frac1{\Delta_{nm}^2}
\mathcal S_{jkl}\operatorname{Re}\Bigl[
(D_l\Acal^{nm}_j)
(\Acal^{mr}_i\Acal^{rn}_k-\Acal^{mr}_k\Acal^{rn}_i)\Bigr].
\label{eq:s12-t0-dtl-collected}
\end{align}
We obtain the displayed loop order by conjugating the second product and cyclically reordering the third. The last equality follows from the decompositions
\begin{align}
&\frac{2(\Delta_{nm}+\Delta_{nr})}{\Delta_{nm}\Delta_{nr}^2}
=\frac2{\Delta_{nm}\Delta_{nr}}+\frac2{\Delta_{nr}^2},
\label{eq:s12-t0-dtl-coefficient-one}\\
&-\frac{2\Delta_{mr}}{\Delta_{nm}^2\Delta_{nr}}
=\frac2{\Delta_{nm}\Delta_{nr}}-\frac2{\Delta_{nm}^2},
\label{eq:s12-t0-dtl-coefficient-three}\\
&\sum_{\substack{m,r\ne n\\m\ne r}}\frac1{\Delta_{nr}^2}
\mathcal S_{jkl}\operatorname{Re}
[\Acal^{nm}_i\Acal^{mr}_j(D_l\Acal^{rn}_k)]
=\sum_{\substack{m,r\ne n\\m\ne r}}\frac1{\Delta_{nm}^2}
\mathcal S_{jkl}\operatorname{Re}
[(D_l\Acal^{nm}_j)\Acal^{mr}_k\Acal^{rn}_i],
\label{eq:s12-t0-ub-canonical}
\end{align}
where the last identity follows from conjugation, $m\leftrightarrow r$, and exchange of field indices. We denote the first group on the right of Eq.~\eqref{eq:s12-t0-dtl-collected} by $\mathcal T_D^n$, and the last line equals $-\mathcal E_D^n$. Parent (vii) therefore contributes $\mathcal T_D^n-\mathcal E_D^n$.

The remaining terms of $F^{n,[3]}_{ijkl}$ are (iv-1)--(iv-3). Terms (iv-4) and (iv-5) have already been included in Eq.~\eqref{eq:s12-t0-product-derivatives}. We decompose the combined coefficient of $f_n$ in (iv-1)--(iv-3) as
\begin{align}
&\sum_{\substack{m,r\ne n\\m\ne r}}\mathcal S_{jkl}\left[
\frac{(\Delta_{nm}+\Delta_{nr})\Omega^{nm}_{ij}\mathcal G^{nr}_{kl}}
{\Delta_{nm}\Delta_{nr}^2}
-\frac{\Omega^{nm}_{ij}\mathcal G^{mr}_{kl}}{\Delta_{nm}\Delta_{nr}}
-\frac{\Delta_{mr}\Omega^{mr}_{ij}\mathcal G^{nm}_{kl}}{\Delta_{nm}^2\Delta_{nr}}\right]\notag\\*
&=\sum_{\substack{m,r\ne n\\m\ne r}}\frac1{\Delta_{nm}^2}
\mathcal S_{jkl}[(\Omega^{nr}_{ij}-\Omega^{mr}_{ij})\mathcal G^{nm}_{kl}]
+\sum_{\substack{m,r\ne n\\m\ne r}}\frac1{\Delta_{nm}\Delta_{nr}}
\mathcal S_{jkl}[\Omega^{nm}_{ij}\mathcal G^{nr}_{kl}
-\Omega^{nm}_{ij}\mathcal G^{mr}_{kl}
+\Omega^{mr}_{ij}\mathcal G^{nm}_{kl}].
\label{eq:s12-t0-qqsea-canonical}
\end{align}
The right-hand side follows from the decompositions $(\Delta_{nm}+\Delta_{nr})/(\Delta_{nm}\Delta_{nr}^2)=1/\Delta_{nr}^2+1/(\Delta_{nm}\Delta_{nr})$ in (iv-1) and $-\Delta_{mr}/(\Delta_{nm}^2\Delta_{nr})=-1/\Delta_{nm}^2+1/(\Delta_{nm}\Delta_{nr})$ in (iv-3), together with $m\leftrightarrow r$ in the $1/\Delta_{nr}^2$ part of (iv-1). The two terms with squared gaps in the denominator combine into the first sum, which equals $-\mathcal E_{\Omega\mathcal G}^n$. The mixed-gap pieces of (iv-1) and (iv-3), together with (iv-2), form the second sum, which we denote by $\mathcal T_{\mathrm{rep}}^n$.

Adding the three groups just obtained from Eq.~\eqref{eq:s12-t0-three-band-coefficient} gives
\begin{align}
\mathcal S_{jkl}F^{n,[3]}_{ijkl}
&=\mathcal T_{\varepsilon}^n+\mathcal T_D^n+\mathcal T_{\mathrm{rep}}^n
-\mathcal E_D^n-\mathcal E_{\varepsilon}^n-\mathcal E_{\Omega\mathcal G}^n.
\label{eq:s12-t0-three-band-collected}
\end{align}
We next combine the first two terms using the product rule. The connection-derivative terms obey
\begin{align}
&\sum_{\substack{m,r\ne n\\m\ne r}}\frac1{\Delta_{nm}\Delta_{nr}}
\mathcal S_{jkl}\operatorname{Re}\Bigl[
(D_l\Acal^{nm}_i)\Acal^{mr}_j\Acal^{rn}_k
-\Acal^{nm}_j\Acal^{mr}_k(D_l\Acal^{rn}_i)\Bigr]=0.
\label{eq:s12-t0-first-derivative-cancellation}
\end{align}
Conjugation followed by $m\leftrightarrow r$ and $j\leftrightarrow k$ maps the second product onto the first. Applying the same operations to the other connection derivatives gives
\begin{align}
\mathcal T_D^n
&=2\sum_{\substack{m,r\ne n\\m\ne r}}\frac1{\Delta_{nm}\Delta_{nr}}
\mathcal S_{jkl}\operatorname{Re}\Bigl[
\Acal^{nm}_i(D_l\Acal^{mr}_j)\Acal^{rn}_k
+\Acal^{nm}_i\Acal^{mr}_j(D_l\Acal^{rn}_k)
+(D_l\Acal^{nm}_j)\Acal^{mr}_i\Acal^{rn}_k\Bigr]\notag\\*
&=\sum_{\substack{m,r\ne n\\m\ne r}}\frac1{\Delta_{nm}\Delta_{nr}}
\mathcal S_{jkl}\operatorname{Re}\Bigl[
2(D_l\Acal^{nm}_i)\Acal^{mr}_j\Acal^{rn}_k
+2\Acal^{nm}_i(D_l\Acal^{mr}_j)\Acal^{rn}_k\notag\\*
&\qquad+2\Acal^{nm}_i\Acal^{mr}_j(D_l\Acal^{rn}_k)
+(D_l\Acal^{nm}_j)\Acal^{mr}_i\Acal^{rn}_k\notag\\*
&\qquad+\Acal^{nm}_j(D_l\Acal^{mr}_i)\Acal^{rn}_k
+\Acal^{nm}_j\Acal^{mr}_i(D_l\Acal^{rn}_k)\notag\\*
&\qquad-(D_i\Acal^{nm}_j)\Acal^{mr}_k\Acal^{rn}_l
-\Acal^{nm}_j(D_i\Acal^{mr}_k)\Acal^{rn}_l
-\Acal^{nm}_j\Acal^{mr}_k(D_i\Acal^{rn}_l)\Bigr]\notag\\*
&\quad+\sum_{\substack{m,r\ne n\\m\ne r}}\frac1{\Delta_{nm}\Delta_{nr}}
\mathcal S_{jkl}\operatorname{Re}\Bigl[
(D_i\Acal^{nm}_j-D_j\Acal^{nm}_i)\Acal^{mr}_k\Acal^{rn}_l\notag\\*
&\qquad+\Acal^{nm}_j(D_i\Acal^{mr}_k-D_k\Acal^{mr}_i)\Acal^{rn}_l
+\Acal^{nm}_j\Acal^{mr}_k(D_i\Acal^{rn}_l-D_l\Acal^{rn}_i)\Bigr]\notag\\*
&=\sum_{\substack{m,r\ne n\\m\ne r}}\frac1{\Delta_{nm}\Delta_{nr}}
\mathcal S_{jkl}\Bigl\{
\partial_l(2\mathcal R^{nmr}_{ijk}+\mathcal R^{nmr}_{jik})
-\partial_i\mathcal R^{nmr}_{jkl}\notag\\*
&\qquad+\operatorname{Re}\Bigl[
(D_i\Acal^{nm}_j-D_j\Acal^{nm}_i)\Acal^{mr}_k\Acal^{rn}_l\notag\\*
&\qquad\qquad+\Acal^{nm}_j(D_i\Acal^{mr}_k-D_k\Acal^{mr}_i)\Acal^{rn}_l
+\Acal^{nm}_j\Acal^{mr}_k(D_i\Acal^{rn}_l-D_l\Acal^{rn}_i)\Bigr]\Bigr\}.
\label{eq:s12-t0-three-band-numerator-reconstruction}
\end{align}
The nine derivative insertions in the middle expression come from applying the product rule to the three closed loops in $2\mathcal R^{nmr}_{ijk}+\mathcal R^{nmr}_{jik}$ and $\mathcal R^{nmr}_{jkl}$, each of which contains three factors. The diagonal gauge connections cancel around each loop, leaving the ordinary derivatives on the final right-hand side. The other terms form the three covariant curls shown above.

The inverse-gap derivatives in $\mathcal T_{\varepsilon}^n$, obtained in Eq.~\eqref{eq:s12-t0-t-canonical}, now complete the product rule. Substitution into Eq.~\eqref{eq:s12-t0-three-band-collected} therefore gives
\begin{align}
\mathcal S_{jkl}F^{n,[3]}_{ijkl}
&=\sum_{\substack{m,r\ne n\\m\ne r}}\mathcal S_{jkl}\left[
\partial_l\frac{2\mathcal R^{nmr}_{ijk}+\mathcal R^{nmr}_{jik}}{\Delta_{nm}\Delta_{nr}}
-\partial_i\frac{\mathcal R^{nmr}_{jkl}}{\Delta_{nm}\Delta_{nr}}\right]\notag\\*
&\quad+\sum_{\substack{m,r\ne n\\m\ne r}}\frac1{\Delta_{nm}\Delta_{nr}}
\mathcal S_{jkl}\operatorname{Re}\Bigl[
(D_i\Acal^{nm}_j-D_j\Acal^{nm}_i)\Acal^{mr}_k\Acal^{rn}_l\notag\\*
&\qquad+\Acal^{nm}_j(D_i\Acal^{mr}_k-D_k\Acal^{mr}_i)\Acal^{rn}_l
+\Acal^{nm}_j\Acal^{mr}_k(D_i\Acal^{rn}_l-D_l\Acal^{rn}_i)\Bigr]\notag\\*
&\quad+\mathcal T_{\mathrm{rep}}^n
-\mathcal E_D^n-\mathcal E_{\varepsilon}^n-\mathcal E_{\Omega\mathcal G}^n.
\label{eq:s12-t0-three-band-before-naming}
\end{align}
Combining the gap and numerator derivatives gives the first sum. We denote its tensor before the outer field average by
\begin{align}
N^{n,[3]}_{ijkl}
&\equiv\sum_{\substack{m,r\ne n\\m\ne r}}\left[
\partial_l\frac{2\mathcal R^{nmr}_{ijk}+\mathcal R^{nmr}_{jik}}{\Delta_{nm}\Delta_{nr}}
-\partial_i\frac{\mathcal R^{nmr}_{jkl}}{\Delta_{nm}\Delta_{nr}}\right],
\label{eq:s12-t0-n-three-definition}\\
\mathcal T_{\mathrm{curl}}^n
&\equiv-\sum_{\substack{m,r\ne n\\m\ne r}}\frac1{\Delta_{nm}\Delta_{nr}}
\mathcal S_{jkl}\operatorname{Re}\Bigl[
(D_i\Acal^{nm}_j-D_j\Acal^{nm}_i)\Acal^{mr}_k\Acal^{rn}_l\notag\\*
&\qquad+\Acal^{nm}_j(D_i\Acal^{mr}_k-D_k\Acal^{mr}_i)\Acal^{rn}_l
+\Acal^{nm}_j\Acal^{mr}_k(D_i\Acal^{rn}_l-D_l\Acal^{rn}_i)\Bigr].
\label{eq:s12-t0-curl-remainder-definition}
\end{align}
The minus sign in $\mathcal T_{\mathrm{curl}}^n$ fixes its relation to the positive curl sum in Eq.~\eqref{eq:s12-t0-three-band-before-naming}. The three-band coefficient has consequently been reduced to
\begin{align}
\mathcal S_{jkl}F^{n,[3]}_{ijkl}
&=\mathcal S_{jkl}N^{n,[3]}_{ijkl}
-\mathcal E_D^n-\mathcal E_{\varepsilon}^n-\mathcal E_{\Omega\mathcal G}^n
+\mathcal T_{\mathrm{rep}}^n-\mathcal T_{\mathrm{curl}}^n.
\label{eq:s12-t0-three-band-reduced}
\end{align}
Each of the three $\mathcal E$ terms has the opposite sign to its counterpart in the two-band reduction, Eq.~\eqref{eq:s12-t0-signed-pair-remainders}. This leaves the difference $\mathcal T_{\mathrm{rep}}^n-\mathcal T_{\mathrm{curl}}^n$, which we combine with $F^{n,[4]}$ below.

\subsubsection{Reduction of the four-band coefficient}
\label{sec:s12-t0-four-band-reduction}
The remaining parent is the original four-band coefficient in Eq.~\eqref{eq:s12-t0-four-band-coefficient}. Its field average is
\begin{align}
\mathcal S_{jkl}F^{n,[4]}_{ijkl}
&=\mathcal T_{\mathrm{dist}}^n
\notag\\*
&=\sum_{\substack{m,r,s\ne n\\m,r,s\ \mathrm{distinct}}}\mathcal S_{jkl}
\left[\frac{2\mathcal I^{nmrs}_{ijkl}}{\Delta_{nr}\Delta_{ns}}
+\frac{2\Delta_{mr}\mathcal I^{nmrs}_{jikl}}{\Delta_{nm}\Delta_{nr}\Delta_{ns}}\right].
\label{eq:s12-t0-four-band-collected}
\end{align}
The factors of two are the occupation-center multiplicities already included in the common-occupation parent formula.

\paragraph*{Divided-difference representation and Hall character.}
Before combining the four-band parent with the three-band remainder, we examine how the former depends on occupation and transforms under index permutations. For four mutually distinct band labels, we introduce
\begin{align}
F^{\mathrm{div}}_{nmrs}&=\frac{f_n}{\Delta_{nm}\Delta_{nr}\Delta_{ns}}+\frac{f_m}{\Delta_{mn}\Delta_{mr}\Delta_{ms}}\nonumber\\
&\quad+\frac{f_r}{\Delta_{rn}\Delta_{rm}\Delta_{rs}}+\frac{f_s}{\Delta_{sn}\Delta_{sm}\Delta_{sr}}.
\label{eq:fourband_divided_difference}
\end{align}
This third divided difference of the Fermi function at the four band energies is symmetric under arbitrary permutations of $n,m,r,s$. Undoing the relabeling of the occupation index in Eq.~\eqref{eq:s12-t0-four-band-collected}, we can equivalently write the contribution of the four-band parent to the conductivity as
\begin{equation}
\sigma^{[4],\tau^0}_{i;jkl}=\frac{e^4}{\hbar}\BZ\sum_{nmrs}^{[4]}\Delta_{nm}F^{\mathrm{div}}_{nmrs}\,\mathcal S_{jkl}\mathcal I^{nmrs}_{ijkl},
\label{eq:fourband_divided_conductivity}
\end{equation}
where $\mathcal I^{nmrs}_{ijkl}=\Imag(\Acal^{nm}_i\Acal^{mr}_j\Acal^{rs}_k\Acal^{sn}_l)$ and $\sum^{[4]}$ denotes the ordered sum over four mutually distinct band labels, as defined above. Expanding $F^{\mathrm{div}}_{nmrs}$ and relabeling the ordered band sums reproduces the factors of two in the common-occupation expression. The contributions proportional to $f_n$ and $f_m$ become identical after loop reversal and field symmetrization, as do those proportional to $f_r$ and $f_s$.

Two properties follow from Eq.~\eqref{eq:fourband_divided_conductivity}. First, the divided difference $F^{\mathrm{div}}_{nmrs}$ vanishes whenever a polynomial of degree at most two in energy reproduces the four occupations. In particular, four equally occupied bands give no contribution to this parent.

Second, the four-band parent is itself a pure Hall tensor. Let $\mathcal S^{(4)}_{ijkl}$ denote the normalized average over all permutations of the four Cartesian indices. Under this symmetrization, the geometric loop and its divided-difference weight are invariant under a cyclic relabeling of the four bands. The current-edge energy gap in Eq.~\eqref{eq:fourband_divided_conductivity} can consequently be replaced by its cyclic average,
\begin{equation}
\frac14(\Delta_{nm}+\Delta_{mr}+\Delta_{rs}+\Delta_{sn})=0.
\end{equation}
It follows that
\begin{equation}
\mathcal S^{(4)}_{ijkl}\sigma^{[4],\tau^0}_{i;jkl}=0,\qquad E_i\sigma^{[4],\tau^0}_{i;jkl}E_jE_kE_l=0.
\label{eq:fourband_pure_hall}
\end{equation}
The four-band contribution can therefore be finite even though it does no electrical work on its own. We show below how it enters the derivatives of the positional-shift tensor.

We compare the common-occupation expression in Eq.~\eqref{eq:s12-t0-four-band-collected} with the curl--product difference left by the three-band reduction. To do so, we substitute Eq.~\eqref{eq:s11-offdiagonal-curl} into the three curls in $\mathcal T_{\mathrm{curl}}^n$. The intermediate band introduced on the first, second, and third edges may coincide with $r$, $n$, and $m$, respectively. For such repeated labels, a field--field pair of connections reduces to its metric part after symmetrization, and a current--field pair to its curvature part,
\begin{align}
&\mathcal S_{jkl}\operatorname{Im}
(\Acal^{nr}_i\Acal^{rm}_j\Acal^{mr}_k\Acal^{rn}_l)
=-\frac12\mathcal S_{jkl}[\Omega^{nr}_{ij}\mathcal G^{mr}_{kl}],\notag\\*
&-\mathcal S_{jkl}\operatorname{Im}
(\Acal^{nr}_j\Acal^{rm}_i\Acal^{mr}_k\Acal^{rn}_l)
=-\frac12\mathcal S_{jkl}[\Omega^{mr}_{ij}\mathcal G^{nr}_{kl}],
\label{eq:s12-t0-repeated-two}\\
&\mathcal S_{jkl}\operatorname{Im}
(\Acal^{nm}_j\Acal^{mn}_i\Acal^{nr}_k\Acal^{rn}_l)
=\frac12\mathcal S_{jkl}[\Omega^{nm}_{ij}\mathcal G^{nr}_{kl}],\notag\\*
&-\mathcal S_{jkl}\operatorname{Im}
(\Acal^{nm}_j\Acal^{mn}_k\Acal^{nr}_i\Acal^{rn}_l)
=\frac12\mathcal S_{jkl}[\Omega^{nr}_{ij}\mathcal G^{nm}_{kl}],
\label{eq:s12-t0-repeated-four}\\
&\mathcal S_{jkl}\operatorname{Im}
(\Acal^{nm}_j\Acal^{mr}_k\Acal^{rm}_i\Acal^{mn}_l)
=\frac12\mathcal S_{jkl}[\Omega^{mr}_{ij}\mathcal G^{nm}_{kl}],\notag\\*
&-\mathcal S_{jkl}\operatorname{Im}
(\Acal^{nm}_j\Acal^{mr}_k\Acal^{rm}_l\Acal^{mn}_i)
=-\frac12\mathcal S_{jkl}[\Omega^{nm}_{ij}\mathcal G^{mr}_{kl}].
\label{eq:s12-t0-repeated-six}
\end{align}
All six products carry the same gap factor $1/(\Delta_{nm}\Delta_{nr})$. Numbering them 1--6 in the displayed order, we pair (1,6), (2,5), and (3,4) and interchange $m$ and $r$ in the first member of each pair. The three pairs then reproduce the $-\Omega^{nm}_{ij}\mathcal G^{mr}_{kl}$, $+\Omega^{mr}_{ij}\mathcal G^{nm}_{kl}$, and $+\Omega^{nm}_{ij}\mathcal G^{nr}_{kl}$ terms of $\mathcal T_{\mathrm{rep}}^n$ in Eq.~\eqref{eq:s12-t0-qqsea-canonical}, respectively.

When all labels are distinct, substituting the curls gives six products that reduce to the same loops,
\begin{align}
&\sum_{\substack{m,r,s\ne n\\m,r,s\ \mathrm{distinct}}}
\frac{\mathcal S_{jkl}\operatorname{Im}
(\Acal^{ns}_i\Acal^{sm}_j\Acal^{mr}_k\Acal^{rn}_l)}
{\Delta_{nm}\Delta_{nr}}
=\sum_{\substack{m,r,s\ne n\\m,r,s\ \mathrm{distinct}}}
\frac{\mathcal S_{jkl}\mathcal I^{nmrs}_{ijkl}}{\Delta_{nr}\Delta_{ns}},
\label{eq:s12-t0-distinct-one}\\
&-\sum_{\substack{m,r,s\ne n\\m,r,s\ \mathrm{distinct}}}
\frac{\mathcal S_{jkl}\operatorname{Im}
(\Acal^{ns}_j\Acal^{sm}_i\Acal^{mr}_k\Acal^{rn}_l)}
{\Delta_{nm}\Delta_{nr}}
=-\sum_{\substack{m,r,s\ne n\\m,r,s\ \mathrm{distinct}}}
\frac{\mathcal S_{jkl}\mathcal I^{nmrs}_{jikl}}{\Delta_{nr}\Delta_{ns}},
\label{eq:s12-t0-distinct-two}\\
&\sum_{\substack{m,r,s\ne n\\m,r,s\ \mathrm{distinct}}}
\frac{\mathcal S_{jkl}\operatorname{Im}
(\Acal^{nm}_j\Acal^{ms}_i\Acal^{sr}_k\Acal^{rn}_l)}
{\Delta_{nm}\Delta_{nr}}
=\sum_{\substack{m,r,s\ne n\\m,r,s\ \mathrm{distinct}}}
\frac{\mathcal S_{jkl}\mathcal I^{nmrs}_{jikl}}{\Delta_{nm}\Delta_{ns}},
\label{eq:s12-t0-distinct-three}\\
&-\sum_{\substack{m,r,s\ne n\\m,r,s\ \mathrm{distinct}}}
\frac{\mathcal S_{jkl}\operatorname{Im}
(\Acal^{nm}_j\Acal^{ms}_k\Acal^{sr}_i\Acal^{rn}_l)}
{\Delta_{nm}\Delta_{nr}}
=\sum_{\substack{m,r,s\ne n\\m,r,s\ \mathrm{distinct}}}
\frac{\mathcal S_{jkl}\mathcal I^{nmrs}_{jikl}}{\Delta_{nm}\Delta_{ns}},
\label{eq:s12-t0-distinct-four}\\
&\sum_{\substack{m,r,s\ne n\\m,r,s\ \mathrm{distinct}}}
\frac{\mathcal S_{jkl}\operatorname{Im}
(\Acal^{nm}_j\Acal^{mr}_k\Acal^{rs}_i\Acal^{sn}_l)}
{\Delta_{nm}\Delta_{nr}}
=-\sum_{\substack{m,r,s\ne n\\m,r,s\ \mathrm{distinct}}}
\frac{\mathcal S_{jkl}\mathcal I^{nmrs}_{jikl}}{\Delta_{nr}\Delta_{ns}},
\label{eq:s12-t0-distinct-five}\\
&-\sum_{\substack{m,r,s\ne n\\m,r,s\ \mathrm{distinct}}}
\frac{\mathcal S_{jkl}\operatorname{Im}
(\Acal^{nm}_j\Acal^{mr}_k\Acal^{rs}_l\Acal^{sn}_i)}
{\Delta_{nm}\Delta_{nr}}
=\sum_{\substack{m,r,s\ne n\\m,r,s\ \mathrm{distinct}}}
\frac{\mathcal S_{jkl}\mathcal I^{nmrs}_{ijkl}}{\Delta_{nr}\Delta_{ns}}.
\label{eq:s12-t0-distinct-six}
\end{align}
These equalities follow from the relabelings $(m,r,s)\to(r,s,m)$ for the first two products, $(m,r,s)\to(m,s,r)$ for the third, $(m,r,s)\to(s,m,r)$ for the fourth, and $(m,r,s)\to(s,r,m)$ for the last two. Products four through six also require reversal, conjugation, and relabeling of the field indices. The two $\mathcal I_{ijkl}^{nmrs}$ terms add directly, and the four $\mathcal I_{jikl}^{nmrs}$ terms combine through
\begin{align}
&\frac2{\Delta_{nm}\Delta_{ns}}
-\frac2{\Delta_{nr}\Delta_{ns}}
=\frac{2\Delta_{mr}}{\Delta_{nm}\Delta_{nr}\Delta_{ns}}.
\label{eq:s12-t0-distinct-gap-identity}
\end{align}
Adding the terms with repeated labels and those with four distinct labels gives
\begin{align}
&\sum_{\substack{m,r\ne n\\m\ne r}}\frac1{\Delta_{nm}\Delta_{nr}}
\mathcal S_{jkl}[\Omega^{nm}_{ij}\mathcal G^{nr}_{kl}
-\Omega^{nm}_{ij}\mathcal G^{mr}_{kl}+\Omega^{mr}_{ij}\mathcal G^{nm}_{kl}]+\sum_{\substack{m,r,s\ne n\\m,r,s\ \mathrm{distinct}}}\mathcal S_{jkl}
\left[\frac{2\mathcal I^{nmrs}_{ijkl}}{\Delta_{nr}\Delta_{ns}}
+\frac{2\Delta_{mr}\mathcal I^{nmrs}_{jikl}}
{\Delta_{nm}\Delta_{nr}\Delta_{ns}}\right]\notag\\*
&=-\sum_{\substack{m,r\ne n\\m\ne r}}\frac1{\Delta_{nm}\Delta_{nr}}
\mathcal S_{jkl}\operatorname{Re}\Bigl[
(D_i\Acal^{nm}_j-D_j\Acal^{nm}_i)\Acal^{mr}_k\Acal^{rn}_l\notag\\*
&\qquad+\Acal^{nm}_j(D_i\Acal^{mr}_k-D_k\Acal^{mr}_i)\Acal^{rn}_l
+\Acal^{nm}_j\Acal^{mr}_k(D_i\Acal^{rn}_l-D_l\Acal^{rn}_i)\Bigr].
\label{eq:s12-t0-product-four-band-matching}
\end{align}
The left-hand side is $\mathcal T_{\mathrm{rep}}^n+\mathcal T_{\mathrm{dist}}^n$, and the right-hand side is $\mathcal T_{\mathrm{curl}}^n$. Since $\mathcal T_{\mathrm{dist}}^n=\mathcal S_{jkl}F^{n,[4]}_{ijkl}$ by Eq.~\eqref{eq:s12-t0-four-band-collected}, solving this identity for the four-band coefficient gives
\begin{align}
\mathcal S_{jkl}F^{n,[4]}_{ijkl}
&=\mathcal T_{\mathrm{curl}}^n-\mathcal T_{\mathrm{rep}}^n.
\label{eq:s12-t0-four-band-reduced}
\end{align}
This is the negative of the curl--product difference retained in Eq.~\eqref{eq:s12-t0-three-band-reduced}.

\subsubsection{Cancellation of the intermediate remainders}
\label{sec:s12-t0-remainder-cancellation}
The table identifies the parent terms that cancel each of the three remainders in the pair contribution of Eq.~\eqref{eq:s12-t0-two-band-coefficient}.
\begin{center}
\small
\begin{tabular}{@{}p{0.19\linewidth}p{0.34\linewidth}p{0.39\linewidth}@{}}
\toprule
Pair remainder & Terms supplying its opposite & Contribution retained after cancellation\\
\midrule
$\mathcal E_{\varepsilon}^n$ & (vi-1)--(vi-3); last line of Eq.~\eqref{eq:s12-t0-t-canonical} & $\mathcal T_{\varepsilon}^n$: derivatives of the inverse gaps\\[5pt]
$\mathcal E_D^n$ & (vii-1)--(vii-3); last line of Eq.~\eqref{eq:s12-t0-dtl-collected} & $\mathcal T_D^n$: covariant derivatives of the loop numerator\\[5pt]
$\mathcal E_{\Omega\mathcal G}^n$ & Square-gap pieces of (iv-1) and (iv-3); first sum on the right-hand side of Eq.~\eqref{eq:s12-t0-qqsea-canonical} & $\mathcal T_{\mathrm{rep}}^n$: the remaining parts of (iv-1), (iv-3), and (iv-2)\\
\bottomrule
\end{tabular}
\end{center}
We now add the independently reduced coefficients in Eqs.~\eqref{eq:s12-t0-signed-pair-remainders} and \eqref{eq:s12-t0-three-band-reduced}, keeping the four-band coefficient explicit,
\begin{align}
&\mathcal S_{jkl}\bigl(F^{n,[2]}_{ijkl}+F^{n,[3]}_{ijkl}+F^{n,[4]}_{ijkl}\bigr)\notag\\*
&=\bigl[\mathcal S_{jkl}N^{n,[2]}_{ijkl}
+\mathcal E_D^n+\mathcal E_{\varepsilon}^n+\mathcal E_{\Omega\mathcal G}^n\bigr]\notag\\*
&\quad+\bigl[\mathcal S_{jkl}N^{n,[3]}_{ijkl}
-\mathcal E_D^n-\mathcal E_{\varepsilon}^n-\mathcal E_{\Omega\mathcal G}^n
+\mathcal T_{\mathrm{rep}}^n-\mathcal T_{\mathrm{curl}}^n\bigr]\notag\\*
&\quad+\mathcal S_{jkl}F^{n,[4]}_{ijkl}\notag\\*
&=\mathcal S_{jkl}\bigl(N^{n,[2]}_{ijkl}+N^{n,[3]}_{ijkl}\bigr)
+\mathcal T_{\mathrm{rep}}^n-\mathcal T_{\mathrm{curl}}^n
+\mathcal S_{jkl}F^{n,[4]}_{ijkl}\notag\\*
&=\mathcal S_{jkl}\bigl(N^{n,[2]}_{ijkl}+N^{n,[3]}_{ijkl}\bigr)
+\mathcal T_{\mathrm{rep}}^n-\mathcal T_{\mathrm{curl}}^n
+\bigl(\mathcal T_{\mathrm{curl}}^n-\mathcal T_{\mathrm{rep}}^n\bigr)\notag\\*
&=\mathcal S_{jkl}\bigl(N^{n,[2]}_{ijkl}+N^{n,[3]}_{ijkl}\bigr).
\label{eq:s12-t0-parent-cancellation-ledger}
\end{align}
The three $\mathcal E$ remainders cancel in the second equality. In the third we use the independently derived four-band identity, Eq.~\eqref{eq:s12-t0-four-band-reduced}, so that the remaining curl--product difference cancels in the last step. The left-hand side is $\mathcal S_{jkl}F^n_{ijkl}$ by Eq.~\eqref{eq:s12-t0-band-decomposition}. The full coefficient thus reduces to two derivative blocks, which we combine in the tensor
\begin{align}
N^n_{ijkl}
&\equiv N^{n,[2]}_{ijkl}+N^{n,[3]}_{ijkl}\notag\\*
&=\sum_{m\ne n}\left[
3\partial_j\frac{\Gam^{nm,\mathrm{cyc}}_{ikl}}{\Delta_{nm}^2}
-\partial_i\frac{\Gam^{nm,\mathrm{cyc}}_{jkl}}{\Delta_{nm}^2}
+\frac12\partial_k\partial_l\frac{\Omega^{nm}_{ij}}{\Delta_{nm}^2}\right]
+\sum_{\substack{m,r\ne n\\m\ne r}}\left[
\partial_l\frac{2\mathcal R^{nmr}_{ijk}+\mathcal R^{nmr}_{jik}}{\Delta_{nm}\Delta_{nr}}
-\partial_i\frac{\mathcal R^{nmr}_{jkl}}{\Delta_{nm}\Delta_{nr}}\right].
\label{eq:s12-t0-n-total-definition}
\end{align}
For the three-band term, Hermitian reversal and $m\leftrightarrow r$, followed by the field average, imply
\begin{align}
&\sum_{\substack{m,r\ne n\\m\ne r}}\mathcal S_{jkl}
\partial_l\frac{2\mathcal R^{nmr}_{ijk}+\mathcal R^{nmr}_{jik}}
{\Delta_{nm}\Delta_{nr}}
=3\sum_{\substack{m,r\ne n\\m\ne r}}\mathcal S_{jkl}
\partial_j\frac{\mathcal R^{nmr,\mathrm{cyc}}_{ikl}}
{\Delta_{nm}\Delta_{nr}}.
\label{eq:s12-t0-three-band-symmetry}
\end{align}
Equation~\eqref{eq:s12-t0-parent-cancellation-ledger} establishes $\mathcal S_{jkl}F^n_{ijkl}=\mathcal S_{jkl}N^n_{ijkl}$. Applying the field average to Eq.~\eqref{eq:s12-t0-n-total-definition} and using Eq.~\eqref{eq:s12-t0-three-band-symmetry} gives
\begin{align}
\mathcal S_{jkl}N^n_{ijkl}
&=\mathcal S_{jkl}\Biggl\{
3\partial_j\left[
\sum_{m\ne n}\frac{\Gam^{nm,\mathrm{cyc}}_{ikl}}{\Delta_{nm}^2}
+\sum_{\substack{m,r\ne n\\m\ne r}}\frac{\mathcal R^{nmr,\mathrm{cyc}}_{ikl}}{\Delta_{nm}\Delta_{nr}}\right]
-\partial_i\left[
\sum_{m\ne n}\frac{\Gam^{nm,\mathrm{cyc}}_{jkl}}{\Delta_{nm}^2}
+\sum_{\substack{m,r\ne n\\m\ne r}}\frac{\mathcal R^{nmr,\mathrm{cyc}}_{jkl}}{\Delta_{nm}\Delta_{nr}}\right]
+\frac12\partial_k\partial_l\sum_{m\ne n}\frac{\Omega^{nm}_{ij}}{\Delta_{nm}^2}\Biggr\}\notag\\*
&=\mathcal S_{jkl}\left[
\partial_j\mathcal P^n_{i|kl}-\frac13\partial_i\mathcal P^n_{j|kl}
+\frac12\partial_k\partial_l\widetilde\Omega^n_{ij}\right].
\label{eq:s12-t0-complete-occupation-identity}
\end{align}
The last line uses the definitions in Eqs.~\eqref{eq:s12-t0-summed-pair} and \eqref{eq:s12-t0-positional-tensor}. These identities hold pointwise in $\bm k$ after the band sums and the field average, before any integration by parts in momentum space. The result agrees with the original coefficient for $\mathcal S_{jkl}F^n$, as required by Eq.~\eqref{eq:s12-t0-all-before-ibp}.

\subsubsection{Final integrations by parts}
\label{sec:s12-t0-final-ibp}
Using $\mathcal S_{jkl}F^n_{ijkl}=\mathcal S_{jkl}N^n_{ijkl}$ from Eq.~\eqref{eq:s12-t0-parent-cancellation-ledger}, we substitute Eq.~\eqref{eq:s12-t0-complete-occupation-identity} into Eq.~\eqref{eq:s12-t0-all-before-ibp}. The positional derivative block combines with $\frac23f_n^{(1)}u^n_i\mathcal P^n_{j|kl}$, which originates from (ii-3) and (vi-4). For fixed $n$, integration by parts gives
\begin{align}
&\BZ\left[f_n\left(\partial_j\mathcal P^n_{i|kl}-\frac13\partial_i\mathcal P^n_{j|kl}\right)
+\frac23 f_n^{(1)}u^n_i\mathcal P^n_{j|kl}\right]\notag\\*
&=\BZ f_n^{(1)}\left[-u^n_j\mathcal P^n_{i|kl}
+\frac13u^n_{i}\mathcal P^n_{j|kl}+\frac23u^n_{i}\mathcal P^n_{j|kl}\right]\notag\\*
&=\BZ f_n^{(1)}(u^n_i\mathcal P^n_{j|kl}-u^n_j\mathcal P^n_{i|kl}).
\label{eq:s12-t0-ibp-p-combined}
\end{align}
Here we have used $\partial_a f_n^{(p)}=f_n^{(p+1)}u^n_a$, and the boundary terms vanish by periodicity. The same identities hold after applying $\mathcal S_{jkl}$ and summing over $n$. For the weighted-curvature term, integration by parts with respect to $k_k$ and then $k_l$ gives
\begin{align}
\frac12\BZ f_n\partial_k\partial_l\widetilde\Omega^n_{ij}
&=-\frac12\BZ(\partial_kf_n)\partial_l\widetilde\Omega^n_{ij}
=\frac12\BZ(\partial_l\partial_kf_n)\widetilde\Omega^n_{ij}\notag\\*
&=\frac12\BZ(f_n^{(2)}u^n_ku^n_l+f_n^{(1)}u^n_{kl})\widetilde\Omega^n_{ij}.
\label{eq:s12-t0-curvature-ibp}
\end{align}
Finally, the $L^n$ term from (ii-4) and (vi-5), and the $C^n$ term from (ii-5) and (vi-6), can each be integrated by parts once:
\begin{align}
&-\BZ f_n^{(2)}u^n_iL^n_{jkl}
=\BZ f_n^{(1)}\partial_iL^n_{jkl},
\label{eq:s12-t0-connection-ibp-1}\\
&\frac16\BZ f_n^{(3)}u^n_iC^n_{jkl}
=-\frac16\BZ f_n^{(2)}\partial_iC^n_{jkl}.
\label{eq:s12-t0-connection-ibp}
\end{align}
The curvature--metric terms from [(iii-3)+(iv-5)] and [(iii-2)+(iv-4)], as well as term (i-3), already contain derivatives of the occupation and remain unchanged.

\subsubsection{Three geometric contributions}
\label{sec:s12-t0-three-blocks}
Restoring the prefactor $e^4/\hbar$, we obtain
\begin{align}
&\sigma_{i;jkl}(\tau^0)
=\sigma^{\mathcal P}_{i;jkl}+\sigma^{\Omega}_{i;jkl}
+\sigma^{\mathrm{SC}}_{i;jkl},
\label{eq:s12-tau0-total}
\end{align}
with
\begin{align}
\sigma^{\mathcal P}_{i;jkl}
&=\frac{e^4}{\hbar}\sum_n\BZ f_n^{(1)}\mathcal S_{jkl}
[u^n_i\mathcal P^n_{j|kl}-u^n_j\mathcal P^n_{i|kl}]\notag\\*
&=\frac{e^4}{\hbar}\sum_n\BZ f_n\mathcal S_{jkl}
[\partial_j\mathcal P^n_{i|kl}-\partial_i\mathcal P^n_{j|kl}],
\label{eq:s12-tau0-p}
\end{align}
\begin{align}
\sigma^{\Omega}_{i;jkl}
&=\frac{e^4}{\hbar}\sum_n\BZ\mathcal S_{jkl}\Biggl[
f_n^{(1)}\left(\frac12\widetilde\Omega^n_{ij}u^n_{kl}+\frac12\Omega^n_{ij}\widetilde{\mathcal G}^n_{kl}\right)+f_n^{(2)}\left(\frac12\widetilde\Omega^n_{ij}u^n_ku^n_l-\frac12\Omega^n_{ij}\mathcal G^n_{kl}\right)
+\frac{f_n^{(3)}}{24}\Omega^n_{ij}u^n_{kl}\Biggr],
\label{eq:s12-tau0-omega}
\end{align}
\begin{align}
\sigma^{\mathrm{SC}}_{i;jkl}
&=\frac{e^4}{\hbar}\sum_n\BZ\mathcal S_{jkl}
\left[-f_n^{(2)}u^n_iL^n_{jkl}+\frac16f_n^{(3)}u^n_iC^n_{jkl}\right]\notag\\*
&=\frac{e^4}{\hbar}\sum_n\BZ\mathcal S_{jkl}
\left[f_n^{(1)}\partial_iL^n_{jkl}-\frac16f_n^{(2)}\partial_iC^n_{jkl}\right].
\label{eq:s12-tau0-sc}
\end{align}
The positional block $\sigma^{\mathcal P}$ is the antisymmetrized derivative (curl) of $\mathcal P^n$. The curvature block $\sigma^{\Omega}$ consists of the weighted-curvature quadrupole, the curvature--metric products, and the curvature--Hessian correction. The symplectic-connection block $\sigma^{\mathrm{SC}}$ contains $L^n$ and $C^n$, including their real three-band loops. We reserve the label SC for this full combination, which extends beyond the imaginary-connection parent (ii).

\subsubsection{Location of the constant BCQ partner in the final curvature block}
\label{sec:s12-bcq-constant-map}
We express the common-$n$ curvature term in the parent formula using derivatives of the inverse gap,
\begin{align}
\sigma^{\mathrm{QG},\Omega}_{i;jkl}(\tau^0)
&=\frac{e^4}{\hbar}\BZ\sum_{nm}^{[2]}
\mathcal S_{jkl}\left[\Omega^{nm}_{ij}
\left(\frac12 f_n\partial_k\partial_l\frac1{\Delta_{nm}^2}
+\frac1{24}f_n^{(3)}u^n_{kl}\right)\right],
\label{eq:s12-bcq-map-raw-constant}\\
\frac12\partial_k\partial_l\frac1{\Delta_{nm}^2}
&=\frac{3(\partial_k\Delta_{nm})(\partial_l\Delta_{nm})}
{\Delta_{nm}^4}
-\frac{\partial_k\partial_l\Delta_{nm}}{\Delta_{nm}^3}.
\label{eq:s12-bcq-map-gap-derivative}
\end{align}
The lifetime-independent counterpart of the BCQ thus contains both $f_n^{(3)}u^n_{kl}\Omega^{nm}_{ij}/24$ and the gap-derivative term. To locate these contributions in the final curvature block, we apply the product rule to the gap-weighted curvature,
\begin{align}
\frac12\partial_k\partial_l
\left(\frac{\Omega^{nm}_{ij}}{\Delta_{nm}^2}\right)
&=\frac12\Omega^{nm}_{ij}\partial_k\partial_l\frac1{\Delta_{nm}^2}
+\frac1{2\Delta_{nm}^2}\partial_k\partial_l\Omega^{nm}_{ij}+\frac12\left(\partial_k\frac1{\Delta_{nm}^2}\right)
\partial_l\Omega^{nm}_{ij}
+\frac12\left(\partial_l\frac1{\Delta_{nm}^2}\right)
\partial_k\Omega^{nm}_{ij}.
\label{eq:s12-bcq-map-product-rule}
\end{align}
Under $\mathcal S_{jkl}$, the last two terms are equal. Substituting this identity into the curvature part of Eq.~\eqref{eq:s12-t0-complete-occupation-identity} and adding the curvature--metric terms of Eq.~\eqref{eq:s12-t0-all-before-ibp}, we obtain
\begin{align}
\sigma^{\Omega}_{i;jkl}
&=\sigma^{\mathrm{QG},\Omega}_{i;jkl}(\tau^0)
+\frac{e^4}{\hbar}\BZ\sum_{nm}^{[2]}f_n\mathcal S_{jkl}
\left[\frac{\partial_k\partial_l\Omega^{nm}_{ij}}{2\Delta_{nm}^2}
+\left(\partial_k\frac1{\Delta_{nm}^2}\right)
\partial_l\Omega^{nm}_{ij}\right]\notag\\
&\quad+\frac{e^4}{\hbar}\sum_n\BZ\mathcal S_{jkl}
\left[\Omega^n_{ij}\left(\frac12 f_n^{(1)}\widetilde{\mathcal G}^n_{kl}
-\frac12f_n^{(2)}\mathcal G^n_{kl}\right)\right]\notag\\*
&=\frac{e^4}{\hbar}\sum_n\BZ\mathcal S_{jkl}
\left[\frac12f_n\partial_k\partial_l\widetilde\Omega^n_{ij}
+\Omega^n_{ij}\left(\frac12 f_n^{(1)}\widetilde{\mathcal G}^n_{kl}
-\frac12f_n^{(2)}\mathcal G^n_{kl}
+\frac1{24}f_n^{(3)}u^n_{kl}\right)\right],
\label{eq:s12-bcq-map-completed-parent}
\end{align}
where $\Omega^n$ and $\widetilde\Omega^n$ are defined in Eqs.~\eqref{eq:s12-t0-positional-tensor-1} and \eqref{eq:s12-t0-summed-pair}. With the integration by parts in Eq.~\eqref{eq:s12-t0-curvature-ibp}, the last line reproduces Eq.~\eqref{eq:s12-tau0-omega}.

Equation~\eqref{eq:s12-bcq-map-completed-parent} shows why parent (i) accounts for only part of $\sigma^{\Omega}$. The second term on the first line, involving derivatives of $\Omega^{nm}_{ij}$, comes from the other parents through the occupation identity in Eq.~\eqref{eq:s12-t0-complete-occupation-identity}. Parents (iii) and (iv) supply the curvature--metric terms. Integration by parts can redistribute these terms without changing the full block.

\subsubsection{Tensor character and scope of the reduction}
\label{sec:s12-t0-scope}
The positional and curvature blocks do no electrical work. Contracting $\sigma^{\mathcal P}_{i;jkl}$ with four copies of the field cancels its two velocity--position terms, and the same contraction of $\sigma^{\Omega}_{i;jkl}$ vanishes by the antisymmetry of $\Omega^n_{ij}$ and $\widetilde\Omega^n_{ij}$. Hence the fully symmetric (Ohmic) part of $\sigma_{i;jkl}(\tau^0)$ resides entirely in $\sigma^{\mathrm{SC}}_{i;jkl}$, even though the split into blocks is not unique under integrations by parts. For a fixed direction $a$, with no summation, the longitudinal component is
\begin{align}
\sigma_{a;aaa}(\tau^0)
&=\frac{e^4}{\hbar}\sum_n\BZ
\left[f_n^{(1)}\partial_aL^n_{aaa}
-\frac16f_n^{(2)}\partial_aC^n_{aaa}\right]\notag\\*
&=\frac{e^4}{\hbar}\sum_n\BZ u^n_a
\left[-f_n^{(2)}L^n_{aaa}+\frac16f_n^{(3)}C^n_{aaa}\right].
\label{eq:s12-t0-longitudinal}
\end{align}
A lifetime-independent response can therefore have an Ohmic component. All constant terms can be written as Fermi-surface integrals. Under the assumptions below, they vanish at zero temperature if the chemical potential lies in a gap. This result applies to the asymptotic coefficient in the clean limit and does not imply that the exact response vanishes at finite broadening.

The cancellation requires complete sums over intermediate bands. Differentiating the pair numerators leaves three-band terms. The three-band loops (vi), the loops with derivative insertions (vii), and the products (iv) cancel these terms. In turn, the covariant curls in the three-band derivatives generate four-band terms. The four-band loops (viii) and the remaining products account for these terms, so the final expression contains the four-band contribution without an explicit four-band sum.

The curl identity in Eq.~\eqref{eq:s11-offdiagonal-curl} requires a complete eigenbasis. It therefore applies to finite tight-binding models and to finite effective orbital Hamiltonians whenever their full eigenbasis is used. If one simply discards some bands and keeps the original eigenstates of the others, the identity need no longer hold.

The ordered sums, field average, and width prescription are those of SM Sec.~\ref{sm:directexpansion}. The reduction further assumes bands that are nondegenerate throughout the Brillouin zone, smooth periodic gauge-invariant integrands, and a smooth Fermi function. We take the zero-temperature limit afterward in the distributional sense. The nondegeneracy assumption excludes $\mathcal{PT}$-symmetric systems with Kramers-degenerate bands, which require a non-Abelian generalization. Points where an interband gap closes, such as Weyl points, also require separate treatment because the integrations by parts are no longer justified there.

The comparison with positional-shift and other constant-order formulas is given in Sec.~\ref{sec:s12-comparison-constant}.

\clearpage

\section{Comparison with previous formulations}
\label{sec:s12-comparison}
Several earlier formulations involve the same geometric tensors. Comparing transport coefficients also requires matching the field coupling, steady-state distribution, relaxation rates, and order of limits. Table~\ref{tab:s12-comparison-overview} separates the established structures from the coefficients determined by the scalar reservoir of Sec.~\ref{sec:formalism}. Section~\ref{app:TRparity} gives the time-reversal properties.

\begin{table*}[b]
\caption{Comparison of the terms in the lifetime expansion of Eq.~\eqref{eq:directhierarchy} with
previous formulations. ``Agreement'' refers to the structure or
coefficient that coincides after the conventions are translated;
``Difference'' lists the origin of any discrepancy.}
\label{tab:s12-comparison-overview}
\renewcommand{\arraystretch}{1.15}
\begin{ruledtabular}
\linespread{1}\footnotesize
\begin{tabular}{p{0.17\textwidth}p{0.17\textwidth}p{0.21\textwidth}p{0.22\textwidth}p{0.16\textwidth}}
Term & Reference & Agreement & Difference & Present result \tabularnewline
\hline
\raggedright $\sigma^{\mathrm{ND},\tau^3}$ ($\tau^3$) & \raggedright Resta~\cite{Resta2022NonlinearDrude}; Liu \textit{et al.}~\cite{LiuThirdOrder2022}, Eq.~(18) & \raggedright Identical to the bare-band Boltzmann result, Eq.~\eqref{eq:s12-lit-rta-distribution} & \raggedright Mandal \textit{et al.}~\cite{MandalThirdOrder2024}: extra $1/6$ from the rate $r/\tau$ & \raggedright Established \tabularnewline
\raggedright $\sigma^{\mathrm{BCQ}}$ ($\tau^2$) & \raggedright Zhang \textit{et al.}~\cite{Zhang2023BerryMultipoles}; Mandal \textit{et al.}~\cite{MandalThirdOrder2024}, Eq.~(18) & \raggedright Same curvature-quadrupole structure & \raggedright --- & \raggedright Established; time-reversal odd \tabularnewline
\raggedright $\sigma^{\mathrm{ND},\tau}$ ($\tau$) & \raggedright Second-order analogs~\cite{UlrichGeometry2026,Kitamura2026,Guo2026,Shibata2026} & \raggedright One drift of the dispersion source of Ref.~\cite{Kitamura2026} & \raggedright Absent from Eq.~\eqref{eq:s12-lit-rta-distribution} and from BCP formulas & \raggedright Explicit third-order coefficient from the complete Keldysh kernel \tabularnewline
\raggedright $\sigma^{\mathrm{QM,BCP}}+\sigma^{\mathrm{QM,QMQ}}$ ($\tau$) & \raggedright Liu \textit{et al.}~\cite{LiuThirdOrder2022}, Eq.~(17); Liu \textit{et al.}~\cite{Liu2025QuantumMetricQuadrupole}; Gong \textit{et al.}~\cite{GongThirdOrder2026} & \raggedright Exact agreement with Ref.~\cite{LiuThirdOrder2022} for $G^{\mathrm{BCP},n}=\widetilde{\mathcal G}^n$ & \raggedright Ref.~\cite{GongThirdOrder2026}: Hall-antisymmetrized; Refs.~\cite{MandalThirdOrder2024,Fang2024Altermagnet,FarragThirdOrder2026}: different weights of $A$ and $B$, and no $D$ term (Table~\ref{tab:s12-comparison-metric}) & \raggedright Established; multiband weights retained \tabularnewline
\raggedright $\sigma^{\mathrm{QMH}}$ ($\tau$) & \raggedright Kitamura \textit{et al.}~\cite{Kitamura2026}, Eqs.~(46), (55) and Appendix D (occupation source and drift) & \raggedright One drift of the band-metric source & \raggedright Not absorbable into the coefficient of the BCP block & \raggedright Explicit third-order coefficient from the complete Keldysh kernel \tabularnewline
\raggedright $\sigma^{\Lambda}$, $\sigma^{\mathrm{QM},\nabla}$, $\sigma^{\mathcal T,\mathcal I}(\tau)$ & \raggedright --- & \raggedright --- & \raggedright In two bands the two remainders cancel each other; the explicit loop is absent & \raggedright Exact torsion-mediated cancellation, Eq.~\eqref{eq:tau1cancellation} \tabularnewline
\raggedright $\sigma^{\mathcal P}$ ($\tau^0$) & \raggedright Gao \textit{et al.}~\cite{GYN2014}; Xiang \textit{et al.}~\cite{XiangThirdOrder2023}; Farrag \textit{et al.}~\cite{FarragThirdOrder2026}, Eqs.~(35)--(37) & \raggedright Curl of the second-order positional shift & \raggedright Ref.~\cite{FarragThirdOrder2026}: unit weight of the symmetrized pair term & \raggedright Complete multiband weights, including the three-state loop \tabularnewline
\raggedright $\sigma^{\Omega}$ ($\tau^0$) & \raggedright Mandal \textit{et al.}~\cite{MandalThirdOrder2024}, Eq.~(23) & \raggedright Inverse-gap-squared constant curvature term & \raggedright Coefficient depends on the relaxation prescription; two bands only in Ref.~\cite{MandalThirdOrder2024} & \raggedright Includes curvature--metric and curvature--Hessian terms \tabularnewline
\raggedright $\sigma^{\mathrm{SC}}$ ($\tau^0$) & \raggedright Mandal \textit{et al.}~\cite{MandalThirdOrder2024}, Eqs.~(24), (26); Cao \textit{et al.}~\cite{Cao2026Symplectic} & \raggedright Symplectic-connection response; two-band longitudinal term & \raggedright Longitudinal energy weight (Table~\ref{tab:s12-comparison-ohmic}); enters with the real three-band loop & \raggedright Complete multiband weights \tabularnewline
\end{tabular}
\end{ruledtabular}
\end{table*}

\subsection{Lifetime hierarchies}
\label{sec:s12-comparison-hierarchy}
For comparison, the stationary bare-band Boltzmann equation with one common relaxation time gives
\begin{align}
&\delta f_n^{[r]}
=\left(\frac{e\tau}{\hbar}\right)^r
E_{a_1}\cdots E_{a_r}\partial_{a_1}\cdots\partial_{a_r}f_n,
\label{eq:s12-lit-rta-distribution}\\
&j_i^{[r]}=-\frac{e}{\hbar}\sum_n\BZ u^n_i\delta f_n^{[r]}.
\label{eq:s12-lit-rta-current}
\end{align}
These formulas reproduce the leading nonlinear Drude coefficients discussed by Resta~\cite{Resta2022NonlinearDrude} but contain no finite-width correction to the distribution. With the width prescription of the present calculation, the second-order result is
\begin{align}
&\sigma^{(2),\mathrm{ND}}_{ijk}
=-\frac{e^3\tau^2}{\hbar^3}\sum_n\BZ f_n u^n_{ijk}
-\frac{e^3}{24\hbar}\sum_n\BZ f_n^{(2)}u^n_{ijk}
+\mathcal O(\tau^{-1}),
\label{eq:s12-nd-second-order}\\
&\sigma^{(2),\mathrm{ND}}_{ijk}(\tau^0)
=-\frac{e^3}{48\hbar}\sum_n\BZ
u^n_iu^n_ju^n_kf_n^{(4)}.
\label{eq:s12-nd-second-kinetic}
\end{align}
Equation~\eqref{eq:s12-nd-second-kinetic} follows from the $\tau^0$ term of Eq.~\eqref{eq:s12-nd-second-order} by momentum integration by parts. Ulrich \textit{et al.} give a related dispersion-only kinetic term in Eqs.~(75)--(80) of their Supplemental Material~\cite{UlrichGeometry2026}. Kitamura \textit{et al.} show that the ratio of this correction to the leading Drude term is quadratic in the width. The leading term itself scales as the inverse width squared. Their Eq.~(49) expresses the kinetic correction as a velocity product involving $f_n^{(4)}$~\cite{Kitamura2026}. Guo \textit{et al.} also obtain a dispersion-only kinetic term in their Eq.~(5) and show that its coefficient depends on the mechanism establishing the steady state~\cite{Guo2026}. Numerical coefficients must be compared with the same charge, multiplicity, and relaxation conventions.

The nonnegative ND powers can therefore be displayed as
\begin{align}
&\text{first-order ND}:\quad\tau,
\label{eq:s12-nd-linear-powers}\\
&\text{second-order ND}:\quad\tau^2,\ \tau^0,
\label{eq:s12-nd-second-powers}\\
&\text{third-order ND}:\quad\tau^3,\ \tau.
\label{eq:s12-nd-third-powers}
\end{align}
At second and third order in the field, the subleading ND term is two powers of the lifetime below the leading one. This observation fixes neither higher-order corrections nor coefficients for other relaxation models. Both third-order ND terms are Ohmic. Inversion and time reversal each forbid the second-order dispersion response and allow the third-order one.

The leading anomalous-velocity hierarchy is
\begin{align}
&\text{linear intrinsic anomalous Hall}:\quad\tau^0,
\label{eq:s12-curvature-linear-powers}\\
&\text{second-order Berry-curvature dipole}:\quad\tau,
\label{eq:s12-curvature-second-powers}\\
&\text{third-order Berry-curvature quadrupole}:\quad\tau^2.
\label{eq:s12-curvature-third-powers}
\end{align}
Sodemann and Fu established the dipole response~\cite{SF2015}. Zhang \textit{et al.} studied higher curvature multipoles, including the quadrupole~\cite{Zhang2023BerryMultipoles}. Here the third-order curvature sector has both $\tau^2$ and $\tau^0$ terms, again separated by two lifetime powers. Corrections two powers below the second-order dipole or the linear intrinsic Hall term would be of order $\tau^{-1}$ or $\tau^{-2}$. They lie outside the present classification of nonnegative powers and have not been evaluated.

An inverse-gap-squared third-order curvature response at $\tau^0$ already appears in Eq.~(23) of Mandal \textit{et al.}, alongside the leading BCQ of their Eq.~(18)~\cite{MandalThirdOrder2024}. Their Eq.~(24) contains a symplectic-connection response as well. A lifetime-independent curvature term is therefore already known. Comparing its coefficient requires matching the relaxation prescription and the complete geometric sum, since connection identities and integrations by parts redistribute terms among sectors.

\subsection{Lifetime-linear coefficient}
\label{sec:s12-comparison-linear}
\label{sec:s12-tau1-literature}
The inverse-gap metric in Eqs.~\eqref{eq:tau1closure} and \eqref{eq:tau1closurealt} describes virtual interband mixing induced by the field. It is proportional to the Berry-connection polarizability, or first-order positional shift. The BCP term couples this tensor to the drift of the occupation. The QMQ term involves its second momentum derivative, which can be large near an avoided crossing even when the dispersion derivatives are small.

The combination $\sigma^{\mathrm{QM},\mathrm{BCP}} +\sigma^{\mathrm{QM},\mathrm{QMQ}}$ has a direct precedent in Eq.~(17) of Liu \textit{et al.}~\cite{LiuThirdOrder2022}. Their polarizability convention is
\begin{align}
&G^{\mathrm{BCP},n}_{ab}
=\widetilde{\mathcal G}^{n}_{ab}.
\label{eq:s12-liu-bcp-convention}
\end{align}
For symmetric $G^{\mathrm{BCP}}$, relabeling the field indices in their derivative term gives two identities,
\begin{align}
&\mathcal S_{jkl}\bigl[
-\partial_i\partial_jG^{\mathrm{BCP},n}_{kl}
+\partial_i\partial_lG^{\mathrm{BCP},n}_{jk}\bigr]=0,
\label{eq:s12-liu-current-derivative-cancellation}\\
&-\mathcal S_{jkl}\partial_j\partial_l
G^{\mathrm{BCP},n}_{ik}
=-\mathcal S_{jkl}\partial_k\partial_l
\widetilde{\mathcal G}^{n}_{ij}.
\label{eq:s12-liu-qmq-match}
\end{align}
Their term with $f_n^{(2)}$ is
\begin{align}
&\frac12 f_n^{(2)}u^n_iu^n_jG^{\mathrm{BCP},n}_{kl}
=\frac12 f_n^{(2)}u^n_i u^n_j\widetilde{\mathcal G}^n_{kl}.
\label{eq:s12-liu-occupation-match}
\end{align}
Restoring $e^4\tau/\hbar^2$ gives the BCP and QMQ terms defined above, and Eq.~(18) of Ref.~\cite{LiuThirdOrder2022} gives the leading Drude term. These results establish the inverse-gap metric contributions.

The band-metric term $\sigma^{\mathrm{QMH}}$ contains the band Hessian and $f_n^{(2)}$. A change in the overall prefactor of the BCP tensor cannot generate this structure. The quadratic occupation source in Eqs.~(46) and (55) of Kitamura \textit{et al.}, together with the drift expansion in their Appendix D, provides an interpretation of this term after one drift and one integration by parts~\cite{Kitamura2026}, as shown in Eqs.~\eqref{eq:source_metric} and \eqref{eq:tau1closurealt}.

Mandal \textit{et al.} derive geometric $\tau$ terms and their Hall and Ohmic projections in Eqs.~(19)--(21), restricting that derivation to two bands~\cite{MandalThirdOrder2024}. Their order-$r$ relaxation rate $r/\tau$ in Eq.~(5) produces $1/r!$ for a diagonal distribution, including the $1/6$ in their third-order Drude term, Eq.~(17). The difference arises from the steady-state prescription and is independent of the convention for averaging the input fields.

Section~\ref{sec:s15-multiband-benchmarks} tests how the surviving band-metric term changes the complete coefficient.

\paragraph*{Comparison of the inverse-gap metric coefficients.}
The band-metric occupation correction differs from the inverse-gap metric QMQ term in Eq.~(11) of Gong \textit{et al.}~\cite{GongThirdOrder2026}. Antisymmetrizing the current index with a field index makes their tensor Hall-like and eliminates the longitudinal component. This comparison applies only to that specific formula in their classification of disorder contributions.

For an explicit comparison with Farrag \textit{et al.}~\cite{FarragThirdOrder2026}, we denote the present inverse-gap metric by $M^n_{ab}=\widetilde{\mathcal G}^n_{ab}/2$ in this paragraph only. The Berry-connection convention, gap sign, and barred tensor in Eqs.~(7), (14), and (21) of Ref.~\cite{FarragThirdOrder2026} give precisely $M$, with no change of sign or factor of two. Their field indices $(a,b,c)$ and current index $d$ map to $(j,k,l)$ and $i$. For the terms compared below, their normalized cyclic field sum equals the present six-permutation average. We define three integrated geometric tensors,
\begin{align}
&A_{ijkl}=\sum_n\BZ f_n\mathcal S_{jkl}
[\partial_i\partial_jM_{kl}^n],
\label{eq:s12-farrag-A}\\
&B_{ijkl}=\sum_n\BZ f_n\mathcal S_{jkl}
[\partial_k\partial_lM_{ij}^n],
\label{eq:s12-farrag-B}\\
&D_{ijkl}=\sum_n\BZ f_n^{(1)}\mathcal S_{jkl}
[u^n_{ij}M_{kl}^n].
\label{eq:s12-farrag-D}
\end{align}
These tensors correspond to $A_{i;jkl}$, $B_{i;jkl}$, and $D_{i;jkl}$ in Eqs.~\eqref{eq:comparison_A}--\eqref{eq:comparison_D} of the main text, respectively. Here we use the compact four-index notation. Equation~(34) of Ref.~\cite{FarragThirdOrder2026}, translated with these conventions, is
\begin{align}
&\sigma^{\mathrm F}_{i;jkl}(\tau)
=\frac{e^4\tau}{\hbar^2}(2B_{ijkl}-A_{ijkl}).
\label{eq:s12-farrag-printed}
\end{align}
For the present BCP term use
\begin{align}
&\partial_i\partial_j f_n
=f_n^{(2)}u^n_iu^n_j+f_n^{(1)}u^n_{ij},
\label{eq:s12-farrag-occupation-product}\\
&\sum_n\BZ f_n^{(2)}\mathcal S_{jkl}
[u^n_iu^n_jM_{kl}^n]=A_{ijkl}-D_{ijkl}.
\label{eq:s12-farrag-BCP-ibp}
\end{align}
The second identity uses two integrations by parts over the Brillouin zone. It gives
\begin{align}
&\sigma^{\mathrm{QM},\mathrm{BCP}}_{i;jkl}
+\sigma^{\mathrm{QM},\mathrm{QMQ}}_{i;jkl}
=\frac{e^4\tau}{\hbar^2}(A_{ijkl}-2B_{ijkl}-D_{ijkl}),
\label{eq:s12-farrag-present}\\
&\sigma^{\mathrm F}_{i;jkl}(\tau)
+\sigma^{\mathrm{QM},\mathrm{BCP}}_{i;jkl}
+\sigma^{\mathrm{QM},\mathrm{QMQ}}_{i;jkl}
=-\frac{e^4\tau}{\hbar^2}D_{ijkl}.
\label{eq:s12-farrag-difference}
\end{align}
An overall change of convention therefore cannot reconcile the lifetime-linear terms. Farrag \textit{et al.} use the energy correction $+e^2E_aE_bM_{ab}^n$ in Eq.~(S43) and apply the drift to the bare Fermi population in Eq.~(S35). Their Eq.~(S52) pairs the first-order population with the second-order velocity. These source assignments differ from the field-dressed energy and shifted population used in the quasiequilibrium comparison of Sec.~\ref{sec:tau1}. Equation~\eqref{eq:s12-farrag-difference} compares only the specified channels. Establishing equality of the complete third-order responses would require matching every source.

Table~\ref{tab:s12-comparison-metric} compares the inverse-gap metric coefficients in the same conventions. The distribution corrections $\sigma^{\mathrm{ND},\tau}$ and $\sigma^{\mathrm{QMH}}$ supplement the terms listed in the table.

\paragraph*{Sign of the longitudinal metric quadrupole.}
For the longitudinal component, we can trace the opposite signs to their origin without invoking an anomalous velocity. Apply $E_x$ and write the field-dressed band energy as $\varepsilon_n+\frac{s}{2}e^2E_x^2\widetilde{\mathcal G}^n_{xx}$. We write the population as $f_n+\frac{\lambda s}{2}e^2E_x^2f^{(1)}_n\widetilde{\mathcal G}^n_{xx}$, where $\lambda=1$ selects the shifted population and $\lambda=0$ the bare one. We apply the drift $(e\tau/\hbar)E_x\partial_x$ to this population and multiply by the current per state, obtained by applying $-(e/\hbar)\partial_x$ to the dressed energy. Keeping the terms of third order in $E_x$ and integrating by parts gives
\begin{equation}
  \sigma^{\mathrm{BCP},\tau}_{x;xxx}=\frac{e^4\tau}{\hbar^2}\,s\,\bigl(A_{xxxx}+\lambda D_{xxxx}\bigr).
  \label{eq:s12-comparison-sign}
\end{equation}
The wave-packet energy in Eqs.~(7) and (13) of Liu \textit{et al.} has $s=-1$, and their expansion of the distribution in Eq.~(15) supplies $\lambda=1$~\cite{LiuThirdOrder2022}. In the Schrieffer--Wolff calculation of Fang \textit{et al.}, the energy shift has $s=+1$ [Eq.~(28) of their Supplemental Material], and the drift acts on the bare population~\cite{Fang2024Altermagnet}. The corresponding choices of Farrag \textit{et al.} are explicit in their Eqs.~(S35) and (S43)~\cite{FarragThirdOrder2026}. Fang \textit{et al.} and Farrag \textit{et al.} both obtain $+A$ for $xxxx$, although their field-symmetric tensors differ.

For the reservoir used here, the finite-width calculation independently recovers the combination of Liu \textit{et al.} in the inverse-gap sector. Table~\ref{tab:s12-comparison-metric} lists the result for the damping prescription of Mandal \textit{et al.} separately. The multiplier of $A$ has a definite sign in each row, whereas the sign of the integrated response depends on the filling.

By Eq.~\eqref{eq:tau1cancellation} the connection remainder $\sigma^{\Lambda}$ cannot be counted as a separate mechanism. With three or more bands, the explicit loop cancels the sum of the two remainders. With two bands, the loop and torsion vanish, and the connection and metric-gradient remainders cancel each other. Neither remainder need vanish on its own.

\subsection{Lifetime-independent coefficient}
\label{sec:s12-comparison-constant}
\label{sec:s12-t0-literature}
The positional-shift approach originated in semiclassical theory~\cite{GYN2014}. Xiang \textit{et al.} give the second-order shift in their Eq.~(8) and the resulting third-order Hall response in Eqs.~(9) and (10)~\cite{XiangThirdOrder2023}. With the present connection and gap conventions, their field-symmetric tensor equals $\mathcal P^n_{i|jk}$, including the intermediate-band term. To show this, we denote their tensor by $T^n_{abc}$, with field indices $b,c$, and write
\begin{align}
&M_a^{nm}=-\frac{\Acal^{nm}_a}{\Delta_{nm}},
\label{eq:s12-t0-xiang-M}\\
&\operatorname{Re}U_{abc}^{nm}
=\frac{\Gam^{nm}_{bc|a}}{\Delta_{nm}^2}
-\frac{\Omega_{bc}^{nm}\partial_a\Delta_{nm}}{2\Delta_{nm}^3},
\label{eq:s12-t0-xiang-U}
\end{align}
where $U_{abc}^{nm}=M_b^{nm}(-iD_aM_c^{mn})$ in the present notation. In the combination $U_{abc}^{nm}+U_{bac}^{nm}-U_{bca}^{mn}$, the gap-derivative numerators are proportional to $\Omega_{bc}^{nm}\partial_a\Delta_{nm}+(\Omega_{ac}^{nm}+\Omega_{ca}^{nm})\partial_b\Delta_{nm}$. The second term vanishes identically, and the first vanishes after averaging over $b,c$. The remaining pair part is
\begin{align}
&T^{n,\mathrm{pair}}_{a|(bc)}
=\sum_{m\ne n}\frac{1}{2\Delta_{nm}^2}
\bigl(\Gam^{nm}_{bc|a}+\Gam^{nm}_{cb|a}
+\Gam^{nm}_{ac|b}+\Gam^{nm}_{ab|c}
+\Gam^{nm}_{ca|b}+\Gam^{nm}_{ba|c}\bigr)
=3\sum_{m\ne n}\frac{\Gam^{nm,\mathrm{cyc}}_{abc}}{\Delta_{nm}^2}.
\label{eq:s12-t0-xiang-pair}
\end{align}
For the intermediate-band term, we recall $\mathcal R^{nmr}_{abc}=\operatorname{Re}(\Acal^{nm}_a\Acal^{mr}_b\Acal^{rn}_c)$. Including the minus sign in front of $V$ in their Eq.~(8) and the two $M$ factors, we obtain
\begin{align}
&-\operatorname{Re}V^{nmr}_{abc}
=\frac{2\mathcal R^{nmr}_{abc}+\mathcal R^{nmr}_{bac}}
{\Delta_{nm}\Delta_{nr}},
\label{eq:s12-t0-xiang-V}\\
&T^{n,\mathrm{triple}}_{a|(bc)}
=\frac12\sum_{\substack{m,r\ne n\\m\ne r}}
\frac{2\mathcal R^{nmr}_{abc}+2\mathcal R^{nmr}_{acb}+\mathcal R^{nmr}_{bac}+\mathcal R^{nmr}_{cab}}
{\Delta_{nm}\Delta_{nr}}.
\label{eq:s12-t0-xiang-three-band-one}
\end{align}
With the Hermitian reversal $\mathcal R^{nrm}_{abc}=\mathcal R^{nmr}_{cba}$ and the invariance of the denominator under $m\leftrightarrow r$, the two doubled numerators can be paired with their reversed loops,
\begin{align}
&T^{n,\mathrm{triple}}_{a|(bc)}
=\frac12\sum_{\substack{m,r\ne n\\m\ne r}}
\frac{\mathcal R^{nmr}_{abc}+\mathcal R^{nmr}_{acb}+\mathcal R^{nmr}_{bac}
+\mathcal R^{nmr}_{bca}+\mathcal R^{nmr}_{cab}+\mathcal R^{nmr}_{cba}}
{\Delta_{nm}\Delta_{nr}}
=3\sum_{\substack{m,r\ne n\\m\ne r}}
\frac{\mathcal R^{nmr,\mathrm{cyc}}_{abc}}
{\Delta_{nm}\Delta_{nr}},
\label{eq:s12-t0-xiang-three-band-two}\\
&T^n_{a|(bc)}=\mathcal P^n_{a|bc}.
\label{eq:s12-t0-xiang-match}
\end{align}
The equality requires the complete intermediate-band sums and symmetrization over the field indices. An individual unsymmetrized $U$ or $V$ numerator need not be symmetric in all three Cartesian indices. We thus recover the established positional-shift contribution $\sigma^{\mathcal P}$ as the curl of the second-order wave-packet displacement, including the intermediate-band term.

The same loop and sign occur in the connection curl of Eqs.~(22)--(24) and (35)--(36) of Farrag \textit{et al.}~\cite{FarragThirdOrder2026}. Their pair term symmetrizes the two field indices of $\Gam^{nm}_{ab|c}$ with unit weight. A two-band model isolates this difference because the loop vanishes.

Inverse-gap curvature and the symplectic connection also appear in Eqs.~(23)--(26) of Mandal \textit{et al.}~\cite{MandalThirdOrder2024}. Farrag \textit{et al.} give a multiband decomposition into five channels in their Eq.~(31)~\cite{FarragThirdOrder2026}. Their Eqs.~(35)--(37) include the curl of a second-order connection polarizability and the gradient of a three-band energy loop, the latter vanishing in a complete two-band model. These structures allow a direct comparison with the positional and three-band contributions obtained here.

Grouping the terms into three blocks does not establish how many physical mechanisms are independent. The first describes the field-induced positional shift. The second describes the curvature response weighted by band geometry and occupation. The third describes how the field changes the geometry of the states through the symplectic connection and real loops. Only this third block has an Ohmic part (Sec.~\ref{sec:s12-t0-scope}). A transverse component alone cannot distinguish the three contributions~{\hypersetup{citecolor=red}\cite{TsirkinSouza2022}}. Neither their geometric origin nor their $\tau^0$ scaling makes them independent of the steady-state prescription.

The symplectic connection was used by Cao \textit{et al.} to interpret the third-order Hall response of Fe$_3$GaTe$_2$~\cite{Cao2026Symplectic}. In the complete band sum, it enters $\sigma^{\mathrm{SC}}$ only through $C^n$ and $L^n$, together with the real three-band loop.

\paragraph*{Longitudinal lifetime-independent response.}
For $i=j=k=l=a$, the blocks $\sigma^{\mathcal P}$ and $\sigma^{\Omega}$ vanish by antisymmetry, and integrating Eq.~\eqref{eq:s12-tau0-sc} by parts gives
\begin{equation}
  \begin{gathered}
  \sigma_{a;aaa}(\tau^0)
  =\frac{e^4}{\hbar}\sum_n\BZ u^n_aw^n_a,\\
  w^n_a=-f^{(2)}_nL^n_{aaa}+\frac{1}{6}f^{(3)}_nC^n_{aaa}.
  \end{gathered}
  \label{eq:s12-comparison-long}
\end{equation}
To compare this Fermi-surface weight with other theories, we define
\begin{equation}
  X^n_a=\sum_{m\neq n}\frac{\Gam^{nm,\mathrm{cyc}}_{aaa}}{\Delta_{nm}^2},\qquad
  Y^n_a=\sum_{\substack{m,r\neq n\\ m\neq r}}
   \frac{\mathcal R^{nmr,\mathrm{cyc}}_{aaa}}{\Delta_{nm}\Delta_{nr}}.
  \label{eq:s12-comparison-XY}
\end{equation}
Table~\ref{tab:s12-comparison-ohmic} lists the longitudinal predictions. The pair ordering and numerical prefactors are converted as follows.

In Eq.~(26) of Mandal \textit{et al.}, four identical terms occur, each containing the cyclic sum of three pair connections, so that their prefactor $2/3$ becomes $8$ in their native pair convention~\cite{MandalThirdOrder2024}. In their Eq.~(16), the product $\Acal^{mn}_aD_a\Acal^{nm}_a$ for the band label $n$ in the Fermi factor is the complex conjugate of the product defining $\Gam^{nm,\mathrm{cyc}}_{aaa}$. Converting to our convention thus reverses the sign of the imaginary part. Equation~(37) of Farrag \textit{et al.} instead differentiates a three-band energy loop, and integrating by parts gives the last row of Table~\ref{tab:s12-comparison-ohmic}~\cite{FarragThirdOrder2026}.

Mandal \textit{et al.} already identified a two-band Ohmic term. Our calculation determines its energy weights. The connection weighted by one inverse gap multiplies $f^{(2)}_n$, and the unweighted connection multiplies $f^{(3)}_n$. With three or more bands, each acquires a real three-band loop with the corresponding weight. These differences survive in a longitudinal component and are therefore independent of how integrations by parts distribute terms between intermediate expressions.

\subsection{Summary and scope}
\label{sec:s12-comparison-scope}
The leading Drude response, the curvature multipoles, the geometric lifetime-linear response, the second-order positional shift, and multistate geometry all have precedents (Table~\ref{tab:s12-comparison-overview}). Here we determine the coefficients of the one- through four-band contributions from the full finite-width response of a single model. We identify two field-induced distribution corrections, $\sigma^{\mathrm{ND},\tau}$ and $\sigma^{\mathrm{QMH}}$, and show how the cancellation involving torsion completes the lifetime-linear coefficient. We also determine the multiband energy weights of all $\tau^0$ blocks. A contribution absent from a restricted BCP formula may still be present in a fuller semiclassical or density-matrix treatment.

We first take the dc limit at fixed positive linewidth. We then reduce the linewidth to obtain the expansion in $\tau$. The clean adiabatic prescription continues all input frequencies to $i\eta$ with $\eta\to0^+$ and no reservoir~\cite{AhmadXue2026Gauge}. Because the self-energy in Sec.~\ref{sec:formalism} is momentum independent, it is unchanged by the Peierls substitution and does not spoil gauge covariance. The lifetime-independent coefficients nevertheless depend on this reservoir. A term of order $\tau^0$ need not coincide with a clean intrinsic response, because it can depend on the mechanism that establishes the steady state~\cite{Guo2026,AhmadXue2026Gauge}.

The scalar reservoir does not include disorder vertex corrections, side jump, or skew scattering, which can also scale linearly with $\tau$~\cite{Barman2025Disorder} and are treated together with geometric terms by Gong \textit{et al.}~\cite{GongThirdOrder2026}. The time-reversal parity in Eq.~\eqref{eq:TR-parity}, derived in Sec.~\ref{app:TRparity}, likewise concerns the present coefficients in the separated-band regime. It does not define isolated-band expressions at Kramers degeneracies or extend automatically to other collision prescriptions.

\FloatBarrier
\clearpage

\clearpage
\section{Multiband Hamiltonians, exact spectra, and band geometry}
\label{sec:s14-exact-model-geometry}
\label{sec:s14-models}
\label{sec:s14-eigenstates}

We obtain the spectra and band geometry in closed form for the chiral kagome model of Sec.~\ref{sec:kagome_main} and for two further benchmarks, the two-band QWZ model and the spin-mixed four-band magnetic BHZ model. We retain every band and make no expansion in the hopping, exchange, or spin-mixing parameters. Thus the spectra and geometric quantities are exact for these tight-binding matrices. For the conductivity we use the lifetime expansion of the main text.

We measure energies in units of $E_0$ and momenta in units of $a^{-1}$. The Berry connections and metrics below are therefore dimensionless. Multiplication by $a$ and $a^2$, respectively, restores their physical units.

All three models use the orbital-position Bloch convention $H_{\mu\nu}(\bk)=\sum_{\bm R}t_{\mu\nu}(\bm R)e^{i\bk\cdot(\bm R+\bm x_\nu-\bm x_\mu)}$, with each orbital placed at its position in the unit cell and no additional intra-atomic position matrix elements. Under a reciprocal-lattice translation, the matrices in this convention transform by a momentum-independent diagonal unitary matrix. The band energies and gauge-invariant geometric tensors are periodic. In the QWZ and BHZ models, all orbitals sit on the same site, $\bm{x}_{\mu}=0$. In the kagome model, they sit at the sublattice positions given in Sec.~\ref{sec:s14-exact-kagome}.

\subsection{Conventions and formulas common to all three models}
\label{sec:s14-exact-conventions}
The normalized eigenvectors satisfy
\begin{equation}
 H(\bm k)|u_n(\bm k)\rangle=\varepsilon_n(\bm k)|u_n(\bm k)\rangle,
 \qquad \langle u_n|u_m\rangle=\delta_{nm},
 \qquad \Delta_{nm}=\varepsilon_n-\varepsilon_m.
 \label{eq:s14-exact-eigenproblem}
\end{equation}
The Berry-connection matrix, including its off-diagonal elements, and the band quantum metric are
\begin{align}
 \Acal^{nm}_a&=i\langle u_n|\partial_a u_m\rangle,
 \label{eq:s14-exact-berry-definition}\\
 \mathcal G^n_{ab}&=\operatorname{Re}\langle\partial_a u_n|(1-|u_n\rangle\langle u_n|)|\partial_bu_n\rangle
 =\sum_{m\ne n}\operatorname{Re}(\Acal^{nm}_a\Acal^{mn}_b).
 \label{eq:s14-exact-metric-definition}
\end{align}
Under a change of eigenvector phases $|u_n\rangle\to e^{i\chi_n}|u_n\rangle$, the connection transforms as $\Acal^{nn}_a\to\Acal^{nn}_a-\partial_a\chi_n$ and $\Acal^{nm}_a\to e^{i(\chi_m-\chi_n)}\Acal^{nm}_a$ for $m\ne n$, whereas the metric is invariant. A single smooth gauge need not cover the Brillouin zone. We therefore give both local expressions in specified gauges and projector formulas that require no choice of phase.

We write $H_a=\partial_aH$, $H_{ab}=\partial_a\partial_bH$, and $h_a^{nm}=\langle u_n|H_a|u_m\rangle$. Differentiating Eq.~\eqref{eq:s14-exact-eigenproblem} gives the exact interband relations
\begin{equation}
 \Acal^{nm}_a=-i\frac{h_a^{nm}}{\Delta_{nm}}\quad(n\ne m),\qquad
 \mathcal G^n_{ab}=\operatorname{Re}\sum_{m\ne n}\frac{h_a^{nm}h_b^{mn}}{\Delta_{nm}^2}.
 \label{eq:s14-exact-connection-metric}
\end{equation}
The sum over $m$ contains one, two, and three bands for the two-, three-, and four-band models, respectively. These relations do not fix the diagonal connection, which is given by the explicit gauges below.

For an unnormalized nonzero eigenvector $c_n$, we define $\mathcal N_n=c_n^\dagger c_n$ and $|u_n\rangle=c_n/\sqrt{\mathcal N_n}$. Then
\begin{align}
 \Acal^{nn}_a&=-\frac{\operatorname{Im}(c_n^\dagger\partial_a c_n)}{\mathcal N_n},
 \qquad \Acal^{nm}_a=i\frac{c_n^\dagger\partial_a c_m}{\sqrt{\mathcal N_n\mathcal N_m}}\quad(n\ne m),
 \label{eq:s14-exact-cofactor-berry}\\
 \mathcal G^n_{ab}&=\operatorname{Re}\left[
 \frac{(\partial_a c_n)^\dagger(\partial_b c_n)}{\mathcal N_n}
 -\frac{[(\partial_a c_n)^\dagger c_n][c_n^\dagger(\partial_b c_n)]}{\mathcal N_n^2}
 \right].
 \label{eq:s14-exact-cofactor-metric}
\end{align}
These expressions include the derivatives of the normalization.

Alternatively, one can use the rank-one spectral projector $P_n=|u_n\rangle\langle u_n|$, which is a polynomial in $H$,
\begin{equation}
 P_n=\prod_{m\ne n}\frac{H-\varepsilon_m I}{\varepsilon_n-\varepsilon_m},\qquad
 \mathcal G^n_{ab}=\frac12\operatorname{Re}\operatorname{Tr}[(\partial_aP_n)(\partial_bP_n)].
 \label{eq:s14-exact-general-projector}
\end{equation}
To fix the eigenvector phase on a patch, we choose an orbital basis vector $e_j$ with $w_n=(P_n)_{jj}>0$ and set
\begin{align}
 |u_n^{[j]}\rangle&=\frac{P_ne_j}{\sqrt{w_n}},
 \qquad \Acal^{nn,[j]}_a=-\frac{\operatorname{Im}[(P_n\partial_aP_n)_{jj}]}{w_n},
 \label{eq:s14-exact-projector-gauge}\\
 \Acal^{nm}_a&=-i\frac{e_{j_n}^\dagger P_n H_aP_m e_{j_m}}
 {\Delta_{nm}\sqrt{(P_n)_{j_nj_n}(P_m)_{j_mj_m}}}\quad(n\ne m).
 \label{eq:s14-exact-projector-offdiagonal}
\end{align}
Choosing $j$ to maximize $(P_n)_{jj}$ keeps the denominator away from zero. We hold $j$ fixed when differentiating within a patch. The metric can be evaluated with either of two equivalent trace formulas,
\begin{equation}
 \mathcal G^n_{ab}
 =\operatorname{Re}\sum_{m\ne n}\frac{\operatorname{Tr}(P_nH_aP_mH_b)}{\Delta_{nm}^2}
 =\frac12\operatorname{Re}\operatorname{Tr}(P_{n,a}P_{n,b}),
 \qquad P_{n,a}=\partial_aP_n.
 \label{eq:s14-exact-trace-metric}
\end{equation}
These are closed matrix expressions and involve no numerical differentiation.

The Hamiltonian derivatives also give the band velocity and Hessian,
\begin{align}
u^n_a&=\langle u_n|\partial_aH|u_n\rangle,
\label{eq:s14-band-velocity}\\
u^n_{ab}&=\langle u_n|\partial_a\partial_bH|u_n\rangle
+2\operatorname{Re}\sum_{m\ne n}
\frac{\langle u_n|\partial_aH|u_m\rangle\langle u_m|\partial_bH|u_n\rangle}{\Delta_{nm}}.
\label{eq:s14-band-hessian}
\end{align}
The second term of the Hessian arises from the $\bm k$ dependence of the eigenstates. The covariant derivatives of the connection and the $\tau^0$ tensors are obtained from the same Hamiltonian derivatives. All intermediate bands are kept, and no finite differences of eigenvectors enter the conductivity.

\subsection{Two-band QWZ model: Hamiltonian, eigenstates, and geometry}
\label{sec:s14-exact-qwz}
The first benchmark is a deformed version of the square-lattice Chern-band model of Qi, Wu, and Zhang~\cite{Qi2006QWZ}. Writing $k_a$ for $k_aa$, we take
\begin{align}
&H_2(\bm k)=d_0(\bm k)1_2+\sum_{b=x,y,z}d_b(\bm k)s_b,
\label{eq:s14-QWZ-H}\\
&d_0=0.25\cos k_x+0.15\cos k_y+0.12\cos(k_x+k_y),
\label{eq:s14-QWZ-d0}\\
&d_x=\sin k_x+0.20\sin k_y,
\label{eq:s14-QWZ-dx}\\
&d_y=0.80\sin k_y+0.15\sin(k_x+k_y),
\label{eq:s14-QWZ-dy}\\
&d_z=-1+\cos k_x+0.90\cos k_y+0.20\cos(k_x+k_y),
\label{eq:s14-QWZ-dz}
\end{align}
where $s_b$ are Pauli matrices. Without the term $0.20\sin k_y$ and the $k_x+k_y$ harmonics, $H_2$ satisfies $H_2^*(k_x,-k_y)=H_2(k_x,k_y)$, the magnetic reflection $M_x\mathcal T$ combining time reversal with $x\to-x$, as in Sec.~\ref{sec:s15-symmetry-controls}. Combining the time-reversal parity in Eq.~\eqref{eq:TR-parity} with the reflection sign gives $C_{p,ijkl}\to(-1)^{p+1+n_x}C_{p,ijkl}$, where $n_x$ is the number of $x$ indices and $C_{p,ijkl}$ is defined in Eq.~\eqref{eq:s15-reduced-expansion}. The magnetic reflection therefore forbids $C_{1,yxxx}$, including its Hall projection, and $C_{0,xxxx}$, but allows the transverse components at orders $\tau^2$ and $\tau^0$. In particular, $C_{0,yxxx}$ remains finite at the symmetric endpoint in Table~\ref{tab:s15-symmetry-endpoints} before the Ohmic--Hall decomposition.

The symmetry-breaking terms allow the lifetime-linear Hall component and the lifetime-independent longitudinal component tested in Sec.~\ref{sec:s15-symmetry-controls}. Even at the symmetric endpoint the Hamiltonian breaks time reversal. The pointwise tests use $\mu=-1.10E_0$.

Let $d=\sqrt{d_x^2+d_y^2+d_z^2}$ and $\rho=\sqrt{d_x^2+d_y^2}$, and on a patch with $\rho>0$ define the angles by $\cos\theta=d_z/d$ and $e^{i\varphi}=(d_x+id_y)/\rho$. The energies and one choice of normalized eigenstates are
\begin{equation}
 \varepsilon_s=d_0+s d,\quad s=\pm1,\qquad
 |u_+\rangle=\begin{pmatrix}\cos(\theta/2)\\e^{i\varphi}\sin(\theta/2)\end{pmatrix},\quad
 |u_-\rangle=\begin{pmatrix}-e^{-i\varphi}\sin(\theta/2)\\\cos(\theta/2)\end{pmatrix}.
 \label{eq:s14-exact-qwz-states}
\end{equation}
In this gauge, all four elements of the connection are
\begin{align}
 \Acal^{++}_a&=-\sin^2\frac\theta2\,\partial_a\varphi,
 \qquad \Acal^{--}_a=+\sin^2\frac\theta2\,\partial_a\varphi,\nonumber\\
 \Acal^{+-}_a&=-\frac{e^{-i\varphi}}2
 (\sin\theta\,\partial_a\varphi+i\partial_a\theta),
 \qquad \Acal^{-+}_a=(\Acal^{+-}_a)^*,
 \label{eq:s14-exact-qwz-berry}
\end{align}
and the angular derivatives are given directly by $\bm d$ and its derivatives:
\begin{equation}
 \partial_a\varphi=\frac{d_x\partial_ad_y-d_y\partial_ad_x}{\rho^2},\qquad
 \partial_a\theta=
 \frac{d_z(d_x\partial_ad_x+d_y\partial_ad_y)-\rho^2\partial_ad_z}{d^2\rho}.
 \label{eq:s14-exact-angle-derivatives}
\end{equation}
Near the poles $\rho=0$, where the angles are ill defined, we use the gauge of Eq.~\eqref{eq:s14-exact-projector-gauge} with $P_s=(I_2+s\hat{\bm d}\cdot\bm s)/2$ and $\hat{\bm d}=\bm d/d$. The metric is regular wherever $d>0$:
\begin{equation}
 \mathcal G^{s}_{ab}=\frac14\partial_a\hat{\bm d}\cdot\partial_b\hat{\bm d}
 =\frac{d^2(\partial_a\bm d\cdot\partial_b\bm d)
 -(\bm d\cdot\partial_a\bm d)(\bm d\cdot\partial_b\bm d)}{4d^4}.
 \label{eq:s14-exact-qwz-metric}
\end{equation}
It is the same for both bands. For direct substitution, with $x=k_x$, $y=k_y$, and $q=x+y$,
\begin{align}
 \bm d_{,x}&=(\cos x,\;0.15\cos q,\;-\sin x-0.20\sin q),\nonumber\\
 \bm d_{,y}&=(0.20\cos y,\;0.80\cos y+0.15\cos q,\;-0.90\sin y-0.20\sin q),\nonumber\\
 \bm d_{,xx}&=(-\sin x,\;-0.15\sin q,\;-\cos x-0.20\cos q),\nonumber\\
 \bm d_{,yy}&=(-0.20\sin y,\;-0.80\sin y-0.15\sin q,\;-0.90\cos y-0.20\cos q),\nonumber\\
 \bm d_{,xy}&=(0,\;-0.15\sin q,\;-0.20\cos q).
 \label{eq:s14-exact-qwz-jets}
\end{align}
Equations~\eqref{eq:s14-exact-qwz-metric} and \eqref{eq:s14-exact-qwz-jets} give all metric components as explicit trigonometric functions. The curvature and the inverse-gap metric are
\begin{equation}
 \Omega^s_{ab}=-\frac{s}{2d^3}\bm d\cdot(\bm d_{,a}\times\bm d_{,b}),\qquad
 \widetilde{\mathcal G}^s_{ab}=\frac{\mathcal G^s_{ab}}{s d}.
 \label{eq:s14-exact-qwz-curvature-weighted-metric}
\end{equation}
The identity term $d_0$ enters the energies but not the eigenvectors, connection, or metric. The velocity and Hessian are
\begin{align}
 u_a^s&=d_{0,a}+s\frac{\bm d\cdot\bm d_{,a}}d,\nonumber\\
 u_{ab}^s&=d_{0,ab}+s\left[
 \frac{\bm d_{,a}\cdot\bm d_{,b}+\bm d\cdot\bm d_{,ab}}d
 -\frac{(\bm d\cdot\bm d_{,a})(\bm d\cdot\bm d_{,b})}{d^3}\right],
 \label{eq:s14-exact-qwz-hessian}
\end{align}
where $d_{0,a}$ and $d_{0,ab}$ follow directly from Eq.~\eqref{eq:s14-QWZ-d0}. For example, $d_{0,xy}=-0.12\cos q$.

\subsection{Three-band kagome model: Hamiltonian, cubic roots, and cofactor states}
\label{sec:s14-exact-kagome}
The second benchmark is a chiral kagome model related to the anomalous-Hall lattice model of Ohgushi, Murakami, and Nagaosa~\cite{Ohgushi2000}. The primitive vectors and orbital positions are
\begin{align}
&\bm a_1=a(1,0),
\label{eq:s14-kagome-a1}\\
&\bm a_2=a\left(\frac{1}{2},\frac{\sqrt{3}}{2}\right),
\label{eq:s14-kagome-a2}\\
&\bm r_A=0,
\label{eq:s14-kagome-rA}\\
&\bm r_B=\frac{\bm a_1}{2},
\label{eq:s14-kagome-rB}\\
&\bm r_C=\frac{\bm a_2}{2}.
\label{eq:s14-kagome-rC}
\end{align}
These positions enter as $\bm{x}_{\mu}=\bm r_\mu$ in Eq.~\eqref{eq:model-kagome}, so the intracell displacements are included in $H_3(\bm k)$ and its current vertices. The Bloch Hamiltonian is
\begin{equation}
 H_3=\begin{pmatrix}e_A&z_1&z_3^*\\z_1^*&e_B&z_2\\z_3&z_2^*&e_C\end{pmatrix},\qquad
 z_j=-2t_j e^{i\phi/3}\cos(\bm k\cdot\bm b_j),
 \label{eq:s14-exact-kagome-matrix}
\end{equation}
with $(e_A,e_B,e_C)=(0.10,-0.04,-0.06)$, $(t_1,t_2,t_3)=(1,0.90,1.10)$, $\phi=0.55$, and the bond vectors (in units of $a$)
\begin{equation}
 \bm b_1=(1/2,0),\qquad \bm b_2=(-1/4,\sqrt3/4),\qquad
 \bm b_3=(-1/4,-\sqrt3/4).
 \label{eq:s14-exact-kagome-bonds}
\end{equation}
The flux $\phi$ breaks time reversal. Unequal hoppings and on-site energies remove the magnetic-reflection constraint examined in Sec.~\ref{sec:s15-symmetry-controls}, allowing the components forbidden in the symmetric control. As in the main text, the representative chemical potential is $\mu=1.00E_0$. We label results at $\mu=0.90E_0$ as additional checks.

Since $e_A+e_B+e_C=0$, the characteristic polynomial has no quadratic term:
\begin{align}
 \det(\varepsilon I_3-H_3)&=\varepsilon^3-S\varepsilon-D,\nonumber\\
 S&=\tfrac12(e_A^2+e_B^2+e_C^2)+|z_1|^2+|z_2|^2+|z_3|^2,\nonumber\\
 D&=e_Ae_Be_C-e_A|z_2|^2-e_B|z_3|^2-e_C|z_1|^2+2\operatorname{Re}(z_1z_2z_3).
 \label{eq:s14-exact-kagome-polynomial}
\end{align}
With $r_3=\sqrt{S/3}$ and $\alpha=\tfrac13\arccos[D/(2r_3^3)]$, the three roots are
\begin{equation}
 \varepsilon_\ell=2r_3\cos\left(\alpha-\frac{2\pi\ell}{3}\right),\qquad \ell=0,1,2.
 \label{eq:s14-exact-kagome-roots}
\end{equation}
Since $H_3$ is Hermitian, the roots are real. We label them $n=1,2,3$ in ascending order. The formulas below assume nondegenerate bands, $3\varepsilon_n^2-S\ne0$, which holds for the parameters used in the figures.

For each root $\varepsilon_n$, an explicit eigenvector is the third column of $\operatorname{adj}(\varepsilon_nI_3-H_3)$:
\begin{equation}
 c_n=\begin{pmatrix}
 z_1z_2+(\varepsilon_n-e_B)z_3^*\\
 z_1^*z_3^*+(\varepsilon_n-e_A)z_2\\
 (\varepsilon_n-e_A)(\varepsilon_n-e_B)-|z_1|^2
 \end{pmatrix},\qquad
 |u_n\rangle=\frac{c_n}{\sqrt{c_n^\dagger c_n}}.
 \label{eq:s14-exact-kagome-state}
\end{equation}
Where this column vanishes, we use another nonzero column of the adjugate. We can avoid this choice by using the projector
\begin{equation}
 P_n=\frac{H_3^2+\varepsilon_nH_3+(\varepsilon_n^2-S)I_3}{3\varepsilon_n^2-S}.
 \label{eq:s14-exact-kagome-projector}
\end{equation}

All derivatives needed for the Berry connection and metric can be written explicitly. With $K_j=\bm k\cdot\bm b_j$,
\begin{equation}
 z_{j,a}=2t_j e^{i\phi/3}b_{ja}\sin K_j,\qquad
 z_{j,ab}=2t_j e^{i\phi/3}b_{ja}b_{jb}\cos K_j.
 \label{eq:s14-exact-kagome-hopping-derivatives}
\end{equation}
Since the on-site energies are constant, $H_{3,a}$ and $H_{3,ab}$ follow by replacing $z_j$ with $z_{j,a}$ and $z_{j,ab}$ in the off-diagonal entries of Eq.~\eqref{eq:s14-exact-kagome-matrix} and setting the diagonal to zero. Differentiating the characteristic equation gives the band velocity
\begin{equation}
 u^n_a=\frac{S_a\varepsilon_n+D_a}{3\varepsilon_n^2-S},\qquad
 S_a=2\operatorname{Re}\sum_jz_j^*z_{j,a},
 \label{eq:s14-exact-kagome-energy-gradient}
\end{equation}
with
\begin{align}
 D_a={}&-2\operatorname{Re}(e_Az_2^*z_{2,a}+e_Bz_3^*z_{3,a}+e_Cz_1^*z_{1,a})\nonumber\\
 &+2\operatorname{Re}(z_{1,a}z_2z_3+z_1z_{2,a}z_3+z_1z_2z_{3,a}).
 \label{eq:s14-exact-kagome-determinant-gradient}
\end{align}
In the cofactor gauge, the derivative $c_{n,a}=\partial_ac_n$ is
\begin{equation}
 c_{n,a}=\begin{pmatrix}
 z_{1,a}z_2+z_1z_{2,a}+u^n_az_3^*+(\varepsilon_n-e_B)z_{3,a}^*\\
 z_{1,a}^*z_3^*+z_1^*z_{3,a}^*+u^n_az_2+(\varepsilon_n-e_A)z_{2,a}\\
 (2\varepsilon_n-e_A-e_B)u^n_a-2\operatorname{Re}(z_1^*z_{1,a})
 \end{pmatrix}.
 \label{eq:s14-exact-kagome-state-gradient}
\end{equation}
Substituting Eqs.~\eqref{eq:s14-exact-kagome-state} and \eqref{eq:s14-exact-kagome-state-gradient} into Eqs.~\eqref{eq:s14-exact-cofactor-berry} and \eqref{eq:s14-exact-cofactor-metric} gives all connection and metric components without an eigensolver or finite differences.

For the projector form, with $F_n=3\varepsilon_n^2-S$,
\begin{equation}
 P_{n,a}=\frac{H_{3,a}H_3+H_3H_{3,a}+u^n_aH_3+\varepsilon_nH_{3,a}
 +(2\varepsilon_nu^n_{a}-S_a)I_3
 -(6\varepsilon_nu^n_{a}-S_a)P_n}{F_n}.
 \label{eq:s14-exact-kagome-projector-gradient}
\end{equation}
With this matrix, Eq.~\eqref{eq:s14-exact-trace-metric} reproduces the cofactor metric. The interband form of Eq.~\eqref{eq:s14-exact-trace-metric} requires a sum over both remaining bands.

The Hessian needed for the QMH term follows from differentiating the characteristic equation once more:
\begin{equation}
 u^n_{ab}=
 \frac{S_{ab}\varepsilon_n+D_{ab}+S_au^n_{b}+S_bu^n_{a}
 -6\varepsilon_nu^n_{a}u^n_b}{3\varepsilon_n^2-S}.
 \label{eq:s14-exact-kagome-hessian}
\end{equation}
Because $\operatorname{Tr}H_3=0$, $S=\operatorname{Tr}(H_3^2)/2$ and $D=\operatorname{Tr}(H_3^3)/3$, so their derivatives are traces:
\begin{align}
 S_{ab}&=\operatorname{Tr}(H_{3,a}H_{3,b}+H_3H_{3,ab}),\nonumber\\
 D_a&=\operatorname{Tr}(H_3^2H_{3,a}),\qquad
 D_{ab}=\operatorname{Tr}[(H_{3,a}H_3+H_3H_{3,a})H_{3,b}+H_3^2H_{3,ab}].
 \label{eq:s14-exact-kagome-invariant-derivatives}
\end{align}
This $D_a$ is equivalent to Eq.~\eqref{eq:s14-exact-kagome-determinant-gradient}.

\subsection{Four-band magnetic BHZ model: Hamiltonian and exact geometry}
\label{sec:s14-exact-bhz}
The last benchmark is a lattice BHZ Hamiltonian~\cite{Bernevig2006BHZ} with exchange and spin mixing. The Pauli matrices $\eta_b$ act on orbitals and $s_b$ on spin. Here $\eta_xs_z$ denotes a tensor product, $\eta_0s_0$ is the $4\times4$ identity, and omitted factors $\eta_0$ or $s_0$ are understood. We take
\begin{align}
&H_4(\bm k)=H_{\mathrm{BHZ}}(\bm k)+H_{\mathrm{mix}}(\bm k),
\label{eq:s14-BHZ-H}\\
&H_{\mathrm{BHZ}}=d_0\eta_0s_0
+M\eta_zs_0+\sin k_x\eta_xs_z
+0.80\sin k_y\eta_ys_0,
\label{eq:s14-BHZ-bare}\\
&d_0=0.25\cos k_x+0.15\cos k_y,
\label{eq:s14-BHZ-d0}\\
&M=-1+\cos k_x+0.90\cos k_y,
\label{eq:s14-BHZ-M}\\
&H_{\mathrm{mix}}=0.55\eta_0s_z+0.18\eta_0s_x
+0.28\sin k_y\eta_0s_x-0.28\sin k_x\eta_0s_y
+0.13\eta_xs_x.
\label{eq:s14-BHZ-mixing}
\end{align}
Because the spin-mixing terms couple the two spin sectors, all four bands must be treated together. We use $\mu=0.15E_0$.

In matrix form,
\begin{equation}
 H_4=d_0I_4+K,\qquad
 K=\begin{pmatrix}
 M+B&b&v&r\\b^*&M-B&r&w\\v^*&r&-M+B&b\\r&w^*&b^*&-M-B
 \end{pmatrix},
 \label{eq:s14-exact-bhz-matrix}
\end{equation}
where $d_0$ and $M$ are as above, $B=0.55$, $r=0.13$, and
\begin{equation}
 \begin{gathered}
 X=\sin k_x,\quad Y=0.80\sin k_y,\quad
 \beta=0.18+0.28\sin k_y,\quad\zeta=-0.28\sin k_x,\\
 b=\beta-i\zeta,\quad v=X-iY,\quad w=-X-iY.
 \end{gathered}
 \label{eq:s14-exact-bhz-scalars}
\end{equation}
In terms of Pauli matrices,
\begin{equation}
 K=M\eta_z+X\eta_xs_z+Y\eta_y+Bs_z+\beta s_x+\zeta s_y+r\eta_xs_x.
 \label{eq:s14-exact-bhz-pauli}
\end{equation}
The spectrum is simple because $K^2$ has only two distinct eigenvalues. To see this, define the real scalars
\begin{align}
 Q&=M^2+X^2+Y^2+B^2+\beta^2+\zeta^2+r^2,\nonumber\\
 U_0&=M^2+Y^2,\qquad V_0=B^2+\beta^2+\zeta^2,\qquad W=BX+\beta r,\nonumber\\
 R&=\sqrt{U_0V_0+W^2},
 \label{eq:s14-exact-bhz-invariants}
\end{align}
and the matrix
\begin{equation}
 J=(M\eta_z+Y\eta_y)(Bs_z+\beta s_x+\zeta s_y)+W\eta_x.
 \label{eq:s14-exact-bhz-J}
\end{equation}
Multiplying out the Pauli matrices gives
\begin{equation}
 K^2=QI_4+2J,\qquad J^2=R^2I_4,\qquad
 \operatorname{Tr}K=\operatorname{Tr}K^3=0.
 \label{eq:s14-exact-bhz-identities}
\end{equation}
The characteristic polynomial is therefore quadratic in $\lambda^2$,
\begin{equation}
 \det(\lambda I_4-K)=\lambda^4-2Q\lambda^2+Q^2-4R^2,
 \label{eq:s14-exact-bhz-polynomial}
\end{equation}
and the four band energies are
\begin{equation}
 \varepsilon_{s\nu}=d_0+sE_\nu,\qquad
 E_\nu=\sqrt{Q+2\nu R},\qquad s,\nu=\pm1.
 \label{eq:s14-exact-bhz-energies}
\end{equation}
In ascending order, the bands are $(s,\nu)=(-,+),(-,-),(+,-),(+,+)$. This spectrum includes the exchange and spin-mixing terms in full, even when the spin sectors are coupled. Its form follows from the specific structure of Eq.~\eqref{eq:s14-exact-bhz-matrix} and need not extend to a general four-band Hamiltonian.

For $R>0$ and $E_\nu>0$, the rank-one projectors are
\begin{equation}
 P_{s\nu}=\frac14\left(I_4+\frac{sK}{E_\nu}\right)
                       \left(I_4+\frac{\nu J}{R}\right).
 \label{eq:s14-exact-bhz-projectors}
\end{equation}
They satisfy $P_{s\nu}^2=P_{s\nu}$, $\operatorname{Tr}P_{s\nu}=1$, $KP_{s\nu}=sE_\nu P_{s\nu}$, and $\sum_{s,\nu}P_{s\nu}=I_4$. Equation~\eqref{eq:s14-exact-projector-gauge} then gives a normalized eigenvector in terms of trigonometric functions and square roots.

The Hamiltonian derivatives are, for $a=x,y$,
\begin{align}
 H_{4,a}&=\cos k_a\,X_a-\sin k_a\,Z_a,
 \qquad H_{4,aa}=-\sin k_a\,X_a-\cos k_a\,Z_a,\nonumber\\
 X_x&=\eta_xs_z-0.28s_y,
 \qquad Z_x=0.25I_4+\eta_z,\nonumber\\
 X_y&=0.80\eta_y+0.28s_x,
 \qquad Z_y=0.15I_4+0.90\eta_z,
 \qquad H_{4,xy}=0.
 \label{eq:s14-exact-bhz-hamiltonian-derivatives}
\end{align}
Let $K_a=H_{4,a}-d_{0,a}I_4$, $Q_a=\partial_aQ$, and $R_a=\partial_aR$. Using $J=(K^2-QI_4)/2$, we find
\begin{equation}
 J_a=\tfrac12(K_aK+KK_a-Q_aI_4),\qquad
 E_{\nu,a}=\frac{Q_a+2\nu R_a}{2E_\nu}.
 \label{eq:s14-exact-bhz-J-gradient}
\end{equation}
The derivative of the projector is then
\begin{align}
 P_{s\nu,a}=\frac14\Bigg[
 &s\left(\frac{K_a}{E_\nu}-\frac{K E_{\nu,a}}{E_\nu^2}\right)
       \left(I_4+\frac{\nu J}{R}\right)\nonumber\\
 &+\left(I_4+\frac{sK}{E_\nu}\right)
       \nu\left(\frac{J_a}{R}-\frac{J R_a}{R^2}\right)\Bigg].
 \label{eq:s14-exact-bhz-projector-gradient}
\end{align}
Substituting it into Eqs.~\eqref{eq:s14-exact-projector-gauge} and \eqref{eq:s14-exact-trace-metric} gives the metric and diagonal connection,
\begin{equation}
 \mathcal G^{s\nu}_{ab}=\tfrac12\operatorname{Re}\operatorname{Tr}(P_{s\nu,a}P_{s\nu,b}),\qquad
 \Acal^{s\nu,s\nu,[j]}_a=-\frac{\operatorname{Im}[(P_{s\nu}P_{s\nu,a})_{jj}]}{(P_{s\nu})_{jj}}.
 \label{eq:s14-exact-bhz-geometry}
\end{equation}
The off-diagonal connections follow from Eq.~\eqref{eq:s14-exact-projector-offdiagonal} with the same projectors and $H_{4,a}$. No numerical eigenvectors or numerical derivatives are needed.

The scalar derivatives are generated as follows. With $\mathcal T=U_0V_0+W^2=R^2$ and $\bm t=(M,X,Y,B,\beta,\zeta,r)$,
\begin{align}
 Q_a&=2\bm t\cdot\bm t_{,a},\qquad
 Q_{ab}=2(\bm t_{,a}\cdot\bm t_{,b}+\bm t\cdot\bm t_{,ab}),\nonumber\\
 R_a&=\frac{\mathcal T_a}{2R},\qquad
 R_{ab}=\frac{\mathcal T_{ab}}{2R}-\frac{\mathcal T_a\mathcal T_b}{4R^3},\nonumber\\
 \mathcal T_a&=U_{0,a}V_0+U_0V_{0,a}+2WW_a,\nonumber\\
 \mathcal T_{ab}&=U_{0,ab}V_0+U_{0,a}V_{0,b}+U_{0,b}V_{0,a}+U_0V_{0,ab}
 +2W_aW_b+2WW_{ab}.
 \label{eq:s14-exact-bhz-invariant-derivatives}
\end{align}
The derivatives of $\bm t$ are
\begin{align}
 \bm t_{,x}&=(-\sin x,\cos x,0,0,0,-0.28\cos x,0),\nonumber\\
 \bm t_{,y}&=(-0.90\sin y,0,0.80\cos y,0,0.28\cos y,0,0),\nonumber\\
 \bm t_{,xx}&=(-\cos x,-\sin x,0,0,0,0.28\sin x,0),\nonumber\\
 \bm t_{,yy}&=(-0.90\cos y,0,-0.80\sin y,0,-0.28\sin y,0,0),\qquad \bm t_{,xy}=0.
 \label{eq:s14-exact-bhz-scalar-jets}
\end{align}
The derivatives of $U_0=M^2+Y^2$ and $V_0=B^2+\beta^2+\zeta^2$ follow from the same rule as for $Q$, and $W_a=BX_a+r\beta_a$, $W_{ab}=BX_{ab}+r\beta_{ab}$. The band Hessian is
\begin{equation}
 u^{s\nu}_{ab}=d_{0,ab}+s\left[
 \frac{Q_{ab}+2\nu R_{ab}}{2E_\nu}
 -\frac{(Q_a+2\nu R_a)(Q_b+2\nu R_b)}{4E_\nu^3}\right].
 \label{eq:s14-exact-bhz-hessian}
\end{equation}
Although $H_{4,xy}=0$, the mixed Hessian $u^{s\nu}_{xy}$ is generally nonzero because Eq.~\eqref{eq:s14-band-hessian} includes an interband term. Identifying the band Hessian with the diagonal element of $H_{ab}$ alone would omit this contribution to the QMH response.

\subsection{Connection to the conductivity and numerical verification}
\label{sec:s14-exact-verification}
For all three models, the quantum metric, the inverse-gap metric, and the Berry curvature are evaluated with the full sum over intermediate bands:
\begin{equation}
 \mathcal G^n_{ab}=\operatorname{Re}\sum_{m\ne n}\frac{h_a^{nm}h_b^{mn}}{\Delta_{nm}^2},\qquad
 \widetilde{\mathcal G}^n_{ab}=2\operatorname{Re}\sum_{m\ne n}\frac{h_a^{nm}h_b^{mn}}{\Delta_{nm}^3},\qquad
 \Omega^n_{ab}=-2\operatorname{Im}\sum_{m\ne n}\frac{h_a^{nm}h_b^{mn}}{\Delta_{nm}^2}.
 \label{eq:s14-exact-geometry-for-conductivity}
\end{equation}
The inverse-gap metric carries one more energy denominator and enters the BCP response. The QMH term involves $\mathcal G$ in place of $\widetilde{\mathcal G}$. Equation~\eqref{eq:s15-hessian-hall} gives its Hall contraction.

We use Eqs.~\eqref{eq:s14-exact-qwz-hessian}, \eqref{eq:s14-exact-kagome-hessian}, and \eqref{eq:s14-exact-bhz-hessian} for the band Hessians, avoiding finite differences of the dispersions. At 445 momenta per model, we compared the analytic energies, normalized states, projector derivatives, metrics, and Berry connections with values obtained by direct Hermitian diagonalization and the Hamiltonian-derivative formulas used for the figures. The largest absolute deviations were below $5\times10^{-15}$ for the energies, $1.1\times10^{-13}$ for the metrics, $1.3\times10^{-14}$ for the off-diagonal connections (after matching phases), and $2.7\times10^{-14}$ for the band Hessians.

As a separate check at 12 momenta per model, five-point finite differences within a fixed patch reproduced the diagonal Berry connections and the projector derivatives to within $1.5\times10^{-12}$ and $6\times10^{-11}$, respectively. The conductivity calculation uses no such finite differences.

All band-resolved formulas assume nondegenerate eigenvalues. At an exact degeneracy, the Abelian connection and metric of each band are not uniquely defined, and the degenerate subspace must be treated as a whole. For the decoupled BHZ control in Sec.~\ref{sec:s15-symmetry-controls}, we therefore evaluate the two spin blocks separately and add their responses. A change of gauge patch alone does not signal a degeneracy.

\subsection{Connection tensors from Hamiltonian derivatives}\label{sec:s14-connection-from-vertices}
We use the complex geometric connection $\mathcal C_{ab|c}^{nm}$ defined in Sec.~\ref{sec:tau0}. To calculate it from any of the three Hamiltonians in this section, set
\begin{align}
 h_b^{mn}&=\langle u_m|\partial_b H|u_n\rangle,\qquad
 h_{bc}^{mn}=\langle u_m|\partial_b\partial_c H|u_n\rangle,\nonumber\\
 \partial_b\Delta_{nm}&=h_b^{nn}-h_b^{mm}.
\end{align}
Differentiating the eigenvalue equation gives $\Acal^{nm}_b=-ih_b^{nm}/\Delta_{nm}$ for $n\ne m$. Inserting a complete set of states into its covariant derivative expresses the connection in terms of the Peierls vertices,
\begin{align}
 \mathcal C_{ab|c}^{nm}&=B_{ab|c}^{nm}+\sum_{r\ne n,m}W_{ab|c}^{nmr}, \label{eq:s14-connection-from-vertices}\\
 B_{ab|c}^{nm}&=\frac{h_a^{nm}h_{bc}^{mn}}{\Delta_{nm}^2}
 -\frac{h_a^{nm}((\partial_b\Delta_{nm})h_c^{mn}+(\partial_c\Delta_{nm})h_b^{mn})}{\Delta_{nm}^3},\nonumber\\
 W_{ab|c}^{nmr}&=\frac{h_a^{nm}}{\Delta_{nm}^2}\!
 \left(\frac{h_c^{mr}h_b^{rn}}{\Delta_{mr}}
       +\frac{h_b^{mr}h_c^{rn}}{\Delta_{nr}}\right).\nonumber
\end{align}
The pair term $B^{nm}_{ab|c}$ is distinct from the integrated tensor $B_{ijkl}$ in Sec.~\ref{sec:s12-comparison-linear}. For example, for the pair $(1,2)$ the QWZ model gives $B^{12}$, kagome gives $B^{12}+W^{123}$, and BHZ gives $B^{12}+W^{123}+W^{124}$, with the same Cartesian slots throughout. The symmetric band tensor $C^n_{abc}$ in Eq.~\eqref{eq:tau0matchC} is obtained by summing $-\operatorname{Im}\mathcal C_{ab|c}^{nm}$ over partners and permutations and adding the real three-band loops.

The normalized eigenstates in Sec.~\ref{sec:s14-exact-model-geometry} specify the change of basis $U=(u_1,\ldots,u_N)$. For instance, $h_x=U^\dagger(\partial_x H)U$ and $h_{xx}=U^\dagger(\partial_x^2 H)U$. The band Hessian follows from Eq.~\eqref{eq:s14-band-hessian}. The same $h_i$ determine $\mathcal G^n_{ij}$, $\widetilde{\mathcal G}^n_{ij}$, $\Omega^n_{ij}$, and $\widetilde\Omega^n_{ij}$. For the first two tensors we take the real part with weights $\Delta_{nm}^{-2},2\Delta_{nm}^{-3}$, respectively. For the last two we take $-2$ times the imaginary part with weights $\Delta_{nm}^{-2},\Delta_{nm}^{-4}$, respectively. In each case we use the product $h_i^{nm}h_j^{mn}$ and sum over $m\ne n$.

\paragraph*{QWZ.}
For the two bands of Eq.~\eqref{eq:s14-QWZ-H}, take $s=\pm1$ and $\hat{\bm d}=\bm d/d$. For real vectors $\bm X,\bm Y$, define $K_s(\bm X,\bm Y)=\langle u_s|\bm X\cdot\bm s|u_{-s}\rangle\langle u_{-s}|\bm Y\cdot\bm s|u_s\rangle$, where $\bm s=(s_x,s_y,s_z)$ is the vector of Pauli matrices and the scalar $s$ is the band label. This product is
\begin{align}
 K_s(\bm X,\bm Y)&=\bm X\!\cdot\!\bm Y
 -(\hat{\bm d}\!\cdot\!\bm X)(\hat{\bm d}\!\cdot\!\bm Y)\nonumber\\
 &\quad+is\,\hat{\bm d}\!\cdot\!(\bm X\times\bm Y).
\end{align}
In $B^{s,-s}$ in Eq.~\eqref{eq:s14-connection-from-vertices}, the first numerator is $K_s(\partial_a\bm d,\partial_b\partial_c\bm d)$, and $h_a^{s,-s}h_b^{-s,s}=K_s(\partial_a\bm d,\partial_b\bm d)$. With $\Delta_{s,-s}=2s d$, the longitudinal rank-three tensor therefore has the simple form
\begin{equation}
 C^s_{xxx}=-\operatorname{Im}\mathcal C^{s,-s}_{xx|x}
 =-\frac{s}{4d^2}\,\hat{\bm d}\cdot
       (\partial_x\bm d\times\partial_x^2\bm d).
 \label{eq:s14-qwz-longitudinal-C}
\end{equation}

\paragraph*{Kagome and magnetic BHZ.}
For kagome and magnetic BHZ, the Hamiltonian derivatives in Secs.~\ref{sec:s14-exact-kagome} and \ref{sec:s14-exact-bhz} determine the same pair and intermediate-band terms. Both intermediate bands of the four-band model enter Eq.~\eqref{eq:s14-connection-from-vertices}.

For any number of bands, Hermitian reversal makes the two orientations of a fully $xxx$ real loop equal. For the $xxx$ component, Eq.~\eqref{eq:tau0matchC} reads
\begin{equation}
 C^n_{xxx}=-\sum_{m\ne n}\operatorname{Im}\mathcal C^{nm}_{xx|x}
   +2\sum_{\substack{m<r\\m,r\ne n}}
   \operatorname{Re}(\Acal^{nm}_x\Acal^{mr}_x\Acal^{rn}_x).
\end{equation}
For a fixed initial band $n$, there are zero, one, and three such unordered loops in the two-, three-, and four-band models, respectively.

For the two lowest bands at $(k_x,k_y)=(\pi/3,\pi/5)$, the complex connection takes the numerical values
\begin{align}
 \mathcal C^{12}_{xx|x} &=
 \begin{cases}
 -0.040457-0.083918\,i & \text{QWZ},\\
 \phantom{-}0.001458+0.000374\,i & \text{kagome},\\
 \phantom{-}0.076937+0.067974\,i & \text{magnetic BHZ}.
 \end{cases}
\end{align}
The momenta are Cartesian and the derivatives are with respect to the dimensionless $k_x$ of Sec.~\ref{sec:s14-exact-model-geometry}. The pair connection $\mathcal C^{nm}_{ab|c}$ is gauge invariant, so these values do not depend on the eigenvector phases.

\clearpage
\section{Multiband coefficients, symmetry controls, and independent finite-width checks}
\label{sec:s15-multiband-benchmarks}
We evaluate the coefficients of Sec.~\ref{sec:hierarchy} for the models of Sec.~\ref{sec:s14-exact-model-geometry}. The exact scalar calculation in Sec.~\ref{sec:s13-singleband} already tests the dispersion-only terms. In the multiband models we use the lifetime-linear coefficient to isolate the QMH contribution and the constant coefficient to test the multiband energy weights. Restoring selected symmetries tests the selection rules. We also compute the current directly at finite width to check selected full coefficients independently of the geometric decomposition.

\subsection{Normalization and numerical procedure}
\label{sec:s15-protocol}
We consider two-dimensional systems and give the conductivity per layer. The hopping and lattice scales are $E_0$ and $a$. We define
\begin{align}
&\sigma_0=\frac{e^4a^2}{\hbar E_0^2},
\label{eq:s15-conductivity-unit}\\
&\bar\tau=\frac{\tau E_0}{\hbar},
\label{eq:s15-lifetime-unit}\\
&\frac{\sigma_{i;jkl}}{\sigma_0}
=C_{3,ijkl}\bar\tau^3+C_{2,ijkl}\bar\tau^2+C_{1,ijkl}\bar\tau+C_{0,ijkl}
+\mathcal O(\bar\tau^{-1}).
\label{eq:s15-reduced-expansion}
\end{align}
Here $C_{p,ijkl}$ abbreviates $C_{p,i;jkl}$. We set $e=\hbar=a=E_0=1$ and include no spin-degeneracy factor. The plotted quantities $C_p$ are expansion coefficients. To obtain the conductivity at a given lifetime, we include the factors $\bar\tau^p$. We evaluate the Fermi function at finite temperature with $k_{\mathrm B}=1$ and use the momentum measure $d^2k/(2\pi)^2$. For the triangular lattice, the integral equals the average over the uniform grid divided by the unit-cell area $\sqrt{3}/2$.

The analytic Hamiltonian derivatives and geometric formulas are those of Sec.~\ref{sec:s14-exact-model-geometry}. We retain all intermediate bands and take no finite differences of eigenvectors. On the $384\times384$ grid, the smallest direct gaps of the QWZ, kagome, and BHZ models are $1.8617E_0$, $0.6273E_0$, and $0.2081E_0$, respectively. These gaps remain unchanged as the linewidth decreases.

Unless stated otherwise, $k_{\mathrm B}T/E_0=0.12$. The chemical-potential scans in this supplement, including the four-power scans in Fig.~\ref{fig:s15-four-lifetime-powers}, use $256\times256$ grids shifted by half a grid spacing in each primitive reciprocal coordinate. The band--Hall panels in Figs.~\ref{fig:s15-bands-hall-qwz}--\ref{fig:s15-bands-hall-bhz} use $256^2$ grids. We compared the results with those on $192^2$ grids over the full energy range, as described in Sec.~\ref{sec:s15-hall-energy-scans}. The symmetry-restoration curves use $192\times192$ grids, and both endpoints were recomputed on $384\times384$ grids.

At the selected BHZ point, refining the grid from $256^2$ to $384^2$ changes the complete $C_{1,xxxx}$ by $2.2\times10^{-13}$, and further refinement from $192^2$ to $384^2$ changes it by less than $3\times10^{-9}$. Other grid checks are given with the corresponding tables. These checks at selected points do not imply uniform convergence as $T\to0$. Section~\ref{sec:s15-hall-energy-scans} reports separate tests of the Hall response over the full energy range.

After integration by parts, the two leading coefficients can be written as
\begin{align}
&C_{3,ijkl}=\BZ\sum_n
\mathcal S_{jkl}\left[
 f_n^{(1)}u^n_{ij}u^n_{kl}
-\frac{1}{3}f_n^{(3)}u^n_iu^n_ju^n_ku^n_l\right],
\label{eq:s15-C3-evaluation}\\
&C_{2,ijkl}=-\BZ\sum_n
\mathcal S_{jkl}\left[
\Omega^n_{ij}\left(f_n^{(2)}u^n_ku^n_l+f_n^{(1)}u^n_{kl}\right)
\right].
\label{eq:s15-C2-evaluation}
\end{align}
All numerical formulas are in the reduced units of Eqs.~\eqref{eq:s15-conductivity-unit} and \eqref{eq:s15-lifetime-unit}. To check the integrations by parts, we also evaluated the original expressions by spectral differentiation of the periodic dispersions and geometric tensors. At the selected points, the largest absolute differences for $C_3$, $C_2$, and the QMQ term are $3.8\times10^{-14}$, $9.3\times10^{-15}$, and $1.2\times10^{-12}$, respectively.

\subsection{Lifetime coefficients and Hall contractions}
\label{sec:multiband-coefficient-formulas}
To separate contributions with the same lifetime dependence, we split the linear coefficient as
\begin{align}
&C_{1,ijkl}=C^{\mathrm{ND}}_{1,ijkl}
+C^{\mathrm{BCP}}_{1,ijkl}
+C^{\mathrm{QMQ}}_{1,ijkl}+C^{\mathrm{QMH}}_{1,ijkl},
\label{eq:s15-C1-blocks}\\
&C^{\mathrm{ND}}_{1,ijkl}
=-\frac{1}{24}\BZ\sum_n
f_n^{(3)}\mathcal S_{jkl}[u^n_{ij}u^n_{kl}],
\label{eq:s15-C1-ND}\\
&C^{\mathrm{BCP}}_{1,ijkl}
=\frac12\BZ\sum_n f_n^{(2)}u^n_i
\mathcal S_{jkl}[u^n_j\widetilde{\mathcal G}^n_{kl}],
\label{eq:s15-C1-BCP}\\
&C^{\mathrm{QMQ}}_{1,ijkl}
=-\BZ\sum_n\mathcal S_{jkl}
[(f_n^{(2)}u^n_ku^n_l+f_n^{(1)}u^n_{kl})
\widetilde{\mathcal G}^n_{ij}],
\label{eq:s15-C1-QMQ}\\
&C^{\mathrm{QMH}}_{1,ijkl}=\frac{1}{2}\BZ\sum_n
f_n^{(2)}\mathcal S_{jkl}[u^n_{ij}\mathcal G^{n}_{kl}].
\label{eq:s15-C1-H}
\end{align}
The tensors $\mathcal G^n$ and $\widetilde{\mathcal G}^n$ are defined as in Sec.~\ref{sec:tau1}. Equation~\eqref{eq:s15-C1-ND} is Eq.~\eqref{eq:kin} in reduced units, while Eqs.~\eqref{eq:s15-C1-BCP}--\eqref{eq:s15-C1-H} are the geometric terms of Eq.~\eqref{eq:tau1closurealt}. In the numerical decomposition and figures, ND denotes the lifetime-linear kinetic correction, BCP denotes the velocity-weighted BCP term, QMQ denotes the second-derivative BCP term, and QMH denotes the quantum metric--Hessian contribution. Thus BCP and QMQ together constitute the full BCP sector in the main text; the longitudinal $Q^{\mathrm{QMQ}}_{x;xxx}$ in Eq.~\eqref{eq:tau1QMQ} denotes that full sector. The QMH contribution should not be confused with the parent term $\mathcal H$ before the reorganization.

For a tensor symmetric in its three field indices, we define the Ohmic part as its full symmetrization over all four indices and the Hall part as the remainder,
\begin{align}
&\sigma^{\mathrm{Ohm}}_{i;jkl}
=\frac14(\sigma_{i;jkl}+\sigma_{j;ikl}+\sigma_{k;ijl}+\sigma_{l;ijk}),
\label{eq:s15-Ohmic-projector}\\
&\sigma^{\mathrm{Hall}}_{i;jkl}
=\sigma_{i;jkl}-\sigma^{\mathrm{Ohm}}_{i;jkl},
\label{eq:s15-Hall-projector}\\
&\sigma^{\mathrm{Hall}}_{yxxx}
=\frac34(\sigma_{y;xxx}-\sigma_{x;xxy}).
\label{eq:s15-Hall-yxxx}
\end{align}
\subsubsection{Hall projection of the \texorpdfstring{QMH}{QMH} term}
We denote the Hall projection by the superscript $\mathrm{Hall}$ and abbreviate it to $H$ in the Hall scans and band--response plots. Symmetrizing over the field indices gives
\begin{align}
 C^{\mathrm{QMH}}_{1,yxxx}
 &=\frac12\BZ\sum_n f_n^{(2)}u^n_{xy}\mathcal G^n_{xx},
 \label{eq:s15-hessian-direct}\\
 C^{\mathrm{QMH}}_{1,xyxx}
 &=\frac16\BZ\sum_n f_n^{(2)}
 \left(u^n_{xy}\mathcal G^n_{xx}+2u^n_{xx}\mathcal G^n_{xy}\right),
 \label{eq:s15-hessian-permuted}\\
 C^{\mathrm{Hall,QMH}}_{1,yxxx}
 &=\frac34\left(C^{\mathrm{QMH}}_{1,yxxx}-C^{\mathrm{QMH}}_{1,xyxx}\right)
 =\frac14\BZ\sum_n f_n^{(2)}
 \left(u^n_{xy}\mathcal G^n_{xx}-u^n_{xx}\mathcal G^n_{xy}\right).
 \label{eq:s15-hessian-hall}
\end{align}
In physical units, with derivatives taken with respect to the physical wave vector $\bm k$, the integral of the bracketed expression in Eq.~\eqref{eq:s15-hessian-hall}, without its explicit factor $1/4$, enters $\sigma^{\mathrm{Hall,QMH}}_{yxxx}$ with the prefactor $e^4\tau/(4\hbar^2)$. The two terms in the integrand depend on the relative anisotropies of the Hessian and the metric near the Fermi surface. They can therefore cancel even if both tensors are large. Equation~\eqref{eq:s15-hessian-hall} and the tensor subtraction of Eq.~\eqref{eq:s15-Hall-yxxx}, computed separately, agree to better than $10^{-12}$ in all control calculations.

The part involving the inverse-gap metric is the field-symmetrized BCP tensor of Ref.~\cite{LiuThirdOrder2022}. The quadratic occupation source involving the band metric was obtained in Eqs.~(46) and (55) of Ref.~\cite{Kitamura2026}, which also gives the general drift expansion in Appendix D. Applying one drift step and integrating by parts gives the Hessian contraction, as derived in Sec.~\ref{sec:tau1}. The numerical results determine the effect of this known source on the third-order coefficient for the present reservoir.

\subsubsection{Remaining Hall contractions}
The two dispersion-only Drude coefficients are fully symmetric and therefore drop out of the Hall projection. Writing $y;xxx$ for the fixed indices, we have
\begin{equation}
 \frac{\sigma^H_{y;xxx}}{\sigma_0}=\bar\tau^2C^H_2+\bar\tau C^H_1+C^H_0+\mathcal O(\bar\tau^{-1}).
 \label{eq:s15-hallscan-expansion}
\end{equation}
The plotted quantities are the coefficients $C^H_1$ and $C^H_0$, which are independent of $\bar\tau$.

Let $F_{ab}=f_n^{(2)}u_au_b+f_n^{(1)}u_{ab}$, and let $\langle\cdots\rangle$ denote the sum over all bands and the integral with measure $d^2k/(2\pi)^2$. We omit the band labels on velocities and geometric tensors. The Hall scans use
\begin{align}
 C^H_2&=-\langle\Omega_{yx}F_{xx}\rangle,\label{eq:s15-hallscan-C2}\\
 C^{H,\mathrm{BCP}}_1&=\tfrac14\langle f_n^{(2)}(u_xu_y\widetilde{\mathcal G}_{xx}-u_x^2\widetilde{\mathcal G}_{xy})\rangle,\label{eq:s15-hallscan-BCP}\\
 C^{H,\mathrm{QMQ}}_1&=\tfrac12\langle \widetilde{\mathcal G}_{xx}F_{xy}-\widetilde{\mathcal G}_{xy}F_{xx}\rangle.\label{eq:s15-hallscan-QMQ}
\end{align}
$C^H_1$ is the sum of these BCP and QMQ terms and the QMH term of Eq.~\eqref{eq:s15-hessian-hall}. BCP and QMQ label two parts of the known inverse-gap-metric response. The QMQ term includes its full prefactor, as in Eq.~\eqref{eq:tau1closurealt}. For the constant term we use the fully symmetric tensors $\mathcal P_{abc}=\mathcal P_{a|bc}$, $L_{abc}$, and $C^n_{abc}$ of Sec.~\ref{sec:tau0}. Their Hall projections are
\begin{align}
 C^{H,P}_0&=\langle f_n^{(1)}(u_y\mathcal P_{xxx}-u_x\mathcal P_{yxx})\rangle,\label{eq:s15-hallscan-P}\\
 C^{H,\Omega}_0&=\left\langle\tfrac12\widetilde\Omega_{yx}F_{xx}
 +\Omega_{yx}\left(\tfrac12 f_n^{(1)}\widetilde{\mathcal G}_{xx}-\tfrac12f_n^{(2)}\mathcal G_{xx}+\tfrac1{24}f_n^{(3)}u_{xx}\right)\right\rangle,\label{eq:s15-hallscan-Omega}\\
 C^{H,\mathrm{SC}}_0&=-\tfrac34\langle f_n^{(2)}(u_yL_{xxx}-u_xL_{yxx})\rangle
 +\tfrac18\langle f_n^{(3)}(u_yC_{xxx}-u_xC_{yxx})\rangle,\label{eq:s15-hallscan-SC}
\end{align}
and $C^H_0$ is their sum. The P and $\Omega$ blocks have no Ohmic part, whereas the SC block does. This accounts for the factor $3/4$ in Eq.~\eqref{eq:s15-hallscan-SC}.

\subsection{Lifetime-linear response and the \texorpdfstring{QMH}{QMH} contribution}
\label{sec:s15-lifetime-curves}
\begin{figure}[!t]
\centering
\includegraphics[width=0.92\linewidth,height=0.76\textheight,keepaspectratio]{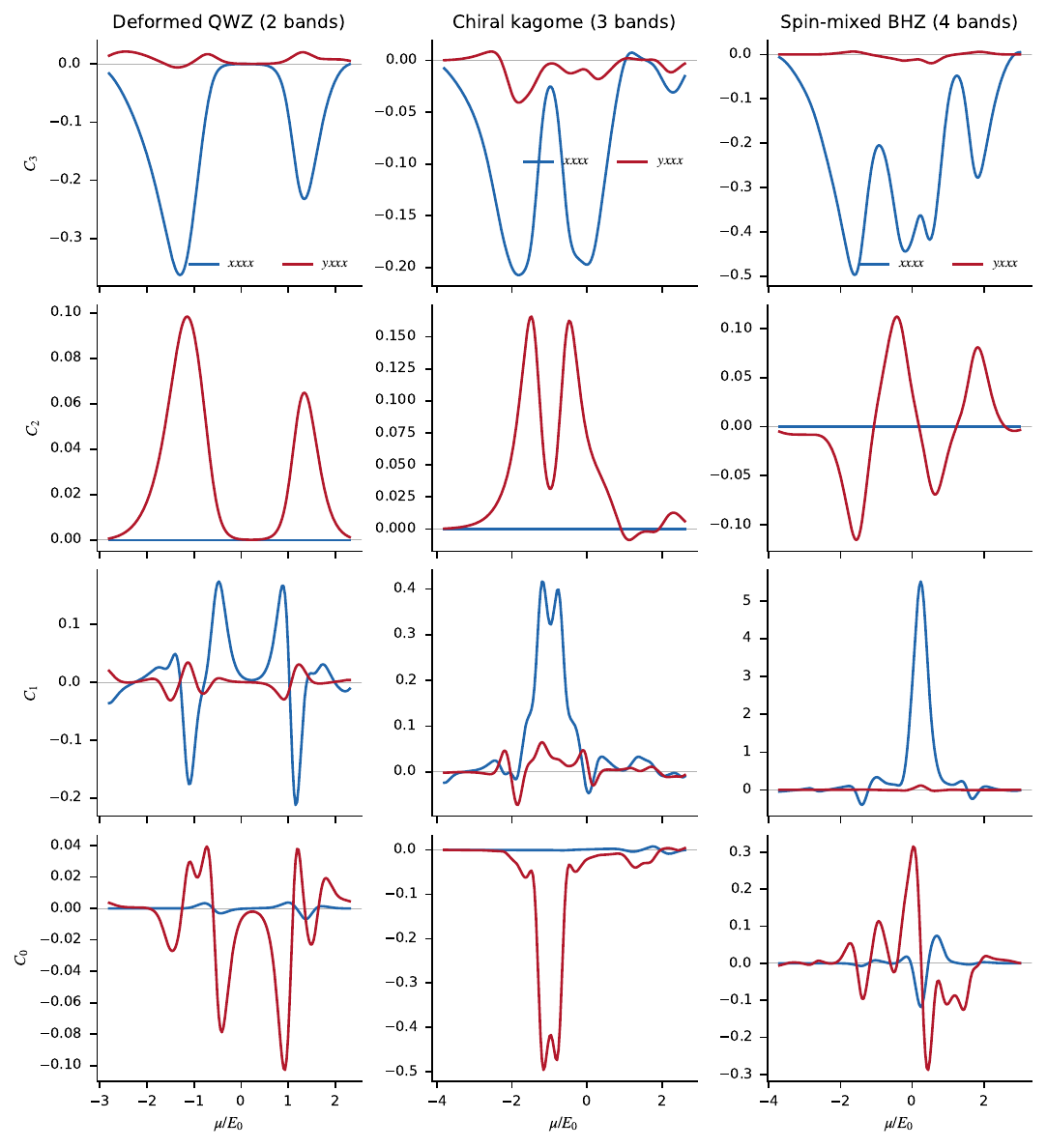}
\caption{Coefficients of the four powers of $\bar\tau$ in Eq.~\eqref{eq:s15-reduced-expansion}, with all bands kept. Columns: two-, three-, and four-band models. Rows: $C_3$, $C_2$, $C_1$, and $C_0$. Blue and red curves show the $xxxx$ and $yxxx$ components. Because they multiply different powers of $\bar\tau$, the coefficients cannot be added without the factors $\bar\tau^p$. $k_{\mathrm B}T/E_0=0.12$; $256\times256$ grid.}
\label{fig:s15-four-lifetime-powers}
\end{figure}

Figure~\ref{fig:s15-four-lifetime-powers} shows how the four coefficients vary with chemical potential. With the field along $x$, $xxxx$ is longitudinal and $yxxx$ is transverse. The transverse component can mix Hall and Ohmic contributions. The symplectic-connection block, for example, contributes to both in general.

\begin{figure}[tbp]
\centering
\includegraphics[width=\linewidth]{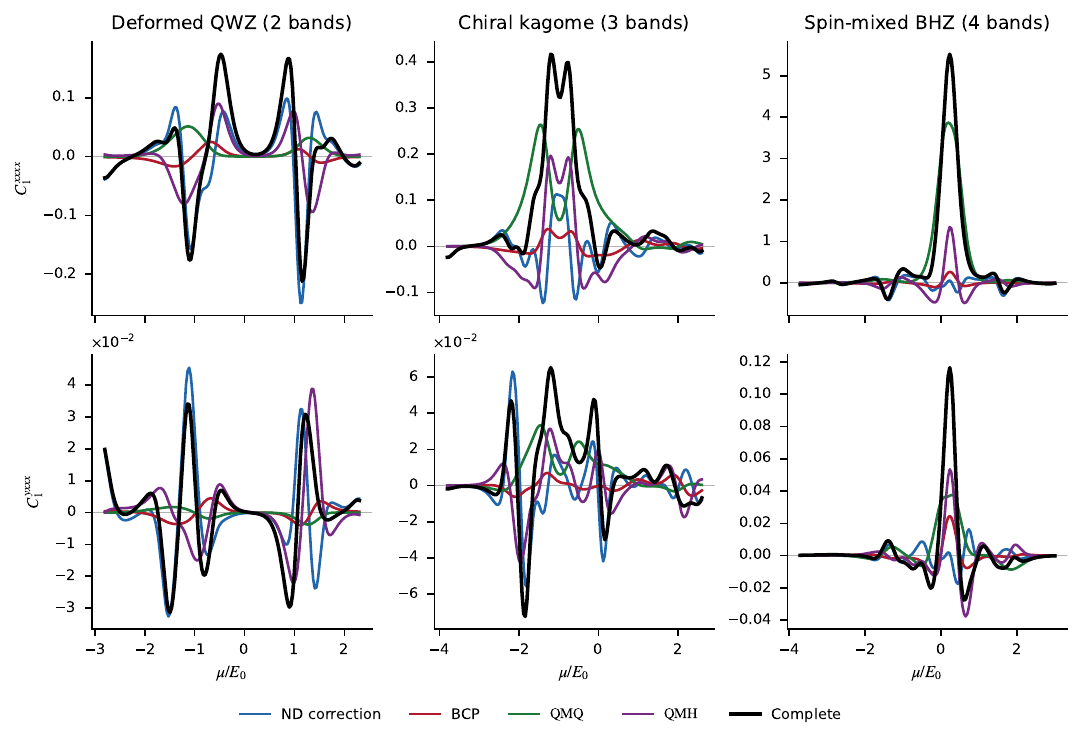}
\caption{Decomposition of the coefficient linear in $\bar\tau$. The four contributions of Eq.~\eqref{eq:s15-C1-blocks} are shown separately, and the black curve is their sum. Upper row: $xxxx$; lower row: $yxxx$. The ND correction and the QMH term $\sigma^{\mathrm{QMH}}$ are in general comparable to the BCP and QMQ terms. Parameters, temperature, and grid as in Fig.~\ref{fig:s15-four-lifetime-powers}.}
\label{fig:s15-tau1-decomposition}
\end{figure}

Figure~\ref{fig:s15-tau1-decomposition} shows the four contributions to $C_1$ separately, together with their sum.

Table~\ref{tab:s15-four-power-selected} also gives all four lifetime coefficients for the directly indexed longitudinal and transverse components.
\begin{table}[bt]
\caption{Lifetime coefficients of the three lattice models. The upper and lower groups give the longitudinal and transverse responses, respectively, at the indicated chemical potentials. The grid is $192^2$ and $k_{\rm B}T/E_0=0.12$.}
\label{tab:s15-four-power-selected}
\begin{ruledtabular}
\begin{tabular}{lrrr}
 & QWZ & Kagome & BHZ\\
$\mu/E_0$ & $-1.10$ & $1.00$ & $0.15$\\ \hline
$C_{3,xxxx}$ & $-0.3114$ & $-0.001581$ & $-0.3728$\\
$C_{2,xxxx}$ & $0$ & $0$ & $0$\\
$C_{1,xxxx}$ & $-0.1773$ & $0.004014$ & $4.994$\\
$C_{0,xxxx}$ & $0.0004034$ & $-0.0007451$ & $-0.09423$\\
\hline
$C_{3,yxxx}$ & $-0.0004462$ & $0.001823$ & $-0.01071$\\
$C_{2,yxxx}$ & $0.09758$ & $-0.005965$ & $0.008179$\\
$C_{1,yxxx}$ & $0.03300$ & $0.006733$ & $0.09688$\\
$C_{0,yxxx}$ & $0.02964$ & $-0.01445$ & $0.2266$\\
\end{tabular}
\end{ruledtabular}
\end{table}
Table~\ref{tab:s15-tau1-selected} lists the longitudinal coefficients at the selected chemical potentials. In the kagome model, $\sigma^{\mathrm{QMH}}$ determines the sign of the complete lifetime-linear coefficient,
\begin{align}
&C_{1,xxxx}^{\mathrm{kagome}}=+0.00401444,
\label{eq:s15-kagome-C1-full}\\
&\left.C_{1,xxxx}^{\mathrm{kagome}}\right|_{\sigma^{\mathrm{QMH}}\ \mathrm{omitted}}
=-0.00907422,
\label{eq:s15-kagome-C1-noH}\\
&\left.C_{1,xxxx}^{\mathrm{kagome}}\right|_{\mathrm{ND}\ \mathrm{correction\ omitted}}
=+0.02574016.
\label{eq:s15-kagome-C1-noND}
\end{align}
At $\mu/E_0=1.00$ the QMH contribution is $0.0130887$, well above the grid variation of less than $10^{-12}$ for all three selected longitudinal coefficients. To isolate its effect, we omit only QMH and keep the Hamiltonian fixed. The lifetime-linear coefficient then changes sign. The full conductivity need not change sign because it also contains the leading $\bar\tau^3$ term.

\begin{table}[t]
\caption{Contributions to $C_{1,xxxx}$ at $k_{\mathrm B}T/E_0=0.12$. The chemical potentials are $-1.10E_0$ (QWZ), $1.00E_0$ (kagome), and $0.15E_0$ (BHZ). Values are from the $384\times384$ calculation; each entry is rounded separately.}
\label{tab:s15-tau1-selected}
\centering
\begin{tabular}{lrrrrr}
\hline\hline
Model & ND & BCP & $\mathrm{QMQ}$ & QMH & Total\\
\hline
QWZ & $-0.154446$ & $-0.004236$ & $0.051061$ & $-0.069702$ & $-0.177322$\\
Kagome & $-0.021726$ & $0.013587$ & $-0.000935$ & $0.013089$ & $0.004014$\\
BHZ & $-0.005915$ & $0.201204$ & $3.840566$ & $0.958634$ & $4.994489$\\
\hline\hline
\end{tabular}
\end{table}

At $\mu/E_0=0.90$ and the same temperature, $C_{1,xxxx}=0.00385743$, and omitting QMH gives $-0.000180652$. The representative point $\mu/E_0=1.00$ lies deeper inside the sign-reversal interval discussed in Sec.~\ref{sec:s15-kagome-longitudinal-window}.

The BCP and QMQ mechanisms are known in third-order transport~\cite{LiuThirdOrder2022,MandalThirdOrder2024,GongThirdOrder2026}. Here we quantify their contributions relative to the occupation terms derived in Sec.~\ref{sec:tau1} for the specified reservoir. A comparison with other relaxation models must also use the same tensor normalization.

\subsubsection{Kagome longitudinal sign reversal over a \texorpdfstring{finite chemical-potential interval}{finite chemical-potential interval}}
\label{sec:s15-kagome-longitudinal-window}
\begin{figure}[t]
\centering
\includegraphics[width=0.95\linewidth]{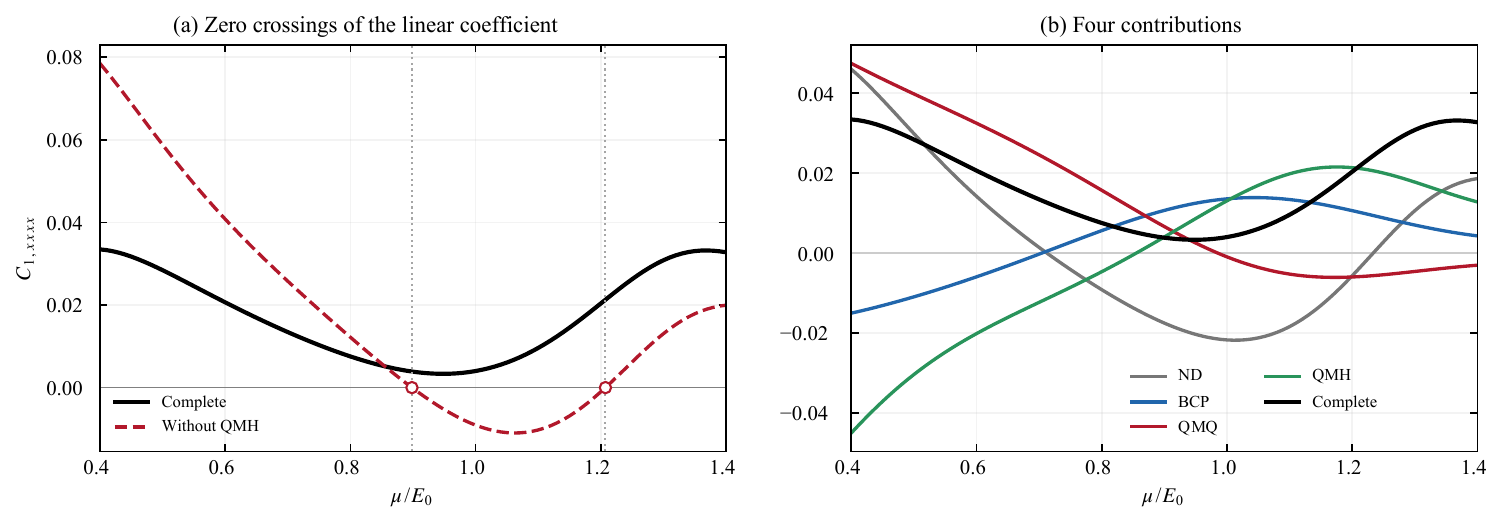}
\caption{Kagome longitudinal coefficient linear in $\bar\tau$, with and without the QMH term, together with its four contributions. The two zeros appear only when that term is removed. Both curves use the same full spectrum and eigenstates.}
\label{fig:s15-kagome-H-window}
\end{figure}

We examine the sign of the kagome longitudinal coefficient on $I=[0.4,1.4]E_0$. With only $\sigma^{\mathrm{QMH}}$ removed, the coefficient has two zeros in this interval, whereas the complete coefficient stays positive,
\begin{align}
&\mu_{*,1}/E_0=0.89839722,
\label{eq:s15-kagome-zero-one}\\
&\mu_{*,2}/E_0=1.20742392,
\label{eq:s15-kagome-zero-two}\\
&\min_{\mu\in I}C_{1,xxxx}^{\mathrm{full}}=0.00333838.
\label{eq:s15-kagome-full-minimum}
\end{align}
The minimum lies at $\mu/E_0=0.94824$. Between the $256^2$ and $384^2$ grids, the zeros and the minimum value change by less than $10^{-10}$, and the position of the minimum by $1.5\times10^{-10}E_0$. To quantify the weight of QMH over the entire interval, we use
\begin{align}
&w_{\mathrm{QMH}}(I)=
\left[\frac{\int_I d\mu\,|C_{1,xxxx}^{\mathrm{QMH}}|^2}
{\int_I d\mu\,|C_{1,xxxx}^{\mathrm{full}}|^2}\right]^{1/2},
\label{eq:s15-H-RMS-definition}\\
&w_{\mathrm{QMH}}([0.4,1.4]E_0)=0.971383,
\label{eq:s15-H-RMS-focused}\\
&w_{\mathrm{QMH}}([-3.8,2.6]E_0)=0.515537.
\label{eq:s15-H-RMS-global}
\end{align}
The $\mu$ integrals use 192-point Gauss quadrature. With 96 points, the ratio changes by less than $10^{-11}$ on $I$ and by $1.1\times10^{-6}$ on the full range. Refining the momentum grid from $256^2$ to $384^2$ changes both ratios by less than $10^{-12}$. Because the contributions to $C_1$ can cancel, $w_{\mathrm{QMH}}$ can exceed unity. Figure~\ref{fig:s15-kagome-H-window} shows the interval and the individual terms.

\paragraph*{Temperature dependence at fixed Hamiltonian.}
Figure~\ref{fig:kagome_window} shows that the sign difference extends over a finite interval. At $k_{\mathrm B}T/E_0=0.12$, the partial sum crosses zero at $\mu/E_0=0.89840$ and $1.20742$, while the full coefficient has a positive minimum of $0.0033384$ on $0.4\leq\mu/E_0\leq1.4$. Cooling the same model to $0.09E_0/k_{\mathrm B}$ restores two zeros even in the full result. Tracking the intervening local minimum gives a double zero near $(k_{\mathrm B}T/E_0,\mu/E_0)=(0.09915,0.96563)$. The location agrees to the digits shown on the $96^2$, $192^2$, and $288^2$ meshes.

The Hamiltonian and metric are fixed throughout this calculation. The two zeros of the lifetime-linear coefficient thus merge as a result of the temperature dependence of the Fermi weights. The total longitudinal current also contains the leading $\bar\tau^3$ Drude term.

Third-order transport in RbV$_3$Sb$_5$ motivates such a separation~\cite{Shi2026Kagome}. That work uses a 12-site $2\times2$ charge-density-wave model with loop-current order. Our three-site fixed-flux model tests the coefficient and its sign. It does not describe that ordered structure or its temperature evolution.

\subsubsection{Lifetime-linear Hall response}
\begin{figure}[t]
\centering
\includegraphics[width=0.95\linewidth]{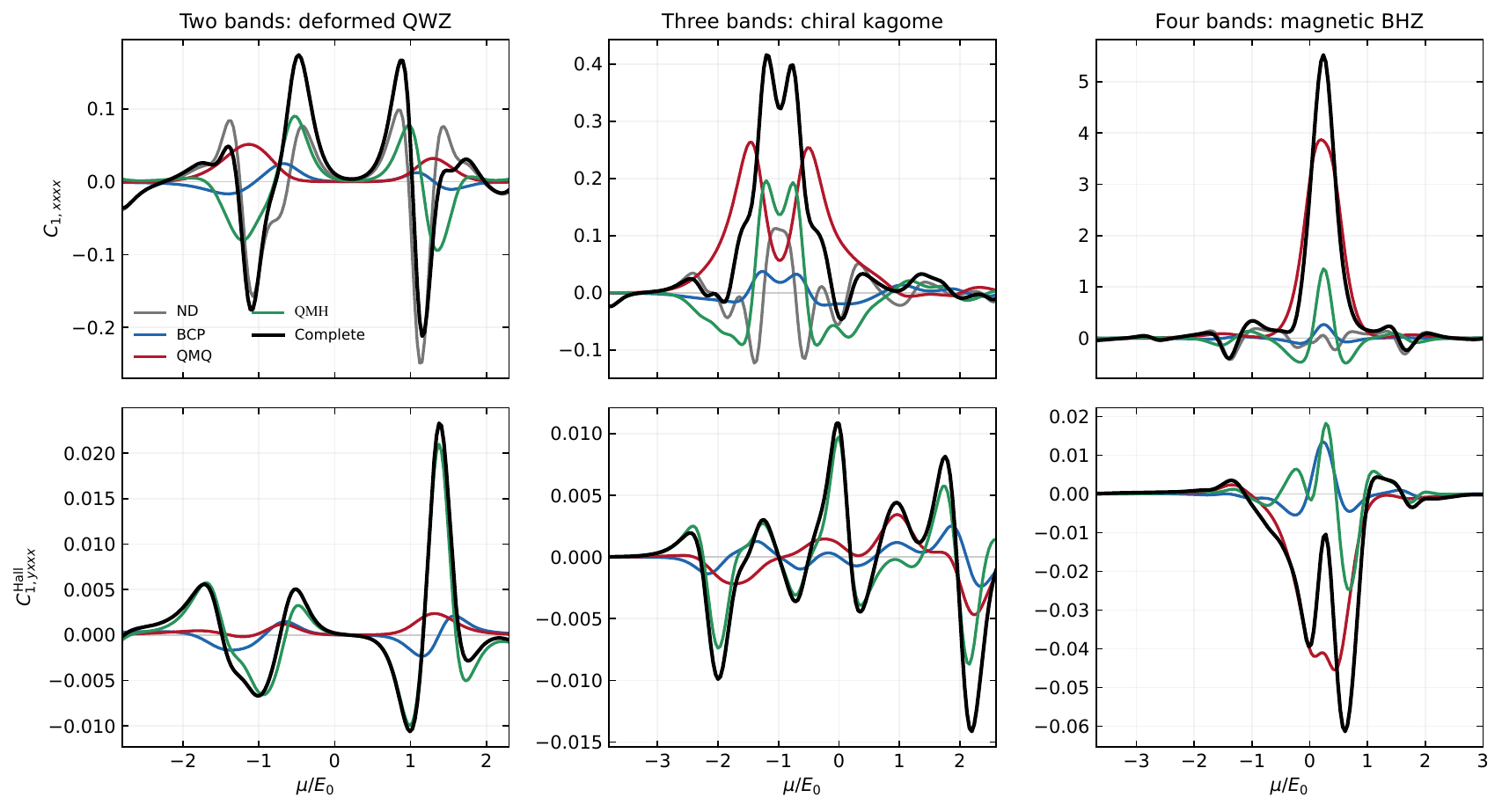}
\caption{Longitudinal and Hall-projected coefficients linear in $\bar\tau$. Upper row: complete longitudinal coefficient. Lower row: Hall projection, Eq.~\eqref{eq:s15-Hall-yxxx}, in which both ND terms vanish. Temperature and grid as in the chemical-potential scans.}
\label{fig:s15-Hall-linear}
\end{figure}

Both ND coefficients are fully symmetric, and their Hall projections are below $3\times10^{-17}$ in all three scans. Figure~\ref{fig:s15-Hall-linear} therefore shows the geometric part of the linear coefficient without a Drude background.

Although the band plots show dispersions along selected paths, the Hall integrals cover the entire Brillouin zone. Table~\ref{tab:s15-hallscan-reference} lists the full Hall coefficients at the representative chemical potentials, with and without the QMH contribution. The energy ranges and grid checks, which are the same for the linear and constant Hall scans, are given in Sec.~\ref{sec:s15-hall-energy-scans}.

\paragraph*{QWZ: enhancement of the Hall coefficient.}
At $\mu/E_0=-1.10$, the inverse-gap sector gives $C^{\mathrm{Hall}}_1=-0.0012293$ and the band-metric term adds $-0.0048956$. The full Hall coefficient is $-0.0061249$, of which the QMH term accounts for about $80\%$ at this chemical potential (Table~\ref{tab:s15-hallscan-reference}). The directly indexed component $C_{1,yxxx}=+0.03300$ has the opposite sign, illustrating why the projection is essential. The longitudinal coefficient is negative both without the QMH term ($-0.10762$) and with it ($-0.17732$). In the QWZ model, the term therefore enhances the Hall coefficient while leaving the sign of the longitudinal coefficient unchanged.

\paragraph*{BHZ: a coupled four-band test.}
At $\mu/E_0=0.15$, the QMH term contributes $0.95863$ to the longitudinal $C_{1,xxxx}=4.99449$, or about $19\%$. In the Hall response, the QMH term opposes the sum of the BCP and QMQ terms and reduces the magnitude of that sum by about $24\%$ (Table~\ref{tab:s15-hallscan-reference}). All four spin-mixed eigenstates enter these coefficients. Refining $192^2$ to $384^2$ changes the selected $C_{1,xxxx}$ by less than $3\times10^{-9}$. These ratios depend on the model parameters and do not imply a universal enhancement with band number.

\subsection{The constant term and the complete multiband sums}
\label{sec:s15-constant-term}
\begin{figure}[tbp]
\centering
\includegraphics[width=\linewidth]{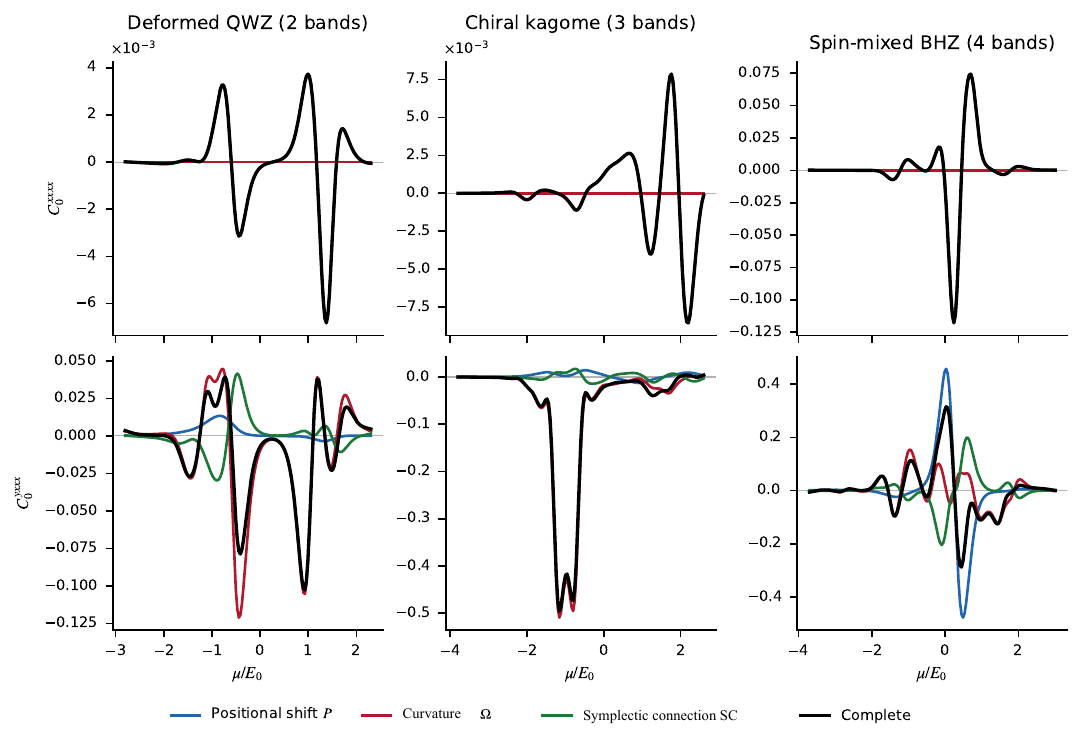}
\caption{The three blocks of the constant-order response after reorganization. For $xxxx$, the positional-shift and curvature blocks vanish and only the symplectic-connection block remains. For $yxxx$, all three blocks can contribute, with different signs. The black curve is the total. All intermediate bands are kept.}
\label{fig:s15-tau0-three-blocks}
\end{figure}

Figure~\ref{fig:s15-tau0-three-blocks} shows the three blocks of $C_0$ defined in Eqs.~\eqref{eq:s12-tau0-p}--\eqref{eq:s12-tau0-sc}. For a longitudinal component, the positional-shift and curvature blocks vanish, so that
\begin{align}
&C_{0,xxxx}=C^{\mathrm{SC}}_{0,xxxx}.
\label{eq:s15-longitudinal-SC}
\end{align}
The longitudinal curves therefore test a constant-order response that does not arise from the anomalous velocity. At the selected QWZ, kagome, and BHZ points, the values are $0.000403443$, $-0.000745114$, and $-0.0942272$. These coefficients come from the finite-width steady state. Their independence of $\tau$ does not mean that the transport is dissipationless.

\begin{figure}[tbp]
\centering
\includegraphics[width=\linewidth]{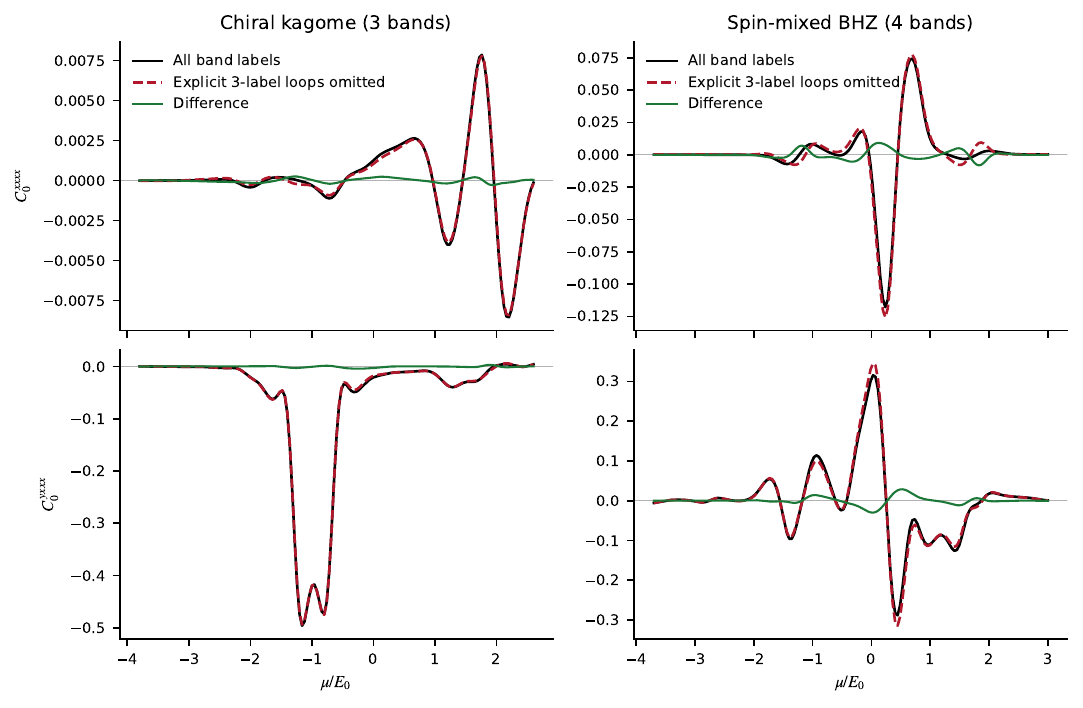}
\caption{Effect of removing the explicit three-label loop terms from the reorganized constant-order tensors. Solid black: all band labels kept. Dashed red: only those loop terms removed. Green: difference. The full band structure is kept fixed; this is not a two-band truncation.}
\label{fig:s15-multiband-loop-diagnostic}
\end{figure}

To isolate the explicit three-band terms, we omit only the summands with three distinct labels in $\mathcal P$, $L$, and $C$. We keep the full spectrum and the pair tensors, including their dependence on all other bands. Figure~\ref{fig:s15-multiband-loop-diagnostic} shows the change in the response.

At the selected kagome and BHZ points, the relative change $|C_0^{\mathrm{full}}-C_0^{\mathrm{without\ loops}}|/|C_0^{\mathrm{full}}|$ is $1.04\%$ and $9.04\%$ for $yxxx$, and $15.50\%$ and $9.67\%$ for $xxxx$. These numbers hold only for the stated parameters and do not indicate a trend with the number of bands, because the models also differ in spectra, gaps, and Fermi surfaces.

The positional tensor is the known second-order wave-packet shift~\cite{XiangThirdOrder2023}, and multiband decompositions of the third-order response have also been given~\cite{FarragThirdOrder2026}. Our comparison concerns the complete transport coefficients for a specified steady state. Shared tensor names or block counts do not by themselves imply equal coefficients.

\subsubsection{Comparison of published coefficients at fixed bands}
\label{sec:s15-published-comparison}

The $\tau^0$ coefficient tests a different part of the calculation. For $xxxx$, the positional-shift and curvature blocks vanish, leaving the symplectic-connection block. The QWZ model tests a longitudinal constant coefficient without any explicit three-band loop. Such a two-band Ohmic response has a precedent~\cite{MandalThirdOrder2024}. Here we determine its coefficient for the specified reservoir. Its lifetime independence does not imply dissipationless transport.

\begin{figure}[t]
\centering
\includegraphics[width=.94\textwidth]{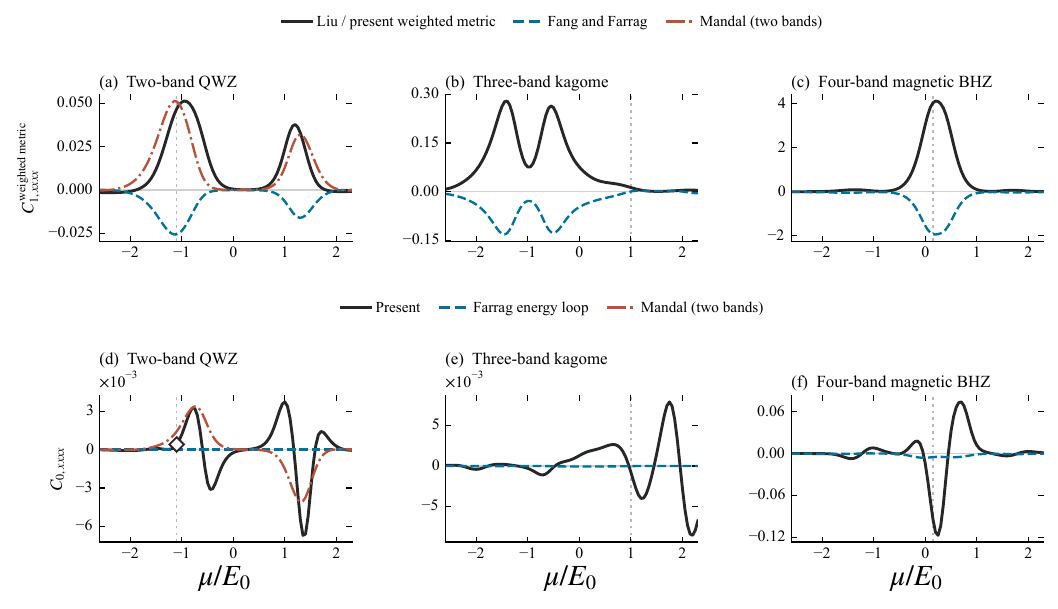}
\caption{Published expressions at fixed Hamiltonian. (a)--(c) Only the inverse-gap metric sector of Table~\ref{tab:s12-comparison-metric} is plotted. The Liu and present curves coincide, as do the Fang and Farrag longitudinal curves. (d)--(f) Longitudinal constant conductivity for the weights in Table~\ref{tab:s12-comparison-ohmic}. The Farrag energy loop vanishes identically in (d). The open diamond in (d) is the TR-odd finite-width longitudinal coefficient at $\gamma/E_0=0.002$. Mandal's two-band expressions are shown in the QWZ column. Vertical guides mark the fillings in Table~\ref{tab:s15-tau1-selected}.}
\label{fig:s15-published-comparison}
\end{figure}

Figure~\ref{fig:s15-published-comparison} compares the same longitudinal component across formulations. In the QWZ model at the selected point, the constant coefficient is $4.0344\times10^{-4}$ here, $1.4238\times10^{-3}$ for the pair weight of Mandal \textit{et al.}~\cite{MandalThirdOrder2024}, and zero for the energy loop of Farrag \textit{et al.}~\cite{FarragThirdOrder2026}. In the kagome and BHZ models, respectively, the reservoir gives $-7.4511\times10^{-4}$ and $-0.09423$. The energy loop alone gives $-2.2436\times10^{-5}$ and $-0.00500$. The energy weights change the coefficient even when the bands, filling, and allowed longitudinal symmetry are the same.

We compare the geometric terms in the Hall response separately. At the QWZ point, inserting the two-band $U$ terms of Eq.~(8) of Xiang \textit{et al.} directly gives $C^{\mathrm P}_{0,yxxx}=0.009518$, equal to our displacement contribution~\cite{XiangThirdOrder2023}. For the same Hamiltonian, evaluating the curl of Eqs.~(23)--(24) of Farrag \textit{et al.} gives $0.006080$, and inserting the two-band additional interband contribution of Eq.~(5) of Fang \textit{et al.} gives $-0.002681$~\cite{FarragThirdOrder2026,Fang2024Altermagnet}. For this last comparison, their external indices are $abc;d=xxx;y$ and we use their $\Omega^{xy}$ as printed.

These values refer to individual terms in the published formulas. The full component $C_{0,yxxx}=0.029645$ obtained directly from its indices also includes the curvature and connection terms in Eqs.~\eqref{eq:s12-tau0-omega} and \eqref{eq:s12-tau0-sc}.

\subsubsection{Hall scans over the full energy range}
\label{sec:s15-hall-energy-scans}
\begin{figure}[t]
\centering
\includegraphics[width=\textwidth]{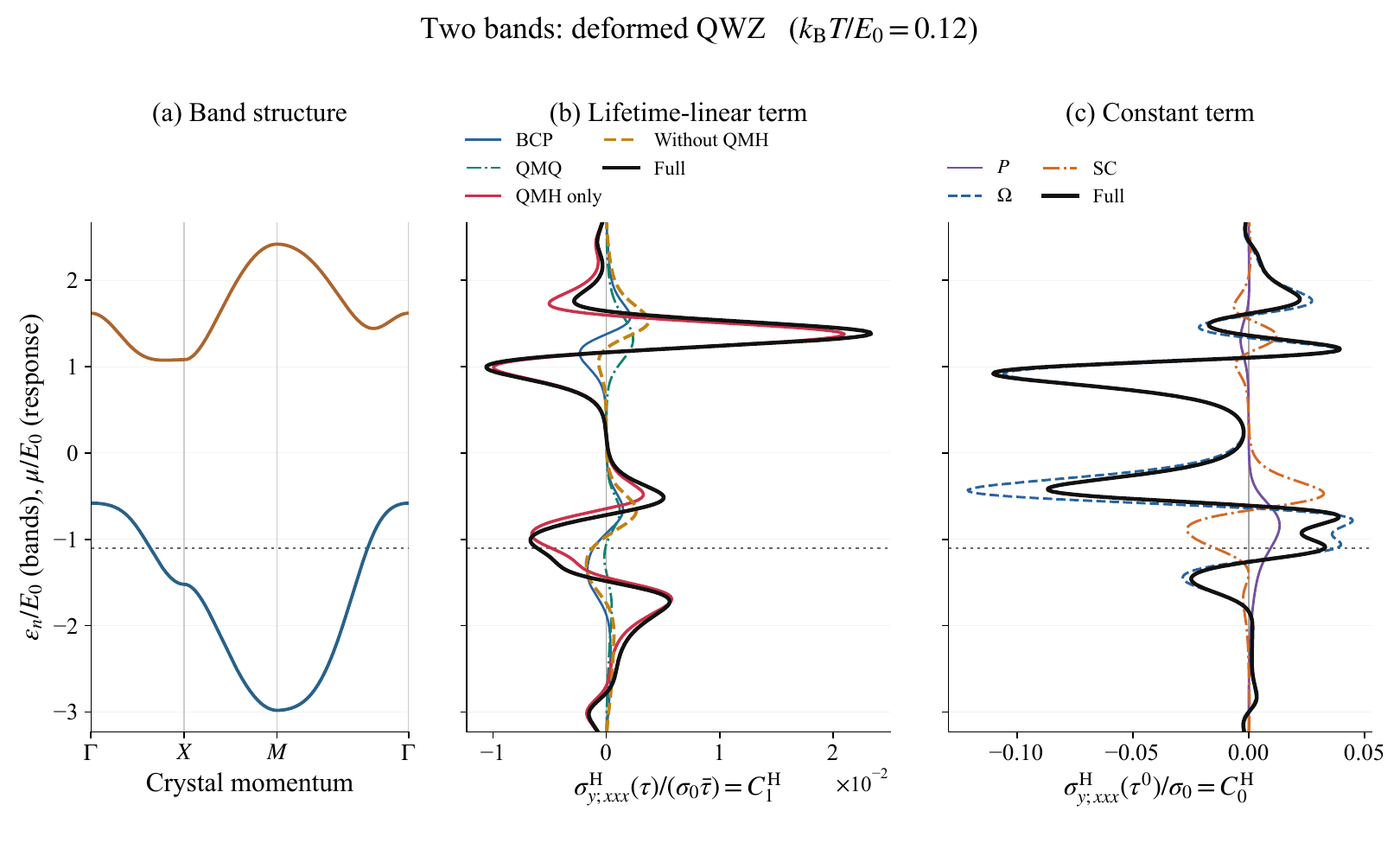}
\caption{Two-band QWZ model: band structure beside the lifetime-linear and constant Hall coefficients. In (b), the full coefficient is BCP+QMQ+QMH; the dashed partial sum removes only QMH. In (c), the full coefficient includes all three constant blocks. The horizontal guide is $\mu/E_0=-1.10$. The curves use $k_{\mathrm B}T/E_0=0.12$ and a $256^2$ momentum grid. The superscript $H$ on the axes denotes the Hall projection.}
\label{fig:s15-bands-hall-qwz}
\end{figure}

\begin{figure}[t]
\centering
\includegraphics[width=\textwidth]{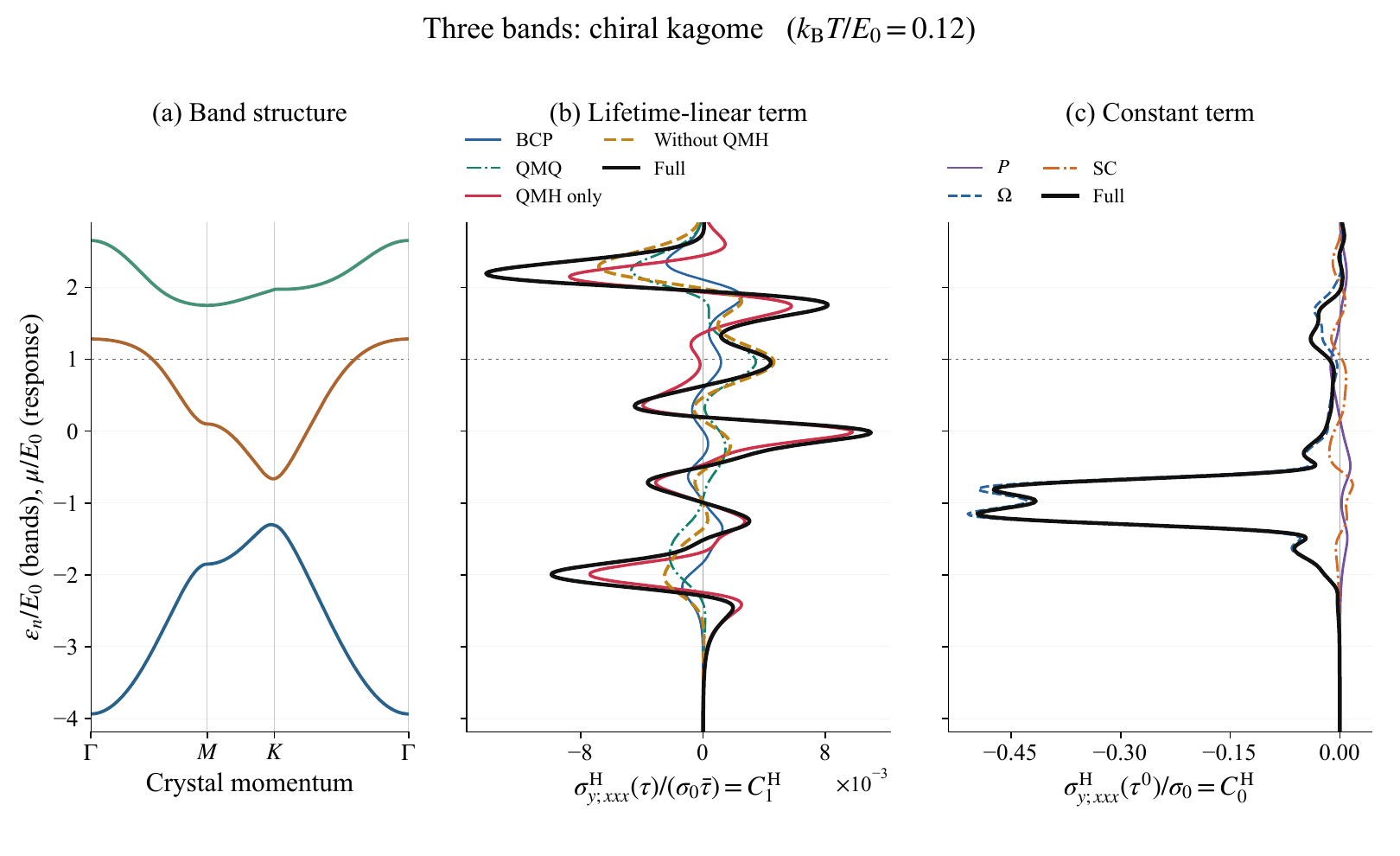}
\caption{Three-band chiral kagome model, with the normalization and decomposition of Fig.~\ref{fig:s15-bands-hall-qwz}. The horizontal guide is $\mu/E_0=1.00$. At this chemical potential, the QMH contribution reduces the lifetime-linear Hall coefficient from $0.00457557$ to $0.00430381$, in contrast to the sign reversal of the longitudinal coefficient in Fig.~\ref{fig:kagome_window}. The constant-order band tensors retain their real three-band loops.}
\label{fig:s15-bands-hall-kagome}
\end{figure}

\begin{figure}[t]
\centering
\includegraphics[width=\textwidth]{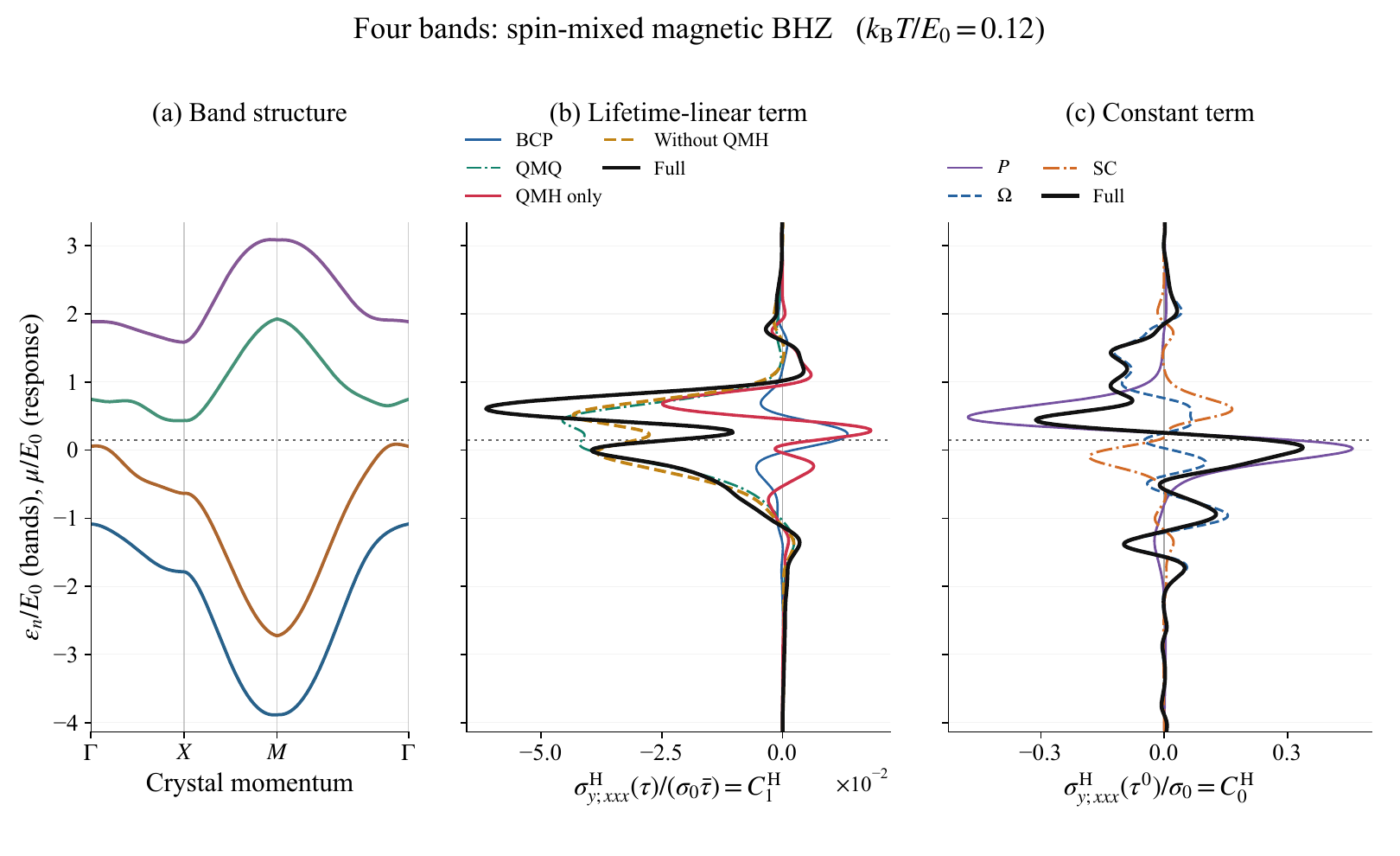}
\caption{Four-band spin-mixed magnetic BHZ model. The guide is $\mu/E_0=0.15$. The QMH term opposes the inverse-gap-metric sector at this chemical potential. All four bands enter the energy denominators, and the constant coefficient includes the complete multiband weights. The exact spectrum of this matrix has a double-square-root form, derived in Sec.~\ref{sec:s14-exact-model-geometry}.}
\label{fig:s15-bands-hall-bhz}
\end{figure}

The band--response panels in Figs.~\ref{fig:s15-bands-hall-qwz}--\ref{fig:s15-bands-hall-bhz} use the Hamiltonians of Sec.~\ref{sec:s14-exact-model-geometry}. Each panel shows the band structure along a path (left) and the Hall coefficients $C^H_1$ and $C^H_0$ versus chemical potential (right), computed from the contractions in Sec.~\ref{sec:multiband-coefficient-formulas}. Table~\ref{tab:s15-hallscan-reference} gives both coefficients at the representative chemical potentials, including $\mu/E_0=1.00$ for kagome. The finite-width check of the longitudinal coefficient at that chemical potential is given in Sec.~\ref{sec:s15-kagome-sign-width}.

\begin{table}[htbp]
\caption{Hall-projected coefficients on the $256^2$ grid at $k_{\mathrm B}T/E_0=0.12$. ``Without QMH'' removes only that term, with the Hamiltonian and occupation weights unchanged.}
\label{tab:s15-hallscan-reference}
\begin{ruledtabular}
\begin{tabular}{lrrrrr}
Model & $\mu/E_0$ & $C^H_1$ without QMH & $C^{H,\mathrm{QMH}}_1$ & Full $C^H_1$ & Full $C^H_0$\\
QWZ & -1.10 & -0.0012293 & -0.0048956 & -0.0061249 & 0.0328867 \\
Kagome & 1.00 & 0.0045756 & -0.0002718 & 0.0043038 & -0.0145121 \\
BHZ & 0.15 & -0.0300104 & 0.0073018 & -0.0227086 & 0.2431898 \\

\end{tabular}
\end{ruledtabular}
\end{table}

The energy axes cover the full band widths. The square-lattice path is $\Gamma(0,0)$--$X(\pi,0)$--$M(\pi,\pi)$--$\Gamma$, and the kagome path is $\Gamma(0,0)$--$M(\pi,\pi/\sqrt3)$--$K(4\pi/3,0)$--$\Gamma$. The responses are integrated over the whole primitive reciprocal cell, corresponding to real-space cell areas $1$ and $\sqrt3/2$, respectively.

Across the 322 chemical potentials, the largest absolute differences between the $192^2$ and $256^2$ grids over all blocks are $1.4\times10^{-14}$, $7.3\times10^{-14}$, and $2.1\times10^{-11}$ for QWZ, kagome, and BHZ, respectively. The minimum direct gaps reported in Sec.~\ref{sec:s15-protocol} are minima over the sampled grid points and need not be analytic lower bounds. The reduced Hall contractions were checked against explicit permutations of the field indices before integration.

Figures~\ref{fig:s15-bands-hall-qwz}--\ref{fig:s15-bands-hall-bhz} show the band structures beside the Hall coefficients. The common vertical axis is the band energy in the left panels and the chemical potential in the response panels. The paths refer to the underlying two-dimensional lattices. The deformed Hamiltonians need not retain all the point symmetries of the parent lattices.

The size of the QMH term depends on both the model and the tensor component. At the representative chemical potentials in Table~\ref{tab:s15-hallscan-reference}, QMH accounts for approximately $80\%$ of the full lifetime-linear Hall coefficient in the QWZ model, whereas it reduces the magnitude of the inverse-gap metric contribution in the magnetic BHZ model by approximately $24\%$. In the kagome model, the QMH contribution to the Hall coefficient is relatively small, despite its qualitative importance for the longitudinal coefficient demonstrated in Sec.~\ref{sec:kagome_main}. These differences reflect the size of the quantum metric, its contraction with the band Hessian, and the occupation weights.

The figures show the geometric contributions at orders $\tau$ and $\tau^0$ separately. They leave open whether either exceeds the leading BCQ contribution, whose dependence on chemical potential is shown in Fig.~\ref{fig:s15-four-lifetime-powers}.

At the marked chemical potentials, the full constant Hall coefficients are $0.03288672$ for QWZ, $-0.01451213$ for kagome, and $0.24318979$ for BHZ. These differ from the directly indexed $C_{0,yxxx}$ in Table~\ref{tab:s15-four-power-selected}, because the symplectic-connection block also has an Ohmic part. The positional-shift and curvature blocks already have zero fully symmetric projection. Removing only the explicit real three-band-loop summands changes the constant Hall coefficient by $0$, $-0.00015166$, and $+0.01865813$, respectively, while keeping the full eigenstates and pair connections. Here the change is the value without these summands minus the full value. This diagnostic does not replace the multiband model by isolated pairs.

\subsection{Symmetry restoration and spin-block controls}
\label{sec:s15-symmetry-controls}
The controls in this section use the reduced geometric expressions with analytic Hamiltonian derivatives and complement the finite-width tests of Sec.~\ref{sec:s15-width-test}. All coefficients are in the units of Eqs.~\eqref{eq:s15-conductivity-unit} and \eqref{eq:s15-lifetime-unit}, with $k_{\mathrm B}T/E_0=0.12$. The chemical potential is held fixed while the Hamiltonian is deformed, so the carrier density may change along the path.

\subsubsection{Two-band magnetic reflection control}
We define a family $H_{2,\lambda}=d_{0,\lambda}I_2+\bm d_\lambda\cdot\bm s$ by
\begin{align}
 d_{0,\lambda}&=0.25\cos k_x+0.15\cos k_y+0.12\lambda\cos(k_x+k_y),\nonumber\\
 d_{x,\lambda}&=\sin k_x+0.20\lambda\sin k_y,\nonumber\\
 d_{y,\lambda}&=0.80\sin k_y+0.15\lambda\sin(k_x+k_y),\nonumber\\
 d_{z,\lambda}&=-1+\cos k_x+0.90\cos k_y+0.20\lambda\cos(k_x+k_y).
 \label{eq:s15-qwz-restoration}
\end{align}
At $\lambda=1$ this is Eq.~\eqref{eq:s14-QWZ-H}. At $\lambda=0$ it satisfies
\begin{equation}
 H_{2,0}(k_x,k_y)^*=H_{2,0}(k_x,-k_y).
 \label{eq:s15-qwz-magnetic-reflection}
\end{equation}
This relation, complex conjugation combined with $k_y\to-k_y$, represents the antiunitary magnetic reflection $M_x\mathcal T$, where $M_x$ reverses the real-space $x$ coordinate. Time reversal alone remains broken. We use $\mu=-1.10E_0$ along the whole family.

\subsubsection{Three-band magnetic reflection control}
For the kagome family, we keep the bond vectors and the flux $\phi=0.55$ of Sec.~\ref{sec:s14-models} and set
\begin{align}
 (e_A,e_B,e_C)&=\lambda(0.10,-0.04,-0.06)E_0,\nonumber\\
 (t_1,t_2,t_3)&=(1,1-0.10\lambda,1+0.10\lambda)E_0.
 \label{eq:s15-kagome-restoration}
\end{align}
At $\lambda=0$ the Hamiltonian satisfies
\begin{align}
 P_{AB}H_{3,0}(k_x,k_y)^*P_{AB}^{-1}&=H_{3,0}(-k_x,k_y),\nonumber\\
 P_{AB}&=\begin{pmatrix}0&1&0\\1&0&0\\0&0&1\end{pmatrix}.
 \label{eq:s15-kagome-magnetic-reflection}
\end{align}
This is the magnetic reflection that exchanges $A$ and $B$ and leaves $C$ fixed. Its spatial part is the reflection $x\mapsto a/2-x$, which we denote by $M_x$. Because $H_3(\bm k)=H_3(-\bm k)$, the right-hand side could equally be written with $(k_x,-k_y)$. The momentum relation alone therefore does not identify the reflection. The flux stays nonzero, and we use $\mu=1.00E_0$ along the whole family. We also checked Eqs.~\eqref{eq:s15-qwz-magnetic-reflection} and \eqref{eq:s15-kagome-magnetic-reflection} numerically at 149 momenta drawn uniformly from $[-\pi,\pi]^2$ (random seed 20261122). The largest residual over all matrix elements is below $10^{-14}$.

\subsubsection{Forbidden and allowed components}
The complete $C_1$ is even under time reversal and $C_0$ is odd (Sec.~\ref{app:TRparity}). Under $M_x$, the polar rank-four component $yxxx$ changes sign and $xxxx$ does not. Invariance under $M_x\mathcal T$ therefore requires
\begin{equation}
 C^{\mathrm{Hall,QMH}}_{1,yxxx}=C^{\mathrm{Hall}}_{1,yxxx}=C_{0,xxxx}=0
 \qquad (\lambda=0).
 \label{eq:s15-restored-selection-rules}
\end{equation}
The unprojected component $C_{1,yxxx}$ is also forbidden. Symmetry allows $C^{\mathrm{QMH}}_{1,xxxx}$ and $C_{0,yxxx}$, and Table~\ref{tab:s15-symmetry-endpoints} shows that they remain nonzero. Restoring the symmetry thus removes specific tensor components while preserving the magnetic geometric response. The $C_{0,yxxx}$ entries give the tensor components before the Hall projection.

\begin{table}[tbp]
\caption{Endpoints of the symmetry-restoration paths at $k_{\mathrm B}T/E_0=0.12$, with $\mu=-1.10E_0$ for QWZ and $1.00E_0$ for kagome, on $384^2$ grids. A zero means an absolute value below $10^{-16}$. For these four coefficients, going from $192^2$ to $384^2$ changes each endpoint by less than $10^{-14}$.}
\label{tab:s15-symmetry-endpoints}
\centering
\setlength{\tabcolsep}{6pt}
\begin{tabular}{llrrrr}
\hline\hline
Model & $\lambda$ & $C^{\mathrm{Hall,QMH}}_{1,yxxx}$ & $C_{0,xxxx}$ & $C^{\mathrm{QMH}}_{1,xxxx}$ & $C_{0,yxxx}$\\
\hline
QWZ & 0 & 0 & 0 & $-0.08524772$ & $-0.04782723$\\
QWZ & 1 & $-0.00489560$ & $0.000403443$ & $-0.06970174$ & $0.02964472$\\
Kagome & 0 & 0 & 0 & $0.00980170$ & $-0.01082228$\\
Kagome & 1 & $-0.000271761$ & $-0.000745114$ & $0.01308866$ & $-0.01444812$\\
\hline\hline
\end{tabular}
\end{table}

\begin{figure}[t]
\centering
\includegraphics[width=0.92\textwidth]{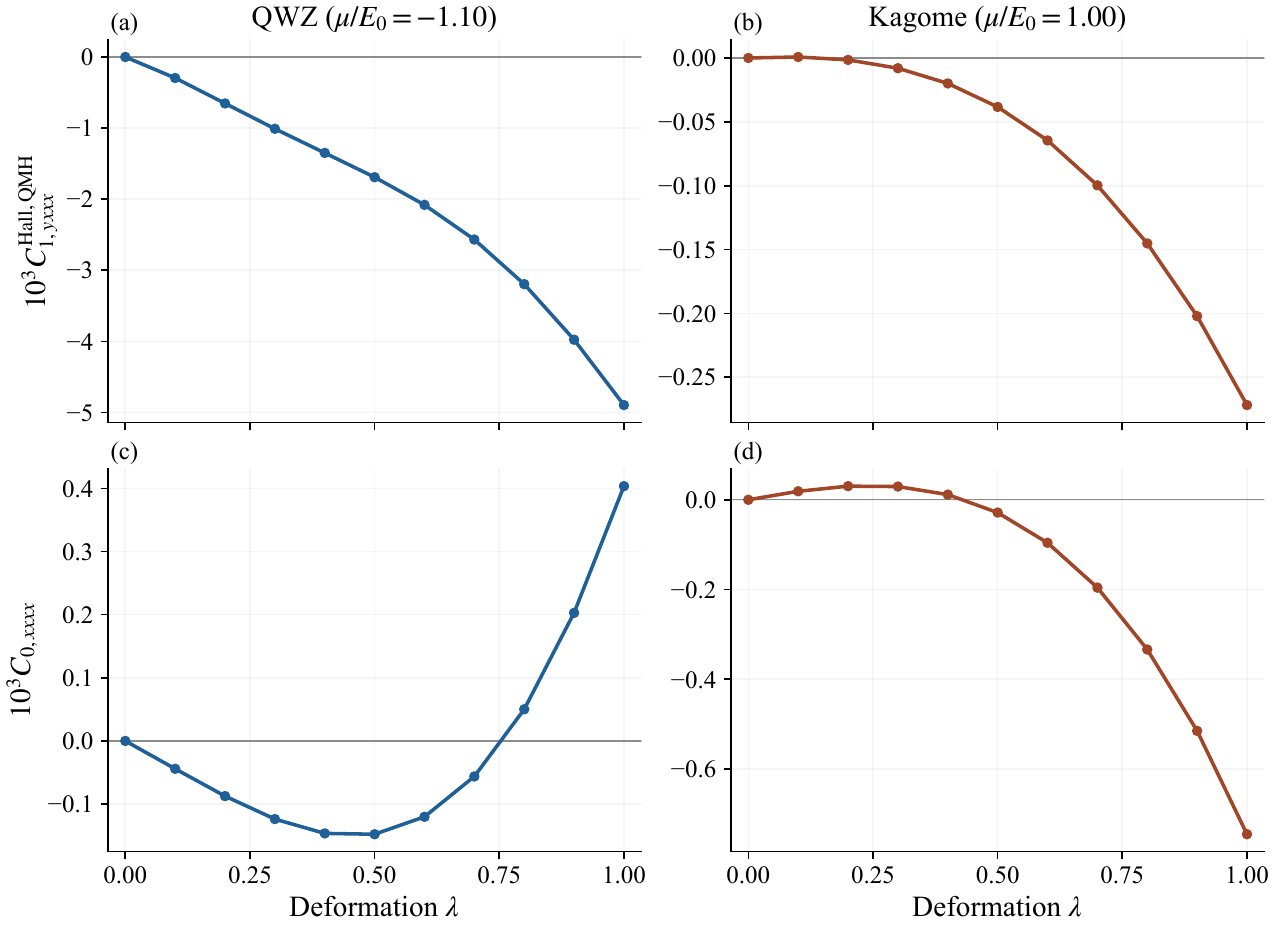}
\caption{Restoration of magnetic reflection symmetry. The QMH Hall coefficient (top) and full constant longitudinal coefficient (bottom) vanish at $\lambda=0$. The deformed models of Eqs.~\eqref{eq:s14-QWZ-H} and \eqref{eq:s14-exact-kagome-matrix} are recovered at $\lambda=1$. Temperature is $k_{\mathrm B}T/E_0=0.12$; the chemical potentials remain fixed at the values in the panel headings. Points use $192^2$ momenta, with straight segments as guides. Both endpoints were checked on $384^2$ grids. Each vertical axis is scaled by $10^3$. This calculation evaluates the geometric coefficients; the independent finite-width check is described in Sec.~\ref{sec:s15-width-test}.}
\label{fig:s15-symmetry-restoration}
\end{figure}

The deformation curves in Fig.~\ref{fig:s15-symmetry-restoration} use $\lambda=0,0.1,\ldots,1$ on $192^2$ midpoint grids, at the chemical potentials of Table~\ref{tab:s15-symmetry-endpoints}. A coefficient need not vary monotonically with $\lambda$. For example, $C_{0,xxxx}$ in the QWZ model changes sign along the path. The exact zero at the symmetric endpoint tests the symmetry, while the finite values away from it test the Hamiltonian and occupation weights.

Figure~\ref{fig:s15-symmetry-restoration} displays the selected Hall and longitudinal constant coefficients along these deformations.
\subsubsection{Restoring spin conservation in the four-band model}
We separate the exchange field from the spin-mixing terms in Eq.~\eqref{eq:s14-BHZ-mixing} and define
\begin{align}
 H_{4,\lambda_s}&=H_{\mathrm{BHZ}}+0.55\eta_0s_z+\lambda_s V_{\mathrm{spin}},\nonumber\\
 V_{\mathrm{spin}}&=0.18\eta_0s_x+0.28\sin k_y\eta_0s_x
 -0.28\sin k_x\eta_0s_y+0.13\eta_xs_x.
 \label{eq:s15-bhz-spin-restoration}
\end{align}
The original model corresponds to $\lambda_s=1$. At $\lambda_s=0$, $[H_{4,0},s_z]=0$. In the reordered basis $(1\uparrow,2\uparrow)$, $(1\downarrow,2\downarrow)$, the Hamiltonian splits into two independent two-band blocks,
\begin{equation}
 H_s=(d_0+sB)I_2+M\eta_z+s\sin k_x\eta_x+0.80\sin k_y\eta_y,
 \qquad s=\pm1,\qquad B=0.55,
 \label{eq:s15-bhz-spin-blocks}
\end{equation}
with energies $d_0+sB\pm\sqrt{M^2+\sin^2 k_x+0.80^2\sin^2 k_y}$. Each block satisfies the magnetic-reflection relation of Eq.~\eqref{eq:s15-qwz-magnetic-reflection}. We integrate the two blocks separately and add their conductivities at the same $\mu=0.15E_0$. This procedure retains all states and avoids spurious energy denominators where bands from different blocks cross. Because we compute both contributions explicitly, we need no assumed factor of two. Table~\ref{tab:s15-bhz-conductivity-control} confirms that the forbidden components vanish and the allowed ones remain finite.

\begin{table}[tbp]
\caption{BHZ conductivity control at $\mu=0.15E_0$ and $k_{\mathrm B}T/E_0=0.12$ on $384^2$ grids. A zero means an absolute value below $10^{-16}$. For the decoupled model, all entries agree between $192^2$ and $384^2$ grids to within $10^{-14}$.}
\label{tab:s15-bhz-conductivity-control}
\centering
\setlength{\tabcolsep}{6pt}
\begin{tabular}{lrr}
\hline\hline
Coefficient & $\lambda_s=0$ & $\lambda_s=1$\\
\hline
$C^{\mathrm{Hall,QMH}}_{1,yxxx}$ & 0 & $0.00730179$\\
$C^{\mathrm{Hall}}_{1,yxxx}$ & 0 & $-0.02270858$\\
$C_{0,xxxx}$ & 0 & $-0.09422718$\\
$C^{\mathrm{QMH}}_{1,xxxx}$ & $0.18280253$ & $0.95863386$\\
$C_{1,xxxx}$ & $0.50123191$ & $4.99448895$\\
$C_{0,yxxx}$ & $-0.01762175$ & $0.22661219$\\
\hline\hline
\end{tabular}
\end{table}

In a basis of definite spin, all connection matrix elements between the blocks vanish. Every closed product with three or four distinct band labels contains at least one such element and therefore vanishes as well. The exchange field remains finite, so this limit tests spin conservation in a magnetic system.

As a numerical check away from degeneracies, we define the gauge-invariant loop magnitudes
\begin{align}
 \ell_3&=\max_{\bm k\in\mathcal K}\ \max_{n,m,r\ \mathrm{distinct}}
 \left|\Acal^{nm}_x\Acal^{mr}_x\Acal^{rn}_x\right|,\nonumber\\
 \ell_4&=\max_{\bm k\in\mathcal K}\ \max_{n,m,r,s\ \mathrm{distinct}}
 \left|\Acal^{nm}_x\Acal^{mr}_x\Acal^{rs}_x\Acal^{sn}_x\right|.
 \label{eq:s15-distinct-loop-control}
\end{align}
The set $\mathcal K$ consists of the 149 random momenta used to check Eqs.~\eqref{eq:s15-qwz-magnetic-reflection} and \eqref{eq:s15-kagome-magnetic-reflection}. We use these points as a diagnostic sample, without attempting to evaluate a Brillouin-zone integral or to locate the global maximum. In reduced momenta, $\ell_3$ and $\ell_4$ are dimensionless. Table~\ref{tab:s15-spin-loop-control} shows that they vanish in the block-diagonal limit and reappear when spin mixing is switched on. These magnitudes contain no Fermi factors and no energy denominators beyond those inside each connection. They show that the blocks are mixed but do not represent a separately measurable loop contribution to the conductivity.

\begin{table}[tbp]
\caption{Loop magnitudes with distinct band labels as spin conservation is restored in BHZ. The last column is the smallest direct gap among the 149 sampled momenta, not a bound over the Brillouin zone.}
\label{tab:s15-spin-loop-control}
\centering
\setlength{\tabcolsep}{6pt}
\begin{tabular}{rrrr}
\hline\hline
$\lambda_s$ & $\ell_3$ & $\ell_4$ & Sample minimum gap/$E_0$\\
\hline
0 & $<10^{-28}$ & $<10^{-28}$ & $0.552159$\\
0.5 & $0.0626925$ & $0.0287471$ & $0.470286$\\
1 & $0.171497$ & $0.0854386$ & $0.252389$\\
\hline\hline
\end{tabular}
\end{table}
\FloatBarrier

\subsubsection{Hall selection rules over the full energy range}
\begin{figure}[htbp]
\centering
\includegraphics[width=0.94\linewidth,height=.72\textheight,keepaspectratio]{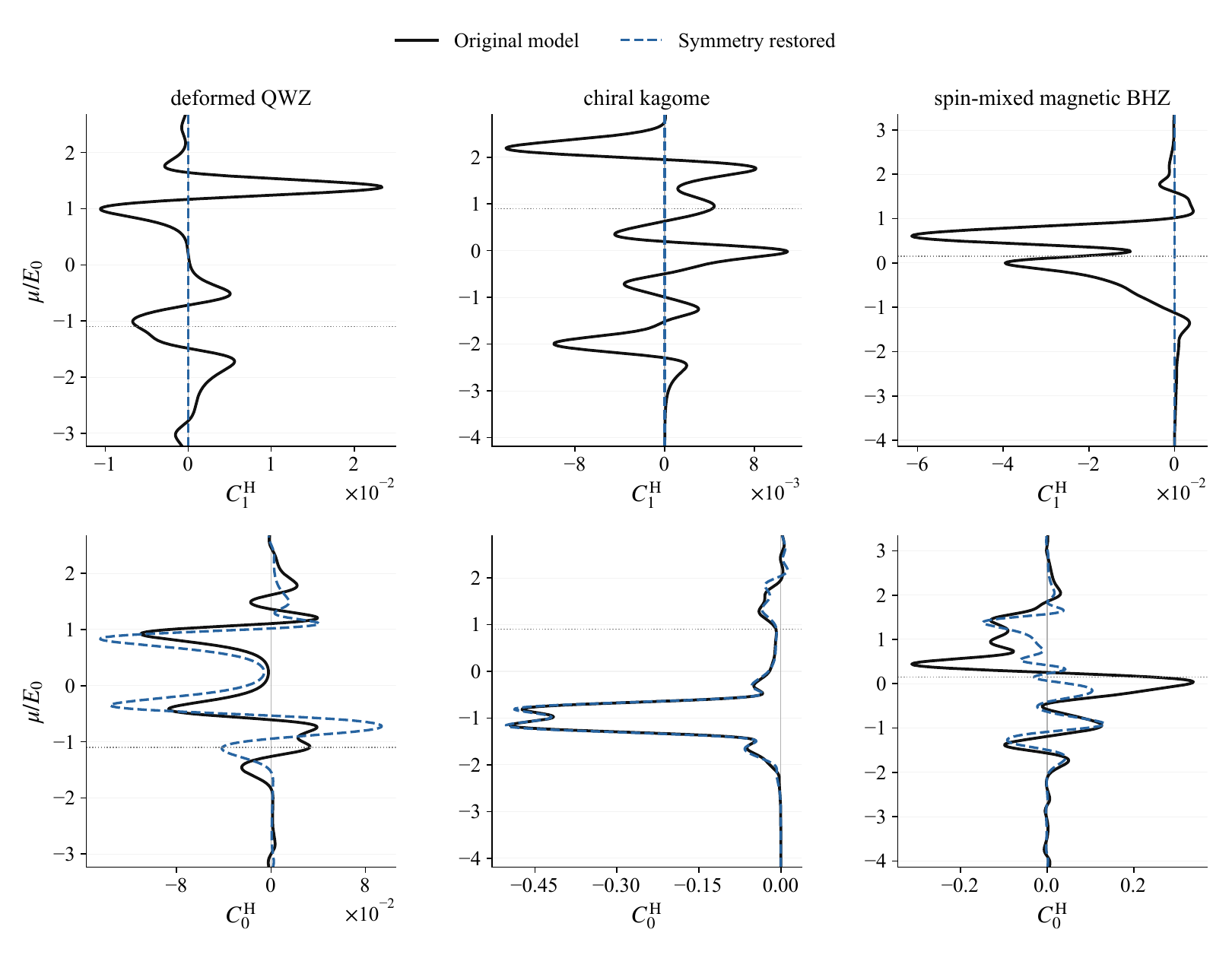}
\caption{Full Hall coefficients before and after the symmetries are restored. Upper row: $C^H_1$. Lower row: $C^H_0$. The original models use $256^2$ grids and the controls $192^2$ grids, both at $k_{\mathrm B}T/E_0=0.12$. The original Hamiltonians include all deformations; the control parameters are given in the text.}
\label{fig:s15-hallscan-symmetry}
\end{figure}

Figure~\ref{fig:s15-hallscan-symmetry} shows the symmetry tests over the full range of chemical potentials. To restore the relevant symmetries, we remove the four $\lambda$-dependent terms in the QWZ model. In the kagome model, we equalize the hoppings and set the on-site energies to zero at fixed flux. In the BHZ model, we decouple the spin sectors at fixed exchange and again integrate each sector separately.

In all three models the Hall terms linear in $\tau$ vanish, with a maximum residual below $2\times10^{-17}$. Time reversal remains broken, and the magnetic reflections allow a constant Hall response. We find a nonzero $C^H_0$ over parts of the scanned range. Time-reversal breaking alone does not guarantee this result.
\FloatBarrier

\subsection{Independent finite-linewidth checks}
\label{sec:s15-width-test}
We extract the linear and constant coefficients directly from the current calculated with orbital Green functions at finite linewidth. This procedure uses the original current operator and requires none of the tensors $\mathcal P$, $C$, or $L$. It therefore tests the geometric reduction independently. In reduced units we define
\begin{align}
&G^{\mathrm R}(\varepsilon,\bm k)
=[\varepsilon-H(\bm k)+i\gamma]^{-1},
\label{eq:s15-resolvent}\\
&X_0=G^{\mathrm R},
\label{eq:s15-X0}\\
&X_q=iG^{\mathrm R}\partial_xX_{q-1},\quad  q=1,2,3,
\label{eq:s15-X-recursion}\\
&\rho^{[3]}(\bm k)=\frac{\gamma}{\pi}\int d\varepsilon\,
f(\varepsilon)\sum_{q=0}^{3}X_qX_{3-q}^{\dagger},
\label{eq:s15-rho3}\\
&\sigma^{\mathrm{orb}}_{ixxx}(\gamma)
=-\BZ\operatorname{Tr}
[(\partial_iH)\rho^{[3]}].
\label{eq:s15-orbital-current}
\end{align}
The momentum derivatives in Eq.~\eqref{eq:s15-X-recursion} are taken analytically from the Hamiltonian before the energy integration. The time-reversed partner is $H^{\mathrm{TR}}(\bm k)=H^*(-\bm k)$, up to a constant rotation in orbital or spin space. At the same positive linewidth, chemical potential, and temperature, averaging the responses of $H$ and $H^{\mathrm{TR}}$ removes the time-reversal-odd $\bar\tau^2$ and $\bar\tau^0$ terms,
\begin{align}
&\sigma^{\mathrm{even}}_{ixxx}(\gamma)
=\frac{1}{2}\left[
\sigma^{\mathrm{orb}}_{ixxx}(H;\gamma)
+\sigma^{\mathrm{orb}}_{ixxx}(H^{\mathrm{TR}};\gamma)
\right],
\label{eq:s15-TR-even}\\
&D_{1,ixxx}(\gamma)=2\gamma\left[
\sigma^{\mathrm{even}}_{ixxx}(\gamma)
-\frac{C_{3,ixxx}}{8\gamma^3}\right],
\label{eq:s15-tau1-residual}\\
&\lim_{\gamma\to0}D_{1,ixxx}(\gamma)=C_{1,ixxx}.
\label{eq:s15-tau1-test}
\end{align}
The factors $8\gamma^3$ and $2\gamma$ follow from $\bar\tau=1/(2\gamma)$. The test checks the complete linear coefficient. Reproducing the limit in Eq.~\eqref{eq:s15-tau1-test} requires the ND correction.

For the constant term, we take the TR-odd part,
\begin{align}
&\sigma^{\mathrm{odd}}_{ixxx}(\gamma)=\frac{1}{2}
\left[\sigma^{\mathrm{orb}}_{ixxx}(H;\gamma)
-\sigma^{\mathrm{orb}}_{ixxx}(H^{\mathrm{TR}};\gamma)\right],
\label{eq:s15-TR-odd}\\
&D_{0,ixxx}(\gamma)=\sigma^{\mathrm{odd}}_{ixxx}(\gamma)
-\frac{C_{2,ixxx}}{4\gamma^2},
\label{eq:s15-tau0-residual}\\
&\lim_{\gamma\to0}D_{0,ixxx}(\gamma)=C_{0,ixxx}.
\label{eq:s15-tau0-test}
\end{align}

At the smallest widths, the subtraction in Eq.~\eqref{eq:s15-tau1-residual} amplifies quadrature errors beyond the accuracy available in double precision. For the lifetime-linear tests and the longitudinal constant-order test, we therefore evaluate the finite-width expression at $\gamma>0$ by partial fractions. We express the Cauchy transforms of the Fermi function in terms of polygamma functions and evaluate them with 45 decimal digits of precision. The constant that appears in each simple-pole transform drops out of every complete kernel, because the coefficients multiplying it add up to zero. We integrate at finite linewidth throughout, without a principal-value prescription or an expansion in small width. We use binary64 arithmetic for the eigensystems and Hamiltonian vertices. Increasing the precision of the energy integration alone cannot remove roundoff in the vertices and their products. At extremely small linewidth, the cancellation of large pole contributions can amplify such errors; maintaining Hermiticity of the vertices and checking the precision of the vertex products are therefore important for reliable evaluation of the Hermitian-paired kernel.

\subsubsection{Lifetime-linear coefficient: two-band QWZ model}
\label{sec:s15-stable-qwz}
For QWZ, we use $\mu=-1.1E_0$, $k_{\mathrm B}T=0.30E_0$, and $48\times48$ momenta. The Drude coefficient subtracted in Eq.~\eqref{eq:s15-tau1-residual} is evaluated on the same grid before integration by parts. Otherwise, $\gamma^{-2}$ would amplify the small discretization error introduced by integrating by parts.

As a separate check on the same $48^2$ grid, we evaluated the parent sum in Eq.~\eqref{eq:tau1-parents} before integrating by parts in momentum space. We compared it with the four-block expression in Eq.~\eqref{eq:tau1closurealt} obtained after integration by parts and the geometric cancellations. The two values of $C_1$ differ by less than $1.1\times10^{-14}$ for $xxxx$ and $1.5\times10^{-16}$ for $yxxx$. This comparison of the two expressions requires no extrapolation in the linewidth.

\begin{figure}[tbp]
\centering
\includegraphics[width=0.98\linewidth]{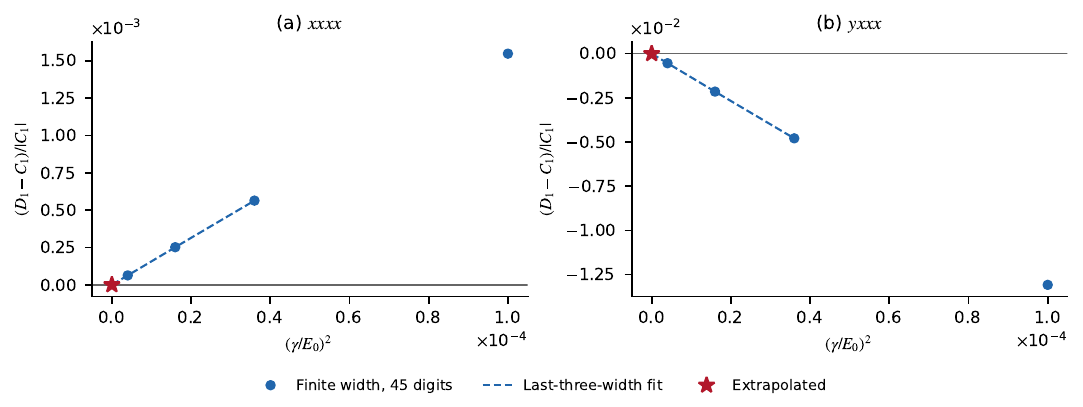}
\caption{High-precision finite-width check of the complete linear coefficient of QWZ. The points are computed from the original finite-width kernels with analytic Hamiltonian vertices; the reference $C_1$ is computed separately from the reorganized formula. The dashed line is the extrapolation from the three smallest widths. The energy integration and the Drude subtraction are both done before the small-width limit is taken.}
\label{fig:s15-stable-qwz}
\end{figure}

Figure~\ref{fig:s15-stable-qwz} shows the results for $\gamma/E_0=0.01,0.006,0.004,0.002$. A quadratic fit in $\gamma^2$ to the three smallest widths gives intercepts that differ from the complete geometric $C_1$ by $2.30\times10^{-7}$ and $2.86\times10^{-6}$ in relative terms. This confirms both components, including the ND occupation correction, for these parameters. The deviations do not bound the errors for other parameters or models.

\FloatBarrier

\subsubsection{Lifetime-linear coefficient: kagome sign-reversal point}
\label{sec:s15-kagome-sign-width}
We test the kagome longitudinal coefficient inside the sign-reversal interval, at $\mu/E_0=1.00$ and $k_{\mathrm B}T/E_0=0.12$, with the same Hamiltonian and occupation weights as in Table~\ref{tab:s15-tau1-selected}. The finite-width poles are integrated with 45-digit arithmetic, and the Drude term before integration by parts is subtracted on the same momentum grid. Table~\ref{tab:s15-kagome-sign-width} lists the residual of Eq.~\eqref{eq:s15-tau1-residual}, as a function of $\gamma/E_0$.
\begin{table}[tbp]
\caption{Independent finite-width test of the kagome $C_{1,xxxx}$ at the representative chemical potential. Energy integrals use 45-digit arithmetic; eigensystems and orbital vertices are computed in binary64.}
\label{tab:s15-kagome-sign-width}
\centering
\begin{tabular}{rrr}
\hline\hline
Momentum grid & $\gamma/E_0$ & $D_{1,xxxx}$\\
\hline
$48^2$ & 0.006 & 0.00401211370\\
$48^2$ & 0.004 & 0.00401337939\\
$48^2$ & 0.002 & 0.00401416571\\
$72^2$ & 0.002 & 0.00401416550\\
\hline\hline
\end{tabular}
\end{table}
The full geometric coefficient is $C_{1,xxxx}=0.00401444$. Omitting QMH gives $-0.00907422$. The finite-width residual approaches the positive value of the full result and rules out the negative value obtained without QMH. At $\gamma/E_0=0.002$, going from the $48^2$ to the $72^2$ grid changes the residual by $2.05\times10^{-10}$ in reduced units, and the geometric reference changes by $1.5\times10^{-11}$. The finite-width calculation is independent of the geometric result $C_1$.

\subsubsection{Additional kagome check at higher temperature}
\label{sec:s15-stable-kagome-selected}
As a further check, we use four widths at $\mu=0.90E_0$ and $k_{\mathrm B}T/E_0=0.30$ on a $96\times96$ grid. These parameters differ from the representative point of Sec.~\ref{sec:s15-kagome-sign-width}. The energy integrals use 45-digit arithmetic, and the Drude coefficient before integration by parts is computed on the same grid. The geometric reference values are $(C_1^{xxxx},C_1^{yxxx})=\allowbreak(0.01665991956337,\allowbreak0.00454277351004)$ in the dimensionless units of this section.
\begin{center}
\setlength{\tabcolsep}{10pt}
\renewcommand{\arraystretch}{1.12}
\begin{tabular}{@{}ccc@{}}
\toprule
$\gamma/E_0$ & $D_1^{xxxx}$ & $D_1^{yxxx}$\\
\midrule
0.010 & 0.01666546033037 & 0.00454400983420\\
0.006 & 0.01666191018726 & 0.00454321854766\\
0.004 & 0.01666080302470 & 0.00454297123623\\
0.002 & 0.01666014004659 & 0.00454282291365\\
\bottomrule
\end{tabular}
\end{center}
A quadratic fit in $\gamma^2$ to the three smallest widths gives $(0.01665991927379,\allowbreak0.00454277348350)$, which differ from the geometric $C_1$ by $-1.74\times10^{-8}$ and $-5.84\times10^{-9}$ in relative terms. Using the three largest widths instead gives $-8.97\times10^{-8}$ and $-2.97\times10^{-8}$, and a linear fit in $\gamma^2$ through the two smallest widths gives $-3.06\times10^{-8}$ and $-8.20\times10^{-9}$. These numbers describe the observed width dependence and provide no rigorous bound on the extrapolation error.

At $\gamma/E_0=0.002$, increasing the precision of the energy integrals from 45 to 60 digits leaves every stored digit of the finite-width response and of $D_1$ unchanged. We store the outputs, eigensystems, and vertices in binary64. The test therefore establishes stability at binary64 resolution and cannot establish 45-digit accuracy for the full calculation.

We also computed the same current on a $128\times128$ grid at $\gamma/E_0=0.006,0.004,0.002$. The geometric reference values agree with the $96^2$ values to all displayed digits. The quadratic fit gives relative differences of $-1.68\times10^{-8}$ and $-5.58\times10^{-9}$, and the linear fit through the two smallest widths gives $-3.00\times10^{-8}$ and $-7.96\times10^{-9}$. At $\gamma/E_0=0.002$, the values of $D_1$ on the $96^2$ and $128^2$ grids, both obtained by summing the binary64 pointwise values at the higher precision, differ by $3.37\times10^{-13}$ and $2.23\times10^{-13}$. Both grids use the same summation and subtraction. On the $128^2$ grid, raising the energy precision from 45 to 60 digits changes $D_1$ by $4.95\times10^{-45}$ and $3.20\times10^{-46}$, and the binary64 outputs are identical. In these precision checks, the binary64 Hamiltonian data are kept fixed.

\subsubsection{Lifetime-linear coefficient: four-band magnetic BHZ model}
\label{sec:s15-stable-bhz-selected}
For the four-band magnetic BHZ model, we use $\mu=0.15E_0$, $k_{\mathrm B}T=0.30E_0$, and a $192\times192$ grid, keeping all ordered band labels and the complete analytic current vertices. The geometric reference values are $(C_1^{xxxx},C_1^{yxxx})=(2.333367061646,0.027543589437)$. The finite-width calculation gives
\begin{center}
\setlength{\tabcolsep}{10pt}
\renewcommand{\arraystretch}{1.12}
\begin{tabular}{@{}ccc@{}}
\toprule
$\gamma/E_0$ & $D_1^{xxxx}$ & $D_1^{yxxx}$\\
\midrule
0.006 & 2.346180836881 & 0.027934760621\\
0.004 & 2.339096841384 & 0.027718140962\\
0.002 & 2.334804743982 & 0.027587331678\\
\bottomrule
\end{tabular}
\end{center}
A quadratic fit in $\gamma^2$ through the three widths gives intercepts that differ from the geometric values by $1.42\times10^{-8}$ and $-1.58\times10^{-8}$ in relative terms. A linear fit through the two smallest widths gives $2.99\times10^{-6}$ and $5.05\times10^{-6}$.

At $\gamma/E_0=0.002$, going from the $192^2$ to the $256^2$ grid changes $D_1$ by $4.37\times10^{-9}$ and $6.40\times10^{-12}$ in absolute value. On the $192^2$ grid, raising the energy precision from 45 to 60 digits changes $D_1$ by $1.39\times10^{-43}$ and $3.67\times10^{-46}$, and the binary64 response and residual are identical. We compute the finite-width current without expanding in the lifetime. Only the subtraction uses the separately evaluated Drude coefficient, calculated before integration by parts on the same grid and at the same energy precision.

These checks show that the selected finite-width calculations are stable. The uncertainty in the extrapolation and the binary64 precision of the Hamiltonian data remain separate limitations.

\subsubsection{Constant-order coefficients}
\label{sec:multiband-constant-width-checks}
Since $\Omega_{xx}=0$, Eq.~\eqref{eq:s15-C2-evaluation} gives $C_{2,xxxx}=0$, and the TR-odd longitudinal response tends to $C_{0,xxxx}$ without a divergent subtraction. For QWZ at $\mu/E_0=-1.10$ and $k_{\mathrm B}T/E_0=0.12$, we evaluate the original complex finite-width energy kernels contracted with the orbital current vertices. The TR half-difference keeps the imaginary parts of the vertex products. The energy integrals use 45-digit arithmetic. Table~\ref{tab:s15-qwz-longitudinal-constant} lists the results.
\begin{table}[tbp]
\caption{Test of the QWZ longitudinal constant term at the representative chemical potential and temperature, on a $72^2$ grid. Here $D_{0,xxxx}=\sigma^{\mathrm{odd}}_{xxxx}$ in reduced units.}
\label{tab:s15-qwz-longitudinal-constant}
\centering
\begin{tabular}{rr}
\hline\hline
$\gamma/E_0$ & $D_{0,xxxx}$\\
\hline
0.008 & 0.00040424143\\
0.004 & 0.00040364780\\
0.002 & 0.00040349474\\
\hline\hline
\end{tabular}
\end{table}
The geometric reference is $C_{0,xxxx}=0.00040344282$. At $\gamma/E_0=0.002$, the relative difference is $1.29\times10^{-4}$, and the difference decreases roughly as $(\gamma/E_0)^2$. Changing the grid from $48^2$ to $72^2$ changes the finite-width value at $\gamma/E_0=0.002$ by $8.13\times10^{-9}$ in reduced units. This confirms the nonzero longitudinal constant term without using its symplectic-connection form.

We perform the transverse tests at $k_{\mathrm B}T/E_0=0.30$ for all three models. We use $\mu/E_0=-1.10$ for QWZ, $0.90$ for kagome, and $0.15$ for BHZ. Each calculation uses $128\times128$ momenta, 192 energy nodes per band interval, and $\gamma/E_0=0.06,0.04,0.025,0.015,0.01$. Table~\ref{tab:s15-tau0-width-control} gives the intercepts of quadratic fits in $\gamma^2$ to the three smallest widths. These tests concern the directly indexed $yxxx$ component at the stated parameters.

\begin{table}[tbp]
\caption{Independent tests of the constant-order coefficient. The relative difference refers to the intercept and is not a rigorous estimate of the total numerical error.}
\label{tab:s15-tau0-width-control}
\centering
\begin{tabular}{lrrr}
\hline\hline
Model & Geometric $C_{0,yxxx}$ & Orbital intercept & Relative difference\\
\hline
QWZ & $0.00178065325$ & $0.00178058975$ & $3.57\times10^{-5}$\\
Kagome & $-0.0197774505$ & $-0.0197774148$ & $1.80\times10^{-6}$\\
BHZ & $0.0393313269$ & $0.0393388914$ & $1.92\times10^{-4}$\\
\hline\hline
\end{tabular}
\end{table}

\begin{figure}[tbp]
\centering
\includegraphics[width=\linewidth]{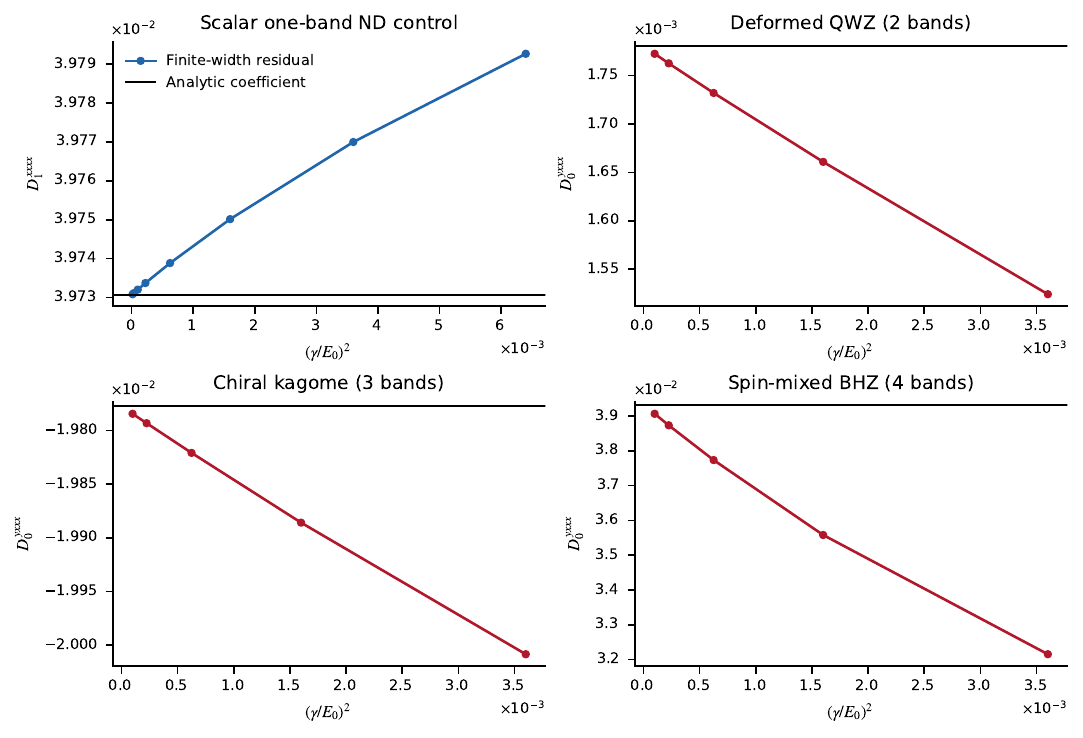}
\caption{Independent finite-width checks. The scalar panel shows the scaled residual for the dispersion-only linear coefficient; the other panels show the TR-odd constant-order residual for the three multiband models. Horizontal lines are the separately computed limiting coefficients. Temperatures, grids, and widths are as given in the text.}
\label{fig:s15-inherited-controls}
\end{figure}

Figure~\ref{fig:s15-inherited-controls} collects these transverse constant-order checks together with the scalar residual of Sec.~\ref{sec:s13-numerics}.

At the stated parameters, we have tested the components $xxxx$ and $yxxx$ directly. Testing the Hall projection itself would also require $xyxx$. The checks do not establish uniform convergence for other components, for degenerate bands, or at $T=0$. In every case we must integrate over energy before taking the limit $\gamma\to0$. The numerical procedure and the selected mesh and linewidth tests are given above.

\subsection{Reconstruction at a specified lifetime}
\label{sec:multiband-finite-lifetime-reconstruction}
\begin{figure}[htbp]
\centering
\includegraphics[width=\linewidth]{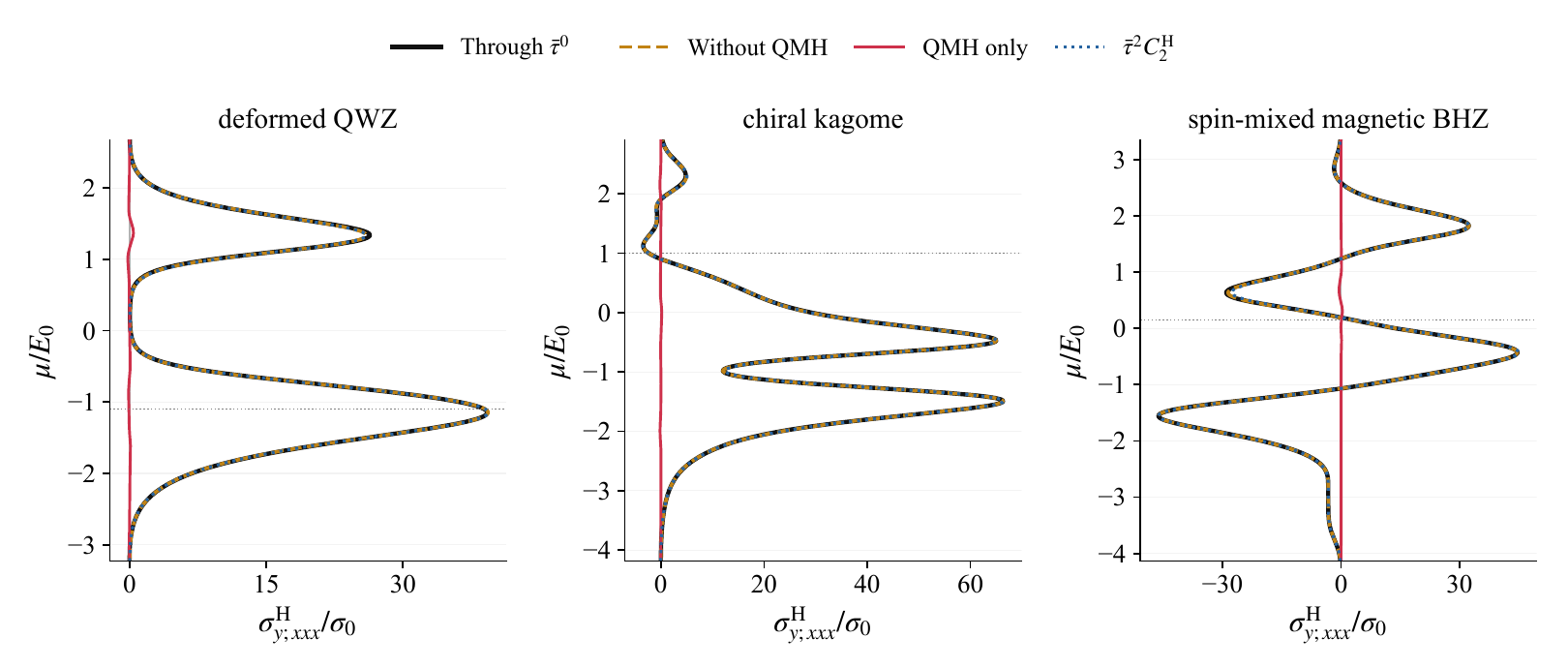}
\caption{Hall conductivity reconstructed up to order $\bar\tau^0$ at $\bar\tau=20$. Solid black: $\bar\tau^2C^H_2+\bar\tau C^H_1+C^H_0$. Dashed: the same without $\bar\tau C^{H,\mathrm{QMH}}_1$. The QMH term alone and the leading BCQ term are also shown. The value of $\bar\tau$ is chosen for illustration and is not fitted to a material.}
\label{fig:s15-hallscan-reconstruction}
\end{figure}

Figure~\ref{fig:s15-hallscan-reconstruction} reconstructs the Hall response of Eq.~\eqref{eq:s15-hallscan-expansion}, truncated after the constant term, for $\bar\tau=20$, i.e., $\gamma/E_0=0.025$. The leading BCQ term can mask a sizable relative change in the linear coefficient. This reconstruction is not a finite-width calculation, and we do not estimate the omitted $\mathcal O(\bar\tau^{-1})$ term. The finite-width tests of this section apply only to the components and grids stated with each test.

\subsection{Consequences for the interpretation of the response}
\label{sec:s15-implications}
Terms from band dispersion and quantum geometry can compete at the same power of $\tau$. The QMH term can reverse the sign of the coefficient linear in the relaxation time [Eqs.~\eqref{eq:s15-kagome-C1-full}--\eqref{eq:s15-kagome-C1-noND}], and a longitudinal constant term and explicit multiband-loop corrections survive the reorganization. The measurable complete coefficient can therefore differ qualitatively from any single contribution.

The exact-state test of Sec.~\ref{sec:s13-singleband} reproduces the scalar ND correction. Independent multiband calculations at finite width reproduce selected lifetime-independent coefficients. For the QWZ, kagome, and magnetic BHZ models, they also reproduce the complete lifetime-linear coefficients of two components to the accuracy reported in Sec.~\ref{sec:s15-width-test}. For kagome and BHZ, the grid and energy-precision dependence was also checked.

The powers of $\tau$ and several of the geometric mechanisms are known~\cite{MandalThirdOrder2024,GongThirdOrder2026,FarragThirdOrder2026}. The identities derived here relate their multiband parent terms to the finite-width response and to the occupation sources of the shifted quasiequilibrium. A comparison with other steady-state theories must take into account their energy and occupation prescriptions~\cite{Guo2026,Kitamura2026}. The scalar reservoir used here does not describe all disorder mechanisms.

\clearpage
\section{Comparison with transport experiments}\label{sec:s16-experiments}
Section~\ref{sec:discussion} of the main text summarizes the comparison with experiment. Here we derive the voltage scaling from the coefficients in Sec.~\ref{sec:hierarchy}, give the details of the cone calculation, and discuss the constraints imposed by material properties and drive frequency.

\subsection{From a third-harmonic voltage to a dc tensor}\label{sec:s16-voltage-conversion}
With the peak-phasor convention of Sec.~\ref{sec:discussion} of the main text, the zero-current condition at $3\omega$ is $0=\sigma^{(1)}_{ai}(3\omega)E_i^{3\omega}+\chi_{a;jkl}E_j^\omega E_k^\omega E_l^\omega/4$. Inverting the linear conductivity gives
\begin{align}
 E_a^{3\omega}&=-\tfrac14\rho^{(1)}_{ai}(3\omega)
       \chi_{i;jkl} E_j^\omega E_k^\omega E_l^\omega,\nonumber\\
 \chi_{i;jkl}&=\sigma_{i;jkl}(3\omega;\omega,\omega,\omega).
 \label{eq:s16-voltage-conversion}
\end{align}
The factor $1/4$ follows from $\cos^3\omega t=(3\cos\omega t+\cos3\omega t)/4$. This relation gives the direct third-order response. A field generated at $2\omega$ can also mix with the fundamental through a second-order tensor and contribute to the measured voltage at $3\omega$. Using the dc value of $\chi$ requires $\omega\tau\ll1$ as well as input frequencies below the interband excitation scales.

For a principal-axis drive and diagonal linear resistivity, substituting $\rho^{(1)}_{aa}\propto\tau^{-1}$ into Eq.~\eqref{eq:s16-voltage-conversion} changes each conductivity power $\tau^p$ into $\tau^{p-1}$ in $E_a^{3\omega}/(E_x^\omega)^3$. This scaling assumes a fixed band structure and fixed occupation weights. In a time-reversal-invariant metal, the retained conductivity powers are $p=1,3$, giving a constant and a term proportional to $(\sigma^{(1)})^2$. The constant contains the full sum in Eq.~\eqref{eq:tau1closurealt}, including the ND and QMH distribution corrections.

Converting the field ratio to a voltage ratio also requires the probe spacings and the amplitude convention. To isolate the Hall part of the sum we apply the projection in Sec.~\ref{sec:multiband-coefficient-formulas}. A transverse measurement alone need not isolate it.

\subsection{Transverse response of nonmagnetic tellurides}\label{sec:s16-nonmagnetic-tellurides}
In thick $T_d$-MoTe$_2$, crystal symmetry suppresses the bulk in-plane second-order response while allowing third-order transport. Lai \textit{et al.} measured the transverse voltage from 10 to 100 K and compared the intercept of $|E_\perp^{3\omega}|/(E_\parallel^\omega)^3$ against $(\sigma^{(1)})^2$ with a first-principles BCP calculation. The values obtained from the device and from theory, about $0.40~\mu{\rm m}^2/{\rm V}^2$ and $1.1~\mu{\rm m}^2/{\rm V}^2$, respectively, agree within a factor of three~\cite{Lai2021BCP}.

In $T_d$-TaIrTe$_4$, Wang \textit{et al.} observed a third-order transverse voltage at zero field with an 18.57-Hz drive. The signal persisted at 300 K. Their fit gave a BCP-like intercept more than twice that in MoTe$_2$ and a Drude-like contribution that decreased more rapidly with temperature~\cite{Wang2022TaIr}.

Section~\ref{sec:s12-comparison-linear} relates the tensor conventions used in these comparisons. Table~\ref{tab:s15-hallscan-reference} separates the inverse-gap and band-metric Hall contributions in the lattice models. The disorder analysis of Ref.~\cite{GongThirdOrder2026}, discussed in Sec.~\ref{sec:discussion} of the main text, fits several powers of the linear conductivity. Fitting data for a specific material therefore requires the anisotropic linear conductivity and the scattering terms as well as the band-geometric coefficients calculated here.

\subsection{Few-layer WTe\texorpdfstring{$_2$}{2} and an identical-band comparison}\label{sec:s16-wte-comparison}
The authors of Ref.~\cite{Liu2025QuantumMetricQuadrupole} reported longitudinal and transverse intercepts of $55.6$ and $-31.8\,\mathrm{V}^{-2}$ for a drive at $74^\circ$ to the $b$ axis, together with the principal-axis mirror constraints. These measured voltage ratios are distinct from the two longitudinal cone coefficients plotted here. For the identical-band comparison in Fig.~\ref{fig:telluride}, we use the Hamiltonian of Supplemental Eq.~(S9) in Ref.~\cite{Liu2025QuantumMetricQuadrupole},
\begin{equation}
 H_{\rm D}= w k_y I+v_x k_x\sigma_x+v_y k_y\sigma_y+\Delta\sigma_z .
 \label{eq:s16-wte-cone}
\end{equation}
The parameters are $v_x=0.8$, $v_y=1.0$, and $w=0.2$ in $\mathrm{eV}\,\mathring{\mathrm A}$, and $\Delta=0.040$ eV. The variables $\bm q=(v_xk_x,v_yk_y)$ and $d=(q^2+\Delta^2)^{1/2}$ give the two energies $wk_y+s d$, with $s=\pm1$. The spinors of Sec.~\ref{sec:s14-exact-qwz} apply with $\cos\theta=\Delta/d$ and $\varphi=\arg(q_x+iq_y)$. They give
\begin{equation}
 \mathcal G_{aa}=\frac{v_a^2}{4d^2}\left(1-\frac{q_a^2}{d^2}\right),
 \qquad \widetilde{\mathcal G}_{aa}=\frac{s}{d}\mathcal G_{aa}.
\end{equation}
The dashed curves retain only the two inverse-gap-metric terms of Eq.~\eqref{eq:tau1closurealt}. Together, these reproduce the longitudinal BCP expression of Ref.~\cite{Liu2025QuantumMetricQuadrupole} using the same BCP normalization as in Eq.~\eqref{eq:geometry}. The solid curves use Eq.~\eqref{eq:tau1closurealt}, with the same bands and $T=10$ K. Each curve gives the result for one cone. Adding a time-reversed partner multiplies both longitudinal results by two.

The change from $\bm k$ to $\bm q$ gives the integration measure $d^2q/[(2\pi)^2v_xv_y]$. We integrate by parts to remove the uniform filled sea. As a separate check, Cartesian quadrature with the explicit second derivative of $\widetilde{\mathcal G}$ reproduces the cone coefficients shown here.

Define the longitudinal lifetime-linear coefficient $\Xi_a=(\hbar^2/e^4)\sigma^{(3),\tau}_{a;aaa}/\tau$. At $\mu=60$ meV, the pair $(\Xi_x,\Xi_y)$ changes from $(62.7,156.4)$ for the BCP contribution to $(53.3,119.3)$ for the full coefficient, in units of $\mathring{\mathrm A}^{2}/\mathrm{eV}$. At $\mu=45$ meV, the corresponding values are $(131.4,299.7)$ and $(38.8,-39.5)$. The cone model predicts this sign reversal of the second component without a fit to the measured off-axis voltage. With the band parameters and thermal broadening fixed, the distribution terms alone account for the difference between the curves. Converting these principal-axis coefficients into the measured off-axis voltage would also require the anisotropic linear resistivity, the carrier density, and information about the other Fermi pockets.

\begin{figure}[t]
\centering
\includegraphics[width=.89\textwidth]{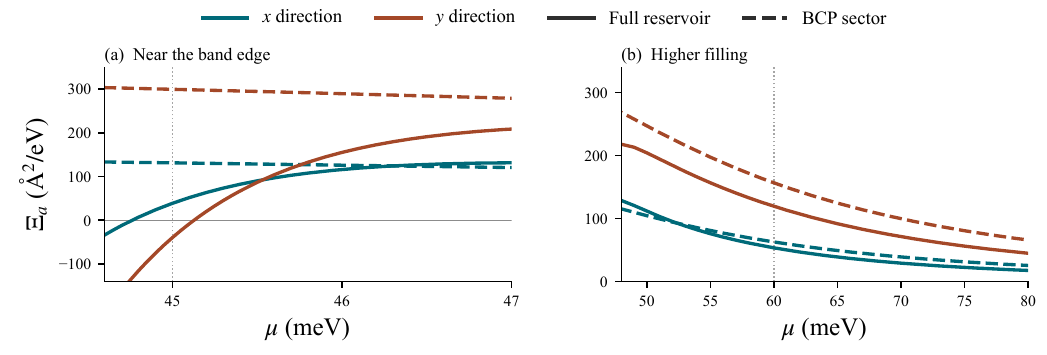}
\caption{Longitudinal lifetime-linear coefficient $\Xi_a=(\hbar^2/e^4)\sigma^{(3),\tau}_{a;aaa}/\tau$ for the cone used to interpret few-layer WTe$_2$~\cite{Liu2025QuantumMetricQuadrupole}. Dashed curves evaluate the published BCP expression. Solid curves include both reservoir distribution terms. The two panels resolve different chemical-potential ranges at 10 K. The vertical guides mark the two chemical potentials discussed in the text. All curves are calculations per cone.}
\label{fig:telluride}
\end{figure}
\subsection{Magnetic metals and reversal of the ordered state}\label{sec:s16-magnetic-metals}
The experiments on FeSn~\cite{Sankar2024FeSn}, Fe$_5$GeTe$_2$~\cite{Yu2025Ferromagnet}, and RbV$_3$Sb$_5$~\cite{Shi2026Kagome} motivate complementary tests of the magnetic-state parity discussed in Sec.~\ref{sec:discussion}. To compare these results with the reservoir tensor, we distinguish the conversion to a voltage from the reversal of the magnetic state.

For the FeSn scaling plot, the additional division by $\sigma^{(1)}_{xx}\propto\tau$ changes the voltage power from $\tau^{p-1}$ to $\tau^{p-2}$. The BCQ term of Eq.~\eqref{eq:bcq} therefore gives a constant in that plot~\cite{Zhang2023BerryMultipoles,Sankar2024FeSn}.

Reversing the complete magnetic state separates the time-reversal-even Drude and metric sectors discussed in Ref.~\cite{GongThirdOrder2026} from the time-reversal-odd sectors in Eq.~\eqref{eq:TR-parity}, but does not distinguish the Drude and metric contributions from each other. The $p=1,3$ coefficients are even, whereas the $p=0,2$ coefficients are odd. This comparison requires the same chemical potential, temperature, and positive linewidth in the reversed states, and any orbital coupling to an applied magnetic field must also be accounted for.

In a longitudinal channel, $\Omega_{aa}=0$ removes BCQ, and the positional-shift and curvature blocks have no fully symmetric part. The leading retained odd coefficient is consequently the symplectic-connection combination in Eq.~\eqref{eq:s12-comparison-long}. This criterion is more restrictive than a transverse constant response, such as that discussed for Fe$_5$GeTe$_2$~\cite{Yu2025Ferromagnet,GongThirdOrder2026} or predicted for V$_2$Se$_2$O~\cite{Xiang2026Altermagnet}.

In the kagome calculation of Sec.~\ref{sec:s15-kagome-longitudinal-window}, we vary the chemical potential and temperature, changing the Fermi weights at fixed Hamiltonian and flux. The temperature at which the two zeros merge therefore cannot determine a magnetic or charge-ordering transition temperature in RbV$_3$Sb$_5$~\cite{Shi2026Kagome}. To make that comparison we would need the temperature dependence of the reconstructed bands and domain populations.

\subsection{Additional experimental constraints}\label{sec:s16-additional-constraints}
WTe$_2$ measurements combined third-order transport with an optical probe of current-induced orbital polarization~\cite{Ye2022Orbital}. Gate-tunable Cd$_3$As$_2$ and third-order longitudinal and transverse measurements in MnBi$_2$Te$_4$ provide further tests of filling and symmetry~\cite{Zhao2023Cd3As2,LiMnBi2Te42024}. These observables provide constraints beyond those available from a fit to the lifetime dependence alone. Charge-density-wave modulation in VSe$_2$ and the response of a misfit layered compound also demonstrate the importance of the actual crystal structure~\cite{Chen2024VSe2,Li2024Misfit}. In TaIrTe$_4$, Chen \textit{et al.} found that low-temperature scaling fails when the effective carrier density changes, with a sign reversal near 134 K~\cite{Chen2026TaIrTe4}. Such a reversal differs from our numerical test, which adds the distribution correction at fixed band parameters and chemical potential.

Magnetic materials illustrate the need to separate geometry from scattering. The RuO$_2$(001) experiment of Chu \textit{et al.} attributes its dominant third-order Hall signal to skew scattering~\cite{Chu2025RuO2}. A separate study of (101)-oriented RuO$_2$, described as an altermagnet candidate, reports room-temperature longitudinal and transverse geometric responses~\cite{Chen2026RuO2}. The different orientations and scattering conditions preclude a direct identification of their coefficients.

In Fe$_3$GaTe$_2$, Cao \textit{et al.} report a magnetization-odd third-order transverse response and interpret it using second-order BCP and a symplectic connection~\cite{Cao2026Symplectic}. This work provides a precedent for the lifetime-independent Hall sector. Comparing the two symplectic connections requires examining their definitions and tensor contractions.

Recent reports extend the experimental range to broadband response in CrSb, correlation-dependent transport in FeTe, and quantum-metric signatures in Bi films~\cite{Sankar2025CrSb,Liu2025FeTe,Atencia2026Bismuth}. Ferroelectric switching in WTe$_2$ and current-induced switching in Mn$_3$Sn further show that the nonlinear state can be controlled~\cite{Wang2026Ferroelectric,Uchimura2026Mn3Sn}. Applying our formula to these materials would require the corresponding bands, magnetic or structural state, and relaxation processes. Our calculations compare contributions at fixed model parameters without fitting the absolute experimental signals.

\subsection{Different frequency and transport regimes}\label{sec:s16-frequency-regimes}
Third-harmonic signals can also arise from mechanisms outside the bulk dc regime considered here. In graphene quantum Hall states, a third-order Hall plateau has been interpreted through interactions between edge states~\cite{He2024QuantumHall}. Near the superconducting transition of CsV$_3$Sb$_5$, vortex dynamics enhance the nonlinear response~\cite{Liu2026CsV3Sb5SC}. Hot-carrier THz generation in graphene involves a changing electronic energy distribution~\cite{Hafez2018Graphene}, while an electron fluid has a distinct collision-dominated response~\cite{Sun2018Fluid}. These regimes require ingredients outside the present normal-state scalar-reservoir model.

The higher odd harmonics observed in Mn(Bi,Sb)$_2$Te$_4$ illustrate a separate issue. To isolate the cubic coefficient one must work in the weak-field limit, since fifth and higher odd powers can also contribute at $3\omega$~\cite{Li2026HigherOdd}.

\paragraph*{Contact vertices and scattering corrections.}
The discussion of scope and limitations in Sec.~\ref{sec:discussion} of the main text distinguishes Peierls contact vertices from collision corrections. The former follow by differentiating the Hamiltonian, whereas impurity self-energies and their associated vertex corrections must be computed from a scattering model~\cite{Rostami2021ManyBody}. In particular, the lifetime-linear skew term of Ref.~\cite{Barman2025Disorder} is not included in the ND and QMH distribution corrections of Sec.~\ref{sec:tau1}.

\clearpage
\section{Gauge, algebraic, and discrete-symmetry properties of the geometric tensors}
\label{sec:sm_geometry_summary}

We collect the gauge transformation laws, algebraic identities, and discrete symmetries of the band-geometric tensors in the lifetime expansion. We use the notation of the main text. Each single-band expression holds locally in momentum space away from degeneracies. In every intermediate-band sum we use the full orbital space of the specified Peierls Hamiltonian.

Under the band-dependent phase transformation $|n\rangle\to e^{i\chi_n}|n\rangle$, an off-diagonal matrix element $M_{nm}$ transforms as $M_{nm}\to e^{i(\chi_m-\chi_n)}M_{nm}$. Its phase-covariant derivative is
\begin{equation}
D_c M_{nm}=\partial_c M_{nm}-i(\Acal^{nn}_c-\Acal^{mm}_c)M_{nm}.
\end{equation}
For reference, we collect the pair tensors defined in Secs.~\ref{sec:tau1} and \ref{sec:tau0}:
\begin{align}
\mathcal Q^{nm}_{ab}&=\Acal^{nm}_a\Acal^{mn}_b=\mathcal G^{nm}_{ab}-\frac{i}{2}\Omega^{nm}_{ab},\\
\mathcal C^{nm}_{ab|c}&=\Acal^{nm}_aD_c\Acal^{mn}_b=\Gamma^{nm}_{ab|c}-i\widetilde\Gamma^{nm}_{ab|c}.
\end{align}
The bar in the connection indices identifies the covariant derivative, as in the main text. The band metric and Berry-connection polarizability are $\mathcal G^n_{ab}=\sum_{m\neq n}\mathcal G^{nm}_{ab}$ and $\widetilde{\mathcal G}^n_{ab}=2\sum_{m\neq n}\mathcal G^{nm}_{ab}/\Delta_{nm}$, respectively.

We also introduce the unsymmetrized closed-loop products
\begin{align}
\mathcal T^{nmr}_{abc}&=\Acal^{nm}_a\Acal^{mr}_b\Acal^{rn}_c,\\
\mathcal Q^{(4),nmrs}_{abcd}&=\Acal^{nm}_a\Acal^{mr}_b\Acal^{rs}_c\Acal^{sn}_d,
\end{align}
with mutually distinct band labels in each expression. Their real and imaginary parts are distinguished from the symmetrized geometric tensors of the main text. In particular, $\mathcal R^{nmr}_{abc}=\Real\mathcal T^{nmr}_{abc}$ and $\mathcal R^{nmr,\mathrm{cyc}}_{abc}=\mathcal S_{abc}\mathcal R^{nmr}_{abc}$.

The two-derivative pair tensor and derivative-inserted three-band loops are defined by
\begin{align}
\mathcal H^{nm}_{ab|cd}&=\Acal^{nm}_aD_cD_d\Acal^{mn}_b,\\
\mathcal T^{nmr;(1)}_{abc|d}&=(D_d\Acal^{nm}_a)\Acal^{mr}_b\Acal^{rn}_c,\\
\mathcal T^{nmr;(2)}_{abc|d}&=\Acal^{nm}_a(D_d\Acal^{mr}_b)\Acal^{rn}_c,\\
\mathcal T^{nmr;(3)}_{abc|d}&=\Acal^{nm}_a\Acal^{mr}_b(D_d\Acal^{rn}_c).
\end{align}
These local definitions suffice to describe the geometric products that appear before the cancellations at the lifetime-linear and lifetime-independent orders.

\begin{table}[htbp]
\centering
\small
\renewcommand{\arraystretch}{1.2}
\caption{Gauge and algebraic properties of band-pair quantities. An off-diagonal covariant quantity transforms with the phase factor $e^{i(\chi_m-\chi_n)}$. All closed products are invariant under independent band phases. The energy gap is $\Delta_{nm}=\eps_n-\eps_m$.}
\label{tab:sm_pair_geometry_summary}
\begin{tabular}{@{}p{0.19\textwidth}p{0.35\textwidth}p{0.37\textwidth}@{}}
\hline\hline
Quantity & Definition & Gauge and algebraic properties \\
\hline
Band derivatives & $u^n_{a_1\cdots a_s}=\partial_{a_1}\cdots\partial_{a_s}\eps_n$ & Gauge invariant; symmetric in all derivative indices. \\
Berry connection & $\Acal^{nm}_a=i\langle n|\partial_a m\rangle$ & Covariant for $n\neq m$; $\Acal^{nn}_a\to\Acal^{nn}_a-\partial_a\chi_n$; $(\Acal^{nm}_a)^*=\Acal^{mn}_a$. \\
Peierls vertices & $V^{nm}_{a_1\cdots a_s}=\langle n|\partial_{a_1}\cdots\partial_{a_s}H_0|m\rangle$ & Covariant off diagonal; invariant on the diagonal; Hermitian and symmetric in the derivative indices. \\
Phase-covariant derivative & $D_c M_{nm}=\partial_c M_{nm}-i(\Acal^{nn}_c-\Acal^{mm}_c)M_{nm}$ & Same gauge covariance as $M_{nm}$; complex conjugation exchanges the band labels for Hermitian matrix elements. \\
Pair geometric tensor & $\mathcal Q^{nm}_{ab}=\Acal^{nm}_a\Acal^{mn}_b$ & Invariant; $\mathcal Q^{nm}_{ba}=\mathcal Q^{mn}_{ab}=(\mathcal Q^{nm}_{ab})^*$. \\
Quantum metric & $\mathcal G^{nm}_{ab}=\Real \mathcal Q^{nm}_{ab}$ & Invariant; $\mathcal G^{nm}_{ab}=\mathcal G^{nm}_{ba}=\mathcal G^{mn}_{ab}$. \\
Berry curvature & $\Omega^{nm}_{ab}=-2\Imag \mathcal Q^{nm}_{ab}$ & Invariant; $\Omega^{nm}_{ab}=-\Omega^{nm}_{ba}=-\Omega^{mn}_{ab}$. \\
Quantum connection & $\mathcal C^{nm}_{ab|c}=\Acal^{nm}_aD_c\Acal^{mn}_b$ & Invariant; $\mathcal C^{mn}_{ab|c}=(\mathcal C^{nm}_{ab|c})^*$. The real part is band-exchange even and the imaginary part is odd. \\
Metric gradient & $\partial_c \mathcal G^{nm}_{ab}=\Gamma^{nm}_{ab|c}+\Gamma^{nm}_{ba|c}$ & Invariant; symmetric in $a,b$. \\
Curvature gradient & $\partial_c\Omega^{nm}_{ab}=2(\widetilde\Gamma^{nm}_{ab|c}-\widetilde\Gamma^{nm}_{ba|c})$ & Invariant; antisymmetric in $a,b$. \\
Band-summed tensors & $\begin{gathered}\mathcal G^n_{ab}=\sum_{m\neq n}\mathcal G^{nm}_{ab}\\\Omega^n_{ab}=\sum_{m\neq n}\Omega^{nm}_{ab}\end{gathered}$ & Invariant; retain the Cartesian symmetries of the pair tensors. \\
Energy-weighted tensors & $\begin{gathered}\widetilde{\mathcal G}^n_{ab}=2\sum_{m\neq n}\mathcal G^{nm}_{ab}/\Delta_{nm}\\\widetilde\Omega^n_{ab}=\sum_{m\neq n}\Omega^{nm}_{ab}/\Delta_{nm}^2\end{gathered}$ & Invariant; $\widetilde{\mathcal G}^n_{ab}$ is symmetric and $\widetilde\Omega^n_{ab}$ is antisymmetric in $a,b$. \\
\hline\hline
\end{tabular}
\end{table}

For the lowest isolated band $n$, all gaps $\Delta_{nm}$ with $m\neq n$ are negative. Since the pair metric satisfies $u_a \mathcal G^{nm}_{ab}u_b\geq0$ for every real vector $\bm u$, the Berry-connection-polarizability tensor obeys
\begin{equation}
u_a\widetilde{\mathcal G}^n_{ab}u_b\leq0.
\end{equation}
Negative semidefiniteness leaves the sign of each off-diagonal component unconstrained.

The real and symplectic components of the pair torsion are
\begin{align}
\Upsilon^{nm}_{a|bc}&=\Gamma^{nm}_{ab|c}-\Gamma^{nm}_{ac|b},\\
\widetilde\Upsilon^{nm}_{a|bc}&=\widetilde\Gamma^{nm}_{ab|c}-\widetilde\Gamma^{nm}_{ac|b}.
\end{align}
The flatness of the complete Berry-connection matrix relates both components to three-band loops,
\begin{align}
\Upsilon^{nm}_{a|bc}&=\sum_{r\neq n,m}\Imag\left[\mathcal T^{nmr}_{abc}-\mathcal T^{nmr}_{acb}\right],\\
\widetilde\Upsilon^{nm}_{a|bc}&=\sum_{r\neq n,m}\Real\left[\mathcal T^{nmr}_{abc}-\mathcal T^{nmr}_{acb}\right].
\end{align}
Both torsions vanish in a complete two-band model. For the two-derivative pair tensor, the covariant-derivative commutator gives
\begin{equation}
\mathcal H^{nm}_{ab|cd}-\mathcal H^{nm}_{ab|dc}=-i(\Omega^m_{cd}-\Omega^n_{cd})\mathcal Q^{nm}_{ab}.
\end{equation}
The derivative-inserted loops satisfy the product rule
\begin{equation}
\partial_d\mathcal T^{nmr}_{abc}=\sum_{q=1}^3\mathcal T^{nmr;(q)}_{abc|d}.
\end{equation}
We use these relations to express explicit multiband products in terms of derivatives of lower-order geometric tensors.

\begin{table}[htbp]
\centering
\small
\renewcommand{\arraystretch}{1.2}
\caption{Gauge-invariant torsions and higher geometric products. The three- and four-band loops have mutually distinct band labels. Repeated-label products are classified separately.}
\label{tab:sm_higher_geometry_summary}
\begin{tabular}{@{}p{0.19\textwidth}p{0.35\textwidth}p{0.37\textwidth}@{}}
\hline\hline
Quantity & Definition & Algebraic properties \\
\hline
Real pair torsion & $\Upsilon^{nm}_{a|bc}=\Gamma^{nm}_{ab|c}-\Gamma^{nm}_{ac|b}$ & Antisymmetric in $b,c$; even under exchange of $n,m$; vanishes in a complete two-band model. \\
Symplectic pair torsion & $\widetilde\Upsilon^{nm}_{a|bc}=\widetilde\Gamma^{nm}_{ab|c}-\widetilde\Gamma^{nm}_{ac|b}$ & Antisymmetric in $b,c$; odd under exchange of $n,m$; vanishes in a complete two-band model. \\
Three-band loop & $\mathcal T^{nmr}_{abc}=\Acal^{nm}_a\Acal^{mr}_b\Acal^{rn}_c$ & $\mathcal T^{nmr}_{abc}=\mathcal T^{mrn}_{bca}$; $(\mathcal T^{nmr}_{abc})^*=\mathcal T^{nrm}_{cba}$. \\
Real and imaginary loops & $\Real\mathcal T^{nmr}_{abc}$, $\Imag\mathcal T^{nmr}_{abc}$ & The real part is even and the imaginary part is odd under reversal of the directed loop. \\
Two-derivative pair tensor & $\mathcal H^{nm}_{ab|cd}=\Acal^{nm}_aD_cD_d\Acal^{mn}_b$ & $(\mathcal H^{nm}_{ab|cd})^*=\mathcal H^{mn}_{ab|cd}$; exchange of $c,d$ is governed by the curvature commutator. \\
Derivative-inserted three-band loops & $\mathcal T^{nmr;(q)}_{abc|d}$, $q=1,2,3$ & Complex conjugation reverses the loop and exchanges insertions $1,3$. The sum over insertions gives $\partial_d\mathcal T^{nmr}_{abc}$. \\
Four-band loop & $\mathcal Q^{(4),nmrs}_{abcd}=\Acal^{nm}_a\Acal^{mr}_b\Acal^{rs}_c\Acal^{sn}_d$ & $\mathcal Q^{(4),nmrs}_{abcd}=\mathcal Q^{(4),mrsn}_{bcda}$; $(\mathcal Q^{(4),nmrs}_{abcd})^*=\mathcal Q^{(4),nsrm}_{dcba}$. \\
Repeated-label quartic products & $\mathcal Q^{nm}_{ab}\mathcal Q^{ns}_{cd}$ or $\mathcal Q^{nm}_{ad}\mathcal Q^{mr}_{bc}$ & Contain two or three distinct band labels; excluded from the four-distinct-band sector. \\
Symmetrized connection and real loop & $\begin{gathered}\Gam^{nm,\mathrm{cyc}}_{abc}=\mathcal S_{abc}\widetilde\Gamma^{nm}_{ab|c}\\\mathcal R^{nmr,\mathrm{cyc}}_{abc}=\mathcal S_{abc}\Real\mathcal T^{nmr}_{abc}\end{gathered}$ & Fully symmetric in $a,b,c$; enter the tensors $C^n$, $L^n$, and $\mathcal P^n$ with different energy weights. \\
\hline\hline
\end{tabular}
\end{table}

\subsection{Transformation under inversion and time reversal}

We compare each Hamiltonian with its inversion-transformed or time-reversed partner at the same orbital embedding. Barred indices label the partner bands.

We choose a local sewn gauge in which the symmetry matrices in the embedded orbital basis are independent of momentum. Other orbital conventions require the corresponding position-covariant derivatives. The transformation laws for gauge-invariant products are independent of these local phase choices.

Under spatial inversion $\mathcal P$, the off-diagonal Berry connection transforms as
\begin{equation}
(\Acal^{\bar n\bar m}_a)^{\mathcal P}(-\bk)=-\Acal^{nm}_a(\bk),
\end{equation}
whereas under time reversal $\mathcal T$,
\begin{equation}
(\Acal^{\bar n\bar m}_a)^{\mathcal T}(-\bk)=(\Acal^{nm}_a(\bk))^*.
\end{equation}
Under time reversal, complex conjugation of the factor $i$ in the Berry connection cancels the minus sign from the momentum derivative. Each additional phase-covariant momentum derivative contributes a further minus sign under either operation.

Consequently, for a gauge-invariant monomial $X$ containing $N_A$ Berry connections and a total of $N_\nabla$ explicit momentum derivatives acting on them, the transformation laws are
\begin{align}
X^{\mathcal P}(-\bk)&=(-1)^{N_A+N_\nabla}X(\bk),\\
X^{\mathcal T}(-\bk)&=(-1)^{N_\nabla}X^*(\bk),
\label{eq:sm_general_geometric_parity}
\end{align}
with all band labels transformed accordingly. The monomial here is the complex product itself, before taking its real or imaginary part. Energy gaps and occupation factors are invariant under the corresponding transformations. Explicit derivatives of band energies contribute the usual minus sign for each momentum derivative.

The transformation laws in the table hold even when the Hamiltonian breaks inversion or time-reversal symmetry. In a magnetic system, time reversal relates the original state to the state with reversed magnetic order. To compare their conductivities we must also hold fixed the positive linewidth, temperature, chemical potential, and scalar-reservoir prescription.

\begin{table}[htbp]
\centering
\small
\renewcommand{\arraystretch}{1.2}
\caption{Transformation properties under inversion $\mathcal P$ and time reversal $\mathcal T$. All entries refer to the transformed Hamiltonian at $-\bk$, with the partner band labels understood. A plus or minus sign denotes even or odd transformation of a real quantity. An asterisk denotes complex conjugation.}
\label{tab:sm_discrete_symmetry_summary}
\begin{tabular}{@{}lcc@{}}
\hline\hline
Quantity & Inversion & Time reversal \\
\hline
$\eps_n$, $\Delta_{nm}$, $f_n^{(p)}$ & $+$ & $+$ \\
$u^n_{a_1\cdots a_s}$ & $(-1)^s$ & $(-1)^s$ \\
$V^{nm}_{a_1\cdots a_s}$ & $(-1)^s V$ & $(-1)^s V^*$ \\
$\Acal^{nm}_a$ ($n\neq m$, sewn gauge) & $-\Acal$ & $\Acal^*$ \\
$\mathcal Q^{nm}_{ab}$ & $\mathcal Q$ & $\mathcal Q^*$ \\
$\mathcal G^{nm}_{ab}$, $\mathcal G^n_{ab}$, $\widetilde{\mathcal G}^n_{ab}$ & $+$ & $+$ \\
$\Omega^{nm}_{ab}$, $\Omega^n_{ab}$, $\widetilde\Omega^n_{ab}$ & $+$ & $-$ \\
$\mathcal C^{nm}_{ab|c}$ & $-\mathcal C$ & $-\mathcal C^*$ \\
$\Gamma^{nm}_{ab|c}$, $\Upsilon^{nm}_{a|bc}$, $\partial_c \mathcal G^{nm}_{ab}$ & $-$ & $-$ \\
$\widetilde\Gamma^{nm}_{ab|c}$, $\widetilde\Upsilon^{nm}_{a|bc}$, $\partial_c\Omega^{nm}_{ab}$ & $-$ & $+$ \\
$\mathcal T^{nmr}_{abc}$ & $-\mathcal T$ & $\mathcal T^*$ \\
$\Real\mathcal T^{nmr}_{abc}$ & $-$ & $+$ \\
$\Imag\mathcal T^{nmr}_{abc}$ & $-$ & $-$ \\
$\mathcal H^{nm}_{ab|cd}$ & $\mathcal H$ & $\mathcal H^*$ \\
$\mathcal T^{nmr;(q)}_{abc|d}$ & $\mathcal T^{(q)}$ & $-(\mathcal T^{(q)})^*$ \\
$\Real\mathcal T^{nmr;(q)}_{abc|d}$ & $+$ & $-$ \\
$\Imag\mathcal T^{nmr;(q)}_{abc|d}$ & $+$ & $+$ \\
$\mathcal Q^{(4),nmrs}_{abcd}$ & $\mathcal Q^{(4)}$ & $(\mathcal Q^{(4)})^*$ \\
$\Imag\mathcal Q^{(4),nmrs}_{abcd}$ & $+$ & $-$ \\
$\Gam^{nm,\mathrm{cyc}}_{abc}$, $\mathcal R^{nmr,\mathrm{cyc}}_{abc}$ & $-$ & $+$ \\
$C^n_{abc}$, $L^n_{abc}$, $\mathcal P^n_{a|bc}$ & $-$ & $+$ \\
\hline\hline
\end{tabular}
\end{table}

Equation~\eqref{eq:sm_general_geometric_parity} also gives the time-reversal parity of the lifetime coefficients. The band metric and the BCP are even, and the Berry curvature is odd. The symplectic connection and the real three-band loop are both even. Each enters the lifetime-independent conductivity with an extra momentum derivative or a band velocity, making its contribution odd. This agrees with the direct derivation of the conductivity transformation law in Appendix G.

\FloatBarrier

\end{document}